\documentclass[11pt]{article}

\usepackage[margin=1in]{geometry}
\usepackage{amsthm,amsmath,amsfonts,amssymb}
\usepackage[authoryear]{natbib}
\usepackage{graphicx}
\usepackage{subcaption}
\usepackage{tikz}
\usetikzlibrary{arrows.meta,positioning,calc,fit,backgrounds}
\usepackage{booktabs}
\usepackage{lscape}
\usepackage{array}
\usepackage[figuresright]{rotating}
\usepackage{authblk}
\usepackage{docmute}   
\usepackage{comment}
\usepackage[colorlinks,citecolor=blue,urlcolor=blue,linkcolor=blue]{hyperref}
\theoremstyle{plain}

\newtheorem{theorem}{Theorem}[section]
\newtheorem{lemma}[theorem]{Lemma}
\theoremstyle{definition}
\newtheorem{assumption}[theorem]{Assumption}

\newcommand{\indep}{\perp\!\!\!\perp}

\excludecomment{frontmatter}       
\excludecomment{submissiononly}    
\newenvironment{funding}{\section*{Funding}}{\par}
\newenvironment{acks}[1][Acknowledgments]{\section*{#1}}{\par}
\newenvironment{supplement}{\section*{Supplementary material and software}}{\par}

\newcommand*{\mainnum}[2]{}
\newcommand*{\mainref}[1]{\ref{#1}}
\newcommand*{\maineqref}[1]{\eqref{#1}}

\title{\textbf{On the legitimacy of causal mediation analysis for environmental mixtures using latent exposure models}}
\author[1]{Henan Xu}
\author[1]{Cheng-Han Yang}
\author[2]{Jonathan Boss}
\author[3]{Brian D. M. Tom}
\author[1]{Joshua L. Warren}
\author[4]{Amber L. Cathey}
\author[4]{John D. Meeker}
\author[1]{Fan Li}
\author[1]{Bhramar Mukherjee\thanks{Corresponding author: \href{mailto:bhramar.mukherjee@yale.edu}{bhramar.mukherjee@yale.edu}}}
\affil[1]{Department of Biostatistics, Yale School of Public Health}
\affil[2]{Eli Lilly and Company}
\affil[3]{MRC Biostatistics Unit, University of Cambridge}
\affil[4]{Department of Environmental Health Sciences, University of Michigan School of Public Health}
\date{}

\begin{document}
\maketitle

\begin{abstract}
Environmental mixture studies often measure correlated biomarkers reflecting shared exposure sources, related molecular structures, or common metabolic pathways. These measurements are often modelled as indicators of latent factors subsequently treated as proxy exposures in analyses claimed to be causal, without rigorously examining the structural assumptions required for that causal interpretation. We examine when such a latent exposure can legitimately be used in a subsequent causal mediation analysis. In the Puerto Rico Testsite for Exploring Contamination Threats (PROTECT), an ongoing birth cohort study funded by the NIEHS Superfund Research Program, we study whether the effect of latent phthalate exposures on gestational age is mediated through the lipoxygenase pathway. We nonparametrically identify natural direct, indirect, and total effects under causal and structural exposure latency assumptions, essentially requiring that exposure measures carry no additional information about the mediator and outcome jointly given latent exposure factors and covariates. We then address how structural sufficiency can be assessed from observed data and develop five tests, spanning parametric Gaussian, assumption-lean projection and kernel procedures. For estimation under the stated causal and structural assumptions, we compare a naive two-stage approach with joint likelihood and Bayesian estimation of the latent-variable mediation model. In 469 participants from the PROTECT study, the proposed tests find no evidence against the structural sufficiency assumption. An interquartile-range increase in the first latent exposure factor, characterized by prominent loadings for biomarkers of DBP and DiBP, phthalates commonly used in adhesives and coatings, is estimated to decrease gestational age by 1.83 days (95\% CI: \(0.03\) to \(3.62\)). An estimated \(20.8\%\) of this total effect is mediated through a biomarker (15-oxoETE) of the lipoxygenase pathway, corresponding to a marginally statistically significant natural indirect effect. An implementation of the proposed methods is available in the \texttt{LExMed} R package at \url{https://github.com/henan-xu/LExMed}.
\end{abstract}


\let\origbibliographystyle\bibliographystyle
\renewcommand{\bibliographystyle}[1]{\origbibliographystyle{plainnat}}

\begin{frontmatter}
\title{On the legitimacy of causal mediation analysis for environmental mixtures using latent exposure models}
\runtitle{Causal mediation analysis with latent exposure models}

\begin{aug}
\author[A]{\fnms{Henan}~\snm{Xu}\ead[label=e1]{henan.xu@yale.edu}\orcid{0009-0009-3106-7615}}
\author[A]{\fnms{Cheng-Han}~\snm{Yang}\ead[label=e2]{cheng-han.yang@yale.edu}\orcid{0000-0002-4161-3140}}
\author[B]{\fnms{Jonathan}~\snm{Boss}\ead[label=e3]{jonathan.boss350@gmail.com}\orcid{0000-0001-5285-3038}}
\author[C]{\fnms{Brian D. M.}~\snm{Tom}\ead[label=e4]{brian.tom@mrc-bsu.cam.ac.uk}\orcid{0000-0002-3335-9322}}
\author[A]{\fnms{Joshua L.}~\snm{Warren}\ead[label=e5]{joshua.warren@yale.edu}\orcid{0000-0002-6274-6970}}
\author[D]{\fnms{Amber L.}~\snm{Cathey}\ead[label=e6]{acathey@umich.edu}\orcid{0000-0003-4562-7053}}
\author[D]{\fnms{John D.}~\snm{Meeker}\ead[label=e7]{meekerj@umich.edu}\orcid{0000-0001-8357-5085}}
\author[A]{\fnms{Fan}~\snm{Li}\ead[label=e8]{fan.f.li@yale.edu}\orcid{0000-0001-6183-1893}}
\author[A]{\fnms{Bhramar}~\snm{Mukherjee}\ead[label=e9]{bhramar.mukherjee@yale.edu}\orcid{0000-0003-0118-4561}}
\address[A]{Department of Biostatistics, Yale School of Public Health \printead[presep={ ,\ }]{e1,e2,e5,e8,e9}}

\address[B]{Eli Lilly and Company \printead[presep={,\ }]{e3}}

\address[C]{MRC Biostatistics Unit, University of Cambridge \printead[presep={,\ }]{e4}}
\address[D]{%
  Department of Environmental Health Sciences,
  University of Michigan School of Public Health
  \printead[presep={,\ }]{e6,e7}}
\end{aug}

\begin{abstract}
Environmental mixture studies often measure correlated biomarkers reflecting shared exposure sources, related molecular structures, or common metabolic pathways. These measurements are often modelled as indicators of latent factors subsequently treated as proxy exposures in analyses claimed to be causal, without rigorously examining the structural assumptions required for that causal interpretation. We examine when such a latent exposure can legitimately be used in a subsequent causal mediation analysis. In the Puerto Rico Testsite for Exploring Contamination Threats (PROTECT), an ongoing birth cohort study funded by the NIEHS Superfund Research Program, we study whether the effect of latent phthalate exposures on gestational age is mediated through the lipoxygenase pathway. We nonparametrically identify natural direct, indirect, and total effects under causal and structural exposure latency assumptions, essentially requiring that exposure measures carry no additional information about the mediator and outcome jointly given latent exposure factors and covariates. We then address how structural sufficiency can be assessed from observed data and develop five tests, spanning parametric Gaussian, assumption-lean projection and kernel procedures. For estimation under the stated causal and structural assumptions, we compare a naive two-stage approach with joint likelihood and Bayesian estimation of the latent-variable mediation model. In 469 participants from the PROTECT study, the proposed tests find no evidence against the structural sufficiency assumption. An interquartile-range increase in the first latent exposure factor, characterized by prominent loadings for biomarkers of DBP and DiBP, phthalates commonly used in adhesives and coatings, is estimated to decrease gestational age by 1.83 days (95\% CI: \(0.03\) to \(3.62\)). An estimated \(20.8\%\) of this total effect is mediated through a biomarker (15-oxoETE) of the lipoxygenase pathway, corresponding to a marginally statistically significant natural indirect effect. An implementation of the proposed methods is available in the \texttt{LExMed} R package at \url{https://github.com/henan-xu/LExMed}.
\end{abstract}


\end{frontmatter}

\section{Introduction}
\label{sec:introduction}

\subsection{Latent variable modelling for environmental mixtures}
\label{subsec:protect-motivation}

Chemicals measured in environmental health studies can have correlated concentrations when they originate from a common source, such as an industrial facility or a personal-care product. Variation in a shared source can cause exposure levels, and hence biomarker concentrations such as urinary metabolites of the same chemical, to vary together \citep{silva2006measurement}. Environmental epidemiologists have long used this joint variation to characterize lower-dimensional exposure patterns. In air pollution research, absolute principal component scores \citep{thurston1985quantitative} and, later, positive matrix factorization \citep{paatero1994positive,su2014modeling} estimated source contributions that then served as exposure variables in analyses of health outcomes \citep{laden2000association,lall2011distributed}. Related work has treated multiple exposure biomarkers as indicators of a latent variable and linked it to health outcomes \citep{sanchez2005structural,sanchez2009estimating,sanchez2012latent}. Other environmental mixture analyses construct deterministic summaries from the observed exposures, either unsupervised or through outcome-guided selection or weighting \citep{sun2013statistical,park2014environmental,carrico2015characterization}, and use them in health models, including mediation analyses \citep{aung2020application,mcgrath2026comparison}.

However, answering a causal question with any such dimension-reduced summary first requires specifying which exposure level is changed in the causal contrast, that of the observed measurements or that of the latent factors. A constructed summary variable is explicitly a deterministic function of the observed measurements. The measurements may instead be treated as indicators of an underlying latent exposure. The causal contrast then involves changing, or intervening on, the latent exposure, for example by reducing industrial emissions or regulating the chemical content of products, instead of directly setting biomarker concentrations. Such a contrast is causal only under implicit structural requirements, namely that the latent exposure carries the causal exposure role and that the observed measurements serve only as its manifestations. For a total effect, these requirements concern the joint distribution of the observed measurements and the outcome \citep{vanderweele2022statistical}, and for mediation, that of the observed measurements, mediator, and outcome, in both cases conditional on the latent exposure and covariates. Investigators who use estimated latent factors in mediation models invoke these requirements implicitly but seldom formalize or examine their legitimacy in a causal framework.

These structural requirements are directly relevant to our motivating question about prenatal phthalate exposure, which is typically assessed through urinary biomarkers of maternal exposure to compounds such as DEP, DBP, and DEHP \citep{cantonwine2014urinary}. Exposure to these compounds can arise from food and personal-care products, from PVC and vinyl products, furnishings, and textiles \citep{schettler2006human,rodriguez2020determinants}, and, in occupational settings, from phthalate production and PVC and rubber-product manufacturing \citep{hines2009urinary}. Because differences in maternal exposure to a shared source induce covariation among the corresponding biomarkers, shown by grouped correlations among the measured metabolites in this paper (Figure~S10(a) in Appendix~J), we represent these unobserved exposure processes by latent variables, with the urinary biomarkers as their indicators. Our mediation question is whether these exposures affect gestational age in part through inflammatory signalling. The lipoxygenase pathway is of particular interest because its lipid signalling products have been associated with prenatal phthalate exposure and preterm birth \citep{park2023associations,aung2019prediction}. To study this potential mediating pathway, we consider 15-oxoeicosatetraenoic acid (15-oxoETE), a lipid metabolite formed downstream of 15-lipoxygenase, as a potential mediator \citep{snyder2015oxoeicosatetraenoic}. We investigate this question in the Puerto Rico Testsite for Exploring Contamination Threats (PROTECT), a prospective pregnancy cohort in northern Puerto Rico \citep{meeker2013distribution,cantonwine2014urinary}.

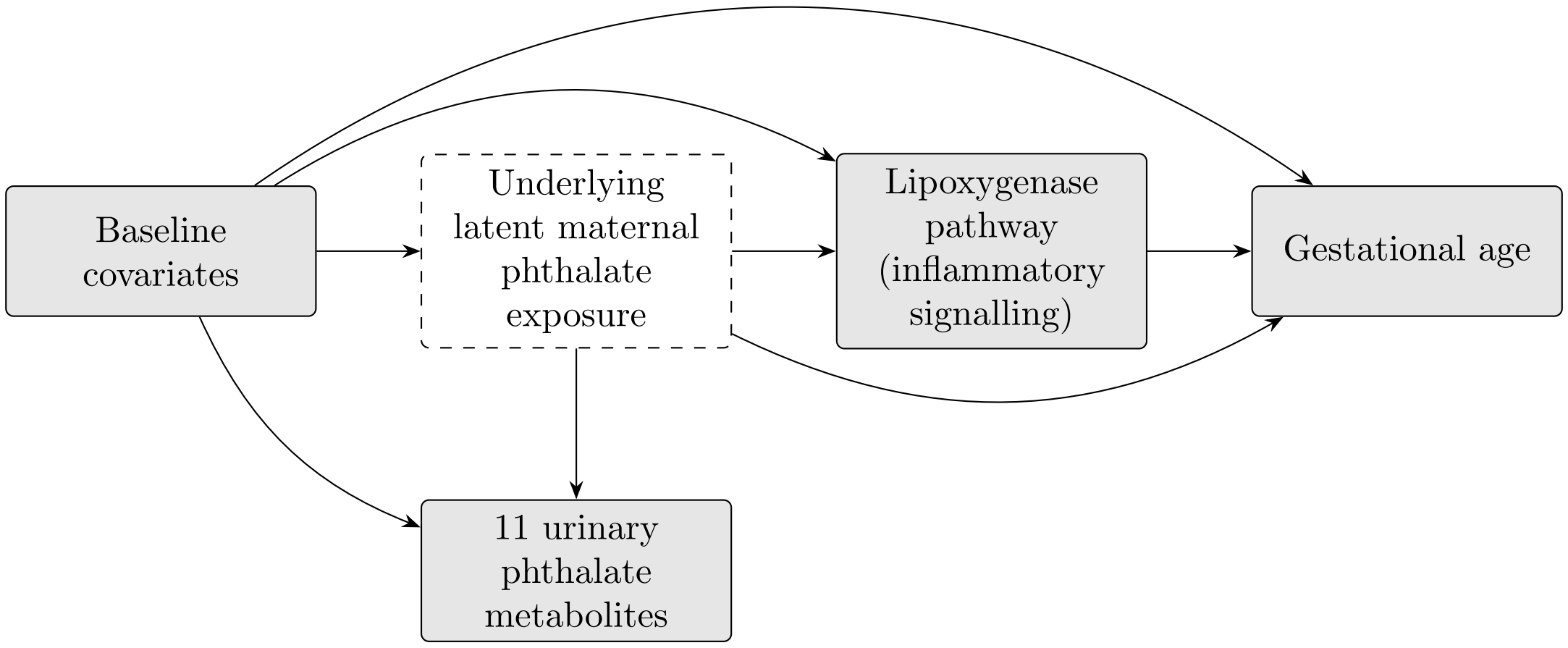
\begin{figure}[t]
\centering
\begin{tikzpicture}[
    scale=0.95,
    transform shape,
    >=Stealth,
    obs/.style={
      draw,
      rounded corners=2pt,
      fill=gray!20,
      text width=2.7cm,
      minimum height=1.25cm,
      align=center,
      inner sep=4pt,
      font=\small,
      execute at begin node={
        \hyphenpenalty=10000\relax
        \exhyphenpenalty=10000\relax
      }
    },
    lat/.style={
      draw,
      rounded corners=2pt,
      dashed,
      text width=2.7cm,
      minimum height=1.25cm,
      align=center,
      inner sep=4pt,
      font=\small,
      execute at begin node={
        \hyphenpenalty=10000\relax
        \exhyphenpenalty=10000\relax
      }
    },
    every edge/.style={draw, ->}
  ]

  \node[obs] (C) {
    Baseline covariates
  };

  \node[lat] (L) [right=1cm of C] {
    Underlying latent maternal phthalate exposure
  };

  \node[obs] (X) [below=1.45cm of L] {
    11 urinary phthalate\\
    metabolites
  };

  \node[obs] (M) [right=1cm of L] {
    Lipoxygenase pathway  (inflammatory signalling)
  };

  \node[obs] (Y) [right=1cm of M] {
    Gestational age
  };

  \path (C) edge (L);
  \path (C) edge[bend right=22] (X);
  \path (C) edge[bend left=30] (M);
  \path (C) edge[bend left=35] (Y);

  \path (L) edge (X);
  \path (L) edge (M);
  \path (L) edge[bend right=28] (Y);

  \path (M) edge (Y);

\end{tikzpicture}

\caption{
Proposed causal mediation model for PROTECT. The underlying latent maternal phthalate exposure generates 11 urinary metabolites and may affect gestational age directly and indirectly through the lipoxygenase pathway, which produces lipid metabolites involved in inflammatory signalling. 15-Oxoeicosatetraenoic acid (15-oxoETE), a downstream metabolite of 15-lipoxygenase, is the measured mediator. Baseline covariates include maternal age, educational attainment, pre-pregnancy body mass index, and parity.
}
\label{fig:protect-dag}
\end{figure}

For the PROTECT analysis, we treat 11 urinary phthalate metabolites as indicators of the latent maternal phthalate exposure (Figure~\ref{fig:protect-dag}). We model this latent exposure as three-dimensional, with the dimension selected by parallel analysis \citep{horn1965rationale} in a sample of 1,333 participants with complete exposure and covariate data, without using 15-oxoETE or gestational age. The metabolites were measured at approximately 18 weeks of gestation and 15-oxoETE at approximately 26 weeks, with gestational age recorded at delivery. We study whether changes in the latent exposure affect gestational age and whether 15-oxoETE mediates any such effect. As this formulation assigns the causal exposure role to the latent variable, we also assess whether the metabolites can be treated solely as manifestations of the latent exposure in relation to 15-oxoETE and gestational age jointly.

\subsection{The methodological challenge: causal mediation analysis with latent exposures}
\label{subsec}

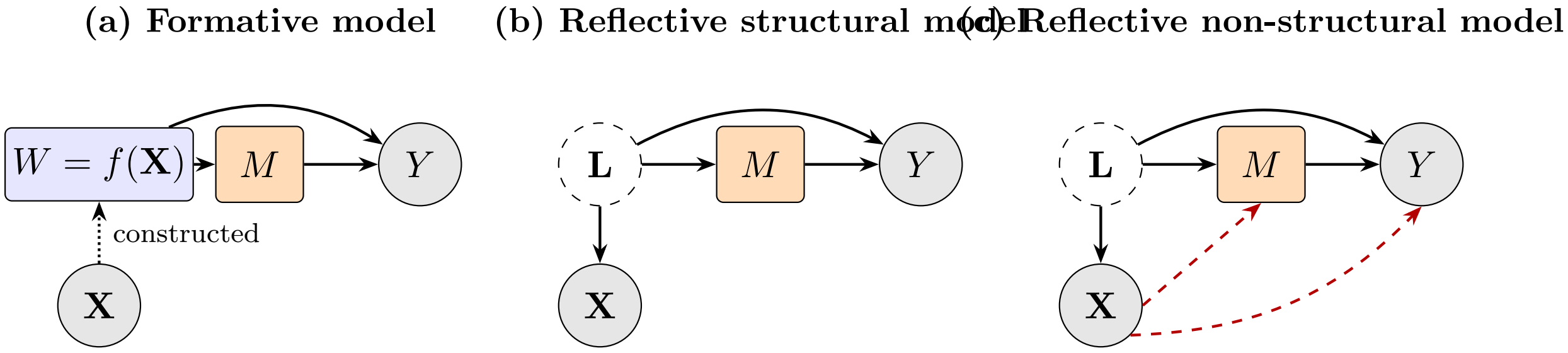
\begin{figure}[t]
\centering

\resizebox{\textwidth}{!}{%
\begin{tikzpicture}[
  >=Stealth,
  obs/.style={
    draw,
    circle,
    fill=gray!20,
    minimum size=0.85cm,
    inner sep=1pt
  },
  lat/.style={
    draw,
    circle,
    dashed,
    fill=white,
    minimum size=0.85cm,
    inner sep=1pt
  },
  med/.style={
    draw,
    rounded corners=2pt,
    fill=orange!28,
    minimum width=0.90cm,
    minimum height=0.78cm,
    inner sep=2pt
  },
  summary/.style={
    draw,
    rounded corners=2pt,
    fill=blue!10,
    minimum width=1.30cm,
    minimum height=0.75cm,
    inner sep=2pt
  },
  arr/.style={
    -{Stealth[length=2mm]},
    thick
  },
  constr/.style={
    -{Stealth[length=2mm]},
    densely dotted,
    thick
  },
  violation/.style={
    -{Stealth[length=2mm]},
    dashed,
    thick,
    red!70!black
  },
  paneltitle/.style={
    font=\small\bfseries,
    align=center
  }
]

\begin{scope}[xshift=0cm]

  \node[paneltitle] at (1.65,1.45)
    {(a) Formative model};

  \node[summary] (SA) at (0,0) {$W=f(\mathbf X)$};
  \node[obs]     (XA) at (0,-1.45) {$\mathbf X$};
  \node[med]     (MA) at (1.65,0) {$M$};
  \node[obs]     (YA) at (3.30,0) {$Y$};

  \draw[constr]
    (XA) --
    node[right, font=\scriptsize] {constructed}
    (SA);

  \draw[arr] (SA) -- (MA);
  \draw[arr] (MA) -- (YA);
  \draw[arr] (SA) to[bend left=28] (YA);

\end{scope}

\begin{scope}[xshift=5.15cm]

  \node[paneltitle] at (1.65,1.45)
    {(b) Reflective structural model};

  \node[lat] (LB) at (0,0) {$\mathbf L$};
  \node[obs] (XB) at (0,-1.45) {$\mathbf X$};
  \node[med] (MB) at (1.65,0) {$M$};
  \node[obs] (YB) at (3.30,0) {$Y$};

  \draw[arr] (LB) -- (XB);
  \draw[arr] (LB) -- (MB);
  \draw[arr] (MB) -- (YB);
  \draw[arr] (LB) to[bend left=28] (YB);

\end{scope}

\begin{scope}[xshift=10.30cm]

  \node[paneltitle] at (1.65,1.45)
    {(c) Reflective non-structural model};

  \node[lat] (LC) at (0,0) {$\mathbf L$};
  \node[obs] (XC) at (0,-1.45) {$\mathbf X$};
  \node[med] (MC) at (1.65,0) {$M$};
  \node[obs] (YC) at (3.30,0) {$Y$};

  \draw[arr] (LC) -- (XC);
  \draw[arr] (LC) -- (MC);
  \draw[arr] (MC) -- (YC);
  \draw[arr] (LC) to[bend left=28] (YC);

  \draw[violation] (XC.east) -- (MC.south);
  \draw[violation] (XC.south east)
    to[bend right=22] (YC.south);

\end{scope}

\end{tikzpicture}%
}

\caption{
A formative representation and two causal interpretations of a reflective representation in a mediation analysis. In the formative model (a), a summary \(W=f(\mathbf X)\) is constructed from the observed exposures and carried into the mediation model. Panels (b) and (c) are both reflective latent factor models in which the latent exposure \(\mathbf L\) generates the observed exposures \(\mathbf X\). Under the structural model in (b), the observed exposures have no additional paths to the mediator or outcome once \(\mathbf L\) is accounted for. In the non-structural model (c), the dashed arrows indicate that one or both direct paths from observed exposures may be present. Baseline covariates are omitted for clarity.
}
\label{fig:composite-reflective}

\end{figure}

Answering the PROTECT question within a causal mediation framework first requires formalizing a latent exposure that generates the observed biomarkers. \citet{vanderweele2022constructed} distinguishes formative and reflective lower-dimensional representations of a multivariate exposure vector. Under a formative representation (Figure~\ref{fig:composite-reflective}(a)), a summary $W=f(\mathbf X)$ of the observed exposures enters the mediation analysis, as in existing mediation methods for environmental mixtures \citep{aung2020application,mcgrath2026comparison}. Under a reflective representation (Figure~\ref{fig:composite-reflective}(b)--(c)), a latent exposure $\mathbf L$ generates the observed indicators $\mathbf X$, and a contrast between $\mathbf L=\boldsymbol\ell$ and $\mathbf L=\boldsymbol\ell'$ compares two upstream exposure states, under each of which $\mathbf X$ follows its conditional distribution given $\mathbf L$.

Existing causal methods involving latent variables have primarily addressed total-effect analysis when the outcome is latent \citep{stoetzer2025causal,fu2026nonparametric,landy2025causal} and mediation analysis when the mediator is latent \citep{albert2016causal,derkach2019high}, with limited work placing the latent variable at the exposure node. \citet{hammerton2024counterfactual} define mediation effects for a categorical latent exposure, but proceed with standard identifying assumptions and focus on estimation under class-assignment uncertainty. In the context of mediation analysis, no existing work treats an environmental exposure mixture as a multivariate reflective latent exposure. More broadly, existing literature offers neither a formal identification theory for causal mediation effects defined with respect to a latent exposure nor tools to assess whether such an exposure has the structural interpretation that mediation requires.

The closest statistical treatment of this structural question is provided by \citet{vanderweele2022statistical}, who distinguish a basic reflective factor model from a structurally sufficient one, in which the latent factor fully accounts for the indicators' relationships with an external variable. They show that structural sufficiency imposes observable restrictions and can therefore be rejected empirically. For mediation, a structurally sufficient latent exposure leaves no direct paths from the indicators to the mediator or the outcome (Figure~\ref{fig:composite-reflective}(b)), and such paths may be present under structural insufficiency (Figure~\ref{fig:composite-reflective}(c)). Their procedures, however, consider a univariate factor and one discrete external variable at a time. PROTECT instead involves a multivariate latent exposure, a continuous mediator and outcome that must be assessed jointly, and baseline covariates. Our central testing challenge is therefore to extend their strategy to this mediation setting, by deriving the restrictions that structural sufficiency places on the observed data and testing these restrictions with flexible, assumption-lean procedures.

We address these challenges within a causal mediation framework for a multivariate latent exposure. First, we define total, natural direct, and natural indirect effects with respect to the latent exposure and show that they are nonparametrically identified in two steps. Under the standard causal mediation assumptions, the effects are expressed through the mediator distribution given the latent exposure and covariates and the outcome mean given the latent exposure, mediator, and covariates, which the exposure latency assumptions then identify from the distribution of the observed data. Second, we derive the restrictions that structural sufficiency places on the distribution of the observed exposures, mediator, and outcome under a linear factor model, and develop five tests of whether these restrictions hold, namely two parametric Gaussian procedures for a continuous mediator and outcome, and three assumption-lean covariance and kernel procedures that also accommodate discrete mediators and outcomes. Under the assumptions of each test, rejection provides evidence against structural sufficiency. Third, for estimation, we compare a naive two-stage procedure with joint maximum likelihood and Bayesian approaches. Finally, we evaluate these procedures in simulation studies and apply the framework to the motivating PROTECT mediation question. Together, these developments provide a principled, end-to-end pipeline for causal mediation analysis with a latent exposure that defines and identifies causal effects, assesses structural sufficiency for mediation, and provides causally defensible estimates with proper uncertainty quantification.

\section{Causal mediation analysis with latent exposures}
\label{sec:framework}

\subsection{Framework and causal estimands}
\label{sec:estimands}

\begin{figure}[t]
\centering
\resizebox{\textwidth}{!}{%
\begin{tikzpicture}[
    >=Stealth,
    obs/.style={
      draw,
      circle,
      fill=gray!20,
      minimum size=1cm,
      inner sep=0pt
    },
    lat/.style={
      draw,
      circle,
      dashed,
      minimum size=1cm,
      inner sep=0pt
    },
    viol/.style={
  draw=red,
  ->,
  dashed,
  line width=0.8pt
},
    every edge/.style={draw, ->}
  ]

  \begin{scope}
    \node[font=\bfseries] at (2.7,1.8)
      {(a) Structural sufficiency ($H_0$)};

    \node[obs] (C0) at (0,0) {$\mathbf C$};
    \node[lat] (L0) at (1.8,0) {$\mathbf L$};
    \node[obs] (X0) at (1.8,-1.4) {$\mathbf X$};
    \node[obs] (M0) at (3.6,0) {$M$};
    \node[obs] (Y0) at (5.4,0) {$Y$};

    \path (C0) edge (L0);
    \path (C0) edge[bend right=20] (X0);
    \path (C0) edge[bend left=25] (M0);
    \path (C0) edge[bend left=35] (Y0);

    \path (L0) edge (X0);
    \path (L0) edge (M0);
    \path (L0) edge[bend left=25] (Y0);

    \path (M0) edge (Y0);
  \end{scope}

  \begin{scope}[xshift=7cm]
    \node[font=\bfseries] at (2.7,1.8)
      {(b) Structural insufficiency ($H_1$)};

    \node[obs] (C1) at (0,0) {$\mathbf C$};
    \node[lat] (L1) at (1.8,0) {$\mathbf L$};
    \node[obs] (X1) at (1.8,-1.4) {$\mathbf X$};
    \node[obs] (M1) at (3.6,0) {$M$};
    \node[obs] (Y1) at (5.4,0) {$Y$};

    \path (C1) edge (L1);
    \path (C1) edge[bend right=20] (X1);
    \path (C1) edge[bend left=25] (M1);
    \path (C1) edge[bend left=35] (Y1);

    \path (L1) edge (X1);
    \path (L1) edge (M1);
    \path (L1) edge[bend left=25] (Y1);

    \path (M1) edge (Y1);

    \path (X1) edge[viol] (M1);
    \path (X1) edge[viol,bend right=18] (Y1);
  \end{scope}

\end{tikzpicture}%
}

\caption{
Mediation model with reflective latent exposures. The latent exposure $\mathbf{L}$ generates the observed exposures $\mathbf{X}$ and acts on the mediator $M$ and outcome $Y$. Baseline covariates $\mathbf{C}$ are common causes of the latent exposure, the observed exposures, the mediator and the outcome.  Under the null model in panel (a), the observed exposures $\mathbf X$ have no direct paths to the mediator or outcome. Under the alternative in panel (b), one or both direct paths represented by the dashed arrows may be present.
}
\label{fig:framework-dag}
\end{figure}
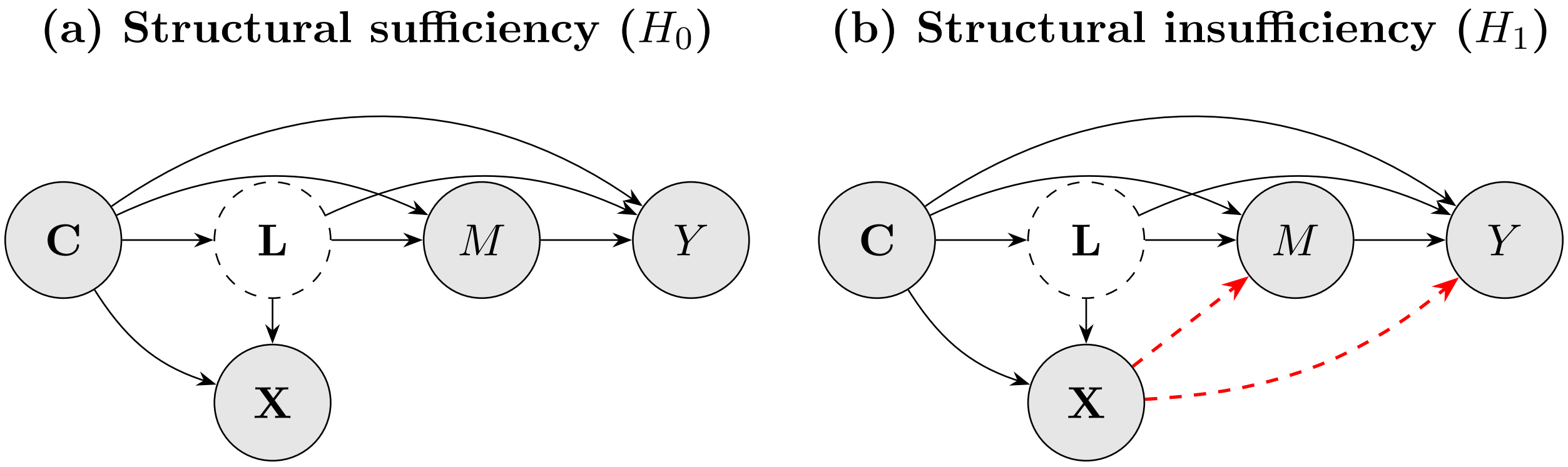

Suppose we observe $n$ independent and identically distributed study subjects. For subject $i$, let $\mathbf{C}_i\in\mathbb{R}^q$ denote observed baseline covariates, $\mathbf{X}_i\in\mathbb{R}^p$ the observed exposures, $M_i\in\mathbb{R}$ the mediator, and $Y_i\in\mathbb{R}$ the outcome. Underlying the observed exposures is an unobserved multivariate latent exposure $\mathbf{L}_i\in\mathbb{R}^d$, with $d<p$ treated as fixed and known. For notational simplicity, we present the identification results using notation for continuous exposures, baseline covariates, mediator, and outcome. When baseline covariates, the mediator, or the outcome are discrete, the corresponding integrals are replaced by sums and densities by probability mass functions.

We formulate the analysis under the reflective structural model shown in Figure~\ref{fig:framework-dag}(a). This model matches the PROTECT question, in which the causal contrast compares levels of the underlying maternal exposure to shared phthalate sources and the urinary metabolites are manifestations of this exposure. Within the reflective setting, our methods distinguish the structural model in Figure~\ref{fig:composite-reflective}(b) from the non-structural model in Figure~\ref{fig:composite-reflective}(c). The latent exposure generates the observed exposures, and we posit a latent exposure model with conditional densities $f(\mathbf{x}\mid\boldsymbol{\ell},\mathbf{c})$ for $\mathbf{X}$ given $(\mathbf{L},\mathbf{C})$ and $f(\boldsymbol{\ell}\mid\mathbf{c})$ for $\mathbf{L}$ given $\mathbf{C}$. The observed exposures carry no arrow into the mediator or outcome.

Within the potential outcomes framework for mediation analysis \citep{rubin1974random,vanderweele2015explanation}, let $Y_i(\boldsymbol{\ell})$ and $M_i(\boldsymbol{\ell})$ be the potential outcome and mediator with $\mathbf{L}_i$ taking value $\boldsymbol{\ell}$, and $Y_i(\boldsymbol{\ell}, m)$ the potential outcome with $\mathbf{L}_i$ taking value $\boldsymbol{\ell}$ and $M_i$ taking value $m$. To separate the part of the effect transmitted through the mediator, we introduce the nested potential outcome $Y(\boldsymbol{\ell}, M(\boldsymbol{\ell}'))$, with the latent exposure taking value $\boldsymbol{\ell}$ and the mediator taking the value it would have under $\boldsymbol{\ell}'$. The total effect of a shift in the latent exposure from $\boldsymbol{\ell}'$ to $\boldsymbol{\ell}$ then decomposes into natural indirect and direct effects:
\begin{equation}\label{eq:effects}
\begin{aligned}
\underbrace{
    E\{Y(\boldsymbol{\ell},M(\boldsymbol{\ell}))
    -Y(\boldsymbol{\ell}',M(\boldsymbol{\ell}'))\}
  }_{\mathrm{TE}(\boldsymbol{\ell},\boldsymbol{\ell}')}
&=
  \underbrace{
    E\{Y(\boldsymbol{\ell},M(\boldsymbol{\ell}))
    -Y(\boldsymbol{\ell},M(\boldsymbol{\ell}'))\}
  }_{\mathrm{NIE}(\boldsymbol{\ell},\boldsymbol{\ell}')}\\
&\quad+
  \underbrace{
    E\{Y(\boldsymbol{\ell},M(\boldsymbol{\ell}'))
    -Y(\boldsymbol{\ell}',M(\boldsymbol{\ell}'))\}
  }_{\mathrm{NDE}(\boldsymbol{\ell},\boldsymbol{\ell}')}.
\end{aligned}
\end{equation}
The interpretation of these effects depends on the choice of latent coordinates. Reparameterizing the latent exposure model using $\mathbf L^*=Q\mathbf L$, for invertible $Q$, leaves the observed data distribution unchanged \citep{anderson1956statistical}, but $\mathbf L^*=\boldsymbol\ell$ corresponds to $\mathbf L=Q^{-1}\boldsymbol\ell$. The same numerical value $\boldsymbol\ell$ therefore generally specifies different interventions under the two representations. We impose latent factor identifying restrictions \citep{cui2026identifiability} that fix the scale of the latent coordinates and resolve rotational indeterminacy up to permutations and sign changes, and we further fix their ordering and signs. The representations based on $\mathbf L$ and $\mathbf L^*=Q\mathbf L$ can then both satisfy these restrictions only if $Q=I_d$, which makes the causal effects well defined for this representation.

\subsection{Effect identification}
\label{sec:identification}

We identify the effects in \eqref{eq:effects} through the mean potential outcome $\mu(\boldsymbol{\ell}, \boldsymbol{\ell}') := E\{Y(\boldsymbol{\ell}, M(\boldsymbol{\ell}'))\}$. Its identification rests on the standard causal mediation assumptions \citep{vanderweele2015explanation}, with $\mathbf{L}$ as a generic causal exposure, and on exposure latency assumptions.

\subsubsection{Causal mediation assumptions}

\begin{assumption}[Consistency]\label{as:cons}
If $\mathbf{L} = \boldsymbol{\ell}$ and $M = m$ then $Y = Y(\boldsymbol{\ell}, m)$;
if $\mathbf{L} = \boldsymbol{\ell}$ then $M = M(\boldsymbol{\ell})$.
\end{assumption}

\begin{assumption}[Sequential ignorability]\label{as:seq}
For all $\boldsymbol{\ell}, m$, $\{Y(\boldsymbol{\ell}, m), M(\boldsymbol{\ell})\} \indep \mathbf{L} \mid \mathbf{C}$ and $Y(\boldsymbol{\ell}, m) \indep M \mid \mathbf{C}, \mathbf{L}$.
\end{assumption}

\begin{assumption}[Cross-world independence]\label{as:xworld}
For all $\boldsymbol{\ell}, \boldsymbol{\ell}', m$, $Y(\boldsymbol{\ell}, m) \indep M(\boldsymbol{\ell}') \mid \mathbf{C}$.
\end{assumption}

\begin{assumption}[Positivity]\label{as:pos}
For all $(\mathbf{c}, \boldsymbol{\ell}, m)$ at which the effects are evaluated, ${f(\boldsymbol{\ell} \mid \mathbf{c}) > 0}$ and
${f(m \mid \mathbf{c}, \boldsymbol{\ell}) > 0}$.
\end{assumption}

Assumptions~\ref{as:cons}--\ref{as:pos} are standard conditions for identifying natural effects \citep{vanderweele2015explanation}. Sequential ignorability excludes unmeasured confounding of the relations between the latent exposure and mediator, the latent exposure and outcome, and the mediator and outcome given $\mathbf C$. In PROTECT, the included baseline covariates must therefore control confounding among latent maternal phthalate exposure, 15-oxoETE, and gestational age. Cross-world independence further excludes post-exposure confounders affected by phthalate exposure that influence both 15-oxoETE and gestational age. Consistency links the observed mediator and outcome to their potential values, and positivity ensures support for the latent exposure and mediator values in the causal contrasts.

\subsubsection{Exposure latency assumptions}

\begin{assumption}[Identifiable latent exposure model]\label{as:meas}
Within the model class satisfying the chosen restrictions on the latent coordinates, any two model specifications $f$ and $\widetilde f$ that induce the same observed data distribution also induce the same joint distribution of $(\mathbf X,\mathbf L,\mathbf C)$, that is,
\[
f(\mathbf x\mid\boldsymbol\ell,\mathbf c)
=\widetilde f(\mathbf x\mid\boldsymbol\ell,\mathbf c),
\quad
f(\boldsymbol\ell\mid\mathbf c)
=\widetilde f(\boldsymbol\ell\mid\mathbf c)
\]
except on a set of values of $(\mathbf x,\boldsymbol\ell,\mathbf c)$ that has probability zero under this distribution.
\end{assumption}

\begin{assumption}[Structural sufficiency]\label{as:ss}
$(M, Y) \indep \mathbf{X} \mid \mathbf{L}, \mathbf{C}$.
\end{assumption}
\noindent Given the latent exposure and covariates, the observed exposures carry no further information about the mediator and outcome, as in Figure~\ref{fig:composite-reflective}(b) but not in panel (c). Structural sufficiency may not hold if an individual urinary metabolite is related to 15-oxoETE or gestational age through a pathway not represented by the latent exposure.

\begin{assumption}[Completeness]\label{as:complete}
For all $\mathbf{c}$ in the support of $\mathbf{C}$ and all functions $\varphi_1$ and $\varphi_2$ with $E\{|\varphi_k(\mathbf{c},\mathbf{L})|\mid\mathbf{C}=\mathbf{c}\}<\infty$ for $k=1,2$, if
\[
  \int \varphi_1(\mathbf{c}, \boldsymbol{\ell})\, f(\boldsymbol{\ell} \mid \mathbf{c}, \mathbf{x})\, d\boldsymbol{\ell}
  = \int \varphi_2(\mathbf{c}, \boldsymbol{\ell})\, f(\boldsymbol{\ell} \mid \mathbf{c}, \mathbf{x})\, d\boldsymbol{\ell}
\]
for almost every $\mathbf{x}$ under the distribution of $\mathbf{X}$ given $\mathbf{C}=\mathbf{c}$, then $\varphi_1(\mathbf{c},\mathbf{L})=\varphi_2(\mathbf{c},\mathbf{L})$ almost surely given $\mathbf{C}=\mathbf{c}$.
\end{assumption}
\noindent Completeness requires the observed exposures to be informative enough about the latent exposure that two functions of $\mathbf L$ that differ with positive probability cannot induce the same average for almost every value of $\mathbf X$.

\subsubsection{Identification result}

With the latent representation fixed as described in
Section~\ref{sec:estimands}, the causal mediation assumptions identify $\mu(\boldsymbol{\ell},\boldsymbol{\ell}')$ from the joint distribution of the covariates, latent exposure, mediator, and outcome through the mediation formula
\begin{equation}\label{eq:gformula}
  \mu(\boldsymbol{\ell}, \boldsymbol{\ell}')
    = \int\!\!\int
      E(Y \mid \mathbf{c}, \boldsymbol{\ell}, m)\,
      f(m \mid \mathbf{c}, \boldsymbol{\ell}')\,
      f(\mathbf{c})\,dm\,d\mathbf{c}.
\end{equation}
This formula involves $E(Y\mid\mathbf c,\boldsymbol\ell,m)$ and $f(m\mid\mathbf c,\boldsymbol\ell')$, which condition on the unobserved latent exposure. The exposure latency assumptions identify both functions from the distribution of the observed data.

\begin{theorem}[Identification]\label{thm:id}
Suppose that Assumptions~\ref{as:cons}--\ref{as:complete} hold, that $E|Y|<\infty$, and that $f(\boldsymbol\ell\mid\mathbf c)$, $f(m\mid\mathbf c,\boldsymbol\ell)$, and $E(Y\mid\mathbf c,\boldsymbol\ell,m)$ are continuous in $\boldsymbol\ell$. Then $\mu(\boldsymbol{\ell}, \boldsymbol{\ell}')$
is identified by \eqref{eq:gformula}, where $f(m \mid \mathbf{c}, \boldsymbol{\ell})$
and $E(Y \mid \mathbf{c}, \boldsymbol{\ell}, m)$ are the unique solutions, continuous in $\boldsymbol\ell$, to the integral
equations
\begin{align}
  f(m \mid \mathbf{c}, \mathbf{x})
    &= \int f(m \mid \mathbf{c}, \boldsymbol{\ell})\,
       f(\boldsymbol{\ell} \mid \mathbf{c}, \mathbf{x})\, d\boldsymbol{\ell},
       \label{eq:ie-med}\\
  E(Y \mid \mathbf{c}, \mathbf{x}, m)\, f(m \mid \mathbf{c}, \mathbf{x})
    &= \int E(Y \mid \mathbf{c}, \boldsymbol{\ell}, m)\,
       f(m \mid \mathbf{c}, \boldsymbol{\ell})\,
       f(\boldsymbol{\ell} \mid \mathbf{c}, \mathbf{x})\, d\boldsymbol{\ell}.
       \label{eq:ie-out}
\end{align}
\end{theorem}
In \eqref{eq:ie-med} and \eqref{eq:ie-out}, the left-hand sides are functions of the observed data, the latent exposure model from Assumption~\ref{as:meas} identifies $f(\boldsymbol{\ell}\mid\mathbf{c},\mathbf{x})$ for the fixed latent representation, and completeness from Assumption~\ref{as:complete}, together with continuity, makes the solutions to the integral equations unique. Section~\ref{sec:estimation} estimates the natural direct, indirect, and total effects under Gaussian structural equation models (SEMs), and Theorem~\ref{thm:id} is proved in Appendix~A of the Supplementary Material.

\section{Testing structural sufficiency}
\label{sec:testing}

Structural sufficiency is required for the identification result in Theorem~\ref{thm:id} and is central to the legitimacy of a causal mediation analysis with a latent exposure. Unlike the causal mediation assumptions, structural sufficiency imposes testable restrictions on the observed data distribution. We consider testing the hypothesis $H_0:(M,Y)\indep\mathbf X\mid\mathbf L,\mathbf C$ against $H_1:(M,Y)\not\indep\mathbf X\mid\mathbf L,\mathbf C$ (Figure~\ref{fig:framework-dag}). As $\mathbf L$ is unobserved, we derive these restrictions under a linear factor model and factor model error conditions.

We propose two likelihood-based tests under Gaussian SEMs for a continuous mediator and outcome, and three assumption-lean residual-based tests that allow both continuous and discrete mediators and outcomes. The residual-based tests build on generalized covariance methods \citep{shah2020hardness,lundborg2022conditional,bergen2026generalised}. In our setting, however, constructing these tests also requires estimating the factor loadings, and we derive loading-space corrections that account for this additional uncertainty in the asymptotic null distributions of the test statistics.

\subsection{Linear factor model}
\label{subsec:model}

All five tests assume a linear factor model for the observed exposures and a linear model for the latent exposure:
\begin{equation}
\label{eq:linear-model}
\mathbf X=\Gamma\mathbf C+\Lambda\mathbf L+\boldsymbol\delta,
\quad
\mathbf L=\Pi\mathbf C+\boldsymbol\eta,
\end{equation}
where $\Lambda\in\mathbb R^{p\times d}$ is the loading matrix, and $\Gamma\in\mathbb R^{p\times q}$ and $\Pi\in\mathbb R^{d\times q}$ contain the covariate coefficients in the observed and latent exposure models, respectively. We treat $d<p$ as known and assume $\operatorname{rank}(\Lambda)=d$. The latent exposure error satisfies $E(\boldsymbol\eta\mid\mathbf C)=\mathbf0_d$, and the factor model error satisfies
\[
\text{(E1)}\quad E(\boldsymbol\delta\mid\mathbf L,\mathbf C)=\mathbf0_p.
\]
Both errors are homoscedastic with respect to $\mathbf C$, with
\[
\operatorname{Var}(\boldsymbol\eta\mid\mathbf C)=I_d,
\quad
\operatorname{Var}(\boldsymbol\delta\mid\mathbf C)=\Theta=\operatorname{diag}(\theta_1,\ldots,\theta_p),
\]
where $\theta_j>0$. Under these assumptions and standard factor model identification conditions \citep{anderson1956statistical}, the covariance decomposition $\operatorname{Var}(\mathbf X\mid\mathbf C)=\Lambda\Lambda^\top+\Theta$ identifies the loading space $\operatorname{col}(\Lambda)$.

\subsection{Likelihood-based tests}
\label{subsec:parametric}
We first specify a Gaussian SEM \citep{Bollen1989} under $H_0$ by combining \eqref{eq:linear-model} with
\[
M=\boldsymbol\alpha_L^\top\mathbf L+\boldsymbol\alpha_C^\top\mathbf C+\varepsilon_M,
\quad
Y=\boldsymbol\beta_L^\top\mathbf L+\beta_M M+\boldsymbol\beta_C^\top\mathbf C+\varepsilon_Y,
\]
where the errors $\boldsymbol\eta\sim\mathcal N_d(\mathbf0_d,I_d)$, $\boldsymbol\delta\sim\mathcal N_p(\mathbf0_p,\Theta)$, $\varepsilon_M\sim\mathcal N(0,\sigma_M^2)$, and $\varepsilon_Y\sim\mathcal N(0,\sigma_Y^2)$ are mutually independent and independent of $\mathbf C$. Because the model errors are independent of $\mathbf C$, the joint Gaussian distribution of $\mathbf X$, $M$, and $Y$ given $\mathbf C$ depends on $\mathbf C$ only through its mean. Subtracting the conditional means gives
\[
\begin{aligned}
\mathbf X^*
&=\mathbf X-E(\mathbf X\mid\mathbf C)
 =\Lambda\boldsymbol\eta+\boldsymbol\delta,\\
M^*
&=M-E(M\mid\mathbf C)
 =\boldsymbol\alpha_L^\top\boldsymbol\eta+\varepsilon_M,\\
Y^*
&=Y-E(Y\mid\mathbf C)
 =\boldsymbol\beta_L^\top\boldsymbol\eta
  +\beta_M M^*+\varepsilon_Y.
\end{aligned}
\]
Let $\Sigma^*$ be the covariance matrix of $(\mathbf X^{*\top},M^*,Y^*)^\top$. The residual equations give
\[
\Sigma^*_{XM}=\operatorname{Cov}(\mathbf X^*,M^*)=\Lambda\boldsymbol\alpha_L,
\quad
\Sigma^*_{XY}=\operatorname{Cov}(\mathbf X^*,Y^*)=\Lambda(\boldsymbol\beta_L+\beta_M\boldsymbol\alpha_L).
\]
Structural sufficiency therefore implies the observable covariance restriction
\begin{equation}
\label{eq:lrt-restriction}
\Sigma^*_{XM}\in\operatorname{col}(\Lambda),
\quad
\Sigma^*_{XY}\in\operatorname{col}(\Lambda).
\end{equation}

To test \eqref{eq:lrt-restriction}, we use the Gaussian log-likelihood conditional on $\mathbf C$ with the conditional means profiled out by ordinary least squares (OLS) regressions on an intercept and $\mathbf C$. This gives the profile log-likelihood
\begin{equation}
\label{eq:profile-gaussian-likelihood}
\ell_n^{\mathrm{PL}}(\Sigma^*)
=-\frac n2\left[
\log|\Sigma^*|
+\operatorname{tr}\{S^*(\Sigma^*)^{-1}\}
\right]+\mathrm{constant},
\end{equation}
where $S^*$ is the sample covariance matrix of the OLS residuals. The null model imposes \eqref{eq:lrt-restriction}, and the alternative model lets $\Sigma^*_{XM}$ and $\Sigma^*_{XY}$ vary freely in $\mathbb R^p$. Both models impose $\Sigma^*_{XX}=\Lambda\Lambda^\top+\Theta$ and leave the mediator-outcome covariance entries unrestricted.

\textbf{Likelihood ratio test.}
The likelihood ratio test (LRT) uses the statistic
\[
Q_{\mathrm{LRT},n}
=2\bigl\{
\ell_n^{\mathrm{PL}}(\widehat\Sigma_1^*)
-\ell_n^{\mathrm{PL}}(\widehat\Sigma_0^*)
\bigr\},
\]
where $\widehat\Sigma_0^*$ and $\widehat\Sigma_1^*$ maximize the profile log-likelihood under the null and alternative, respectively. Under the null and standard regularity conditions \citep{wilks1938large}, $Q_{\mathrm{LRT},n}\xrightarrow{d}\chi^2_{2(p-d)}$. The degrees of freedom are $2(p-d)$ because each of the two cross-covariance vectors has $p$ free parameters under the alternative and $d$ under the null.

\textbf{Gaussian score test.}
Unlike LRT, the Gaussian score test (GSc) uses derivatives of the profile log-likelihood at the null fit, without fitting the alternative model \citep{satorra1989alternative}. We relax \eqref{eq:lrt-restriction} by allowing the factor model error to be correlated with the mediator and outcome errors, with $\boldsymbol\rho=\{\operatorname{Cov}(\boldsymbol\delta,\varepsilon_M)^\top,\operatorname{Cov}(\boldsymbol\delta,\varepsilon_Y)^\top\}^\top\in\mathbb R^{2p}$. Let $\mathbf s_{\boldsymbol\rho}$ be the score of the profile log-likelihood with respect to $\boldsymbol\rho$, evaluated at $\boldsymbol\rho=\mathbf0_{2p}$ and the null estimates of the remaining covariance parameters, and let $\widehat J$ be the efficient information for $\boldsymbol\rho$. The score statistic is
\[
Q_{\mathrm{GSc},n}
=\mathbf s_{\boldsymbol\rho}^{\top}\widehat J^{+}\mathbf s_{\boldsymbol\rho},
\]
where $\widehat J^{+}$ is the Moore--Penrose pseudoinverse. Under standard regularity conditions, $Q_{\mathrm{GSc},n}$ has the same asymptotic null distribution $\chi^2_{2(p-d)}$ as $Q_{\mathrm{LRT},n}$. Details of the profiling, score, and information calculations are given in Appendix~B.

\subsection{Assumption-lean covariance tests}

The likelihood-based tests rely on a joint Gaussian model for $\mathbf X$, $M$, and $Y$ conditional on $\mathbf C$. The assumption-lean covariance tests keep the linear factor model \eqref{eq:linear-model} and condition (E1), but require neither Gaussian distributions for $\boldsymbol\eta$ or $\boldsymbol\delta$ nor parametric models for $M$ and $Y$. Following \citet{vanderweele2022statistical}, we first examine how structural sufficiency restricts the conditional mean of $\mathbf X$ given $(M,Y,\mathbf C)$.

\begin{theorem}[Conditional-mean and covariance restrictions]
\label{thm:mean-cov-restriction}
Suppose that the linear factor model \eqref{eq:linear-model} and condition (E1) hold. Under structural sufficiency $H_0$,
\[
E(\mathbf X\mid M,Y,\mathbf C)-E(\mathbf X\mid\mathbf C)
\in\operatorname{col}(\Lambda)
\]
almost surely with respect to the distribution of $(M,Y,\mathbf C)$. Consequently, for every square-integrable function $f$ of $(M,Y)$,
\[
\operatorname{Cov}\{\mathbf X,f(M,Y)\mid\mathbf C\}
\in\operatorname{col}(\Lambda)
\]
almost surely with respect to the distribution of $\mathbf C$.
\end{theorem}

Choosing $f(M,Y)=M$ or $f(M,Y)=Y$ gives the linear covariance restriction \eqref{eq:lrt-restriction}, now without the Gaussian assumptions. In fact, it turns out that the theorem also restricts covariances with nonlinear functions of $(M,Y)$, the mediator and outcome together, which can reveal departures from structural sufficiency that linear covariances miss.

Let $P^\perp=I_p-\Lambda(\Lambda^\top\Lambda)^{-1}\Lambda^\top$ denote the projection onto the orthogonal complement of $\operatorname{col}(\Lambda)$. Since $\mathbf v\in\mathbb R^p$ lies in $\operatorname{col}(\Lambda)$ if and only if $P^\perp\mathbf v=\mathbf0_p$, the covariance restrictions in Theorem~\ref{thm:mean-cov-restriction} are equivalent, for the projected exposure $R=P^\perp\mathbf X$, to
\begin{equation}
\label{eq:projected-cov-restriction}
\operatorname{Cov}\{R,f(M,Y)\mid\mathbf C\}
=P^\perp\operatorname{Cov}\{\mathbf X,f(M,Y)\mid\mathbf C\}
=\mathbf0_p
\end{equation}
for every square-integrable function $f$ of $(M,Y)$. Following the generalized covariance measure construction \citep{shah2020hardness}, we assess \eqref{eq:projected-cov-restriction} using the mean cross-product of $R$ and $f(M,Y)$ after subtracting their conditional means given $\mathbf C$. Under structural sufficiency,
\begin{equation}
\label{eq:residual-product-restriction}
E\bigl[
\{R-E(R\mid\mathbf C)\}
\{f(M,Y)-E[f(M,Y)\mid\mathbf C]\}
\bigr]
=\mathbf0_p.
\end{equation}
The proof of Theorem~\ref{thm:mean-cov-restriction} and the derivations of \eqref{eq:projected-cov-restriction} and \eqref{eq:residual-product-restriction} are provided in Appendix~C.

\subsubsection{Projected covariance test}

Choosing $f(M,Y)=M$ and $f(M,Y)=Y$ in \eqref{eq:residual-product-restriction} enables us to examine the covariance restrictions used by the likelihood-based tests without assuming Gaussian distributions. The projected covariance test (PCov) jointly tests whether the two resulting mean residual cross-products are zero.

We estimate $E(\mathbf X\mid\mathbf C)$ by OLS regressions on an intercept and $\mathbf C$ and form the residuals $\widehat{\mathbf X}_i^*=\mathbf X_i-\widehat E(\mathbf X\mid\mathbf C_i)$. We estimate $\Lambda$ by fitting the factor model to these residuals and substitute the estimate into $P^\perp$ to obtain $\widehat P^\perp$. Because $R-E(R\mid\mathbf C)=P^\perp\{\mathbf X-E(\mathbf X\mid\mathbf C)\}$, the fitted exposure-side residual is $\widehat P^\perp\widehat{\mathbf X}_i^*$. The conditional means $E(M\mid\mathbf C)$ and $E(Y\mid\mathbf C)$ may be estimated using flexible regression methods, and subtracting their fitted values gives the residuals $\widehat M_i^*$ and $\widehat Y_i^*$. Averaging their cross-products gives the $p\times2$ matrix
\begin{equation}
\label{eq:pcov-sample-moment}
\widehat T_{\mathrm{PCov}}
=\frac1n\sum_{i=1}^n
\bigl(\widehat P^\perp\widehat{\mathbf X}_i^*\bigr)
\begin{pmatrix}
\widehat M_i^*, &\widehat Y_i^*
\end{pmatrix}.
\end{equation}
For a known projection, this is the residual-product average used in the generalized covariance measure \citep{shah2020hardness}.

\textbf{Loading-space correction.}
Write $\widehat T_{\mathrm{PCov}}=\widehat P^\perp\widehat S$, where $\widehat S=n^{-1}\sum_{i=1}^n\widehat{\mathbf X}_i^*(\widehat M_i^*,\widehat Y_i^*)$ estimates the expected conditional covariance $S$ of $\mathbf X$ and $(M,Y)$ given $\mathbf C$. A first-order expansion around $P^\perp$ and $S$ gives
\begin{equation}
\label{eq:pcov-loading-expansion}
\sqrt n\,\widehat T_{\mathrm{PCov}}
=P^\perp\sqrt n(\widehat S-S)
+\sqrt n(\widehat P^\perp-P^\perp)S
+o_P(1).
\end{equation}
Under $H_0$, $P^\perp S=\mathbf0_{p\times2}$, and the first term is $\sqrt n$ times the residual-product average \eqref{eq:pcov-sample-moment} with $P^\perp$ in place of $\widehat P^\perp$. Because $S$ itself is generally nonzero, the second term from estimation of the projection does not vanish. We assume that $\sqrt n(\widehat P^\perp-P^\perp)=n^{-1/2}\sum_{i=1}^n\Phi_{P^\perp,i}+o_P(1)$, where $\Phi_{P^\perp,i}$ is the mean-zero $p\times p$ influence contribution of observation $i$ to estimation of $P^\perp$. Adding the estimated contribution $\widehat\Phi_{P^\perp,i}\widehat S$ to the fitted residual product gives the combined influence contribution
\[
\widehat\psi_{\mathrm{PCov},i}
=\operatorname{vec}\!\left\{
\widehat P^\perp\widehat{\mathbf X}_i^*
\begin{pmatrix}\widehat M_i^*, &\widehat Y_i^*\end{pmatrix}
+\widehat\Phi_{P^\perp,i}\widehat S
\right\},
\]
where $\operatorname{vec}$ stacks the columns of a matrix into a vector. We estimate the asymptotic covariance matrix of $\sqrt n\,\operatorname{vec}(\widehat T_{\mathrm{PCov}})$ by
\[
\widehat\Omega_{\mathrm{PCov}}
=\frac1n\sum_{i=1}^n
\widehat\psi_{\mathrm{PCov},i}
\widehat\psi_{\mathrm{PCov},i}^{\top}
\]
and define the projected covariance test statistic as
\[
Q_{\mathrm{PCov},n}
=n\,\operatorname{vec}(\widehat T_{\mathrm{PCov}})^\top
\widehat\Omega_{\mathrm{PCov}}^{+}
\operatorname{vec}(\widehat T_{\mathrm{PCov}}),
\]
where $\widehat\Omega_{\mathrm{PCov}}^{+}$ is the rank-$2(p-d)$ pseudoinverse of $\widehat\Omega_{\mathrm{PCov}}$, in which the largest $2(p-d)$ eigenvalues are replaced by their reciprocals and the remaining eigenvalues are set to zero.

\begin{lemma}[Projected covariance test]
\label{lem:pcov}
Suppose that the linear factor model \eqref{eq:linear-model} and condition (E1) hold, and that the estimation and regularity conditions in Appendix~D are satisfied. Under structural sufficiency $H_0$,
\[
Q_{\mathrm{PCov},n}
\xrightarrow{d}\chi^2_{2(p-d)}.
\]
\end{lemma}
We derive \eqref{eq:pcov-loading-expansion} and $\Phi_{P^\perp,i}$, and prove Lemma~\ref{lem:pcov} in Appendix~D.

\subsubsection{Kernel covariance test}

The covariances of $R$ with $M$ and $Y$ can be zero even when the covariance of $R$ with a nonlinear function of $(M,Y)$ is nonzero, violating \eqref{eq:residual-product-restriction}. The kernel covariance test (KCov) therefore uses a kernel on $(M,Y)$ to examine this restriction over a class of functions of $(M,Y)$.

Let $k$ be a bounded, continuous positive definite kernel on the space of $(M,Y)$, with reproducing kernel Hilbert space (RKHS) $\mathcal H_k$ and feature map $\phi(M,Y)=k\{(M,Y),\cdot\}$. By the reproducing property, \eqref{eq:residual-product-restriction} holds for every $f\in\mathcal H_k$ if and only if the mean cross-product of the centred $R$ and the centred feature $\phi(M,Y)-E\{\phi(M,Y)\mid\mathbf C\}$ is zero in $\mathcal H_k^p$. For a kernel whose RKHS is dense in the space of square-integrable functions of $(M,Y)$, such as the Gaussian kernel \citep{sriperumbudur2011universality}, this condition is equivalent to \eqref{eq:residual-product-restriction} holding for every such function.

We combine the fitted exposure-side residuals $\widehat P^\perp\widehat{\mathbf X}_i^*$ from PCov with the feature residuals $\widehat\phi_i^*=\phi(M_i,Y_i)-\widehat E\{\phi(M,Y)\mid\mathbf C_i\}$, where the conditional feature mean may be estimated using flexible regression methods. Averaging their cross-products gives
\begin{equation}
\label{eq:kcov-sample-moment}
\widehat T_{\mathrm{KCov}}
=\frac1n\sum_{i=1}^n
\bigl(\widehat P^\perp\widehat{\mathbf X}_i^*\bigr)
\otimes\widehat\phi_i^*,
\end{equation}
where $\otimes$ multiplies each component of the exposure-side residual by the feature residual. With a known projection, $\widehat T_{\mathrm{KCov}}$ underlies the generalized Hilbertian covariance measure \citep{lundborg2022conditional}.

\textbf{Loading-space correction.}
Writing $\widehat T_{\mathrm{KCov}}=\widehat P^\perp\widehat S_k$ with $\widehat S_k=n^{-1}\sum_{i=1}^n\widehat{\mathbf X}_i^*\otimes\widehat\phi_i^*$ gives
\[
\sqrt n\,\widehat T_{\mathrm{KCov}}
=
\frac1{\sqrt n}\sum_{i=1}^n
\bigl(P^\perp\widehat{\mathbf X}_i^*\bigr)
\otimes\widehat\phi_i^*
+\sqrt n(\widehat P^\perp-P^\perp)\widehat S_k,
\]
where the first term is $\sqrt n$ times the residual tensor average \eqref{eq:kcov-sample-moment} with $P^\perp$ in place of $\widehat P^\perp$ and the second term arises from estimation of the projection. Using the projection influence expansion from PCov, the estimated combined influence contribution of observation $i$ is
\[
\widehat\psi_{\mathrm{KCov},i}
=
\bigl(\widehat P^\perp\widehat{\mathbf X}_i^*\bigr)
\otimes\widehat\phi_i^*
+\widehat\Phi_{P^\perp,i}\widehat S_k.
\]
The KCov test statistic is
\[
Q_{\mathrm{KCov},n}
=n\|\widehat T_{\mathrm{KCov}}\|_{\mathcal H_k^p}^{2}
=\frac1n\sum_{i=1}^n\sum_{j=1}^n
\bigl(
\widehat{\mathbf X}_i^{*\top}
\widehat P^\perp
\widehat{\mathbf X}_j^*
\bigr)
\left\langle
\widehat\phi_i^*,\widehat\phi_j^*
\right\rangle_{\mathcal H_k},
\]
where $\|\cdot\|_{\mathcal H_k^p}^{2}$ is the sum of the squared RKHS norms of the $p$ components.

\begin{lemma}[Kernel covariance test]
\label{lem:kcov}
Suppose that the linear factor model \eqref{eq:linear-model} and condition (E1) hold, and that the estimation and regularity conditions in Appendix~E are satisfied. Under structural sufficiency $H_0$,
\[
Q_{\mathrm{KCov},n}
\xrightarrow{d}
\sum_{a\ge1}\lambda_a\chi^2_{1,a},
\]
where $\lambda_a$ are the positive eigenvalues of the asymptotic covariance operator of $\sqrt n\,\widehat T_{\mathrm{KCov}}$ and $\chi^2_{1,a}$ are independent chi-squared random variables with one degree of freedom.
\end{lemma}
In practice, we estimate $\lambda_a$ by the positive eigenvalues of $n^{-1}\widehat G_{\mathrm{KCov}}$, where $\widehat G_{\mathrm{KCov}}$ is the $n\times n$ Gram matrix of the combined influence contributions,
\[
(\widehat G_{\mathrm{KCov}})_{ij}
=
\left\langle
\widehat\psi_{\mathrm{KCov},i},
\widehat\psi_{\mathrm{KCov},j}
\right\rangle_{\mathcal H_k^p},
\]
and compute $p$-values from the resulting weighted chi-squared distribution using Imhof's method \citep{imhof1961computing}. The derivation of the loading-space correction, the kernel calculation of $\widehat G_{\mathrm{KCov}}$, and the proof of Lemma~\ref{lem:kcov} can be found in Appendix~E.

\subsection{Kernel conditional independence test}

PCov and KCov examine only covariances of the projected exposure $R$ itself with functions of $(M,Y)$, as in \eqref{eq:projected-cov-restriction}. A violation of structural sufficiency can leave all of these covariances at zero, for example when the mediator depends on the square of a linear combination of the factor model errors that is correlated with $R$ (Appendix~G). Detecting such a violation requires nonlinear functions of both $R$ and $(M,Y)$.

\textbf{Conditional independence restriction.}
Requiring the conditional covariances between functions $g(R)$ and $f(M,Y)$ given $\mathbf C$ to be zero for every pair of square-integrable functions is equivalent to $R\indep(M,Y)\mid\mathbf C$. Under the linear factor model, $R=P^\perp\Gamma\mathbf C+P^\perp\boldsymbol\delta$. Because condition (E1) restricts only the conditional mean of $\boldsymbol\delta$ given $(\mathbf L,\mathbf C)$, nonlinear functions of $R$ can be associated with $(M,Y)$ through $\mathbf L$ even under structural sufficiency. To exclude this source of dependence, we impose the stronger factor model error condition
\[
\text{(E}\infty\text{)}\quad \boldsymbol\delta\indep\mathbf L\mid\mathbf C.
\]

\begin{theorem}[Conditional independence restriction]
\label{thm:ci-restriction}
Suppose that the linear factor model \eqref{eq:linear-model} and condition (E$\infty$) hold. Under structural sufficiency $H_0$,
\[
R\indep(M,Y)\mid\mathbf C.
\]
Consequently, for every pair of square-integrable functions $g$ of $R$ and $f$ of $(M,Y)$,
\begin{equation}
\label{eq:ci-cov-restriction}
\operatorname{Cov}\{g(R),f(M,Y)\mid\mathbf C\}=0
\end{equation}
almost surely with respect to the distribution of $\mathbf C$.
\end{theorem}

\textbf{Test construction.}
The kernel conditional independence test (KCI) examines \eqref{eq:ci-cov-restriction} using the kernel $k$ and feature map $\phi(M,Y)$ from KCov and a second bounded, continuous positive definite kernel $\kappa$ on the exposure side, with RKHS $\mathcal H_\kappa$ and feature map $\varrho(R)=\kappa(R,\cdot)$. A Gaussian kernel again gives an RKHS dense in the space of square-integrable functions of $R$ \citep{sriperumbudur2011universality}. By the reproducing property, the mean cross-products of the centred $g(R)$ and $f(M,Y)$ are zero for every $g\in\mathcal H_\kappa$ and $f\in\mathcal H_k$ if and only if the centred features satisfy
\[
E\bigl[
\{\varrho(R)-E[\varrho(R)\mid\mathbf C]\}
\otimes
\{\phi(M,Y)-E[\phi(M,Y)\mid\mathbf C]\}
\bigr]
=\mathbf0_{\mathcal H_\kappa\otimes\mathcal H_k}.
\]

In the sample, we form the exposure features $\varrho(\widehat P^\perp\mathbf X_i)$ using the projection estimator from PCov, estimate both conditional feature means using flexible regression methods, and subtract the fitted values to obtain the feature residuals $\widehat\varrho_i^*$ and $\widehat\phi_i^*$. Averaging their tensor products over the $n$ observations gives
\begin{equation}
\label{eq:kci-sample-moment}
\widehat T_{\mathrm{KCI}}
=
\frac1n\sum_{i=1}^n
\widehat\varrho_i^*\otimes\widehat\phi_i^*.
\end{equation}
When the projection is known, this is the residual tensor average underlying the generalized kernel covariance measure \citep{bergen2026generalised}.

\textbf{Loading-space correction.}
Unlike in KCov, where $\widehat P^\perp$ multiplies $\widehat S_k$, the estimated projection enters the exposure features $\varrho(\widehat P^\perp\mathbf X_i)$ and their fitted conditional means. Let $\widehat T_{\mathrm{KCI}}(A)$ denote the sample moment in \eqref{eq:kci-sample-moment} computed with a $p\times p$ matrix $A$ in place of the projection, and $\widehat T_{\mathrm{KCI}}'(A)[D]$ its derivative at $A$ in a $p\times p$ direction $D$. Estimating the projection adds the first-order term $\sqrt n\,\widehat T_{\mathrm{KCI}}'(P^\perp)[\widehat P^\perp-P^\perp]$, and the projection influence expansion from PCov gives the estimated combined influence contribution
\[
\widehat\psi_{\mathrm{KCI},i}
=
\widehat\varrho_i^*\otimes\widehat\phi_i^*
+
\widehat T_{\mathrm{KCI}}'(\widehat P^\perp)
[\widehat\Phi_{P^\perp,i}].
\]
KCI rejects $H_0$ for large values of the test statistic
\[
Q_{\mathrm{KCI},n}
=
n\|\widehat T_{\mathrm{KCI}}\|_{\mathcal H_\kappa\otimes\mathcal H_k}^{2}
=
\frac1n\sum_{i=1}^n\sum_{j=1}^n
\left\langle
\widehat\varrho_i^*,\widehat\varrho_j^*
\right\rangle_{\mathcal H_\kappa}
\left\langle
\widehat\phi_i^*,\widehat\phi_j^*
\right\rangle_{\mathcal H_k}.
\]

\begin{lemma}[Kernel conditional independence test]
\label{lem:kci}
Suppose that the linear factor model \eqref{eq:linear-model} and condition (E$\infty$) hold, and that the estimation and regularity conditions in Appendix~F are satisfied. Under structural sufficiency $H_0$,
\[
Q_{\mathrm{KCI},n}
\xrightarrow{d}
\sum_{a\ge1}\omega_a\chi^2_{1,a},
\]
where $\omega_a$ are the positive eigenvalues of the asymptotic covariance operator of $\sqrt n\,\widehat T_{\mathrm{KCI}}$ and $\chi^2_{1,a}$ are independent chi-squared random variables with one degree of freedom.
\end{lemma}
As in KCov, we estimate $\omega_a$ by the positive eigenvalues of $n^{-1}\widehat G_{\mathrm{KCI}}$, where $\widehat G_{\mathrm{KCI}}$ is the Gram matrix of $\widehat\psi_{\mathrm{KCI},1},\ldots,\widehat\psi_{\mathrm{KCI},n}$, and compute $p$-values using Imhof's method. Appendix~F contains the proofs of Theorem~\ref{thm:ci-restriction} and Lemma~\ref{lem:kci}, as well as the derivation of the loading-space correction and the kernel calculation of $\widehat G_{\mathrm{KCI}}$.

\subsection{Comparison of the testing procedures}
\label{subsec:test-comparison}

\begin{table}[t]
\caption{Comparison of tests of structural sufficiency.}
\label{tab:methods-comparison}
\centering
\footnotesize
\setlength{\tabcolsep}{4pt}
\renewcommand{\arraystretch}{1.12}

\begin{tabular*}{\textwidth}{@{\extracolsep{\fill}}
  >{\raggedright\arraybackslash}p{0.10\textwidth}
  >{\raggedright\arraybackslash}p{0.24\textwidth}
  >{\raggedright\arraybackslash}p{0.30\textwidth}
  >{\raggedright\arraybackslash}p{0.26\textwidth}@{}}
\toprule
Procedure & Working assumptions & Strength and use & Main limitation \\
\midrule

LRT
& Gaussian SEM; continuous $M$ and $Y$
& Straightforward likelihood-based test of the exposure-mediator and
  exposure-outcome covariance restrictions.
& Requires null and alternative fits; sensitive to Gaussian misspecification. \\
\addlinespace[5pt]

GSc
& Gaussian SEM; continuous $M$ and $Y$
& Same covariance target as LRT, using only the null fit.
& Sensitive to Gaussian misspecification. \\
\addlinespace[5pt]

PCov
& Mean-zero factor model errors given $(\mathbf L,\mathbf C)$, (E1)
& Tests the covariances of projected exposure with mediator and outcome without parametric mediator and outcome models.
& Does not examine covariances with nonlinear functions of
  $(M,Y)$. \\
\addlinespace[5pt]

KCov
& Mean-zero factor model errors given $(\mathbf L,\mathbf C)$, (E1)
& Can detect associations with nonlinear functions of $(M,Y)$
  missed by PCov.
& Does not examine nonlinear functions of projected exposure. \\
\addlinespace[5pt]

KCI
& Factor model errors independent of $\mathbf L$ given $\mathbf C$,
  (E$\infty$)
& Can detect dependence involving nonlinear functions of projected exposure missed by PCov and KCov.
& Stronger factor model error condition; computationally intensive. \\

\bottomrule
\end{tabular*}

\smallskip
\begin{minipage}{\textwidth}
\scriptsize
\emph{Note.}
All tests assume the linear factor model \eqref{eq:linear-model}.
PCov, KCov, and KCI allow either or both of $M$ and $Y$ to be discrete. LRT, likelihood ratio test; GSc, Gaussian score test; PCov, projected covariance test; KCov, kernel covariance test; KCI, kernel conditional independence test.
\end{minipage}
\end{table}

When the Gaussian SEM is plausible, LRT and GSc test the exposure-mediator and exposure-outcome covariance restrictions directly. PCov examines the same restrictions without requiring the Gaussian SEM and allows a discrete mediator or outcome. PCov therefore provides an alternative when (E1) is plausible, but the Gaussian SEM is difficult to justify. Under (E1), KCov additionally examines covariances with nonlinear functions of $(M,Y)$ and is preferable when a violation may leave the linear covariances at zero. When (E$\infty$) is also plausible, KCI further examines nonlinear functions of $R$ and can detect violations that KCov misses. Table~\ref{tab:methods-comparison} summarizes the working assumptions, strengths, and limitations of the five tests, and Appendix~G gives examples of violations and the restrictions that each one breaks.

We expect PCov and KCov to maintain the nominal type I error rate whenever condition (E1) holds, KCI only when (E$\infty$) also holds, and LRT and GSc only when the Gaussian SEM is correct. Against violations reflected in the linear covariances, we expect LRT, GSc, and PCov to be more powerful than the kernel tests, which spread their power over a broader class of functions. The simulations that follow examine these tradeoffs.

\section{Simulation studies for structural sufficiency tests}
\label{sim-test}

\subsection{Simulation design and performance measures}
\mbox{}\\
\noindent\textbf{Data-generating settings.}
We use simulation studies to compare the type I error and power of the five tests, with sample sizes $n=250,500,1000$ and 5000 replications per setting. We generate $p=11$ observed exposures, $d=3$ latent exposures, and $q=3$ baseline covariates, with $\mathbf C\sim\mathcal N(\mathbf0,I_q)$, $\boldsymbol\eta\sim\mathcal N(\mathbf0,I_d)$, and $\mathbf L=\Pi\mathbf C+\boldsymbol\eta$. In the Gaussian benchmark null setting (N1), $\mathbf X$, $M$, and $Y$ follow the Gaussian SEM in Section~\ref{subsec:parametric} with $\sigma_M^2=\sigma_Y^2=1$. The loading matrix contains primary loadings and smaller cross-loadings, and $\Theta$ is diagonal with entries chosen so that each observed exposure has unit variance conditional on $\mathbf C$. In this benchmark setting, structural sufficiency and conditions (E1) and (E$\infty$) all hold.

To evaluate type I error control when the factor model errors depend on the latent exposure, the heteroscedastic null setting (N2) generates $\boldsymbol\delta$ given $(\mathbf L,\mathbf C)$ from $\mathcal N_p(\mathbf0,\{(1-\tau)+\tau\eta_1^2\}\Theta)$, where $\eta_1$ is the first component of $\boldsymbol\eta$ and $\tau\in[0,1]$ controls the degree of heteroscedasticity. For $\tau>0$, structural sufficiency and (E1) hold, but neither (E$\infty$) nor the Gaussian SEM does.

For power comparisons, the alternative settings modify the mediator model of N1 through the standardized linear combination $u=\boldsymbol\alpha_X^\top\boldsymbol\delta/(\boldsymbol\alpha_X^\top\Theta\boldsymbol\alpha_X)^{1/2}$ of the factor model errors. We choose $\boldsymbol\alpha_X$ with $P^\perp\Theta\boldsymbol\alpha_X\ne\mathbf0$, which makes $u$ correlated with the projected exposure residual conditional on $\mathbf C$. A violation effect size $\theta\geq0$ controls the strength of the linear (V1), variance (V2), and quadratic (V3) modifications specified in Table~\ref{tab:sim-settings}. Appendix~H lists the parameter values, including $\boldsymbol\alpha_X$ and the grids of $\tau$ and $\theta$.

We choose these settings to separate the tests by the assumptions they need and the restrictions they examine. N2 checks type I error control when only (E1) holds. The three observable restrictions in Table~\ref{tab:sim-settings} are nested, as conditional independence implies the $(M,Y)$-function covariance restriction, which in turn implies the linear covariance restriction. Setting V1 breaks all three restrictions, V2 satisfies only the linear covariance restriction, and V3 breaks only the conditional independence restriction.

\begin{sidewaystable}[p]
\centering
\small
\caption{Data-generating settings, observable restrictions, and empirical performance of the structural sufficiency tests in the simulation studies in Section~\ref{sim-test}.}
\label{tab:sim-settings}

\setlength{\tabcolsep}{3pt}
\renewcommand{\arraystretch}{1.15}

\begin{tabular*}{\linewidth}{
@{\extracolsep{\fill}}
>{\raggedright\arraybackslash}p{0.10\linewidth}
>{\raggedright\arraybackslash}p{0.23\linewidth}
>{\centering\arraybackslash}p{0.085\linewidth}
>{\centering\arraybackslash}p{0.075\linewidth}
>{\centering\arraybackslash}p{0.105\linewidth}
>{\centering\arraybackslash}p{0.09\linewidth}
>{\centering\arraybackslash}p{0.115\linewidth}
>{\centering\arraybackslash}p{0.105\linewidth}
@{}
}
\toprule
& & &
\multicolumn{3}{c}{Observable restrictions}
& \multicolumn{2}{c}{Best-performing methods}\\
\cmidrule(lr){4-6}
\cmidrule(lr){7-8}

Setting
& \shortstack{Change from\\Gaussian benchmark}
& \shortstack{Factor\\model error\\conditions\\(E1)/(E$\infty$)}
& \shortstack{Linear\\covariance}
& \shortstack{$(M,Y)$-\\function\\covariance}
& \shortstack{Conditional\\independence}
& \shortstack{Type I error\\control}
& Power\\
\midrule

\multicolumn{8}{@{}l}{\textit{Null settings (for examining type I error rate)}}\\
\addlinespace[3pt]

N1: Gaussian benchmark
& None
& $\checkmark/\checkmark$
& $\checkmark$
& $\checkmark$
& $\checkmark$
& \shortstack{LRT, GSc, PCov\\KCov, KCI}
& ---\\
\addlinespace[6pt]

N2: Heteroscedastic errors
& Replace $\Theta$ by\newline
  $\{(1-\tau)+\tau\eta_1^2\}\Theta$
& $\checkmark/\times$
& $\checkmark$
& $\checkmark$
& $\times$
& PCov, KCov
& ---\\

\midrule
\multicolumn{8}{@{}l}{\textit{Alternative settings (for examining power)}}\\
\addlinespace[3pt]

V1: Linear
& Add $\theta u$ to the mediator model
& $\checkmark/\checkmark$
& $\times$
& $\times$
& $\times$
& ---
& LRT, GSc, PCov\\
\addlinespace[6pt]

V2: Variance
& Replace $\varepsilon_M$ by
  $(1+\theta u)\varepsilon_M$
& $\checkmark/\checkmark$
& $\checkmark$
& $\times$
& $\times$
& ---
& KCov, KCI\\
\addlinespace[6pt]

V3: Quadratic
& Add $\theta(u^2-1)/\sqrt{2}$ to the mediator model
& $\checkmark/\checkmark$
& $\checkmark$
& $\checkmark$
& $\times$
& ---
& KCI\\

\bottomrule
\end{tabular*}

\smallskip
\begin{minipage}{\linewidth}
\footnotesize
A check mark indicates that the condition or restriction holds, whereas a cross indicates that it fails. A dash indicates that the performance measure is not applicable to the corresponding data-generating setting. LRT, Gaussian likelihood ratio test; GSc, Gaussian score test; PCov, projected covariance test; KCov, kernel covariance test; KCI, kernel conditional independence test. With $R=P^\perp\mathbf X$, the three observable restrictions are
\[
\begin{aligned}
\text{Linear covariance:}\quad&
\operatorname{Cov}(R,M\mid\mathbf C)
=\operatorname{Cov}(R,Y\mid\mathbf C)=\mathbf0,\\
(M,Y)\text{-function covariance:}\quad&
\operatorname{Cov}\{R,f(M,Y)\mid\mathbf C\}=\mathbf0
\quad\text{for every square-integrable }f,\\
\text{Conditional independence:}\quad&
R\indep(M,Y)\mid\mathbf C.
\end{aligned}
\]
\end{minipage}
\end{sidewaystable}

\textbf{Methods and evaluation.}
We implement the five tests as described in Section~\ref{sec:testing}, with loading-space corrections for PCov, KCov, and KCI. All five tests adjust $\mathbf X$ for $\mathbf C$ by OLS with an intercept, and LRT, GSc, and PCov also use OLS for $M$ and $Y$. KCov and KCI instead estimate the conditional means of nonlinear features of $(M,Y)$ by kernel ridge regression with Gaussian kernels, and KCI applies the same feature centring to the projected exposure residuals. Kernel construction, tuning, and $p$-value computation are described in Appendix~H. To compare power at a common empirical $5\%$ null rejection rate, we set $\widehat a_{t,n}$ to the empirical fifth percentile of the 5000 $p$-values from N1 for test $t$ and sample size $n$. We then estimate the type I error rate in N1 and N2 and the level-calibrated power in V1--V3 by
\[
\text{Type I Error}_{t,n}
=\frac{1}{5000}\sum_{b=1}^{5000}
\mathbb I\!\left\{p_{t,n,b}^{(0)}\leq0.05\right\},
\quad
\text{Power}_{t,n}
=\frac{1}{5000}\sum_{b=1}^{5000}
\mathbb I\!\left\{p_{t,n,b}^{(1)}\leq\widehat a_{t,n}\right\},
\]
where $p_{t,n,b}^{(0)}$ and $p_{t,n,b}^{(1)}$ are the $p$-values in replication $b$ of a null and an alternative setting, respectively. Monte Carlo uncertainty is summarized by $95\%$ Wilson intervals.

\subsection{Simulation results: type I error rate under different factor model assumptions}
\mbox{}\\

\begin{figure}[t]
\centering

\begin{subfigure}[t]{\textwidth}
\centering
\includegraphics[width=\textwidth]{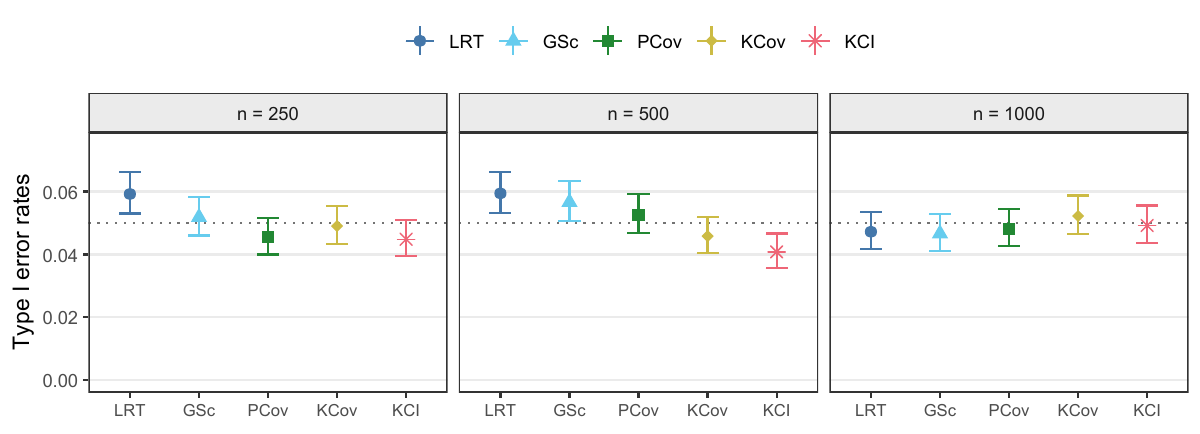}
\caption{Gaussian benchmark (N1).}
\label{fig:sim-a0-size}
\end{subfigure}

\vspace{0.5em}

\begin{subfigure}[t]{\textwidth}
\centering
\includegraphics[width=\textwidth]{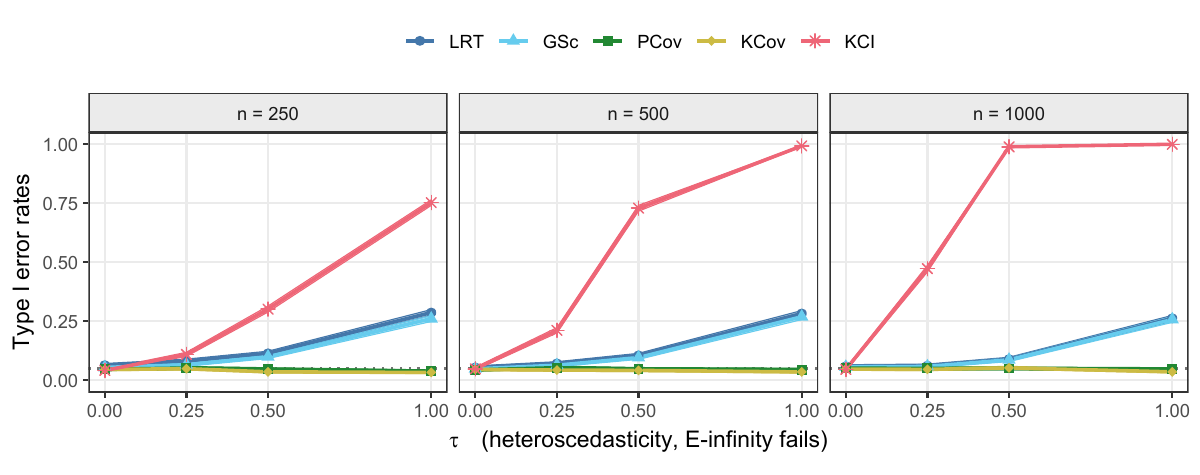}
\caption{Heteroscedastic factor model errors (N2), with increasing
dependence of the error variance on the latent exposure as $\tau$ increases.}
\label{fig:sim-a3}
\end{subfigure}

\caption{Empirical type I error rates of the structural sufficiency tests in the simulation studies in Section~\ref{sim-test}, under structural sufficiency in the Gaussian benchmark setting (N1) and heteroscedastic errors setting (N2). Error bars in (a) and shaded bands in (b) indicate $95\%$ Wilson confidence intervals based on 5000 replications. Dotted lines indicate the nominal $5\%$ level. LRT, Gaussian likelihood ratio test; GSc, Gaussian score test; PCov, projected covariance test; KCov, kernel covariance test; KCI, kernel conditional independence test.}
\label{fig:sim-a0}
\end{figure}

\noindent\textbf{Gaussian benchmark (N1).}
All five tests have rejection rates close to the nominal $5\%$ level (Figure~\ref{fig:sim-a0-size}). At smaller sample sizes, LRT shows mild inflation and KCI is slightly conservative, with rejection rates of $5.94\%$ and $4.08\%$ at $n=500$. At $n=1000$, the rejection rates range from $4.66\%$ to $5.22\%$. Without the loading-space corrections, PCov, KCov, and KCI are severely conservative (Appendix~H).

\textbf{Heteroscedastic errors (N2).}
PCov and KCov have type I error rates near or below the nominal level, whereas LRT, GSc, and KCI increasingly over-reject as heteroscedasticity increases (Figure~\ref{fig:sim-a3}). The rates for PCov and KCov range from $3.30\%$ to $5.32\%$, consistent with condition (E1) on which their validity depends. LRT and GSc reach $26.24\%$ and $25.72\%$ at $n=1000$ and $\tau=1$, as their Gaussian model assumptions no longer hold. KCI shows the most pronounced inflation, even under modest heteroscedasticity. At $\tau=0.25$, its type I error rate increases from $10.94\%$ at $n=250$ to $47.28\%$ at $n=1000$. Although structural sufficiency holds in this setting, the dependence of the factor model errors on the latent exposure violates (E$\infty$) and induces dependence between the projected exposure residuals and $(M,Y)$ given $\mathbf C$.

\subsection{Simulation results: power against structural sufficiency violations}
\mbox{}\\

\begin{figure}[t]
\centering
\includegraphics[width=0.9\textwidth]
{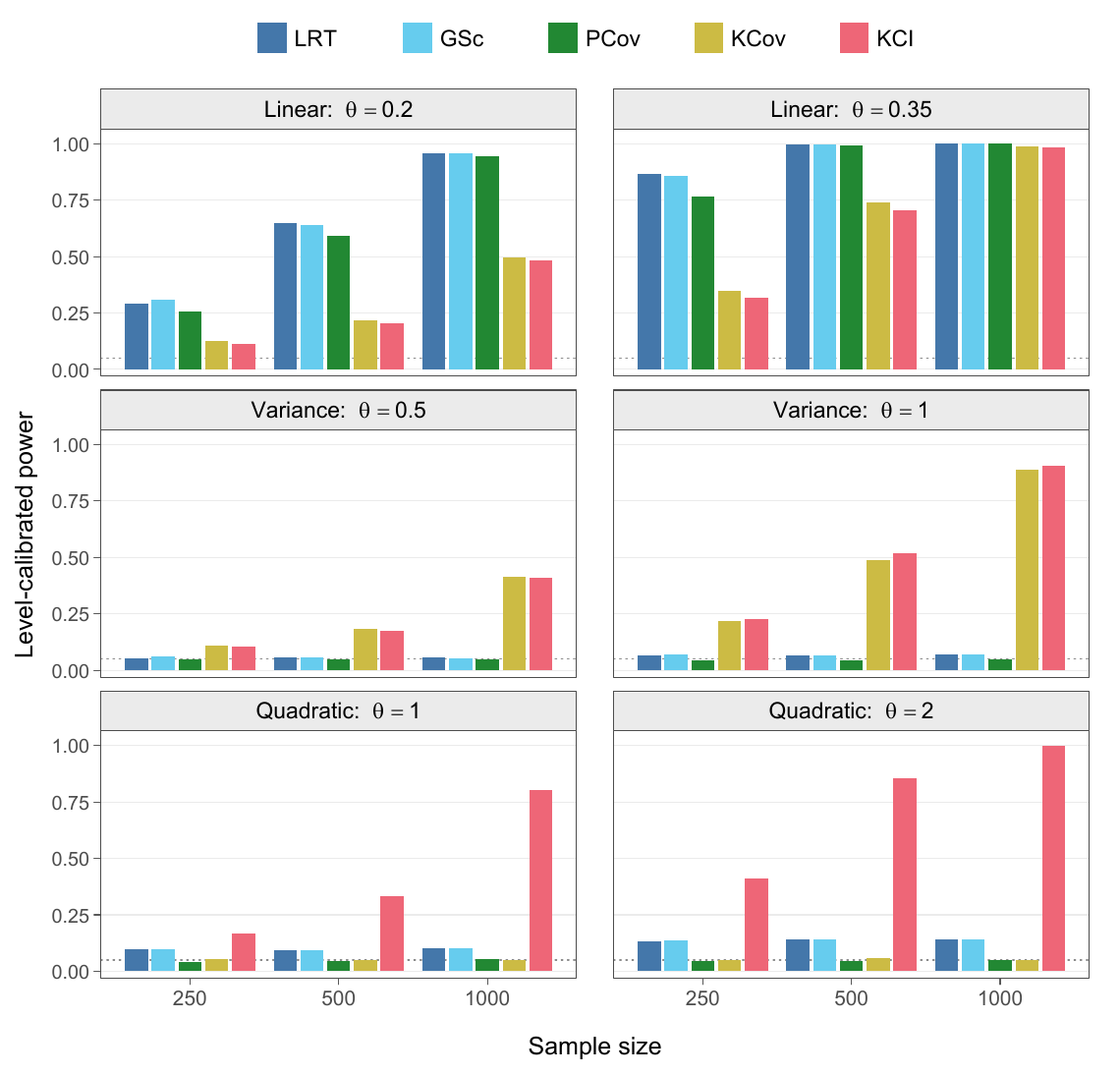}
\caption{
Level-calibrated power of the structural sufficiency tests in the simulation studies in Section~\ref{sim-test}, against linear (V1; top row), variance (V2; middle row), and quadratic (V3; bottom row) violations of structural sufficiency, by test and sample size. Violation effect sizes $\theta$ are shown in the panel headings. Each bar is based on 5000 replications with minimal Monte Carlo uncertainty. Dotted lines indicate the nominal $5\%$ level. LRT, Gaussian likelihood ratio test; GSc, Gaussian score test; PCov, projected covariance test; KCov, kernel covariance test; KCI, kernel conditional independence test.
}
\label{fig:sim-power-pure}
\end{figure}

\noindent\textbf{Linear violations (V1).}
When the mediator depends linearly on the factor model errors through $\theta u$, LRT, GSc, and PCov, which target the linear covariance restriction, are more powerful than the kernel tests (Figure~\ref{fig:sim-power-pure}, top row). At $\theta=0.2$ and $n=1000$, their power is $94.56\%$--$95.86\%$, compared with $49.72\%$ for KCov and $48.20\%$ for KCI. At $\theta=0.35$, the power of all five tests increases with sample size and reaches at least $98.30\%$ at $n=1000$.

\textbf{Variance violations (V2).}
With the mediator error replaced by $(1+\theta u)\varepsilon_M$, KCov and KCI are considerably more powerful (Figure~\ref{fig:sim-power-pure}, middle row). At $\theta=1$ and $n=1000$, their power is $88.68\%$ and $90.76\%$, compared with $4.86\%$--$7.18\%$ for LRT, GSc, and PCov. In this setting, the projected exposure residual is correlated with $M^2$ but not with $M$ or $Y$ given $\mathbf C$.

\textbf{Quadratic violations (V3).}
Under the added quadratic term $\theta(u^2-1)/\sqrt2$, only KCI has power that increases with sample size (Figure~\ref{fig:sim-power-pure}, bottom row). At $\theta=1$, its power rises from $16.62\%$ at $n=250$ to $80.20\%$ at $n=1000$. PCov and KCov have rejection rates of $4.28\%$--$5.98\%$, and LRT and GSc reject in $9.28\%$--$14.12\%$ of replications due to Gaussian model misspecification. In this setting, the projected exposure residual is uncorrelated with every square-integrable function of $(M,Y)$ given $\mathbf C$, leaving no covariance signal for KCov, whereas KCI also uses nonlinear features of the projected exposure residual.

\subsection{Summary takeaways}

The simulations confirm the expectations in Section~\ref{subsec:test-comparison}. With the loading-space corrections, all five tests have type I error rates close to the nominal level in the Gaussian benchmark. Under heteroscedastic factor model errors, PCov and KCov keep the nominal level, whereas LRT, GSc, and KCI over-reject as their stronger assumptions fail. LRT, GSc, and PCov are the most powerful against linear violations, and KCov and KCI detect variance violations through nonlinear features of $(M,Y)$. KCI is the only test that detects all three types of violation and has power similar to KCov against linear and variance violations, but its type I error control requires (E$\infty$). When (E$\infty$) is plausible, KCI therefore works across these settings, at a cost in power against linear violations. When only (E1) is plausible, the choice between PCov and KCov depends on the violations of interest.

Further results are reported in Appendix~H, including the full violation effect size grids, linear-variance and linear-quadratic mixed violations, a violation that leaves no observable signal after projection, and the sensitivity of the tests to the covariate adjustment method and to omitted baseline covariates.

\section{Approaches to estimation}
\label{sec:estimation}

Under the effect identification assumptions in Section~\ref{sec:identification}, we use the Gaussian SEMs introduced in Section~\ref{subsec:parametric} to estimate the natural direct, indirect, and total effects of the latent exposure. For a contrast from \(\boldsymbol\ell'\) to \(\boldsymbol\ell\), the mediation formula in \eqref{eq:gformula} gives
\begin{equation}
\label{eq:estimation-effects}
\begin{aligned}
  \mathrm{NIE}(\boldsymbol\ell,\boldsymbol\ell')
  &=
  \beta_M\boldsymbol\alpha_L^\top
  (\boldsymbol\ell-\boldsymbol\ell'), \quad
  \mathrm{NDE}(\boldsymbol\ell,\boldsymbol\ell')
  =
  \boldsymbol\beta_L^\top
  (\boldsymbol\ell-\boldsymbol\ell'),\\
  \mathrm{TE}(\boldsymbol\ell,\boldsymbol\ell')
  &=
  \left(
    \boldsymbol\beta_L+\beta_M\boldsymbol\alpha_L
  \right)^\top
  (\boldsymbol\ell-\boldsymbol\ell').
\end{aligned}
\end{equation}
In particular, a one-unit increase in latent coordinate \(j\), with the remaining coordinates held fixed, has $\mathrm{NIE}_j=\alpha_{L,j}\beta_M$, $\mathrm{NDE}_j=\beta_{L,j}$, and $\mathrm{TE}_j=\beta_{L,j}+\alpha_{L,j}\beta_M$.

\subsection{Identification of the latent exposure coordinates}
\label{subsec:estimation-identification}

Unlike the tests of structural sufficiency, the coordinate-specific effects in \eqref{eq:estimation-effects} depend on the choice of latent exposure coordinates. We therefore impose a prespecified zero pattern on the loading matrix satisfying the orthogonal factor identification condition discussed by \citet{cui2026identifiability}. One familiar special case requires a $d\times d$ submatrix of $\Lambda$ to be lower triangular with nonzero diagonal entries. Given a prespecified ordering of the latent coordinates, this condition eliminates rotational indeterminacy, and requiring one prespecified nonzero loading for each coordinate to be positive removes the remaining sign indeterminacy. With $\Lambda$ identified, the conditional covariance matrix of the observed exposures, mediator, and outcome identifies $\boldsymbol\alpha_L$, $\boldsymbol\beta_L$, and $\beta_M$, and hence the mediation effects in \eqref{eq:estimation-effects}, without separately identifying $\Pi$ and $\Gamma$ (Appendix~I). All three estimation procedures below use the same loading restrictions.

\subsection{Estimation procedures}
\label{subsec:estimation-procedures}

To estimate the coefficients in \eqref{eq:estimation-effects}, we use the likelihood of the observed exposures, mediator, and outcome conditional on $\mathbf C$. Under the Gaussian models, the observed-data likelihood factorizes as
\begin{equation}
\label{eq:estimation-likelihood}
\mathcal L
=
\prod_{i=1}^n
f(\mathbf X_i\mid\mathbf C_i)
\int_{\mathbb R^d}
f(M_i\mid\boldsymbol\ell,\mathbf C_i)
f(Y_i\mid M_i,\boldsymbol\ell,\mathbf C_i)
f(\boldsymbol\ell\mid\mathbf X_i,\mathbf C_i)
\,d\boldsymbol\ell,
\end{equation}
where the integral averages the mediator and outcome densities over the conditional distribution of $\mathbf L_i$ given $\mathbf X_i$ and $\mathbf C_i$. We collect the covariance parameters of the residual models in Section~\ref{subsec:parametric} in $\boldsymbol\vartheta=(\Lambda,\Theta,\boldsymbol\alpha_L,\boldsymbol\beta_L,\beta_M,\sigma_M^2,\sigma_Y^2)$.

\textbf{Naive two-stage estimation.}
The naive two-stage approach fits the exposure factor model to the OLS residuals $\widehat{\mathbf X}_i^*$ of $\mathbf X_i$ on an intercept and $\mathbf C_i$ and computes the factor scores $\widehat{\boldsymbol\eta}_i=\widehat\Lambda^\top(\widehat\Lambda\widehat\Lambda^\top+\widehat\Theta)^{-1}\widehat{\mathbf X}_i^*$. It then regresses the mediator residual on the scores, and the outcome residual on the scores and the mediator residual, treating the fitted scores as observed covariates. Even with known factor model parameters, the mediator can remain associated with the part of $\boldsymbol\eta$ not captured by its factor score, which generally biases the natural direct and indirect effect estimates \citep{skrondal2001regression}. Appendix~I derives this bias. Conventional second-stage standard errors also ignore estimation of the factor model.

\textbf{Joint maximum likelihood estimation.}
The joint maximum likelihood approach integrates over $\boldsymbol\eta$ instead of substituting factor scores. With the conditional means profiled out, it maximizes the profile log-likelihood \eqref{eq:profile-gaussian-likelihood} over $\boldsymbol\vartheta$. Effect estimates substitute the jointly estimated coefficients into \eqref{eq:estimation-effects}, and their standard errors are calculated by the delta method from the inverse expected information at the fitted model.

\textbf{Joint Bayesian estimation.}
The joint Bayesian approach combines the observed-data likelihood \eqref{eq:estimation-likelihood} with independent priors, and updates the intercepts and covariate coefficients jointly with $\boldsymbol\vartheta$. The intercepts and regression coefficients have independent $\mathcal N(0,2^2)$ priors, the free loadings have $\mathcal N(0,1)$ priors, truncated to $(0,\infty)$ for the loadings that fix the signs, and the error variances have inverse-gamma $\operatorname{IG}(2,1)$ priors, parameterized by shape and scale. A Gibbs sampler alternates between drawing $\boldsymbol\eta_i$ and updating the model parameters, and posterior draws of the effects give posterior means and $95\%$ equal-tailed credible intervals (CrIs). Posterior computation is detailed in Appendix~I.

\subsection{Simulation studies for estimation}
\label{subsec:sim-estimation}

We compare the three procedures in 1000 replications of the Gaussian benchmark (N1) in Section~\ref{sim-test} with $n=250,500,1000$, and Appendix~I gives the design, performance measures, and full results. Joint maximum likelihood and joint Bayesian estimation have absolute biases no greater than $0.03$ and coverage from $93.1\%$ to $96.2\%$. In contrast, naive two-stage estimation overestimates the natural indirect effects and underestimates the natural direct effects, and these biases persist as the sample size increases. At $n=1000$, coverage for the indirect and direct effects of $L_1$ is only $13.2\%$ and $7.8\%$.

\section{Phthalate exposure, 15-oxoETE, and gestational age in PROTECT}
\label{sec:protect}

\subsection{Study population, measures, and analysis samples}
\label{subsec:protect-data}

PROTECT enrolled pregnant participants aged 18--40 years from clinics and hospitals in northern Puerto Rico before 20 weeks of gestation \citep{meeker2013distribution,cantonwine2014urinary}. We use concentrations of 11 phthalate metabolites (MBP, MBZP, MCNP, MCOP, MCPP, MECPP, MEHHP, MEHP, MEOHP, MEP, and MIBP) measured in urine at the first study visit (about 18 weeks of gestation). The concentrations are corrected for urinary specific gravity, so that variation in urinary dilution is not represented as latent exposure variation, and are then log-transformed and standardized. 15-oxoETE, measured at the third visit (about 26 weeks of gestation), is also log-transformed and standardized. The outcome is gestational age at delivery in weeks, and we report effects in days. One possible concern is that gestational age is left-skewed by nature, because preterm deliveries form a long lower tail (Figure~S8 in Appendix~J), and may therefore not fit the Gaussian assumptions of LRT, GSc, and the three estimation procedures. A natural remedy would be a reflected transformation, such as $\log(c-Y)$. However, effects on this scale are difficult to interpret. Earlier analyses of phthalate exposure and gestational age in PROTECT and LIFECODES, including mediation analyses \citep{ferguson2019environmental,cathey2022biomarkers,cathey2022mediation,aung2020application,boss2025mediation}, have analyzed gestational age on its original scale. Moreover, PCov, KCov, and KCI examine structural sufficiency without relying on Gaussian assumptions. We therefore analyze the outcome on its original scale, keeping the effects interpretable as mean differences in gestational age.

Baseline covariates are maternal age, educational attainment, pre-pregnancy body mass index, and parity, with four, three, three, and three categories, respectively. We select the latent dimension in an outcome-independent sample of \(n=1{,}333\) participants with complete exposure and covariate data, and use the \(n=469\) participants who also have 15-oxoETE and gestational age data for the structural sufficiency tests and mediation analysis. Characteristics of both samples are summarized in Appendix~J.

\subsection{Latent exposure dimension and coordinates}
\label{subsec:protect-dimension}

We consider the Bayesian information criterion \citep{schwarz1978estimating}, parallel analysis \citep{horn1965rationale}, and the minimum average partial (MAP) criterion \citep{velicer1976determining} for selecting the latent dimension. The DEHP metabolites MECPP, MEHHP, MEHP, and MEOHP are strongly correlated, as are MCNP, MCOP, and MCPP (Figure~S10(a) in Appendix~J). Only the first three observed factor analysis eigenvalues exceed their parallel analysis reference values (Figure~S10(b)), and all three criteria select \(d=3\).

To define the three latent coordinates, we use MBP, MCOP, and MEOHP as ordered anchor indicators and constrain their loading submatrix to be lower triangular with positive diagonal entries, as described in Section~\ref{subsec:estimation-identification}. MBP and MCOP have concentrated loading patterns and are placed in the first two anchor positions, whereas MEOHP distinguishes the remaining direction. Together with \(\operatorname{Var}(\mathbf L\mid\mathbf C)=I_3\), these restrictions define the order, orientation, and scale of the latent coordinates. All remaining loadings are unrestricted and estimated separately by each procedure.

\subsection{Assessing structural sufficiency}

\begin{table}[t]
\centering
\small
\caption{Structural sufficiency tests for 15-oxoETE and gestational age jointly in the PROTECT mediation sample (\(n=469\)).}
\label{tab:protect-ss}
\begin{tabular}{lc}
\toprule
Test & p-value\\
\midrule
Gaussian likelihood ratio (LRT)       & 0.498\\
Gaussian score (GSc)                   & 0.575\\
Projected covariance (PCov)           & 0.567\\
Kernel covariance (KCov)               & 0.277\\
Kernel conditional independence (KCI) & 0.406\\
\bottomrule
\end{tabular}
\end{table}

We apply the five structural sufficiency tests to the mediation sample, with 15-oxoETE and gestational age jointly as $(M,Y)$. None of the tests rejects at the nominal \(0.05\) level (Table~\ref{tab:protect-ss}), including PCov, KCov, and KCI, which do not require 15-oxoETE or gestational age to be Gaussian. The p-values range from \(0.277\) for KCov to \(0.575\) for GSc. The data therefore provide little evidence that the phthalate metabolites contain information about 15-oxoETE or gestational age beyond the three latent exposure coordinates and the baseline covariates. To investigate the power of the tests in the PROTECT analysis, we conduct a simulation study that mimics the size and structure of the mediation sample (Appendix~J). LRT, GSc, and PCov detect, with power $0.80$, a direct effect of most individual metabolites on 15-oxoETE or gestational age that accounts for about $5\%$ of the variance left unexplained by the other variables in its model. KCov and KCI have similar power for the metabolites least explained by the latent exposure and are the only tests that detect variance violations, and KCI detects large quadratic violations.

\subsection{Total-effect and mediation analyses}
\label{subsec:protect-mediation}

We estimate total, natural direct, and natural indirect effects in the mediation sample using the naive two-stage, joint maximum likelihood, and joint Bayesian procedures described in Section~\ref{sec:estimation}, adjusting for the four baseline covariates. These procedures are based on Gaussian SEMs. We report \(95\%\) confidence intervals (CIs) for the two frequentist procedures, and posterior means with \(95\%\) equal-tailed credible intervals under the priors in Section~\ref{subsec:estimation-procedures} for the Bayesian procedure. Effects are for an interquartile-range (IQR) increase in each latent coordinate, holding the other coordinates and the baseline covariates fixed. Since \(\mathbf L\mid\mathbf C\) is Gaussian with covariance \(I_3\), this contrast corresponds to a \(1.349\)-unit increase in each coordinate.

\begin{figure}[t]
\centering

\begin{subfigure}[t]{0.28\textwidth}
  \centering
  \vspace{0pt}
  \includegraphics[
  width=\linewidth,
  height=0.40\textheight,
  keepaspectratio
]{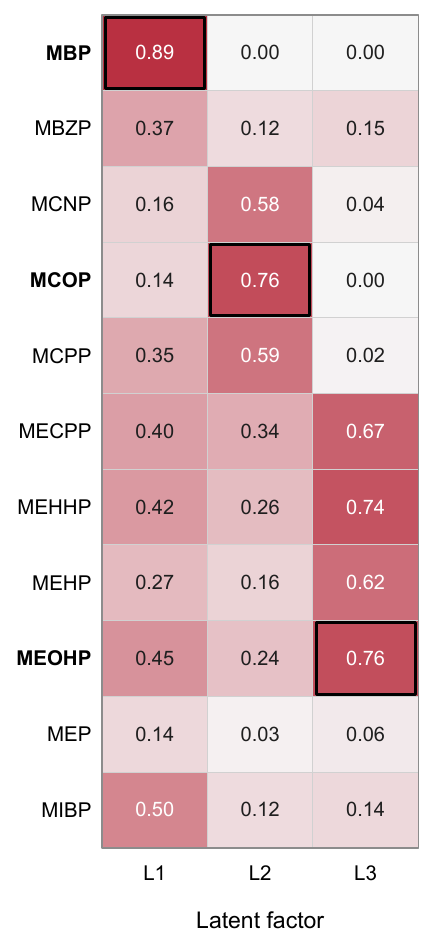}
  \caption{Naive two-stage}
\end{subfigure}
\hfill
\begin{subfigure}[t]{0.28\textwidth}
  \centering
  \vspace{0pt}
  \includegraphics[
  width=\linewidth,
  height=0.40\textheight,
  keepaspectratio
]
    {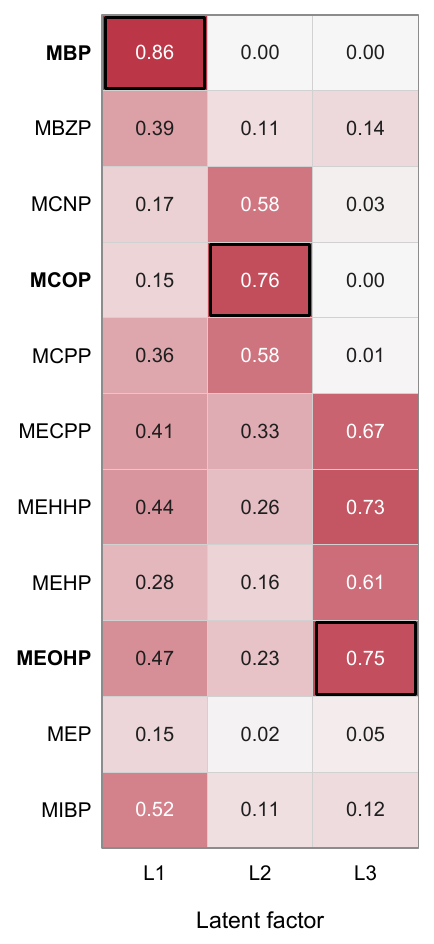}
  \caption{Joint likelihood}
\end{subfigure}
\hfill
\begin{subfigure}[t]{0.28\textwidth}
  \centering
  \vspace{0pt}
  \includegraphics[
  width=\linewidth,
  height=0.40\textheight,
  keepaspectratio
]
    {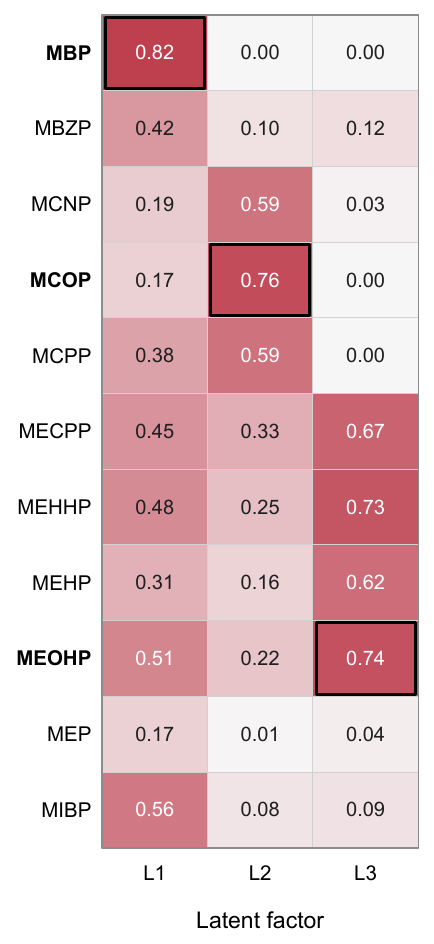}
  \caption{Joint Bayesian}
\end{subfigure}
\hfill
\begin{minipage}[t]{0.1\textwidth}
  \centering
  \vspace{0pt}
      \includegraphics[
      width=\linewidth,
  height=0.40\textheight
]
    {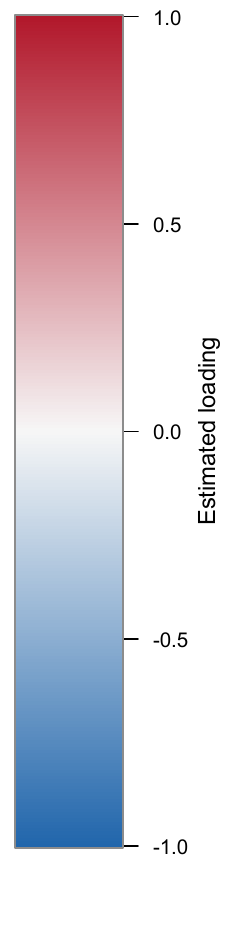}
\end{minipage}

\caption{Estimated loading matrices in the PROTECT mediation analysis (\(n=469\)). All three procedures use the same lower triangular restriction and factor scaling. Outlined cells indicate the positive anchor loadings. The remaining constrained cells are fixed at zero, and all other loadings are estimated separately by each procedure.}
\label{fig:protect-loadings}
\end{figure}

\textbf{Estimated loadings.}
The three procedures give similar loadings (Figure~\ref{fig:protect-loadings}). The naive two-stage and joint maximum likelihood loadings are nearly identical, whereas the Bayesian loadings differ only modestly in magnitude. All 11 metabolites load positively on the first coordinate, most strongly MBP and MIBP, metabolites of DBP and DiBP, respectively. The second coordinate is characterized by MCOP, MCNP, and MCPP, and the third by the DEHP metabolites MEOHP, MEHHP, MECPP, and MEHP.

\begin{figure}[t] 
\centering 
\begin{subfigure}[t]{0.32\textwidth} 
\centering 
\includegraphics[width=\textwidth]{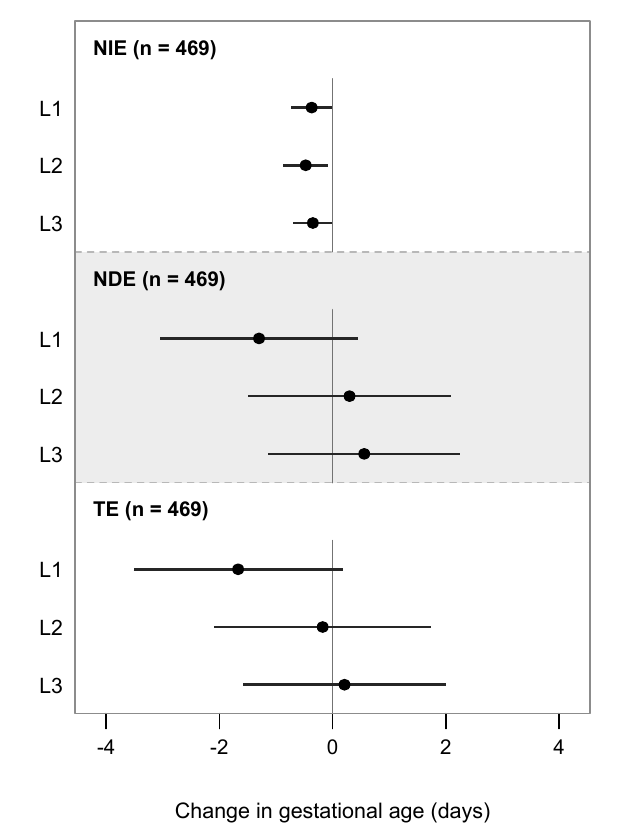} 
\caption{Naive two-stage} \end{subfigure} 
\hfill 
\begin{subfigure}[t]{0.32\textwidth} 
\centering \includegraphics[width=\textwidth]{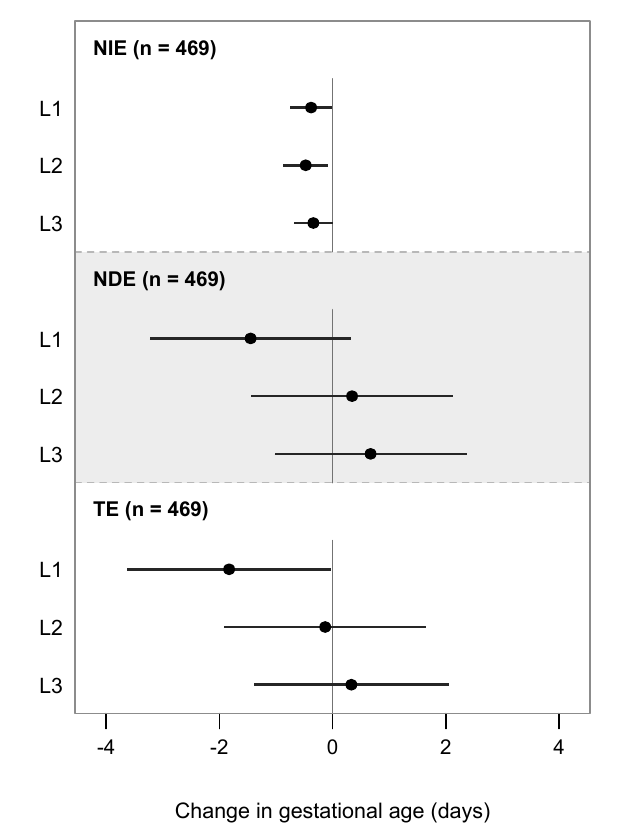}
\caption{Joint maximum likelihood} 
\end{subfigure} \hfill
\begin{subfigure}[t]{0.32\textwidth} 
\centering 
\includegraphics[width=\textwidth] {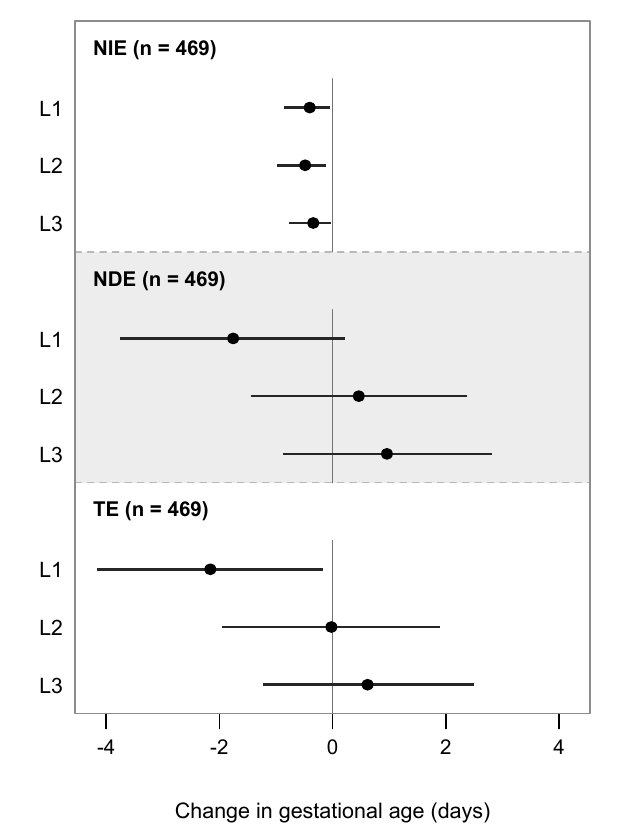} 
\caption{Joint Bayesian} 
\end{subfigure}
\caption{Factor-specific effect estimates in PROTECT under the three estimation procedures. Effects represent changes in gestational age (days) as a result of an IQR increase in the corresponding latent exposure, holding the other coordinates and the baseline covariates fixed. Each panel presents natural indirect effects, natural direct effects, and total effects estimated in the mediation sample (\(n=469\)). Points denote estimates and horizontal lines denote \(95\%\) confidence intervals in panels (a) and (b) and \(95\%\) credible intervals in panel (c).}
\label{fig:protect-effects} 
\end{figure} 

\textbf{Effect estimates.}
Figure~\ref{fig:protect-effects} presents the factor-specific effect estimates. Under joint maximum likelihood, the total effect of \(L_1\) is estimated as \(-1.83\) days (95\% CI: \(-3.62,-0.03\)). The joint Bayesian interval also excludes zero (\(-2.16\) days; 95\% CrI: \(-4.17,-0.17\)), whereas the naive two-stage interval includes zero (\(-1.67\) days; 95\% CI: \(-3.51,0.18\)). Total-effect intervals for \(L_2\) and \(L_3\) include zero under all procedures.

All three procedures estimate negative natural indirect effects through 15-oxoETE for all three coordinates, with intervals excluding zero for \(L_1\) and \(L_2\). The joint maximum likelihood estimates are \(-0.38\) days (95\% CI: \(-0.75,-0.01\)) for \(L_1\) and \(-0.47\) days (95\% CI: \(-0.87,-0.08\)) for \(L_2\). An estimated \(20.8\%\) of the \(L_1\) total effect is mediated through 15-oxoETE. For \(L_3\), only the joint maximum likelihood interval narrowly includes zero, and all direct effect intervals include zero.

\textbf{Sensitivity analysis.}
When we refit the joint maximum likelihood models for all 16 subsets of the baseline covariates (Figure~S11 in Appendix~J), the estimated total and natural indirect effects of \(L_1\) remain negative, ranging from \(-2.84\) to \(-1.60\) days and from \(-0.44\) to \(-0.36\) days, respectively, with intervals excluding zero in 12 of the 16 sets for each. The \(L_2\) natural indirect effect ranges only from \(-0.50\) to \(-0.47\) days, with intervals excluding zero in all 16 sets. We also compute approximate E-values \citep{vanderweele2017sensitivity,smith2019mediational} through a risk ratio transformation of the joint maximum likelihood effect estimates standardized by the sample standard deviation of gestational age. An unmeasured confounder would need risk ratio associations of approximately \(1.51\) with both \(L_1\) and gestational age to explain away the estimated total effect, and \(1.05\) to move its confidence interval to include zero. The corresponding values for the natural indirect effect are \(1.19\) and \(1.03\).

\textbf{Preterm birth.}
In addition to continuous gestational age, preterm birth, delivery before 37 weeks, is a binary outcome of scientific interest \citep{ferguson2019environmental}. We repeat the analysis with preterm birth as a binary outcome, using a logistic outcome model (Appendix~J). As PCov, KCov, and KCI are not reliant on Gaussian assumptions on the mediator or outcome, they are performed to test structural sufficiency, with p-values from 0.318 to 0.513. The mediation effect estimates generally agree in direction with those for gestational age.

\textbf{Summary.}
The main PROTECT findings concern \(L_1\), the coordinate on which the DBP and DiBP metabolites have the largest loadings. The metabolites that load together on a coordinate suggest sources and routes of exposure that their parent compounds may share. DBP and DiBP are low-molecular-weight phthalates, often used in paints and adhesives \citep{wang2019review}. An earlier PROTECT study also linked higher urinary concentrations of DBP and DiBP metabolites to drinking public-supply water, suggesting drinking water as another potential source \citep{rodriguez2020determinants}. The second and third coordinates are characterized by metabolites of DiNP, DiDP, and DnOP \citep{silva2006oxidative,silva2007assessment,calafat2006mono} and of DEHP, respectively. These are high-molecular-weight phthalates, used primarily as plasticizers in plastic products \citep{wang2019review}. The two coordinates may nevertheless represent different product sources. For example, $L_2$ may represent food packaging, as its metabolites were found to be higher among PROTECT participants who had recently eaten ice cream \citep{cantonwine2014urinary,rodriguez2020determinants}. On the other hand, $L_3$ may represent other products that contain DEHP, such as vinyl flooring, furnishings, and medical devices \citep{cantonwine2014urinary}.

\section{Discussion}
\label{sec:discuss}

We establish nonparametric identification of the natural direct, indirect, and total effects of a multivariate reflective latent exposure and develop five tests of structural sufficiency, on which the causal legitimacy of such an analysis rests. The choice among these tests depends first on the plausibility of their assumptions and then on the violations of interest. Some direct effects of the observed exposures on the mediator or outcome may leave the restrictions examined by all five tests unchanged. The tests can therefore reveal incompatibility with structural sufficiency, but a mediation analysis still depends on this assumption even when none of the tests rejects.

In PROTECT, none of the five tests provides evidence against structural sufficiency in the mediation sample. Under the identifying assumptions, the analysis suggests a negative total effect of \(L_1\) on gestational age, consistent with earlier PROTECT results associating higher urinary DBP and DiBP metabolite concentrations with shorter gestation \citep{ferguson2019environmental}. The estimated \(20.8\%\) mediated through 15-oxoETE parallels the suggestive evidence of lipoxygenase-pathway mediation reported by \citet{aung2020application} in LIFECODES for a phthalate risk score.

Several considerations are important when applying this framework. Our tests and inference treat the latent dimension $d$ as known, without accounting for uncertainty from dimension selection. The effect estimates depend on the latent representation defined by the chosen loading restrictions. In particular, a direct effect of an anchor indicator on the mediator or outcome is difficult to distinguish from an effect of the latent exposure coordinate it anchors. In the power study in Appendix~J, the tests have the lowest power against direct effects of the anchor indicators MBP, MCOP, and MEOHP. The estimates also depend on the untestable cross-world independence assumption, which excludes exposure-induced mediator-outcome confounding. In PROTECT, restricting the analysis to the \(469\) complete cases limits precision and may induce bias if the data are not missing completely at random.

\begin{submissiononly}
Future work could extend both the estimation and testing approaches. For estimation, our nonparametric identification result motivates relaxing the Gaussian assumptions, for example through semiparametric mediation methods \citep{tchetgen2012semiparametric} extended to account for estimation of the latent exposure model. For a binary outcome such as preterm birth, such an extension would also replace the logistic outcome model used in Appendix~J, while the residual-based tests already allow a binary outcome. For testing, the hunt-and-test framework of \citet{dhawan2026debiased}, which learns a testing function on one part of the sample and evaluates a debiased score on another, offers an adaptive alternative to the kernel tests, although with an estimated loading space it would also need a loading-space correction. However, loading-space corrections do not address misspecification of the diagonal factor error covariance used to identify the loading space, which motivates tests that avoid loading estimation. \citet{vanderweele2022statistical} propose such a test for a univariate latent variable and a discrete external variable with at least three levels, and extending it to multivariate latent exposures, a continuous mediator and outcome, and covariate adjustment is another direction for future work. The mediator in our analysis, 15-oxoETE, is only one of many eicosanoids measured in PROTECT \citep{park2023associations,boss2025mediation}. Extending our framework to multiple, possibly high-dimensional, mediators would allow these eicosanoids to be studied jointly and facilitate more insights from the PROTECT study.
\end{submissiononly}


\begin{funding}
This work was supported by the National Institute of Environmental Health Sciences (NIEHS), National Institutes of Health, grants R01ES031591 and R01ES032203, and by the NIEHS Superfund Research Program, grant P42ES017198.
\end{funding}

\begin{supplement}
\textbf{Supplementary material for ``On the legitimacy of causal mediation analysis for environmental mixtures using latent exposure models''}. Technical proofs of the results, and tables and figures not shown in the manuscript.

\textbf{R package LExMed}. An R package implementing the proposed structural sufficiency tests and estimation approaches, available at \url{https://github.com/henan-xu/LExMed}. The package has been submitted to CRAN and is currently under review.
\end{supplement}

\begin{acks}[Statement on AI use]
AI tools (Claude Opus 5.5, Anthropic; ChatGPT 6 Astra, OpenAI) were used in preparing this article. For writing, they were used to assist in editing text and to check the manuscript for formatting errors, internal inconsistencies, and reference details. For the proofs, AI tools were used to check the assumptions and derivations. For code, AI tools assisted in writing the simulation code and in developing the R package LExMed. A final check of the manuscript and the Supplementary Material for consistency, numerical, and proof errors used the \texttt{jasa-acs-qc} paper quality control skill with Claude Opus 5.5 (\url{https://github.com/BIG-S2/statistical-paper-qc}). The authors verified all AI output and take full responsibility for the content of this article.
\end{acks}



\bibliographystyle{imsart-nameyear}
\bibliography{references}

\renewcommand{\bibliographystyle}[1]{}
\renewcommand{\bibliography}[1]{}
\clearpage
\setcounter{figure}{0}
\setcounter{table}{0}
\renewcommand{\theHfigure}{S\arabic{figure}}
\renewcommand{\theHtable}{S\arabic{table}}
\begin{center}
{\Large\bfseries Supplementary Material}
\end{center}

\begin{frontmatter}
\title{Supplementary material for ``On the legitimacy of causal mediation analysis for environmental mixtures using latent exposure models''}
\runtitle{Supplement: causal mediation analysis with latent exposure models}

\begin{aug}
\author[A]{\fnms{Henan}~\snm{Xu}\ead[label=e1]{henan.xu@yale.edu}\orcid{0009-0009-3106-7615}}
\author[A]{\fnms{Cheng-Han}~\snm{Yang}\ead[label=e2]{cheng-han.yang@yale.edu}\orcid{0000-0002-4161-3140}}
\author[B]{\fnms{Jonathan}~\snm{Boss}\ead[label=e3]{jonathan.boss350@gmail.com}\orcid{0000-0001-5285-3038}}
\author[C]{\fnms{Brian D. M.}~\snm{Tom}\ead[label=e4]{brian.tom@mrc-bsu.cam.ac.uk}\orcid{0000-0002-3335-9322}}
\author[A]{\fnms{Joshua L.}~\snm{Warren}\ead[label=e5]{joshua.warren@yale.edu}\orcid{0000-0002-6274-6970}}
\author[D]{\fnms{Amber L.}~\snm{Cathey}\ead[label=e6]{acathey@umich.edu}\orcid{0000-0003-4562-7053}}
\author[D]{\fnms{John D.}~\snm{Meeker}\ead[label=e7]{meekerj@umich.edu}\orcid{0000-0001-8357-5085}}
\author[A]{\fnms{Fan}~\snm{Li}\ead[label=e8]{fan.f.li@yale.edu}\orcid{0000-0001-6183-1893}}
\author[A]{\fnms{Bhramar}~\snm{Mukherjee}\ead[label=e9]{bhramar.mukherjee@yale.edu}\orcid{0000-0003-0118-4561}}
\address[A]{Department of Biostatistics, Yale School of Public Health \printead[presep={ ,\ }]{e1,e2,e5,e8,e9}}

\address[B]{Eli Lilly and Company \printead[presep={,\ }]{e3}}

\address[C]{MRC Biostatistics Unit, University of Cambridge \printead[presep={,\ }]{e4}}
\address[D]{%
  Department of Environmental Health Sciences,
  University of Michigan School of Public Health
  \printead[presep={,\ }]{e6,e7}}
\end{aug}
\end{frontmatter}

\appendix
\renewcommand{\thefigure}{S\arabic{figure}}
\renewcommand{\thetable}{S\arabic{table}}
\numberwithin{equation}{section}

\section{Proof of Theorem~\mainref{thm:id}}
\label{app:proof}

The proof has two parts. We first show that, under the causal mediation assumptions, $\mu(\boldsymbol{\ell}, \boldsymbol{\ell}')$ equals the mediation formula \maineqref{eq:gformula} in the outcome mean and mediator density conditional on the latent exposure. Then we show that, under the exposure latency assumptions, these two functions are the unique solutions, continuous in $\boldsymbol\ell$, of the integral equations \maineqref{eq:ie-med}--\maineqref{eq:ie-out}, and hence are identified from the observed data distribution.

\subsection{The mediation formula}
By iterated expectations over the covariates,
\[
  \mu(\boldsymbol{\ell}, \boldsymbol{\ell}')
    = \int E\{Y(\boldsymbol{\ell}, M(\boldsymbol{\ell}')) \mid \mathbf{C} = \mathbf{c}\}\,
      f(\mathbf{c})\, d\mathbf{c}.
\]
Integrating the inner expectation over the potential mediator $M(\boldsymbol{\ell}')$,
\[
  E\{Y(\boldsymbol{\ell}, M(\boldsymbol{\ell}')) \mid \mathbf{C} = \mathbf{c}\}
    = \int E\{Y(\boldsymbol{\ell}, m) \mid \mathbf{C} = \mathbf{c},
      M(\boldsymbol{\ell}') = m\}\,
      f_{M(\boldsymbol{\ell}') \mid \mathbf{C}}(m \mid \mathbf{c})\, dm .
\]
By cross-world independence (Assumption~\mainref{as:xworld}), the conditioning on
$M(\boldsymbol{\ell}') = m$ in the first factor may be dropped:
\[
  E\{Y(\boldsymbol{\ell}, m) \mid \mathbf{C} = \mathbf{c}, M(\boldsymbol{\ell}') = m\}
    = E\{Y(\boldsymbol{\ell}, m) \mid \mathbf{C} = \mathbf{c}\} .
\]
We treat the two factors in turn.

For the outcome factor, the first part of Assumption~\mainref{as:seq} gives
\[
  E\{Y(\boldsymbol{\ell}, m) \mid \mathbf{C} = \mathbf{c}\}
    = E\{Y(\boldsymbol{\ell}, m) \mid \mathbf{C} = \mathbf{c}, \mathbf{L} = \boldsymbol{\ell}\},
\]
where conditioning on $\mathbf{L} = \boldsymbol{\ell}$ is admissible by positivity
(Assumption~\mainref{as:pos}). The second part of Assumption~\mainref{as:seq} then gives
\[
  E\{Y(\boldsymbol{\ell}, m) \mid \mathbf{C} = \mathbf{c}, \mathbf{L} = \boldsymbol{\ell}\}
    = E\{Y(\boldsymbol{\ell}, m) \mid \mathbf{C} = \mathbf{c}, \mathbf{L} = \boldsymbol{\ell}, M = m\},
\]
conditioning on $M = m$ being admissible, again by positivity
(Assumption~\mainref{as:pos}). By consistency (Assumption~\mainref{as:cons}), 
\[
  E\{Y(\boldsymbol{\ell}, m) \mid \mathbf{C} = \mathbf{c}, \mathbf{L} = \boldsymbol{\ell}, M = m\}
    = E(Y \mid \mathbf{c}, \boldsymbol{\ell}, m).
\]

For the mediator factor, the first part of Assumption~\mainref{as:seq} gives
$M(\boldsymbol{\ell}') \indep \mathbf{L} \mid \mathbf{C}$, hence
\[
  f_{M(\boldsymbol{\ell}') \mid \mathbf{C}}(m \mid \mathbf{c})
    = f_{M(\boldsymbol{\ell}') \mid \mathbf{C}, \mathbf{L}}(m \mid \mathbf{c}, \boldsymbol{\ell}'),
\]
admissible by positivity (Assumption~\mainref{as:pos}), and by
consistency (Assumption~\mainref{as:cons}),
\[
  f_{M(\boldsymbol{\ell}') \mid \mathbf{C}, \mathbf{L}}(m \mid \mathbf{c}, \boldsymbol{\ell}')
    = f(m \mid \mathbf{c}, \boldsymbol{\ell}').
\]
Substituting the two factors gives the mediation formula \maineqref{eq:gformula}.

\subsection{Recovery of the latent-conditioned functions}
By the latent exposure model (Assumption~\mainref{as:meas}) $f(\boldsymbol{\ell} \mid \mathbf{c}, \mathbf{x})$ is determined by Bayes' theorem,
\[
  f(\boldsymbol{\ell} \mid \mathbf{c}, \mathbf{x})
    = \frac{f(\mathbf{x} \mid \boldsymbol{\ell}, \mathbf{c})\, f(\boldsymbol{\ell} \mid \mathbf{c})}
           {\int f(\mathbf{x} \mid \boldsymbol{\ell}, \mathbf{c})\, f(\boldsymbol{\ell} \mid \mathbf{c})\, d\boldsymbol{\ell}}.
\]

\emph{Mediator density.} By iterated expectations over the latent exposure,
\[
  f(m \mid \mathbf{c}, \mathbf{x})
    = \int f(m \mid \mathbf{c}, \mathbf{x}, \boldsymbol{\ell})\,
      f(\boldsymbol{\ell} \mid \mathbf{c}, \mathbf{x})\, d\boldsymbol{\ell}.
\]
The mediator part of structural sufficiency (Assumption~\mainref{as:ss}),
$M \indep \mathbf{X} \mid \mathbf{C}, \mathbf{L}$, gives
$f(m \mid \mathbf{c}, \mathbf{x}, \boldsymbol{\ell}) = f(m \mid \mathbf{c}, \boldsymbol{\ell})$,
so that
\[
  f(m \mid \mathbf{c}, \mathbf{x})
    = \int f(m \mid \mathbf{c}, \boldsymbol{\ell})\,
      f(\boldsymbol{\ell} \mid \mathbf{c}, \mathbf{x})\, d\boldsymbol{\ell},
\]
which is \maineqref{eq:ie-med}. Its left-hand side is a function of the observed data and
$f(\boldsymbol{\ell} \mid \mathbf{c}, \mathbf{x})$ is known. The integrability condition in Assumption~\mainref{as:complete} holds, because $E\{f(m \mid \mathbf{c}, \mathbf{L}) \mid \mathbf{C}=\mathbf{c}\} = f(m \mid \mathbf{c}) < \infty$ for almost every $m$. By completeness (Assumption~\mainref{as:complete}), $f(m \mid \mathbf{c}, \boldsymbol{\ell})$ is the unique solution up to a set of $\boldsymbol{\ell}$ values with probability zero given $\mathbf{C}=\mathbf{c}$, and is therefore identified.

\emph{Outcome mean.} By iterated expectations,
\[
  E(Y \mid \mathbf{c}, \mathbf{x}, m)
    = \int E(Y \mid \mathbf{c}, \mathbf{x}, m, \boldsymbol{\ell})\,
      f(\boldsymbol{\ell} \mid \mathbf{c}, \mathbf{x}, m)\, d\boldsymbol{\ell}.
\]
The outcome part of structural sufficiency (Assumption~\mainref{as:ss}),
$Y \indep \mathbf{X} \mid \mathbf{C}, \mathbf{L}, M$, gives
$E(Y \mid \mathbf{c}, \mathbf{x}, m, \boldsymbol{\ell}) = E(Y \mid \mathbf{c}, \boldsymbol{\ell}, m)$.
By Bayes' theorem and using the mediator part of Assumption~\mainref{as:ss},
\[
  f(\boldsymbol{\ell} \mid \mathbf{c}, \mathbf{x}, m)
    = \frac{f(m \mid \mathbf{c}, \mathbf{x}, \boldsymbol{\ell})\, f(\boldsymbol{\ell} \mid \mathbf{c}, \mathbf{x})}
           {f(m \mid \mathbf{c}, \mathbf{x})}
    = \frac{f(m \mid \mathbf{c}, \boldsymbol{\ell})\, f(\boldsymbol{\ell} \mid \mathbf{c}, \mathbf{x})}
           {f(m \mid \mathbf{c}, \mathbf{x})}.
\]
Substituting and multiplying both sides by $f(m \mid \mathbf{c}, \mathbf{x})$,
\[
  E(Y \mid \mathbf{c}, \mathbf{x}, m)\, f(m \mid \mathbf{c}, \mathbf{x})
    = \int E(Y \mid \mathbf{c}, \boldsymbol{\ell}, m)\,
      f(m \mid \mathbf{c}, \boldsymbol{\ell})\,
      f(\boldsymbol{\ell} \mid \mathbf{c}, \mathbf{x})\, d\boldsymbol{\ell},
\]
which is \maineqref{eq:ie-out}. The left-hand side is a function of the observed data,
and the mediator density $f(m \mid \mathbf{c}, \boldsymbol{\ell})$ has been identified above. Since $E|Y|<\infty$, the integrability condition in Assumption~\mainref{as:complete} also holds, because for almost every $m$,
\[
  E\bigl\{|E(Y \mid \mathbf{c}, \mathbf{L}, m)|\, f(m \mid \mathbf{c}, \mathbf{L}) \mid \mathbf{C}=\mathbf{c}\bigr\}
    \le E(|Y| \mid \mathbf{c}, m)\, f(m \mid \mathbf{c}) < \infty.
\]
By completeness (Assumption~\mainref{as:complete}), the product
$E(Y \mid \mathbf{c}, \boldsymbol{\ell}, m)\, f(m \mid \mathbf{c}, \boldsymbol{\ell})$
is the unique solution up to such a set. Since $f(m \mid \mathbf{c}, \boldsymbol{\ell}) > 0$ by
positivity (Assumption~\mainref{as:pos}), the outcome mean
$E(Y \mid \mathbf{c}, \boldsymbol{\ell}, m)$ is identified.

\emph{Values at the evaluation points.} Completeness determines $f(m\mid\mathbf c,\boldsymbol\ell)$ and $E(Y\mid\mathbf c,\boldsymbol\ell,m)$ only up to sets of $\boldsymbol\ell$ values with probability zero given $\mathbf C=\mathbf c$. Suppose that a second solution, also continuous in $\boldsymbol\ell$, differed from the true function at some $\boldsymbol\ell_0$ with $f(\boldsymbol\ell_0\mid\mathbf c)>0$. By continuity, the two functions would differ on a neighbourhood of $\boldsymbol\ell_0$, which has positive probability given $\mathbf C=\mathbf c$ because $f(\boldsymbol\ell\mid\mathbf c)$ is continuous and positive at $\boldsymbol\ell_0$. This contradicts uniqueness up to sets of probability zero. Hence both functions are identified at every $\boldsymbol\ell$ with $f(\boldsymbol\ell\mid\mathbf c)>0$, including the points at which $\mu(\boldsymbol\ell,\boldsymbol\ell')$ is evaluated (Assumption~\mainref{as:pos}).

\subsection{Conclusion}
Both functions entering \maineqref{eq:gformula} are identified from the observed data distribution, and hence so is $\mu(\boldsymbol{\ell}, \boldsymbol{\ell}')$. The
causal effects in \maineqref{eq:effects} are differences of $\mu(\boldsymbol{\ell}, \boldsymbol{\ell}')$ and are therefore identified.
\qed

\section{Additional details for the Gaussian likelihood-based tests}
\label{app:gaussian-tests}

\subsection{Conditional covariances}
\label{app:gaussian-covariance}
\label{app:gaussian-adjustment}

Substituting the mediator model into the outcome model gives
\[
Y=(\boldsymbol\beta_C+\beta_M\boldsymbol\alpha_C)^\top\mathbf C
+(\boldsymbol\beta_L+\beta_M\boldsymbol\alpha_L)^\top\mathbf L
+\beta_M\varepsilon_M+\varepsilon_Y.
\]
Conditional independence of $\mathbf L$, $\boldsymbol\delta$,
$\varepsilon_M$, and $\varepsilon_Y$ then gives
\[
\begin{aligned}
\Sigma^*_{XX}&=\Lambda\Lambda^\top+\Theta,\\
\Sigma^*_{XM}&=\Lambda\boldsymbol\alpha_L,\\
\Sigma^*_{XY}&=\Lambda(\boldsymbol\beta_L+\beta_M\boldsymbol\alpha_L),\\
\sigma^*_{MM}&=\boldsymbol\alpha_L^\top\boldsymbol\alpha_L+\sigma_M^2,\\
\sigma^*_{MY}&=\boldsymbol\alpha_L^\top
(\boldsymbol\beta_L+\beta_M\boldsymbol\alpha_L)+\beta_M\sigma_M^2,\\
\sigma^*_{YY}&=\|\boldsymbol\beta_L+\beta_M\boldsymbol\alpha_L\|^2
+\beta_M^2\sigma_M^2+\sigma_Y^2.
\end{aligned}
\]

\subsection{Profiling the conditional means}
\label{app:gaussian-profile}

Let $\mathbf Z_i=(\mathbf X_i^\top,M_i,Y_i)^\top$ and write $E(\mathbf Z_i\mid\mathbf C_i)=B\mathbf d_i$, where $\mathbf d_i=(1,\mathbf C_i^\top)^\top$ and $B\in\mathbb R^{(p+2)\times(q+1)}$ contains the mean regression coefficients. The population residual vector defined in Section~\mainref{subsec:parametric} can be written as
\[
\mathbf Z_i^*=\mathbf Z_i-B\mathbf d_i.
\]
Substituting $E(\mathbf Z_i\mid\mathbf C_i)=B\mathbf d_i$ into the Gaussian log-likelihood gives
\[
\ell_n(B,\Sigma^*)
=-\frac n2\log|\Sigma^*|
-\frac12\sum_{i=1}^n
(\mathbf Z_i-B\mathbf d_i)^\top
(\Sigma^*)^{-1}
(\mathbf Z_i-B\mathbf d_i)
+\mathrm{constant}.
\]
For fixed positive definite $\Sigma^*$, expanding the
quadratic terms and collecting those involving $B$ gives
\[
\ell_n(B,\Sigma^*)
=\sum_{i=1}^n
\mathbf Z_i^\top(\Sigma^*)^{-1}B\mathbf d_i
-\frac12\sum_{i=1}^n
\mathbf d_i^\top B^\top(\Sigma^*)^{-1}B\mathbf d_i
+\text{terms independent of }B.
\]
Differentiating with respect to $B$ gives
\[
\frac{\partial\ell_n}{\partial B}
=\sum_{i=1}^n
(\Sigma^*)^{-1}\mathbf Z_i\mathbf d_i^\top
-\sum_{i=1}^n
(\Sigma^*)^{-1}B\mathbf d_i\mathbf d_i^\top.
\]
Setting this derivative to zero and multiplying on the
left by $\Sigma^*$ gives
\[
\sum_{i=1}^n\mathbf Z_i\mathbf d_i^\top
-B\sum_{i=1}^n\mathbf d_i\mathbf d_i^\top
=\mathbf0_{(p+2)\times(q+1)}.
\]
Rearranging,
\[
B\left(\sum_{i=1}^n\mathbf d_i\mathbf d_i^\top\right)
=\sum_{i=1}^n\mathbf Z_i\mathbf d_i^\top.
\]
Therefore,
\[
\widehat B
=\left(\sum_{i=1}^n\mathbf Z_i\mathbf d_i^\top\right)
\left(\sum_{i=1}^n\mathbf d_i\mathbf d_i^\top\right)^{-1}.
\]
Subtracting the fitted means gives the OLS residuals
\[
\widehat{\mathbf Z}_i^*
=\mathbf Z_i-\widehat B\mathbf d_i.
\]
Substituting $\widehat B$ into the log-likelihood gives
\[
\ell_n^{\mathrm{PL}}(\Sigma^*)
=\ell_n(\widehat B,\Sigma^*)
=-\frac n2\log|\Sigma^*|
-\frac12\sum_{i=1}^n
\widehat{\mathbf Z}_i^{*\top}(\Sigma^*)^{-1}
\widehat{\mathbf Z}_i^*
+\mathrm{constant}.
\]
To express the sum using the residual covariance matrix, write
\[
S^*=\frac1n\sum_{i=1}^n
\widehat{\mathbf Z}_i^*\widehat{\mathbf Z}_i^{*\top}.
\]
Each quadratic form equals its trace, and hence
\[
\sum_{i=1}^n
\widehat{\mathbf Z}_i^{*\top}(\Sigma^*)^{-1}
\widehat{\mathbf Z}_i^*
=
\sum_{i=1}^n
\operatorname{tr}\left\{
\widehat{\mathbf Z}_i^*\widehat{\mathbf Z}_i^{*\top}
(\Sigma^*)^{-1}
\right\}
=
n\operatorname{tr}\{S^*(\Sigma^*)^{-1}\}.
\]
The profile log-likelihood is therefore
\[
\ell_n^{\mathrm{PL}}(\Sigma^*)
=-\frac n2\left[
\log|\Sigma^*|
+\operatorname{tr}\{S^*(\Sigma^*)^{-1}\}
\right]+\mathrm{constant},
\]
as in \maineqref{eq:profile-gaussian-likelihood}.

\subsection{Score and information calculations}
\label{app:gaussian-score}

Partition $\boldsymbol\rho
=(\boldsymbol\rho_M^\top,\boldsymbol\rho_Y^\top)^\top$, where
\[
\boldsymbol\rho_M
=\operatorname{Cov}(\boldsymbol\delta,\varepsilon_M),
\quad
\boldsymbol\rho_Y
=\operatorname{Cov}(\boldsymbol\delta,\varepsilon_Y).
\]
Allowing these error covariances to vary gives
\[
\Sigma^*_{XM}
=\Lambda\boldsymbol\alpha_L+\boldsymbol\rho_M,
\quad
\Sigma^*_{XY}
=\Lambda(\boldsymbol\beta_L+\beta_M\boldsymbol\alpha_L)
+\beta_M\boldsymbol\rho_M+\boldsymbol\rho_Y.
\]
We collect the covariance parameters of the null model in $\boldsymbol\vartheta=(\Lambda,\Theta,\boldsymbol\alpha_L,\boldsymbol\beta_L,\beta_M,\sigma_M^2,\sigma_Y^2)$, as in Section~\mainref{subsec:estimation-procedures}, and write $\Sigma^*(\boldsymbol\rho,\boldsymbol\vartheta)$ for the resulting covariance matrix, so that the null model corresponds to $\boldsymbol\rho=\mathbf0_{2p}$. Here $\Lambda$ is subject to restrictions that remove its rotational indeterminacy, such as those in Section~\mainref{subsec:estimation-identification}.

The OLS estimate $\widehat B$ of the conditional mean coefficients does not depend on the covariance parameters. Consequently, differentiating the profile log-likelihood gives the Gaussian likelihood score evaluated at $B=\widehat B$:
\[
\frac{\partial\ell_n^{\mathrm{PL}}}{\partial u}
=
\left.
\frac{\partial\ell_n}{\partial u}
\right|_{B=\widehat B},
\]
where $u$ is a scalar component of
$(\boldsymbol\rho,\boldsymbol\vartheta)$.
Write $\dot\Sigma_u^*=\partial\Sigma^*/\partial u$.
Using
\[
\frac{\partial\log|\Sigma^*|}{\partial u}
=\operatorname{tr}\{(\Sigma^*)^{-1}\dot\Sigma_u^*\},
\quad
\frac{\partial(\Sigma^*)^{-1}}{\partial u}
=-(\Sigma^*)^{-1}\dot\Sigma_u^*(\Sigma^*)^{-1},
\]
and differentiating \maineqref{eq:profile-gaussian-likelihood}
gives
\[
\frac{\partial\ell_n^{\mathrm{PL}}}{\partial u}
=-\frac n2\operatorname{tr}\{(\Sigma^*)^{-1}\dot\Sigma_u^*\}
+\frac n2\operatorname{tr}\{
S^*(\Sigma^*)^{-1}\dot\Sigma_u^*(\Sigma^*)^{-1}
\}.
\]
Reordering the factors inside the trace gives
\[
\frac{\partial\ell_n^{\mathrm{PL}}}{\partial u}
=\frac n2\operatorname{tr}\left\{
(\Sigma^*)^{-1}(S^*-\Sigma^*)(\Sigma^*)^{-1}
\dot\Sigma_u^*
\right\}.
\]

Let $\mathbf e_j\in\mathbb R^p$ have $1$ in its $j$-th
position and $0$ elsewhere. The cross-covariance formulas give
\[
\dot\Sigma_{\rho_{M,j}}^*
=\begin{pmatrix}
\mathbf0_{p\times p}&\mathbf e_j&\beta_M\mathbf e_j\\
\mathbf e_j^\top&0&0\\
\beta_M\mathbf e_j^\top&0&0
\end{pmatrix},
\quad
\dot\Sigma_{\rho_{Y,j}}^*
=\begin{pmatrix}
\mathbf0_{p\times p}&\mathbf0_p&\mathbf e_j\\
\mathbf0_p^\top&0&0\\
\mathbf e_j^\top&0&0
\end{pmatrix}.
\]
Let $\widehat{\boldsymbol\vartheta}_0$ maximize \maineqref{eq:profile-gaussian-likelihood} under the null model $\boldsymbol\rho=\mathbf0_{2p}$, and write
$\widehat\Sigma_0^*
=\Sigma^*(\mathbf0_{2p},\widehat{\boldsymbol\vartheta}_0)$
and
\[
\widehat A_0
=(\widehat\Sigma_0^*)^{-1}
(S^*-\widehat\Sigma_0^*)
(\widehat\Sigma_0^*)^{-1}.
\]
Substitution into the score formula gives
\[
s_{\rho_{M,j}}
=\frac n2\operatorname{tr}
\{\widehat A_0\dot\Sigma_{\rho_{M,j}}^*\}
=n\{(\widehat A_0)_{X_j,M}
+\widehat\beta_M(\widehat A_0)_{X_j,Y}\},
\]
\[
s_{\rho_{Y,j}}
=\frac n2\operatorname{tr}
\{\widehat A_0\dot\Sigma_{\rho_{Y,j}}^*\}
=n(\widehat A_0)_{X_j,Y},
\]
where $(\widehat A_0)_{X_j,M}$ and $(\widehat A_0)_{X_j,Y}$ denote the $(j,p+1)$ and $(j,p+2)$ entries of $\widehat A_0$, respectively. Stacking these components gives $\mathbf s_{\boldsymbol\rho}$.

To calculate the expected Fisher information, consider the score contribution from one observation, evaluated at the true parameters:
\[
U_{u,i}
=\frac12\left[
\mathbf Z_i^{*\top}(\Sigma^*)^{-1}\dot\Sigma_u^*
(\Sigma^*)^{-1}\mathbf Z_i^*
-\operatorname{tr}\{(\Sigma^*)^{-1}\dot\Sigma_u^*\}
\right].
\]
Since $\mathbf Z_i^*\sim
\mathcal N_{p+2}(\mathbf0_{p+2},\Sigma^*)$,
$E(U_{u,i})=0$, we have
\[
E(U_{u,i}U_{v,i})
=\frac12\operatorname{tr}\left\{
(\Sigma^*)^{-1}\dot\Sigma_u^*
(\Sigma^*)^{-1}\dot\Sigma_v^*
\right\}.
\]
Independence across observations therefore gives
\[
I_{uv}
=\sum_{i=1}^n E(U_{u,i}U_{v,i})
=\frac n2\operatorname{tr}\left\{
(\Sigma^*)^{-1}\dot\Sigma_u^*
(\Sigma^*)^{-1}\dot\Sigma_v^*
\right\}.
\]
Evaluating this expression at
$(\boldsymbol\rho,\boldsymbol\vartheta)
=(\mathbf0_{2p},\widehat{\boldsymbol\vartheta}_0)$
gives the estimated entries $\widehat I_{uv}$, from which we form the efficient information $\widehat J$ used in Section~\mainref{subsec:parametric}.

The score $\mathbf s_{\boldsymbol\rho}$ also uses the
estimated covariance parameters
$\widehat{\boldsymbol\vartheta}_0$.
To determine the effect of this estimation, let
$\boldsymbol\vartheta_0$ denote their true values under
$H_0$, and let $\mathbf U_{\boldsymbol\rho}$ and
$\mathbf U_{\boldsymbol\vartheta}$ collect the sums
$\sum_{i=1}^n U_{u,i}$ for the corresponding parameters. At the null MLE, the score for $\boldsymbol\vartheta$ is zero. Expanding this score around $\boldsymbol\vartheta_0$ gives
\[
\mathbf0
=\mathbf U_{\boldsymbol\vartheta}
-I_{\boldsymbol\vartheta\boldsymbol\vartheta}
(\widehat{\boldsymbol\vartheta}_0-\boldsymbol\vartheta_0)
+o_P(\sqrt n).
\]
Rearranging,
\[
\widehat{\boldsymbol\vartheta}_0-\boldsymbol\vartheta_0
=I_{\boldsymbol\vartheta\boldsymbol\vartheta}^{-1}
\mathbf U_{\boldsymbol\vartheta}
+o_P(n^{-1/2}).
\]
Expanding the score for $\boldsymbol\rho$ and substituting
this expression gives
\[
\begin{aligned}
\mathbf s_{\boldsymbol\rho}
&=\mathbf U_{\boldsymbol\rho}
-I_{\boldsymbol\rho\boldsymbol\vartheta}
(\widehat{\boldsymbol\vartheta}_0-\boldsymbol\vartheta_0)
+o_P(\sqrt n)\\
&=\mathbf U_{\boldsymbol\rho}
-I_{\boldsymbol\rho\boldsymbol\vartheta}
 I_{\boldsymbol\vartheta\boldsymbol\vartheta}^{-1}
 \mathbf U_{\boldsymbol\vartheta}
+o_P(\sqrt n).
\end{aligned}
\]
The covariance matrix of the leading expression is
\[
\begin{aligned}
J
&=\operatorname{Var}\!\left(
\mathbf U_{\boldsymbol\rho}
-I_{\boldsymbol\rho\boldsymbol\vartheta}
 I_{\boldsymbol\vartheta\boldsymbol\vartheta}^{-1}
 \mathbf U_{\boldsymbol\vartheta}
\right)\\
&=I_{\boldsymbol\rho\boldsymbol\rho}
-I_{\boldsymbol\rho\boldsymbol\vartheta}
 I_{\boldsymbol\vartheta\boldsymbol\vartheta}^{-1}
 I_{\boldsymbol\vartheta\boldsymbol\rho}.
\end{aligned}
\]
This is the efficient information for
$\boldsymbol\rho$. Substituting the null estimates gives
\[
\widehat J
=\widehat I_{\boldsymbol\rho\boldsymbol\rho}
-\widehat I_{\boldsymbol\rho\boldsymbol\vartheta}
 \widehat I_{\boldsymbol\vartheta\boldsymbol\vartheta}^{-1}
 \widehat I_{\boldsymbol\vartheta\boldsymbol\rho}.
\]

To determine the rank of $J$, hold the exposure covariance
fixed. Write $\mathbf b=\boldsymbol\beta_L+\beta_M\boldsymbol\alpha_L$, so that under the null,
\[
\Sigma^*_{XM}=\Lambda\boldsymbol\alpha_L,
\quad
\Sigma^*_{XY}=\Lambda\mathbf b.
\]
With $\sigma^*_{MM}$, $\sigma^*_{MY}$, and $\sigma^*_{YY}$
also fixed, the remaining mediator and outcome parameters are determined
by
\[
\begin{aligned}
\sigma_M^2
&=\sigma^*_{MM}-\|\boldsymbol\alpha_L\|^2,
&
\beta_M
&=\frac{\sigma^*_{MY}-\boldsymbol\alpha_L^\top\mathbf b}
        {\sigma_M^2},\\
\boldsymbol\beta_L
&=\mathbf b-\beta_M\boldsymbol\alpha_L,
&
\sigma_Y^2
&=\sigma^*_{YY}-\|\mathbf b\|^2-\beta_M^2\sigma_M^2.
\end{aligned}
\]
Therefore, we can vary $\boldsymbol\alpha_L$ and $\mathbf b$ while keeping the
exposure and mediator-outcome covariance blocks unchanged. The resulting cross-covariance changes are
\[
\Delta\Sigma^*_{XM}
=\Lambda\Delta\boldsymbol\alpha_L,
\quad
\Delta\Sigma^*_{XY}
=\Lambda\Delta\mathbf b.
\]
Since $\operatorname{rank}(\Lambda)=d$, these span $2d$
independent directions. By comparison, varying $\boldsymbol\rho$ with
$\boldsymbol\vartheta$ fixed gives
\[
\Delta\Sigma^*_{XM}
=\Delta\boldsymbol\rho_M,
\quad
\Delta\Sigma^*_{XY}
=\beta_M\Delta\boldsymbol\rho_M+\Delta\boldsymbol\rho_Y.
\]
So it allows all $2p$ directions. After accounting for the nuisance parameters, the information for $\boldsymbol\rho$ therefore has rank
\[
\operatorname{rank}(J)=2p-2d=2(p-d).
\]
The central limit theorem and the consistency of $\widehat J/n$ then give
\[
Q_{\mathrm{GSc},n}
=\mathbf s_{\boldsymbol\rho}^{\top}
 \widehat J^{+}
 \mathbf s_{\boldsymbol\rho}
\xrightarrow{d}\chi^2_{2(p-d)}.
\]

\section{Additional details and proof for Theorem~\mainref{thm:mean-cov-restriction}}
\label{app:ss-proofs}

\subsection{Proof of conditional restrictions}

\begin{proof}
Since $\boldsymbol\delta=\mathbf X-\Gamma\mathbf C-\Lambda\mathbf L$,
structural sufficiency and (E1) give
\[
E(\boldsymbol\delta\mid M,Y,\mathbf L,\mathbf C)
=E(\boldsymbol\delta\mid\mathbf L,\mathbf C)=\mathbf0_p.
\]
By iterated expectation,
\[
E(\boldsymbol\delta\mid M,Y,\mathbf C)
=E\!\left[
E(\boldsymbol\delta\mid M,Y,\mathbf L,\mathbf C)
\mid M,Y,\mathbf C
\right]
=\mathbf0_p.
\]
The factor model and $E(\mathbf L\mid\mathbf C)=\Pi\mathbf C$
therefore give
\[
\begin{aligned}
E(\mathbf X\mid M,Y,\mathbf C)
&=\Gamma\mathbf C+\Lambda E(\mathbf L\mid M,Y,\mathbf C),\\
E(\mathbf X\mid\mathbf C)
&=\Gamma\mathbf C+\Lambda\Pi\mathbf C.
\end{aligned}
\]
Subtracting yields
\[
E(\mathbf X\mid M,Y,\mathbf C)-E(\mathbf X\mid\mathbf C)
=\Lambda\{E(\mathbf L\mid M,Y,\mathbf C)-\Pi\mathbf C\}
\in\operatorname{col}(\Lambda)
\quad\text{almost surely}.
\]

For every square-integrable function $f$ of $(M,Y)$,
iterated expectation gives
\[
\begin{aligned}
&\operatorname{Cov}\{\mathbf X,f(M,Y)\mid\mathbf C\}\\
&=E\!\left[
\{\mathbf X-E(\mathbf X\mid\mathbf C)\}
\{f(M,Y)-E[f(M,Y)\mid\mathbf C]\}
\mid\mathbf C
\right]\\
&=E\!\left[
\{E(\mathbf X\mid M,Y,\mathbf C)-E(\mathbf X\mid\mathbf C)\}
\{f(M,Y)-E[f(M,Y)\mid\mathbf C]\}
\mid\mathbf C
\right]\\
&=\Lambda E\!\left[
\{E(\mathbf L\mid M,Y,\mathbf C)-\Pi\mathbf C\}
\{f(M,Y)-E[f(M,Y)\mid\mathbf C]\}
\mid\mathbf C
\right]\\
&=\Lambda E\!\left[
\{\mathbf L-\Pi\mathbf C\}
\{f(M,Y)-E[f(M,Y)\mid\mathbf C]\}
\mid\mathbf C
\right]\\
&=\Lambda\operatorname{Cov}\{\mathbf L,f(M,Y)\mid\mathbf C\}
\in\operatorname{col}(\Lambda)
\quad\text{almost surely}.
\end{aligned}
\]
Multiplying by $P^\perp$ and using
$P^\perp\Lambda=\mathbf0_{p\times d}$ gives
\maineqref{eq:projected-cov-restriction}.
\end{proof}

\subsection{From conditional covariances to mean residual cross-products}
\label{app:ss-adjusted-restriction}

For $R=P^\perp\mathbf X$, we have
$E(R\mid\mathbf C)=P^\perp\Gamma\mathbf C$ and
\[
R-E(R\mid\mathbf C)
=P^\perp\{\mathbf X-E(\mathbf X\mid\mathbf C)\}
=P^\perp\boldsymbol\delta.
\]
Under $H_0$, \maineqref{eq:projected-cov-restriction} gives
\[
E\!\left[
\{R-E(R\mid\mathbf C)\}
\{f(M,Y)-E[f(M,Y)\mid\mathbf C]\}
\mid\mathbf C
\right]
=\operatorname{Cov}\{R,f(M,Y)\mid\mathbf C\}
=\mathbf0_p
\quad\text{almost surely}.
\]
Taking expectations gives
\[
E\!\left[
\{R-E(R\mid\mathbf C)\}
\{f(M,Y)-E[f(M,Y)\mid\mathbf C]\}
\right]
=E\!\left[\operatorname{Cov}\{R,f(M,Y)\mid\mathbf C\}\right]
=\mathbf0_p,
\]
which proves \maineqref{eq:residual-product-restriction}.

\section{Additional details and proof for Lemma~\mainref{lem:pcov}}
\label{app:pcov}

\subsection{Estimation conditions}

Assume independent and identically distributed observations, fixed
$p,d,q$, $E(\|\mathbf C\|^2+M^2+Y^2)<\infty$, and nonsingular
$\operatorname{Var}(\mathbf C)$.
The exposure conditional means are fitted by OLS with an intercept
and $\mathbf C$.
The mediator and outcome regressions, including their tuning,
use only $\{(M_i,Y_i,\mathbf C_i)\}_{i=1}^n$.
We use prediction-error conditions adapted from the generalized
covariance measure \citep[Section~3.1]{shah2020hardness}.
Let $\widetilde S$ denote $\widehat S$ with fitted conditional means
replaced by their population values, so $E(\widetilde S)=S$.
We impose the following conditions under $H_0$.

\begin{enumerate}
\item[(A0)] The projection estimator satisfies
\begin{equation}
\label{eq:app-pcov-projection-if}
\sqrt n(\widehat P^\perp-P^\perp)
=\frac1{\sqrt n}\sum_{i=1}^n\Phi_{P^\perp,i}+o_P(1),
\end{equation}
where $\Phi_{P^\perp,i}$ is a $p\times p$ matrix-valued function
of $(\mathbf X_i,\mathbf C_i)$ with
\[
E(\Phi_{P^\perp,i})=\mathbf0_{p\times p},
\quad E\|\Phi_{P^\perp,i}\|_F^2<\infty.
\]
Its estimated influence contributions satisfy
\[
\frac1n\sum_{i=1}^n
\|\widehat\Phi_{P^\perp,i}-\Phi_{P^\perp,i}\|_F^2=o_P(1),
\]
where $\|\cdot\|_F$ denotes the Frobenius norm.

\item[(A1)] The mediator and outcome regressions satisfy
\[
\frac1n\sum_{i=1}^n
\{\widehat E(M\mid\mathbf C_i)-E(M\mid\mathbf C_i)\}^2=o_P(1),
\]
\[
\frac1n\sum_{i=1}^n
\{\widehat E(Y\mid\mathbf C_i)-E(Y\mid\mathbf C_i)\}^2=o_P(1),
\]
and
\[
\frac1n\sum_{i=1}^n
\{\widehat E(M\mid\mathbf C_i)-E(M\mid\mathbf C_i)\}^2
E\!\left[
\|R_i-E(R_i\mid\mathbf C_i)\|^2
\mid M_i,Y_i,\mathbf C_i
\right]=o_P(1),
\]
\[
\frac1n\sum_{i=1}^n
\{\widehat E(Y\mid\mathbf C_i)-E(Y\mid\mathbf C_i)\}^2
E\!\left[
\|R_i-E(R_i\mid\mathbf C_i)\|^2
\mid M_i,Y_i,\mathbf C_i
\right]=o_P(1).
\]

\item[(A2)] Define
\[
\psi_{\mathrm{PCov},i}
=
\begin{pmatrix}
P^\perp\{\mathbf X_i-E(\mathbf X\mid\mathbf C_i)\}
\{M_i-E(M\mid\mathbf C_i)\}\\
P^\perp\{\mathbf X_i-E(\mathbf X\mid\mathbf C_i)\}
\{Y_i-E(Y\mid\mathbf C_i)\}
\end{pmatrix}
+\operatorname{vec}(\Phi_{P^\perp,i}S).
\]
Assume $E\|\psi_{\mathrm{PCov},i}\|^2<\infty$ and
\[
\operatorname{rank}(\Omega_{\mathrm{PCov}})=2(p-d),
\quad
\Omega_{\mathrm{PCov}}
=E(\psi_{\mathrm{PCov},i}\psi_{\mathrm{PCov},i}^{\top}).
\]
\end{enumerate}

\subsection{Influence contributions of the estimated projection}
\label{app:pcov-if}

This subsection gives $\Phi_{P^\perp,i}$ in (A0) for the loading estimator used by PCov, KCov, and KCI, and the way we compute $\widehat\Phi_{P^\perp,i}$. Write $\mathbf X_i^*=\mathbf X_i-E(\mathbf X\mid\mathbf C_i)$, $\Sigma^*_{XX}=\Lambda\Lambda^\top+\Theta$, and $\widehat\Sigma^*_{XX}=n^{-1}\sum_{i=1}^n\widehat{\mathbf X}_i^*\widehat{\mathbf X}_i^{*\top}$. Let $\operatorname{vech}$ stack the lower-triangular entries of a symmetric matrix, including the diagonal, and let $\boldsymbol\theta=\{\operatorname{vec}(\Lambda)^\top,\operatorname{diag}(\Theta)^\top\}^\top$ and $\boldsymbol\sigma(\boldsymbol\theta)=\operatorname{vech}(\Lambda\Lambda^\top+\Theta)$. Least squares factor analysis with identity weights minimizes
\[
\bigl\|\operatorname{vech}(\widehat\Sigma^*_{XX})-\boldsymbol\sigma(\boldsymbol\theta)\bigr\|^2
\]
over $\boldsymbol\theta$, without rotational restrictions on $\Lambda$, since $P^\perp$ depends on $\Lambda$ only through its column space.

The Jacobian of $\boldsymbol\sigma$ is
\[
B_\sigma(\boldsymbol\theta)
=\frac{\partial\boldsymbol\sigma(\boldsymbol\theta)}{\partial\boldsymbol\theta^\top}
=\Bigl[\,D_p^+\bigl\{(\Lambda\otimes I_p)+(I_p\otimes\Lambda)K_{pd}\bigr\},\ E_p\Bigr],
\]
where $D_p$ is the duplication matrix with $\operatorname{vec}(A)=D_p\operatorname{vech}(A)$ for symmetric $A$, $D_p^+=(D_p^\top D_p)^{-1}D_p^\top$, $K_{pd}$ is the commutation matrix with $K_{pd}\operatorname{vec}(\Lambda)=\operatorname{vec}(\Lambda^\top)$, and $E_p$ selects the diagonal positions of $\operatorname{vech}$. The estimator solves $B_\sigma(\widehat{\boldsymbol\theta})^\top\{\operatorname{vech}(\widehat\Sigma^*_{XX})-\boldsymbol\sigma(\widehat{\boldsymbol\theta})\}=\mathbf0$. Because $\Lambda$ is identified only up to rotation, we take $\Lambda$ to be the rotation of the population loading matrix closest to $\widehat\Lambda$, and write $B_\sigma=B_\sigma(\boldsymbol\theta)$. A first-order expansion of the estimating equation gives
\[
B_\sigma^\top B_\sigma(\widehat{\boldsymbol\theta}-\boldsymbol\theta)
=B_\sigma^\top\operatorname{vech}(\widehat\Sigma^*_{XX}-\Sigma^*_{XX})+o_P(n^{-1/2}).
\]
The matrix $B_\sigma^\top B_\sigma$ is singular, because its null space contains the rotation directions $\{\operatorname{vec}(\Lambda A)^\top,\mathbf0_p^\top\}^\top$ for skew-symmetric $A\in\mathbb R^{d\times d}$. Solutions of this equation differ only by such directions, and a perturbation $\Lambda A$ leaves $P^\perp$ unchanged to first order because $P^\perp\Lambda=\mathbf0$. We therefore use the minimum-norm solution with the Moore--Penrose inverse $(B_\sigma^\top B_\sigma)^+$. Since $E\{\mathbf X_i^*(1,\mathbf C_i^\top)\}=\mathbf0$, estimation of the exposure conditional means affects $\widehat\Sigma^*_{XX}$ only at second order, and
\[
\sqrt n\operatorname{vech}(\widehat\Sigma^*_{XX}-\Sigma^*_{XX})
=\frac1{\sqrt n}\sum_{i=1}^n\operatorname{vech}(\mathbf X_i^*\mathbf X_i^{*\top}-\Sigma^*_{XX})+o_P(1).
\]
We define the $p\times d$ loading influence contribution $\Psi_{\Lambda,i}$ by letting $\operatorname{vec}(\Psi_{\Lambda,i})$ be the first $pd$ entries of
\[
(B_\sigma^\top B_\sigma)^+B_\sigma^\top\operatorname{vech}(\mathbf X_i^*\mathbf X_i^{*\top}-\Sigma^*_{XX}).
\]

With $\Lambda^+=(\Lambda^\top\Lambda)^{-1}\Lambda^\top$, the differential of $P^\perp=I_p-\Lambda\Lambda^+$ is $dP^\perp=-P^\perp(d\Lambda)\Lambda^+-(\Lambda^+)^\top(d\Lambda)^\top P^\perp$, which gives
\[
\Phi_{P^\perp,i}
=-P^\perp\Psi_{\Lambda,i}\Lambda^+-(\Lambda^+)^\top\Psi_{\Lambda,i}^\top P^\perp.
\]
This contribution does not depend on the rotation of $\Lambda$, since replacing $\Lambda$ by $\Lambda Q$ for orthogonal $Q$ replaces $\Psi_{\Lambda,i}$ by $\Psi_{\Lambda,i}Q$ and $\Lambda^+$ by $Q^\top\Lambda^+$. Under $H_0$, $P^\perp S=\mathbf0_{p\times2}$, so the correction term for PCov reduces to $\Phi_{P^\perp,i}S=-P^\perp\Psi_{\Lambda,i}\Lambda^+S$, and the same reduction applies to KCov with $S_k$ in place of $S$. KCI uses both terms of $\Phi_{P^\perp,i}$, because the estimated projection also enters the exposure features. We compute $\widehat\Phi_{P^\perp,i}$ from these closed-form expressions, replacing $\Lambda$, $\Theta$, and $\mathbf X_i^*$ by $\widehat\Lambda$, $\widehat\Theta$, and $\widehat{\mathbf X}_i^*$, so no numerical differentiation is involved.

Condition (A0) therefore holds for this estimator if $E\|\mathbf X\|^4<\infty$, $\Lambda$ has full column rank, the diagonal entries of $\Theta$ are positive, $\Sigma^*_{XX}$ identifies $\Theta$ and the column space of $\Lambda$, $\operatorname{rank}(B_\sigma)=pd+p-d(d-1)/2$ in a neighbourhood of $\boldsymbol\theta$, and $\widehat\Theta$ and the column space of $\widehat\Lambda$ are consistent. The fourth-moment condition gives $E\|\Phi_{P^\perp,i}\|_F^2<\infty$. Consistency of the estimated contributions follows from the law of large numbers and the continuity of $B_\sigma$, $(B_\sigma^\top B_\sigma)^+$, and $\Lambda^+$ in $\boldsymbol\theta$, where the rank condition ensures continuity of the Moore--Penrose inverse.

\subsection{Proof of Lemma~\mainref{lem:pcov}}

\begin{proof}
Let $\mathbf d_i=(1,\mathbf C_i^\top)^\top$.
Since $E(\mathbf X\mid\mathbf C)=(\Gamma+\Lambda\Pi)\mathbf C$,
the exposure OLS fit satisfies
\[
\widehat E(\mathbf X\mid\mathbf C_i)-E(\mathbf X\mid\mathbf C_i)
=
\left[
\frac1n\sum_{j=1}^n
\{\mathbf X_j-E(\mathbf X\mid\mathbf C_j)\}\mathbf d_j^\top
\right]
\left(\frac1n\sum_{j=1}^n\mathbf d_j\mathbf d_j^\top\right)^{-1}
\mathbf d_i.
\]
The factor model gives
\[
E\!\left[
\|\mathbf X_i-E(\mathbf X\mid\mathbf C_i)\|^2
\|\mathbf d_i\|^2
\right]
=\operatorname{tr}(\Lambda\Lambda^\top+\Theta)
E\|\mathbf d_i\|^2<\infty.
\]
The first empirical matrix in the OLS expression has mean zero
and is $O_P(n^{-1/2})$.
The design matrix satisfies
\[
\frac1n\sum_{i=1}^n\mathbf d_i\mathbf d_i^\top
\xrightarrow{p}E(\mathbf d_i\mathbf d_i^\top),
\]
with a positive definite limit.
It follows that
\[
\frac1n\sum_{i=1}^n
\|\widehat E(\mathbf X\mid\mathbf C_i)
-E(\mathbf X\mid\mathbf C_i)\|^2
=O_P(n^{-1}).
\]

For the mediator column, expansion of the residual product gives
\[
\begin{aligned}
\sqrt n\{P^\perp(\widehat S-\widetilde S)\}_{\cdot,1}
={}&-\frac1{\sqrt n}\sum_{i=1}^n
\{R_i-E(R_i\mid\mathbf C_i)\}
\{\widehat E(M\mid\mathbf C_i)-E(M\mid\mathbf C_i)\}\\
&-\frac1{\sqrt n}\sum_{i=1}^n
P^\perp\{\widehat E(\mathbf X\mid\mathbf C_i)
-E(\mathbf X\mid\mathbf C_i)\}
\{M_i-E(M\mid\mathbf C_i)\}\\
&+\frac1{\sqrt n}\sum_{i=1}^n
P^\perp\{\widehat E(\mathbf X\mid\mathbf C_i)
-E(\mathbf X\mid\mathbf C_i)\}
\{\widehat E(M\mid\mathbf C_i)-E(M\mid\mathbf C_i)\}.
\end{aligned}
\]
By Theorem~\mainref{thm:mean-cov-restriction},
\[
E\{R_i-E(R_i\mid\mathbf C_i)\mid M_i,Y_i,\mathbf C_i\}
=\mathbf0_p.
\]
Conditional on all mediator, outcome, and covariate observations, the
mediator and outcome prediction errors are fixed. Independence across
observations gives
\[
\begin{aligned}
&E\!\left[
\left\|
\frac1{\sqrt n}\sum_{i=1}^n
\{R_i-E(R_i\mid\mathbf C_i)\}
\{\widehat E(M\mid\mathbf C_i)-E(M\mid\mathbf C_i)\}
\right\|^2
\Bigm|\{(M_i,Y_i,\mathbf C_i)\}_{i=1}^n
\right]\\
&=
E\!\left[
\frac1n\sum_{i=1}^n
\|R_i-E(R_i\mid\mathbf C_i)\|^2
\{\widehat E(M\mid\mathbf C_i)-E(M\mid\mathbf C_i)\}^2
\Bigm|\{(M_i,Y_i,\mathbf C_i)\}_{i=1}^n
\right]\\
&=
\frac1n\sum_{i=1}^n
\{\widehat E(M\mid\mathbf C_i)-E(M\mid\mathbf C_i)\}^2
E\!\left[
\|R_i-E(R_i\mid\mathbf C_i)\|^2
\mid M_i,Y_i,\mathbf C_i
\right]
=o_P(1).
\end{aligned}
\]
Conditional Markov's inequality shows that the first term in
the expansion is $o_P(1)$ and that
\[
\frac1n\sum_{i=1}^n
\|R_i-E(R_i\mid\mathbf C_i)\|^2
\{\widehat E(M\mid\mathbf C_i)-E(M\mid\mathbf C_i)\}^2
=o_P(1).
\]
For the second term, substituting the OLS expression gives
\[
\begin{aligned}
&\frac1{\sqrt n}\sum_{i=1}^n
P^\perp\{\widehat E(\mathbf X\mid\mathbf C_i)
-E(\mathbf X\mid\mathbf C_i)\}
\{M_i-E(M\mid\mathbf C_i)\}\\
&=
P^\perp
\left[
\frac1{\sqrt n}\sum_{j=1}^n
\{\mathbf X_j-E(\mathbf X\mid\mathbf C_j)\}\mathbf d_j^\top
\right]
\left(\frac1n\sum_{j=1}^n\mathbf d_j\mathbf d_j^\top\right)^{-1}
\left[
\frac1n\sum_{i=1}^n
\mathbf d_i\{M_i-E(M\mid\mathbf C_i)\}
\right].
\end{aligned}
\]
The final factor converges in probability to
\[
E[\mathbf d_i\{M_i-E(M\mid\mathbf C_i)\}]
=
E[\mathbf d_i E\{M_i-E(M\mid\mathbf C_i)\mid\mathbf C_i\}]
=\mathbf0_{q+1}.
\]
The preceding two factors are $O_P(1)$, so the second term
is $o_P(1)$.
For the third term, Cauchy--Schwarz gives
\[
\begin{aligned}
&\left\|
\frac1{\sqrt n}\sum_{i=1}^n
P^\perp\{\widehat E(\mathbf X\mid\mathbf C_i)
-E(\mathbf X\mid\mathbf C_i)\}
\{\widehat E(M\mid\mathbf C_i)-E(M\mid\mathbf C_i)\}
\right\|^2\\
&\le
n\left[
\frac1n\sum_{i=1}^n
\|\widehat E(\mathbf X\mid\mathbf C_i)
-E(\mathbf X\mid\mathbf C_i)\|^2
\right]
\left[
\frac1n\sum_{i=1}^n
\{\widehat E(M\mid\mathbf C_i)-E(M\mid\mathbf C_i)\}^2
\right]
=o_P(1).
\end{aligned}
\]
Replacing $M$ by $Y$ proves the same result for the second column:
\[
\sqrt n\,P^\perp(\widehat S-\widetilde S)=o_P(1).
\]

Without the projection, the same residual-product expansion gives
\[
\begin{aligned}
\|(\widehat S-\widetilde S)_{\cdot,1}\|
\le{}&
\left[
\frac1n\sum_{i=1}^n
\|\mathbf X_i-E(\mathbf X\mid\mathbf C_i)\|^2
\right]^{1/2}
\left[
\frac1n\sum_{i=1}^n
\{\widehat E(M\mid\mathbf C_i)-E(M\mid\mathbf C_i)\}^2
\right]^{1/2}\\
&+
\left[
\frac1n\sum_{i=1}^n
\|\widehat E(\mathbf X\mid\mathbf C_i)
-E(\mathbf X\mid\mathbf C_i)\|^2
\right]^{1/2}
\left[
\frac1n\sum_{i=1}^n
\{M_i-E(M\mid\mathbf C_i)\}^2
\right]^{1/2}\\
&+
\left[
\frac1n\sum_{i=1}^n
\|\widehat E(\mathbf X\mid\mathbf C_i)
-E(\mathbf X\mid\mathbf C_i)\|^2
\right]^{1/2}
\left[
\frac1n\sum_{i=1}^n
\{\widehat E(M\mid\mathbf C_i)-E(M\mid\mathbf C_i)\}^2
\right]^{1/2}
=o_P(1).
\end{aligned}
\]
The same bound applies to the outcome column.
Since $\widetilde S\xrightarrow{p}S$ by the law of large numbers,
\[
\widehat S-S=o_P(1).
\]

Under $H_0$, $P^\perp S=\mathbf0_{p\times2}$, so
\[
\widehat T_{\mathrm{PCov}}
=P^\perp(\widehat S-S)
+(\widehat P^\perp-P^\perp)S
+(\widehat P^\perp-P^\perp)(\widehat S-S).
\]
Condition (A0) and consistency of $\widehat S$ give
\[
\sqrt n\|(\widehat P^\perp-P^\perp)(\widehat S-S)\|_F
\le
\sqrt n\|\widehat P^\perp-P^\perp\|_F
\|\widehat S-S\|_F
=o_P(1),
\]
which proves \maineqref{eq:pcov-loading-expansion}.
Substituting the regression remainder and
\eqref{eq:app-pcov-projection-if} gives
\[
\begin{aligned}
\sqrt n\,\operatorname{vec}(\widehat T_{\mathrm{PCov}})
&=
\operatorname{vec}\{P^\perp\sqrt n(\widetilde S-S)\}
+\frac1{\sqrt n}\sum_{i=1}^n
\operatorname{vec}(\Phi_{P^\perp,i}S)+o_P(1)\\
&=
\frac1{\sqrt n}\sum_{i=1}^n\psi_{\mathrm{PCov},i}+o_P(1).
\end{aligned}
\]
The summands have mean zero because
$P^\perp S=\mathbf0_{p\times2}$ and
$E(\Phi_{P^\perp,i})=\mathbf0_{p\times p}$.
By (A2), the multivariate central limit theorem gives
\[
\sqrt n\,\operatorname{vec}(\widehat T_{\mathrm{PCov}})
\xrightarrow{d}
\mathcal N_{2p}(\mathbf0_{2p},\Omega_{\mathrm{PCov}}).
\]

We next verify consistency of the covariance estimate.
The fitted exposure residual satisfies
\[
\begin{aligned}
&\widehat P^\perp\widehat{\mathbf X}_i^*
-P^\perp\{\mathbf X_i-E(\mathbf X\mid\mathbf C_i)\}\\
&=
(\widehat P^\perp-P^\perp)
\{\mathbf X_i-E(\mathbf X\mid\mathbf C_i)\}
-\widehat P^\perp
\{\widehat E(\mathbf X\mid\mathbf C_i)
-E(\mathbf X\mid\mathbf C_i)\}.
\end{aligned}
\]
Since $\widehat P^\perp$ is an orthogonal projection,
\[
\begin{aligned}
&\frac1n\sum_{i=1}^n
\left\|
\widehat P^\perp\widehat{\mathbf X}_i^*
-P^\perp\{\mathbf X_i-E(\mathbf X\mid\mathbf C_i)\}
\right\|^2\\
&\le
2\|\widehat P^\perp-P^\perp\|_F^2
\frac1n\sum_{i=1}^n
\|\mathbf X_i-E(\mathbf X\mid\mathbf C_i)\|^2
+\frac2n\sum_{i=1}^n
\|\widehat E(\mathbf X\mid\mathbf C_i)
-E(\mathbf X\mid\mathbf C_i)\|^2
=O_P(n^{-1}).
\end{aligned}
\]
The finite second moment of $M$ and (A1) also give
\[
\begin{aligned}
\frac1n\max_{1\le i\le n}(\widehat M_i^*)^2
&\le
\frac2n\max_{1\le i\le n}
\{M_i-E(M\mid\mathbf C_i)\}^2\\
&\quad+
\frac2n\sum_{i=1}^n
\{\widehat E(M\mid\mathbf C_i)-E(M\mid\mathbf C_i)\}^2
=o_P(1).
\end{aligned}
\]
Expanding the difference between fitted and population
mediator residual products gives
\[
\begin{aligned}
&\widehat P^\perp\widehat{\mathbf X}_i^*\widehat M_i^*
-P^\perp\{\mathbf X_i-E(\mathbf X\mid\mathbf C_i)\}
\{M_i-E(M\mid\mathbf C_i)\}\\
&=
\left[
\widehat P^\perp\widehat{\mathbf X}_i^*
-P^\perp\{\mathbf X_i-E(\mathbf X\mid\mathbf C_i)\}
\right]\widehat M_i^*\\
&\quad-
\{R_i-E(R_i\mid\mathbf C_i)\}
\{\widehat E(M\mid\mathbf C_i)-E(M\mid\mathbf C_i)\}.
\end{aligned}
\]
The bounds above imply
\[
\begin{aligned}
&\frac1n\sum_{i=1}^n
\left\|
\widehat P^\perp\widehat{\mathbf X}_i^*\widehat M_i^*
-P^\perp\{\mathbf X_i-E(\mathbf X\mid\mathbf C_i)\}
\{M_i-E(M\mid\mathbf C_i)\}
\right\|^2\\
&\le
2\max_{1\le i\le n}(\widehat M_i^*)^2
\frac1n\sum_{i=1}^n
\left\|
\widehat P^\perp\widehat{\mathbf X}_i^*
-P^\perp\{\mathbf X_i-E(\mathbf X\mid\mathbf C_i)\}
\right\|^2\\
&\quad+
\frac2n\sum_{i=1}^n
\|R_i-E(R_i\mid\mathbf C_i)\|^2
\{\widehat E(M\mid\mathbf C_i)-E(M\mid\mathbf C_i)\}^2
=o_P(1).
\end{aligned}
\]
The same argument applies to the outcome residual products.

For the projection contributions,
\[
\widehat\Phi_{P^\perp,i}\widehat S-\Phi_{P^\perp,i}S
=
(\widehat\Phi_{P^\perp,i}-\Phi_{P^\perp,i})\widehat S
+\Phi_{P^\perp,i}(\widehat S-S),
\]
and therefore
\[
\begin{aligned}
&\frac1n\sum_{i=1}^n
\|\widehat\Phi_{P^\perp,i}\widehat S-\Phi_{P^\perp,i}S\|_F^2\\
&\le
2\|\widehat S\|_F^2
\frac1n\sum_{i=1}^n
\|\widehat\Phi_{P^\perp,i}-\Phi_{P^\perp,i}\|_F^2
+
2\|\widehat S-S\|_F^2
\frac1n\sum_{i=1}^n\|\Phi_{P^\perp,i}\|_F^2
=o_P(1).
\end{aligned}
\]
Combining these bounds gives
\[
\frac1n\sum_{i=1}^n
\|\widehat\psi_{\mathrm{PCov},i}
-\psi_{\mathrm{PCov},i}\|^2=o_P(1).
\]
By Cauchy--Schwarz,
\[
\begin{aligned}
&\left\|
\widehat\Omega_{\mathrm{PCov}}
-\frac1n\sum_{i=1}^n
\psi_{\mathrm{PCov},i}\psi_{\mathrm{PCov},i}^{\top}
\right\|_F\\
&\le
\left[
\frac1n\sum_{i=1}^n
\|\widehat\psi_{\mathrm{PCov},i}
-\psi_{\mathrm{PCov},i}\|^2
\right]^{1/2}
\left\{
\left[\frac1n\sum_{i=1}^n
\|\widehat\psi_{\mathrm{PCov},i}\|^2\right]^{1/2}
+
\left[\frac1n\sum_{i=1}^n
\|\psi_{\mathrm{PCov},i}\|^2\right]^{1/2}
\right\}
=o_P(1).
\end{aligned}
\]
The law of large numbers gives
\[
\frac1n\sum_{i=1}^n
\psi_{\mathrm{PCov},i}\psi_{\mathrm{PCov},i}^{\top}
\xrightarrow{p}\Omega_{\mathrm{PCov}},
\]
so $\widehat\Omega_{\mathrm{PCov}}\xrightarrow{p}\Omega_{\mathrm{PCov}}$.

By the rank condition in (A2), replacing the largest
$2(p-d)$ eigenvalues of $\widehat\Omega_{\mathrm{PCov}}$ by their reciprocals
and setting the remaining eigenvalues to zero gives
\[
\widehat\Omega_{\mathrm{PCov}}^{+}
\xrightarrow{p}\Omega_{\mathrm{PCov}}^{+}.
\]
The Gaussian limit and Slutsky's theorem now give
\[
Q_{\mathrm{PCov},n}
=
n\,\operatorname{vec}(\widehat T_{\mathrm{PCov}})^\top
\widehat\Omega_{\mathrm{PCov}}^{+}
\operatorname{vec}(\widehat T_{\mathrm{PCov}})
\xrightarrow{d}\chi^2_{2(p-d)}.
\]
\end{proof}

\section{Additional details and proof for Lemma~\mainref{lem:kcov}}
\label{app:kcov}

\subsection{Kernel form of the residual-product restriction}
\label{app:kcov-kernel}

Assume $E\|\mathbf X\|^2<\infty$, and write $\bar R=R-E(R\mid\mathbf C)$ and $\bar\phi=\phi(M,Y)-E\{\phi(M,Y)\mid\mathbf C\}$. Because $k$ is bounded, $E\{\phi(M,Y)\mid\mathbf C\}$ exists as a Bochner conditional expectation in $\mathcal H_k$, and the reproducing property gives $\langle f,\bar\phi\rangle_{\mathcal H_k}=f(M,Y)-E\{f(M,Y)\mid\mathbf C\}$ for every $f\in\mathcal H_k$. Since $\|\bar\phi\|_{\mathcal H_k}$ is bounded and $E|\bar R_j|<\infty$, expectation and inner product can be interchanged, which gives
\[
E\bigl[\bar R_j\{f(M,Y)-E[f(M,Y)\mid\mathbf C]\}\bigr]
=\bigl\langle f,E(\bar R_j\bar\phi)\bigr\rangle_{\mathcal H_k},
\quad j=1,\ldots,p.
\]
Hence \maineqref{eq:residual-product-restriction} holds for every $f\in\mathcal H_k$ if and only if $E(\bar R\otimes\bar\phi)=\mathbf0$ in $\mathcal H_k^p$.

Now suppose that $\mathcal H_k$ is dense in the space of square-integrable functions of $(M,Y)$, as for the Gaussian kernel. For a square-integrable $f$, choose $f_m\in\mathcal H_k$ with $E\{f_m(M,Y)-f(M,Y)\}^2\to0$, and write $h_m=f_m-f$. Because subtracting the conditional mean given $\mathbf C$ does not increase the second moment, the Cauchy--Schwarz inequality gives
\[
\Bigl|E\bigl[\bar R_j\{h_m(M,Y)-E[h_m(M,Y)\mid\mathbf C]\}\bigr]\Bigr|
\le\bigl(E\bar R_j^2\bigr)^{1/2}
\bigl\{E h_m(M,Y)^2\bigr\}^{1/2}
\to0.
\]
Therefore, $E(\bar R\otimes\bar\phi)=\mathbf0$ implies \maineqref{eq:residual-product-restriction} for every square-integrable $f$. Conversely, every $f\in\mathcal H_k$ is bounded and hence square-integrable. With such a kernel, $E(\bar R\otimes\bar\phi)=\mathbf0$ is therefore equivalent to \maineqref{eq:residual-product-restriction} holding for every square-integrable $f$, and $\widehat T_{\mathrm{KCov}}$ in \maineqref{eq:kcov-sample-moment} is its sample analogue.

\subsection{Estimation conditions}

Assume independent and identically distributed observations, fixed
$p,d,q$, $E\|\mathbf C\|^2<\infty$, and nonsingular
$\operatorname{Var}(\mathbf C)$. The kernel $k$ is fixed, bounded, and continuous. In our implementation, the bandwidth of $k$ is set by the median heuristic (Appendix~\ref{app:sim-implementation}), which depends on the data, and Lemma~\mainref{lem:kcov} does not account for this choice. The exposure conditional means are fitted by OLS with an intercept and $\mathbf C$. The $(M,Y)$-feature regression, including its tuning, uses only $\{(M_i,Y_i,\mathbf C_i)\}_{i=1}^n$. We adapt the prediction-error conditions of
\citet[Section~3.1]{shah2020hardness} and
\citet[Section~4.2]{lundborg2022conditional} and impose the following conditions under $H_0$.

\begin{enumerate}
\item[(B0)] Condition (A0) in Appendix~\ref{app:pcov} holds.

\item[(B1)] The $(M,Y)$-feature regression satisfies
\[
\frac1n\sum_{i=1}^n
\left\|
\widehat E\{\phi(M,Y)\mid\mathbf C_i\}
-E\{\phi(M,Y)\mid\mathbf C_i\}
\right\|_{\mathcal H_k}^2=o_P(1)
\]
and
\[
\begin{aligned}
\frac1n\sum_{i=1}^n
&\left\|
\widehat E\{\phi(M,Y)\mid\mathbf C_i\}
-E\{\phi(M,Y)\mid\mathbf C_i\}
\right\|_{\mathcal H_k}^2\\
&\quad{}\times
E\!\left[
\|R_i-E(R_i\mid\mathbf C_i)\|^2
\mid M_i,Y_i,\mathbf C_i
\right]=o_P(1).
\end{aligned}
\]
\end{enumerate}

\subsection{Proof of Lemma~\mainref{lem:kcov}}

\begin{proof}
Replace the fitted conditional means in $\widehat S_k$ by their
population values:
\[
\widetilde S_k
=\frac1n\sum_{i=1}^n
\{\mathbf X_i-E(\mathbf X\mid\mathbf C_i)\}
\otimes
\{\phi(M_i,Y_i)-E[\phi(M,Y)\mid\mathbf C_i]\}.
\]
Write $S_k=E(\widetilde S_k)$.
The OLS calculation in Appendix~\ref{app:pcov} gives
\[
\frac1n\sum_{i=1}^n
\|\widehat E(\mathbf X\mid\mathbf C_i)
-E(\mathbf X\mid\mathbf C_i)\|^2=O_P(n^{-1}).
\]

Expanding the fitted residual products gives
\[
\begin{aligned}
\sqrt n\,P^\perp(\widehat S_k-\widetilde S_k)
={}&-\frac1{\sqrt n}\sum_{i=1}^n
\{R_i-E(R_i\mid\mathbf C_i)\}\\
&\quad{}\otimes
\{\widehat E[\phi(M,Y)\mid\mathbf C_i]
-E[\phi(M,Y)\mid\mathbf C_i]\}\\
&-\frac1{\sqrt n}\sum_{i=1}^n
P^\perp\{\widehat E(\mathbf X\mid\mathbf C_i)
-E(\mathbf X\mid\mathbf C_i)\}\\
&\quad{}\otimes
\{\phi(M_i,Y_i)-E[\phi(M,Y)\mid\mathbf C_i]\}\\
&+\frac1{\sqrt n}\sum_{i=1}^n
P^\perp\{\widehat E(\mathbf X\mid\mathbf C_i)
-E(\mathbf X\mid\mathbf C_i)\}\\
&\quad{}\otimes
\{\widehat E[\phi(M,Y)\mid\mathbf C_i]
-E[\phi(M,Y)\mid\mathbf C_i]\}.
\end{aligned}
\]

For the first term, Theorem~\mainref{thm:mean-cov-restriction} gives
\[
E\{R_i-E(R_i\mid\mathbf C_i)\mid M_i,Y_i,\mathbf C_i\}
=\mathbf0_p.
\]
Conditional on all mediator, outcome, and covariate observations,
\[
\begin{aligned}
&E\!\left[
\left\|
\frac1{\sqrt n}\sum_{i=1}^n
\{R_i-E(R_i\mid\mathbf C_i)\}
\otimes
\{\widehat E[\phi(M,Y)\mid\mathbf C_i]
-E[\phi(M,Y)\mid\mathbf C_i]\}
\right\|_{\mathcal H_k^p}^2
\Bigm|
\{(M_i,Y_i,\mathbf C_i)\}_{i=1}^n
\right]\\
&\quad=
\frac1n\sum_{i=1}^n
\left\|
\widehat E\{\phi(M,Y)\mid\mathbf C_i\}
-E\{\phi(M,Y)\mid\mathbf C_i\}
\right\|_{\mathcal H_k}^2
E\!\left[
\|R_i-E(R_i\mid\mathbf C_i)\|^2
\mid M_i,Y_i,\mathbf C_i
\right]
=o_P(1).
\end{aligned}
\]
Conditional Markov's inequality makes the first term $o_P(1)$.
Applied to the corresponding average of squared products, it also gives
\[
\begin{aligned}
\frac1n\sum_{i=1}^n
&\|R_i-E(R_i\mid\mathbf C_i)\|^2\\
&\quad{}\times
\left\|
\widehat E\{\phi(M,Y)\mid\mathbf C_i\}
-E\{\phi(M,Y)\mid\mathbf C_i\}
\right\|_{\mathcal H_k}^2=o_P(1).
\end{aligned}
\]

For the second term, use
$\mathbf d_i=(1,\mathbf C_i^\top)^\top$ as in the PCov proof.
The OLS formula gives
\[
\begin{aligned}
&\frac1{\sqrt n}\sum_{i=1}^n
P^\perp\{\widehat E(\mathbf X\mid\mathbf C_i)
-E(\mathbf X\mid\mathbf C_i)\}
\otimes
\{\phi(M_i,Y_i)-E[\phi(M,Y)\mid\mathbf C_i]\}\\
&\quad=
P^\perp
\left[
\frac1{\sqrt n}\sum_{j=1}^n
\{\mathbf X_j-E(\mathbf X\mid\mathbf C_j)\}\mathbf d_j^\top
\right]
\left(\frac1n\sum_{j=1}^n\mathbf d_j\mathbf d_j^\top\right)^{-1}\\
&\qquad\quad{}\times
\left[
\frac1n\sum_{i=1}^n
\mathbf d_i\otimes
\{\phi(M_i,Y_i)-E[\phi(M,Y)\mid\mathbf C_i]\}
\right].
\end{aligned}
\]
The first two matrix factors are $O_P(1)$.
The final factor converges to
\[
E\!\left[
\mathbf d_i\otimes
E\{\phi(M_i,Y_i)-E[\phi(M,Y)\mid\mathbf C_i]\mid\mathbf C_i\}
\right]
=\mathbf0_{\mathcal H_k^{q+1}},
\]
so the second term is $o_P(1)$.

For the third term, Cauchy--Schwarz gives
\[
\begin{aligned}
&\left\|
\frac1{\sqrt n}\sum_{i=1}^n
P^\perp\{\widehat E(\mathbf X\mid\mathbf C_i)
-E(\mathbf X\mid\mathbf C_i)\}
\otimes
\{\widehat E[\phi(M,Y)\mid\mathbf C_i]
-E[\phi(M,Y)\mid\mathbf C_i]\}
\right\|_{\mathcal H_k^p}^2\\
&\quad\le
n\left[
\frac1n\sum_{i=1}^n
\|\widehat E(\mathbf X\mid\mathbf C_i)
-E(\mathbf X\mid\mathbf C_i)\|^2
\right]
\left[
\frac1n\sum_{i=1}^n
\left\|
\widehat E\{\phi(M,Y)\mid\mathbf C_i\}
-E\{\phi(M,Y)\mid\mathbf C_i\}
\right\|_{\mathcal H_k}^2
\right]
=o_P(1).
\end{aligned}
\]
Consequently,
\[
\sqrt n\,P^\perp(\widehat S_k-\widetilde S_k)=o_P(1).
\]

Boundedness of $k$ and (B1) also give
\[
\begin{aligned}
\frac1n\sum_{i=1}^n\|\widehat\phi_i^*\|_{\mathcal H_k}^2
\le{}&
\frac2n\sum_{i=1}^n
\|\phi(M_i,Y_i)-E[\phi(M,Y)\mid\mathbf C_i]\|_{\mathcal H_k}^2\\
&+\frac2n\sum_{i=1}^n
\left\|
\widehat E\{\phi(M,Y)\mid\mathbf C_i\}
-E\{\phi(M,Y)\mid\mathbf C_i\}
\right\|_{\mathcal H_k}^2
=O_P(1).
\end{aligned}
\]
Without projection, the residual-product difference satisfies
\[
\begin{aligned}
\|\widehat S_k-\widetilde S_k\|_{\mathcal H_k^p}
\le{}&
\left[
\frac1n\sum_{i=1}^n
\|\mathbf X_i-E(\mathbf X\mid\mathbf C_i)\|^2
\right]^{1/2}\\
&\quad{}\times
\left[
\frac1n\sum_{i=1}^n
\left\|
\widehat E\{\phi(M,Y)\mid\mathbf C_i\}
-E\{\phi(M,Y)\mid\mathbf C_i\}
\right\|_{\mathcal H_k}^2
\right]^{1/2}\\
&\quad+
\left[
\frac1n\sum_{i=1}^n
\|\widehat E(\mathbf X\mid\mathbf C_i)
-E(\mathbf X\mid\mathbf C_i)\|^2
\right]^{1/2}
\left[
\frac1n\sum_{i=1}^n\|\widehat\phi_i^*\|_{\mathcal H_k}^2
\right]^{1/2}
=o_P(1).
\end{aligned}
\]
The law of large numbers gives $\widetilde S_k\xrightarrow{p}S_k$,
and hence $\widehat S_k-S_k=o_P(1)$.

Under $H_0$, $P^\perp S_k=\mathbf0_{\mathcal H_k^p}$.
Expanding $\widehat T_{\mathrm{KCov}}=\widehat P^\perp\widehat S_k$
gives
\[
\widehat T_{\mathrm{KCov}}
=P^\perp(\widehat S_k-S_k)
+(\widehat P^\perp-P^\perp)S_k
+(\widehat P^\perp-P^\perp)(\widehat S_k-S_k).
\]
The last term satisfies
\[
\sqrt n\,
\|(\widehat P^\perp-P^\perp)(\widehat S_k-S_k)\|_{\mathcal H_k^p}
\le
\sqrt n\,\|\widehat P^\perp-P^\perp\|_F
\|\widehat S_k-S_k\|_{\mathcal H_k^p}
=o_P(1).
\]
Replacing $\widehat S_k$ by $\widetilde S_k$ in the first term
and substituting \eqref{eq:app-pcov-projection-if} in the second gives
\[
\begin{aligned}
\sqrt n\,\widehat T_{\mathrm{KCov}}
&=P^\perp\sqrt n(\widetilde S_k-S_k)
+\frac1{\sqrt n}\sum_{i=1}^n\Phi_{P^\perp,i}S_k+o_P(1)\\
&=\frac1{\sqrt n}\sum_{i=1}^n\psi_{\mathrm{KCov},i}+o_P(1),
\end{aligned}
\]
where
\[
\psi_{\mathrm{KCov},i}
=
P^\perp\{\mathbf X_i-E(\mathbf X\mid\mathbf C_i)\}
\otimes
\{\phi(M_i,Y_i)-E[\phi(M,Y)\mid\mathbf C_i]\}
+\Phi_{P^\perp,i}S_k.
\]
These contributions satisfy
\[
E(\psi_{\mathrm{KCov},i})
=P^\perp S_k+E(\Phi_{P^\perp,i})S_k
=\mathbf0_{\mathcal H_k^p}.
\]
Boundedness of $k$ gives, for a finite constant $c$,
\[
E\|\psi_{\mathrm{KCov},i}\|_{\mathcal H_k^p}^2
\le
cE\|R_i-E(R_i\mid\mathbf C_i)\|^2
+2\|S_k\|_{\mathcal H_k^p}^2E\|\Phi_{P^\perp,i}\|_F^2
<\infty.
\]

Define the covariance operator by
\[
\Omega_{\mathrm{KCov}}h
=
E\!\left[
\langle\psi_{\mathrm{KCov},i},h\rangle_{\mathcal H_k^p}
\psi_{\mathrm{KCov},i}
\right],
\quad h\in\mathcal H_k^p.
\]
The Hilbert-space central limit theorem gives
\[
\sqrt n\,\widehat T_{\mathrm{KCov}}
\xrightarrow{d}
\mathcal N_{\mathcal H_k^p}
(\mathbf0_{\mathcal H_k^p},\Omega_{\mathrm{KCov}}).
\]
The squared norm of this Gaussian limit has distribution
$\sum_{a\ge1}\lambda_a\chi^2_{1,a}$, where $\lambda_a$ are
the positive eigenvalues of $\Omega_{\mathrm{KCov}}$.
The continuous mapping theorem gives
\[
Q_{\mathrm{KCov},n}
=n\|\widehat T_{\mathrm{KCov}}\|_{\mathcal H_k^p}^2
\xrightarrow{d}
\sum_{a\ge1}\lambda_a\chi^2_{1,a}.
\]

To establish consistency of the estimated weights, first note that
\[
\begin{aligned}
\widehat P^\perp\widehat{\mathbf X}_i^*
-P^\perp\{\mathbf X_i-E(\mathbf X\mid\mathbf C_i)\}
={}&
(\widehat P^\perp-P^\perp)
\{\mathbf X_i-E(\mathbf X\mid\mathbf C_i)\}\\
&-\widehat P^\perp
\{\widehat E(\mathbf X\mid\mathbf C_i)
-E(\mathbf X\mid\mathbf C_i)\}.
\end{aligned}
\]
Since $\widehat P^\perp$ is an orthogonal projection,
\[
\begin{aligned}
&\frac1n\sum_{i=1}^n
\left\|
\widehat P^\perp\widehat{\mathbf X}_i^*
-P^\perp\{\mathbf X_i-E(\mathbf X\mid\mathbf C_i)\}
\right\|^2\\
&\quad\le
2\|\widehat P^\perp-P^\perp\|_F^2
\frac1n\sum_{i=1}^n
\|\mathbf X_i-E(\mathbf X\mid\mathbf C_i)\|^2\\
&\qquad\quad+
\frac2n\sum_{i=1}^n
\|\widehat E(\mathbf X\mid\mathbf C_i)
-E(\mathbf X\mid\mathbf C_i)\|^2
=O_P(n^{-1}).
\end{aligned}
\]

The fitted and population residual tensors differ by
\[
\begin{aligned}
&(\widehat P^\perp\widehat{\mathbf X}_i^*)
\otimes\widehat\phi_i^*
-
P^\perp\{\mathbf X_i-E(\mathbf X\mid\mathbf C_i)\}
\otimes
\{\phi(M_i,Y_i)-E[\phi(M,Y)\mid\mathbf C_i]\}\\
&\quad=
\left[
\widehat P^\perp\widehat{\mathbf X}_i^*
-P^\perp\{\mathbf X_i-E(\mathbf X\mid\mathbf C_i)\}
\right]\otimes\widehat\phi_i^*\\
&\qquad\quad-
\{R_i-E(R_i\mid\mathbf C_i)\}
\otimes
\{\widehat E[\phi(M,Y)\mid\mathbf C_i]
-E[\phi(M,Y)\mid\mathbf C_i]\}.
\end{aligned}
\]
Using boundedness of the population $(M,Y)$-feature residuals,
\[
\begin{aligned}
&\frac1n\sum_{i=1}^n
\Big\|
(\widehat P^\perp\widehat{\mathbf X}_i^*)\otimes\widehat\phi_i^*
-
P^\perp\{\mathbf X_i-E(\mathbf X\mid\mathbf C_i)\}
\otimes
\{\phi(M_i,Y_i)-E[\phi(M,Y)\mid\mathbf C_i]\}
\Big\|_{\mathcal H_k^p}^2\\
&\quad\le
c\frac1n\sum_{i=1}^n
\left\|
\widehat P^\perp\widehat{\mathbf X}_i^*
-P^\perp\{\mathbf X_i-E(\mathbf X\mid\mathbf C_i)\}
\right\|^2\\
&\qquad\quad+
4n\left[
\frac1n\sum_{i=1}^n
\left\|
\widehat P^\perp\widehat{\mathbf X}_i^*
-P^\perp\{\mathbf X_i-E(\mathbf X\mid\mathbf C_i)\}
\right\|^2
\right]\\
&\qquad\quad{}\times
\left[
\frac1n\sum_{i=1}^n
\left\|
\widehat E\{\phi(M,Y)\mid\mathbf C_i\}
-E\{\phi(M,Y)\mid\mathbf C_i\}
\right\|_{\mathcal H_k}^2
\right]\\
&\qquad\quad+
\frac2n\sum_{i=1}^n
\|R_i-E(R_i\mid\mathbf C_i)\|^2
\left\|
\widehat E\{\phi(M,Y)\mid\mathbf C_i\}
-E\{\phi(M,Y)\mid\mathbf C_i\}
\right\|_{\mathcal H_k}^2
=o_P(1),
\end{aligned}
\]
where $c$ is a finite constant determined by the bound on $k$.

For the projection contributions,
\[
\widehat\Phi_{P^\perp,i}\widehat S_k-\Phi_{P^\perp,i}S_k
=
(\widehat\Phi_{P^\perp,i}-\Phi_{P^\perp,i})\widehat S_k
+\Phi_{P^\perp,i}(\widehat S_k-S_k).
\]
Condition (B0) and consistency of $\widehat S_k$ give
\[
\begin{aligned}
&\frac1n\sum_{i=1}^n
\|\widehat\Phi_{P^\perp,i}\widehat S_k
-\Phi_{P^\perp,i}S_k\|_{\mathcal H_k^p}^2\\
&\quad\le
2\|\widehat S_k\|_{\mathcal H_k^p}^2
\frac1n\sum_{i=1}^n
\|\widehat\Phi_{P^\perp,i}-\Phi_{P^\perp,i}\|_F^2\\
&\qquad\quad+
2\|\widehat S_k-S_k\|_{\mathcal H_k^p}^2
\frac1n\sum_{i=1}^n\|\Phi_{P^\perp,i}\|_F^2
=o_P(1).
\end{aligned}
\]
Combining the two bounds gives
\[
\frac1n\sum_{i=1}^n
\|\widehat\psi_{\mathrm{KCov},i}
-\psi_{\mathrm{KCov},i}\|_{\mathcal H_k^p}^2=o_P(1).
\]

The estimated covariance operator is
\[
\widehat\Omega_{\mathrm{KCov}}h
=
\frac1n\sum_{i=1}^n
\langle\widehat\psi_{\mathrm{KCov},i},h\rangle_{\mathcal H_k^p}
\widehat\psi_{\mathrm{KCov},i}.
\]
Writing $\|\cdot\|_{\mathrm{tr}}$ for the trace norm,
\[
\begin{aligned}
&\left\|
\widehat\Omega_{\mathrm{KCov}}
-\frac1n\sum_{i=1}^n
\psi_{\mathrm{KCov},i}
\langle\psi_{\mathrm{KCov},i},\cdot\rangle_{\mathcal H_k^p}
\right\|_{\mathrm{tr}}\\
&\quad\le
\left[
\frac1n\sum_{i=1}^n
\|\widehat\psi_{\mathrm{KCov},i}
-\psi_{\mathrm{KCov},i}\|_{\mathcal H_k^p}^2
\right]^{1/2}\\
&\qquad\quad{}\times
\left\{
\left[
\frac1n\sum_{i=1}^n
\|\widehat\psi_{\mathrm{KCov},i}\|_{\mathcal H_k^p}^2
\right]^{1/2}
+
\left[
\frac1n\sum_{i=1}^n
\|\psi_{\mathrm{KCov},i}\|_{\mathcal H_k^p}^2
\right]^{1/2}
\right\}
=o_P(1).
\end{aligned}
\]
Since
\[
E\left\|
\psi_{\mathrm{KCov},i}
\langle\psi_{\mathrm{KCov},i},\cdot\rangle_{\mathcal H_k^p}
\right\|_{\mathrm{tr}}
=E\|\psi_{\mathrm{KCov},i}\|_{\mathcal H_k^p}^2<\infty,
\]
the law of large numbers gives
\[
\left\|
\frac1n\sum_{i=1}^n
\psi_{\mathrm{KCov},i}
\langle\psi_{\mathrm{KCov},i},\cdot\rangle_{\mathcal H_k^p}
-\Omega_{\mathrm{KCov}}
\right\|_{\mathrm{tr}}
\xrightarrow{p}0.
\]
It follows that
\[
\|\widehat\Omega_{\mathrm{KCov}}
-\Omega_{\mathrm{KCov}}\|_{\mathrm{tr}}
\xrightarrow{p}0.
\]

For $\mathbf v\in\mathbb R^n$,
\[
\widehat\Omega_{\mathrm{KCov}}
\left(\sum_{i=1}^n v_i\widehat\psi_{\mathrm{KCov},i}\right)
=
\sum_{i=1}^n
\left(n^{-1}\widehat G_{\mathrm{KCov}}\mathbf v\right)_i
\widehat\psi_{\mathrm{KCov},i}.
\]
The nonzero eigenvalues of $\widehat\Omega_{\mathrm{KCov}}$
therefore coincide with those of
$n^{-1}\widehat G_{\mathrm{KCov}}$.
Order these eigenvalues as $\widehat\lambda_a$, order the population
eigenvalues as $\lambda_a$, and extend finite sequences by zeros.
The eigenvalue bound for positive trace-class operators gives
\[
\sum_{a\ge1}|\widehat\lambda_a-\lambda_a|
\le
\|\widehat\Omega_{\mathrm{KCov}}
-\Omega_{\mathrm{KCov}}\|_{\mathrm{tr}}
\xrightarrow{p}0.
\]
For independent $\chi^2_{1,a}$ variables, expectation with respect
to these variables gives
\[
E_{\chi}\left|
\sum_{a\ge1}\widehat\lambda_a\chi^2_{1,a}
-\sum_{a\ge1}\lambda_a\chi^2_{1,a}
\right|
\le
\sum_{a\ge1}|\widehat\lambda_a-\lambda_a|
=o_P(1).
\]
\end{proof}

\subsection{Kernel calculation of the corrected Gram matrix}

Write
\[
\widetilde k_{ij}
=\langle\widehat\phi_i^*,\widehat\phi_j^*\rangle_{\mathcal H_k}.
\]
Since
\[
\widehat\Phi_{P^\perp,i}\widehat S_k
=
\frac1n\sum_{\ell=1}^n
(\widehat\Phi_{P^\perp,i}\widehat{\mathbf X}_\ell^*)
\otimes\widehat\phi_\ell^*,
\]
the combined influence contribution is
\[
\widehat\psi_{\mathrm{KCov},i}
=
(\widehat P^\perp\widehat{\mathbf X}_i^*)
\otimes\widehat\phi_i^*
+
\frac1n\sum_{\ell=1}^n
(\widehat\Phi_{P^\perp,i}\widehat{\mathbf X}_\ell^*)
\otimes\widehat\phi_\ell^*.
\]
Taking inner products and using
$(\widehat P^\perp)^\top\widehat P^\perp=\widehat P^\perp$
gives
\[
\begin{aligned}
(\widehat G_{\mathrm{KCov}})_{ij}
={}&
(\widehat{\mathbf X}_i^{*\top}\widehat P^\perp
 \widehat{\mathbf X}_j^*)\widetilde k_{ij}\\
&+\frac1n\sum_{\ell=1}^n
\widehat{\mathbf X}_i^{*\top}\widehat P^\perp
\widehat\Phi_{P^\perp,j}\widehat{\mathbf X}_\ell^*
\,\widetilde k_{i\ell}\\
&+\frac1n\sum_{\ell=1}^n
\widehat{\mathbf X}_\ell^{*\top}
\widehat\Phi_{P^\perp,i}^{\top}\widehat P^\perp
\widehat{\mathbf X}_j^*
\,\widetilde k_{\ell j}\\
&+\frac1{n^2}\sum_{\ell=1}^n\sum_{m=1}^n
\widehat{\mathbf X}_\ell^{*\top}
\widehat\Phi_{P^\perp,i}^{\top}
\widehat\Phi_{P^\perp,j}\widehat{\mathbf X}_m^*
\,\widetilde k_{\ell m}.
\end{aligned}
\]

\section{Additional details for the kernel conditional independence test}
\label{app:kci}

\subsection{Proof of Theorem~\mainref{thm:ci-restriction}}

\begin{proof}
Structural sufficiency gives
$R\indep(M,Y)\mid\mathbf L,\mathbf C$.
Since
\[
R=P^\perp\Gamma\mathbf C+P^\perp\boldsymbol\delta,
\]
condition (E$\infty$) gives $R\indep\mathbf L\mid\mathbf C$.
For bounded measurable functions $g$ and $f$,
\[
\begin{aligned}
E\{g(R)f(M,Y)\mid\mathbf C\}
&=E\!\left[
E\{g(R)\mid\mathbf L,\mathbf C\}
E\{f(M,Y)\mid\mathbf L,\mathbf C\}
\mid\mathbf C
\right]\\
&=E\{g(R)\mid\mathbf C\}
E\!\left[E\{f(M,Y)\mid\mathbf L,\mathbf C\}\mid\mathbf C\right]\\
&=E\{g(R)\mid\mathbf C\}E\{f(M,Y)\mid\mathbf C\}.
\end{aligned}
\]
This proves $R\indep(M,Y)\mid\mathbf C$ and hence
\maineqref{eq:ci-cov-restriction} for square-integrable $g$ and $f$.
\end{proof}

\subsection{Kernel form of the conditional independence restriction}
\label{app:kci-kernel}

Write $\bar\varrho=\varrho(R)-E\{\varrho(R)\mid\mathbf C\}$, and let $\bar\phi$ be as in Appendix~\ref{app:kcov-kernel}. Because $\kappa$ and $k$ are bounded, the reproducing property gives $\langle g,\bar\varrho\rangle_{\mathcal H_\kappa}=g(R)-E\{g(R)\mid\mathbf C\}$ for $g\in\mathcal H_\kappa$, together with the corresponding identity for $f\in\mathcal H_k$. Hence
\[
E\bigl[\{g(R)-E[g(R)\mid\mathbf C]\}\{f(M,Y)-E[f(M,Y)\mid\mathbf C]\}\bigr]
=\bigl\langle g\otimes f,E(\bar\varrho\otimes\bar\phi)\bigr\rangle_{\mathcal H_\kappa\otimes\mathcal H_k}.
\]
Since finite linear combinations of the elements $g\otimes f$ are dense in $\mathcal H_\kappa\otimes\mathcal H_k$, these mean cross-products are zero for every $g\in\mathcal H_\kappa$ and $f\in\mathcal H_k$ if and only if $E(\bar\varrho\otimes\bar\phi)=\mathbf0$. The left side equals $E[\operatorname{Cov}\{g(R),f(M,Y)\mid\mathbf C\}]$, so \maineqref{eq:ci-cov-restriction} gives $E(\bar\varrho\otimes\bar\phi)=\mathbf0$ under the conditions in Theorem~\mainref{thm:ci-restriction}. When $\mathcal H_\kappa$ and $\mathcal H_k$ are dense in the spaces of square-integrable functions of $R$ and $(M,Y)$, applying the approximation argument in Appendix~\ref{app:kcov-kernel} to each argument in turn shows that $E(\bar\varrho\otimes\bar\phi)=\mathbf0$ if and only if these mean cross-products are zero for every pair of square-integrable functions $g$ and $f$.

\subsection{Estimation conditions}

Assume independent and identically distributed observations, fixed
$p,d,q$, and $E\|\mathbf X\|^2<\infty$.
The kernels $\kappa$ and $k$ are fixed, bounded, and continuous. The bandwidth $s_\kappa$ of $\kappa$ is a prespecified constant, whereas the bandwidth of $k$ is set by the median heuristic, as for KCov (Appendix~\ref{app:kcov}). The exposure feature conditional mean is fitted by a linear smoother $S_R=(S_{R,ij})_{i,j=1}^n$:
\[
\widehat E\{\varrho(A\mathbf X)\mid\mathbf C_i\}
=\sum_{j=1}^n S_{R,ij}\varrho(A\mathbf X_j).
\]
The weights, including their tuning, depend only on
$(\mathbf C_1,\ldots,\mathbf C_n)$ and are unchanged as $A$ varies.
The $(M,Y)$-feature regression, including its tuning, uses only
$\{(M_i,Y_i,\mathbf C_i)\}_{i=1}^n$.
We adapt the feature prediction-error conditions of
\citet[Theorem~2]{bergen2026generalised} and impose the following
conditions under $H_0$.

\begin{enumerate}
\item[(C0)] Condition (A0) in Appendix~\ref{app:pcov} holds.

\item[(C1)] At the true projection $P^\perp$, the feature regressions
satisfy
\[
\frac1n\sum_{i=1}^n
\left\|
\widehat E\{\varrho(P^\perp\mathbf X)\mid\mathbf C_i\}
-E\{\varrho(R)\mid\mathbf C_i\}
\right\|_{\mathcal H_\kappa}^2=o_P(1)
\]
and
\[
\frac1n\sum_{i=1}^n
\left\|
\widehat E\{\phi(M,Y)\mid\mathbf C_i\}
-E\{\phi(M,Y)\mid\mathbf C_i\}
\right\|_{\mathcal H_k}^2=o_P(1).
\]
The product of these two mean squared prediction errors is
$o_P(n^{-1})$.

\item[(C2)] The feature map $\varrho$ is twice continuously
Fr\'echet differentiable, with uniformly bounded first and second
derivatives, and
\[
\|S_R\|_{\mathrm{op}}=O_P(1),
\quad
\frac1n\sum_{i=1}^n S_{R,ii}^2=o_P(1),
\]
where $\|\cdot\|_{\mathrm{op}}$ is the operator norm.
\end{enumerate}

\subsection{Loading-space correction and proof of Lemma~\mainref{lem:kci}}

Let $B_R=I_n-S_R$ and write
\[
\widehat\varrho_i^*(A)
=\sum_{j=1}^n B_{R,ij}\varrho(A\mathbf X_j),
\quad
\widehat\varrho_i^*=\widehat\varrho_i^*(\widehat P^\perp).
\]
Then
\[
\widehat T_{\mathrm{KCI}}(A)
=\frac1n\sum_{i=1}^n
\widehat\varrho_i^*(A)\otimes\widehat\phi_i^*.
\]
Because the $(M,Y)$-feature residual has conditional mean zero,
the population moment can be written as
\[
T_{\mathrm{KCI}}(A)
=E\!\left[
\varrho(A\mathbf X)
\otimes\{\phi(M,Y)-E[\phi(M,Y)\mid\mathbf C]\}
\right].
\]
Writing $\varrho'(r)[u]$ for the derivative at $r$ in direction $u$
gives
\[
T_{\mathrm{KCI}}'(P^\perp)[D]
=E\!\left[
\varrho'(R)[D\mathbf X]
\otimes\{\phi(M,Y)-E[\phi(M,Y)\mid\mathbf C]\}
\right].
\]
The smoother weights remain fixed as $A$ varies, so
\[
\widehat T_{\mathrm{KCI}}'(A)[D]
=\frac1n\sum_{j=1}^n
\left\{
\sum_{\ell=1}^n
B_{R,j\ell}\varrho'(A\mathbf X_\ell)[D\mathbf X_\ell]
\right\}\otimes\widehat\phi_j^*.
\]

\begin{proof}[Proof of Lemma~\mainref{lem:kci}]
Norms of tensors below are in
$\mathcal H_\kappa\otimes\mathcal H_k$.
For derivative maps, the operator norm uses the Frobenius norm
on matrix directions.

At the true projection, expansion of the fitted residual product gives
\[
\begin{aligned}
\sqrt n\,\widehat T_{\mathrm{KCI}}(P^\perp)
={}&\frac1{\sqrt n}\sum_{i=1}^n
\{\varrho(R_i)-E[\varrho(R)\mid\mathbf C_i]\}
\otimes
\{\phi(M_i,Y_i)-E[\phi(M,Y)\mid\mathbf C_i]\}\\
&-\frac1{\sqrt n}\sum_{i=1}^n
\{\varrho(R_i)-E[\varrho(R)\mid\mathbf C_i]\}
\otimes
\{\widehat E[\phi(M,Y)\mid\mathbf C_i]
-E[\phi(M,Y)\mid\mathbf C_i]\}\\
&-\frac1{\sqrt n}\sum_{i=1}^n
\{\widehat E[\varrho(P^\perp\mathbf X)\mid\mathbf C_i]
-E[\varrho(R)\mid\mathbf C_i]\}
\otimes
\{\phi(M_i,Y_i)-E[\phi(M,Y)\mid\mathbf C_i]\}\\
&+\frac1{\sqrt n}\sum_{i=1}^n
\{\widehat E[\varrho(P^\perp\mathbf X)\mid\mathbf C_i]
-E[\varrho(R)\mid\mathbf C_i]\}
\otimes
\{\widehat E[\phi(M,Y)\mid\mathbf C_i]
-E[\phi(M,Y)\mid\mathbf C_i]\}.
\end{aligned}
\]

For the term containing the $(M,Y)$-feature regression error, apply the
conditional second-moment calculation in Appendix~\ref{app:kcov},
conditioning on all mediator, outcome, and covariate observations.
Theorem~\mainref{thm:ci-restriction} gives
$R\indep(M,Y)\mid\mathbf C$, and boundedness of $\kappa$ bounds
the conditional second moment of the centred exposure feature.
The $(M,Y)$-feature prediction-error condition in (C1) therefore makes
this term $o_P(1)$.

At $P^\perp$, the exposure regression uses only
$\{(R_i,\mathbf C_i)\}_{i=1}^n$.
For the term containing its prediction error,
\[
\begin{aligned}
&E\!\left[
\left\|
\frac1{\sqrt n}\sum_{i=1}^n
\{\widehat E[\varrho(P^\perp\mathbf X)\mid\mathbf C_i]
-E[\varrho(R)\mid\mathbf C_i]\}
\otimes
\{\phi(M_i,Y_i)-E[\phi(M,Y)\mid\mathbf C_i]\}
\right\|^2
\Bigm|
\{(R_i,\mathbf C_i)\}_{i=1}^n
\right]\\
&\quad\le
\frac cn\sum_{i=1}^n
\left\|
\widehat E\{\varrho(P^\perp\mathbf X)\mid\mathbf C_i\}
-E\{\varrho(R)\mid\mathbf C_i\}
\right\|_{\mathcal H_\kappa}^2
=o_P(1).
\end{aligned}
\]
Conditional Markov's inequality makes this term $o_P(1)$.
For the term containing both prediction errors, the
Cauchy--Schwarz bound used in Appendix~\ref{app:kcov} bounds
its squared norm by
\[
\begin{aligned}
n&\left[
\frac1n\sum_{i=1}^n
\left\|
\widehat E\{\varrho(P^\perp\mathbf X)\mid\mathbf C_i\}
-E\{\varrho(R)\mid\mathbf C_i\}
\right\|_{\mathcal H_\kappa}^2
\right]\\
&\quad{}\times
\left[
\frac1n\sum_{i=1}^n
\left\|
\widehat E\{\phi(M,Y)\mid\mathbf C_i\}
-E\{\phi(M,Y)\mid\mathbf C_i\}
\right\|_{\mathcal H_k}^2
\right]
=o_P(1).
\end{aligned}
\]
All three regression-error terms are therefore $o_P(1)$.

We next establish consistency of the sample derivative.
Define its smoother contribution, using population $(M,Y)$-feature residuals, by
\[
H_n(D)
=\frac1n\sum_{j=1}^n\sum_{\ell=1}^n
S_{R,j\ell}\varrho'(R_\ell)[D\mathbf X_\ell]
\otimes
\{\phi(M_j,Y_j)-E[\phi(M,Y)\mid\mathbf C_j]\}.
\]
Replacing the fitted $(M,Y)$-feature residuals in the sample derivative
gives the bound
\[
\begin{aligned}
&\sup_{\|D\|_F\le1}
\left\|
\widehat T_{\mathrm{KCI}}'(P^\perp)[D]+H_n(D)
-\frac1n\sum_{i=1}^n
\varrho'(R_i)[D\mathbf X_i]
\otimes\{\phi(M_i,Y_i)-E[\phi(M,Y)\mid\mathbf C_i]\}
\right\|^2\\
&\quad\le
c\|B_R\|_{\mathrm{op}}^2
\left(\frac1n\sum_{i=1}^n\|\mathbf X_i\|^2\right)
\left[
\frac1n\sum_{i=1}^n
\left\|
\widehat E\{\phi(M,Y)\mid\mathbf C_i\}
-E\{\phi(M,Y)\mid\mathbf C_i\}
\right\|_{\mathcal H_k}^2
\right]
=o_P(1).
\end{aligned}
\]
For each fixed $D$, the law of large numbers gives
\[
\frac1n\sum_{i=1}^n
\varrho'(R_i)[D\mathbf X_i]
\otimes\{\phi(M_i,Y_i)-E[\phi(M,Y)\mid\mathbf C_i]\}
\xrightarrow{p}T_{\mathrm{KCI}}'(P^\perp)[D].
\]

Conditional on all covariates, only the diagonal terms contribute
to the mean of $H_n(D)$:
\[
\begin{aligned}
&E\{H_n(D)\mid\mathbf C_1,\ldots,\mathbf C_n\}\\
&\quad=
\frac1n\sum_{i=1}^n S_{R,ii}
E\!\left[
\varrho'(R_i)[D\mathbf X_i]
\otimes\{\phi(M_i,Y_i)-E[\phi(M,Y)\mid\mathbf C_i]\}
\mid\mathbf C_i
\right].
\end{aligned}
\]
Consequently,
\[
\|E\{H_n(D)\mid\mathbf C_1,\ldots,\mathbf C_n\}\|^2
\le
c\|D\|_F^2
\left(\frac1n\sum_{i=1}^n S_{R,ii}^2\right)
\left(\frac1n\sum_{i=1}^n E[\|\mathbf X_i\|^2\mid\mathbf C_i]\right)
=o_P(1).
\]

After centring the derivative features conditional on the covariates,
only matching or reversed observation-index pairs contribute to
the second moment. Cauchy--Schwarz gives
\[
\begin{aligned}
&E\!\left[
\|H_n(D)-E[H_n(D)\mid\mathbf C_1,\ldots,\mathbf C_n]\|^2
\mid\mathbf C_1,\ldots,\mathbf C_n
\right]\\
&\quad\le
\frac c{n^2}\sum_{j=1}^n
\left\|
\sum_{\ell=1}^n S_{R,j\ell}
E\{\varrho'(R_\ell)[D\mathbf X_\ell]\mid\mathbf C_\ell\}
\right\|_{\mathcal H_\kappa}^2\\
&\quad+
\frac{c\|D\|_F^2}{n^2}
\sum_{j=1}^n\sum_{\ell=1}^n
S_{R,j\ell}^2E[\|\mathbf X_\ell\|^2\mid\mathbf C_\ell]\\
&\quad\le
\frac{c\|D\|_F^2\|S_R\|_{\mathrm{op}}^2}{n^2}
\sum_{i=1}^n E[\|\mathbf X_i\|^2\mid\mathbf C_i]
=O_P(n^{-1}).
\end{aligned}
\]
It follows that $H_n(D)=o_P(1)$.
Linearity in $D$ and fixed $p$ give
\[
\|\widehat T_{\mathrm{KCI}}'(P^\perp)
-T_{\mathrm{KCI}}'(P^\perp)\|_{\mathrm{op}}=o_P(1).
\]

For the Taylor expansion, define
\[
r_i(D)
=\varrho((P^\perp+D)\mathbf X_i)-\varrho(P^\perp\mathbf X_i)
-\varrho'(P^\perp\mathbf X_i)[D\mathbf X_i].
\]
The bounded first and second derivatives give
\[
\|r_i(D)\|_{\mathcal H_\kappa}
\le c\|D\|_F\|\mathbf X_i\|
\min\{\|D\|_F\|\mathbf X_i\|,1\}
\]
and
\[
\sup_{\|D\|_F\le1}
\left\|
\{\varrho'(\widehat P^\perp\mathbf X_i)
-\varrho'(P^\perp\mathbf X_i)\}[D\mathbf X_i]
\right\|_{\mathcal H_\kappa}
\le
c\|\mathbf X_i\|
\min\{\|\widehat P^\perp-P^\perp\|_F\|\mathbf X_i\|,1\}.
\]
For each fixed $K>0$,
\[
\begin{aligned}
&\frac1n\sum_{i=1}^n
\|\mathbf X_i\|^2
\min\{\|\widehat P^\perp-P^\perp\|_F\|\mathbf X_i\|,1\}^2\\
&\quad\le
K^2\|\widehat P^\perp-P^\perp\|_F^2
\frac1n\sum_{i=1}^n\|\mathbf X_i\|^2
+
\frac1n\sum_{i=1}^n
\|\mathbf X_i\|^2\mathbf1_{\{\|\mathbf X_i\|>K\}}.
\end{aligned}
\]
Taking $n\to\infty$ and then $K\to\infty$ gives
\[
\frac1n\sum_{i=1}^n
\|\mathbf X_i\|^2
\min\{\|\widehat P^\perp-P^\perp\|_F\|\mathbf X_i\|,1\}^2
=o_P(1).
\]
Since $\|\widehat P^\perp-P^\perp\|_F=O_P(n^{-1/2})$,
\[
\frac1n\sum_{i=1}^n
\|r_i(\widehat P^\perp-P^\perp)\|_{\mathcal H_\kappa}^2
=o_P(n^{-1}).
\]
The bound on the fitted $(M,Y)$-feature residuals in Appendix~\ref{app:kcov},
using the $(M,Y)$-feature condition in (C1), gives
$n^{-1}\sum_i\|\widehat\phi_i^*\|_{\mathcal H_k}^2=O_P(1)$.

The sample-moment remainder is
\[
\begin{aligned}
&\widehat T_{\mathrm{KCI}}(\widehat P^\perp)
-\widehat T_{\mathrm{KCI}}(P^\perp)
-\widehat T_{\mathrm{KCI}}'(P^\perp)[\widehat P^\perp-P^\perp]\\
&\quad=
\frac1n\sum_{j=1}^n
\left\{
\sum_{\ell=1}^n B_{R,j\ell}
r_\ell(\widehat P^\perp-P^\perp)
\right\}\otimes\widehat\phi_j^*.
\end{aligned}
\]
Its squared norm is at most
\[
\|B_R\|_{\mathrm{op}}^2
\left[
\frac1n\sum_{i=1}^n
\|r_i(\widehat P^\perp-P^\perp)\|_{\mathcal H_\kappa}^2
\right]
\left[
\frac1n\sum_{i=1}^n\|\widehat\phi_i^*\|_{\mathcal H_k}^2
\right]
=o_P(n^{-1}).
\]
The derivative-difference bound gives
\[
\begin{aligned}
&\|\widehat T_{\mathrm{KCI}}'(\widehat P^\perp)
-\widehat T_{\mathrm{KCI}}'(P^\perp)\|_{\mathrm{op}}^2\\
&\quad\le
c\|B_R\|_{\mathrm{op}}^2
\left[
\frac1n\sum_{i=1}^n
\|\mathbf X_i\|^2
\min\{\|\widehat P^\perp-P^\perp\|_F\|\mathbf X_i\|,1\}^2
\right]
\left[
\frac1n\sum_{i=1}^n\|\widehat\phi_i^*\|_{\mathcal H_k}^2
\right]
=o_P(1).
\end{aligned}
\]
Together with consistency at $P^\perp$, this proves
\[
\|\widehat T_{\mathrm{KCI}}'(\widehat P^\perp)
-T_{\mathrm{KCI}}'(P^\perp)\|_{\mathrm{op}}=o_P(1).
\]

Replacing the sample derivative by its population counterpart
in the moment expansion gives
\[
\sqrt n\,\widehat T_{\mathrm{KCI}}
=
\sqrt n\,\widehat T_{\mathrm{KCI}}(P^\perp)
+
T_{\mathrm{KCI}}'(P^\perp)
[\sqrt n(\widehat P^\perp-P^\perp)]
+o_P(1).
\]
Substituting the projection influence expansion
\eqref{eq:app-pcov-projection-if} in Appendix~\ref{app:pcov} gives
\[
\sqrt n\,\widehat T_{\mathrm{KCI}}
=\frac1{\sqrt n}\sum_{i=1}^n\psi_{\mathrm{KCI},i}+o_P(1),
\]
where
\[
\psi_{\mathrm{KCI},i}
=
\{\varrho(R_i)-E[\varrho(R)\mid\mathbf C_i]\}
\otimes
\{\phi(M_i,Y_i)-E[\phi(M,Y)\mid\mathbf C_i]\}
+
T_{\mathrm{KCI}}'(P^\perp)[\Phi_{P^\perp,i}].
\]
Under $H_0$,
\[
E(\psi_{\mathrm{KCI},i})
=T_{\mathrm{KCI}}(P^\perp)
+T_{\mathrm{KCI}}'(P^\perp)[E(\Phi_{P^\perp,i})]
=\mathbf0.
\]
The derivative bound
$\|T_{\mathrm{KCI}}'(P^\perp)[D]\|^2
\le c\|D\|_F^2E\|\mathbf X\|^2$
also gives
\[
E\|\psi_{\mathrm{KCI},i}\|^2
\le c+cE\|\mathbf X\|^2E\|\Phi_{P^\perp,i}\|_F^2<\infty.
\]
The Hilbert-space central limit theorem and squared-norm argument
in Appendix~\ref{app:kcov} apply to these contributions in
$\mathcal H_\kappa\otimes\mathcal H_k$, giving
\[
Q_{\mathrm{KCI},n}
=n\|\widehat T_{\mathrm{KCI}}\|^2
\xrightarrow{d}
\sum_{a\ge1}\omega_a\chi^2_{1,a},
\]
where $\omega_a$ are the positive eigenvalues of the covariance
operator of $\psi_{\mathrm{KCI},i}$ and the $\chi^2_{1,a}$
are independent.

It remains to establish consistency of the fitted influence
contributions.
At $P^\perp$, apply the empirical squared-error bounds for
residual tensors in Appendix~\ref{app:kcov} to the three
regression-error terms above.
Bounded population features control the two single-error terms
by the two mean squared prediction errors in (C1).
The double-error term is bounded by $n$ times their product.
Consequently,
\[
\frac1n\sum_{i=1}^n
\left\|
\widehat\varrho_i^*(P^\perp)\otimes\widehat\phi_i^*
-
\{\varrho(R_i)-E[\varrho(R)\mid\mathbf C_i]\}
\otimes
\{\phi(M_i,Y_i)-E[\phi(M,Y)\mid\mathbf C_i]\}
\right\|^2
=o_P(1).
\]

Changing the projection gives
\[
\widehat\varrho_i^*-\widehat\varrho_i^*(P^\perp)
=
\sum_{j=1}^n B_{R,ij}
\{\varrho(\widehat P^\perp\mathbf X_j)-\varrho(P^\perp\mathbf X_j)\}.
\]
The bounded first derivative implies
\[
\frac1n\sum_{i=1}^n
\|\widehat\varrho_i^*-\widehat\varrho_i^*(P^\perp)\|_{\mathcal H_\kappa}^2
\le
c\|B_R\|_{\mathrm{op}}^2
\|\widehat P^\perp-P^\perp\|_F^2
\frac1n\sum_{i=1}^n\|\mathbf X_i\|^2
=O_P(n^{-1}).
\]
Using boundedness of the population $(M,Y)$-feature residuals,
\[
\begin{aligned}
&\frac1n\sum_{i=1}^n
\|[\widehat\varrho_i^*-\widehat\varrho_i^*(P^\perp)]
\otimes\widehat\phi_i^*\|^2\\
&\quad\le
\left[
c+2\sum_{i=1}^n
\left\|
\widehat E\{\phi(M,Y)\mid\mathbf C_i\}
-E\{\phi(M,Y)\mid\mathbf C_i\}
\right\|_{\mathcal H_k}^2
\right]
\frac1n\sum_{i=1}^n
\|\widehat\varrho_i^*-\widehat\varrho_i^*(P^\perp)\|_{\mathcal H_\kappa}^2
=o_P(1).
\end{aligned}
\]

For the projection contributions, linearity gives
\[
\begin{aligned}
&\frac1n\sum_{i=1}^n
\left\|
\widehat T_{\mathrm{KCI}}'(\widehat P^\perp)
[\widehat\Phi_{P^\perp,i}]
-T_{\mathrm{KCI}}'(P^\perp)[\Phi_{P^\perp,i}]
\right\|^2\\
&\quad\le
2\|\widehat T_{\mathrm{KCI}}'(\widehat P^\perp)
-T_{\mathrm{KCI}}'(P^\perp)\|_{\mathrm{op}}^2
\frac1n\sum_{i=1}^n\|\widehat\Phi_{P^\perp,i}\|_F^2\\
&\quad+
2\|T_{\mathrm{KCI}}'(P^\perp)\|_{\mathrm{op}}^2
\frac1n\sum_{i=1}^n
\|\widehat\Phi_{P^\perp,i}-\Phi_{P^\perp,i}\|_F^2
=o_P(1).
\end{aligned}
\]
Combining these bounds gives
\[
\frac1n\sum_{i=1}^n
\|\widehat\psi_{\mathrm{KCI},i}-\psi_{\mathrm{KCI},i}\|^2=o_P(1).
\]

This empirical mean-square convergence and
$E\|\psi_{\mathrm{KCI},i}\|^2<\infty$ are the two bounds used
in the covariance-consistency argument in Appendix~\ref{app:kcov}.
Applying its trace-norm and Gram-eigenvalue calculations with
$\psi_{\mathrm{KCI},i}$ and $\widehat\psi_{\mathrm{KCI},i}$
in $\mathcal H_\kappa\otimes\mathcal H_k$ gives
\[
\sum_{a\ge1}|\widehat\omega_a-\omega_a|\xrightarrow{p}0,
\]
where $\widehat\omega_a$ are the eigenvalues of
$n^{-1}\widehat G_{\mathrm{KCI}}$ in decreasing order,
with finite sequences extended by zeros.
\end{proof}

\subsection{Kernel calculation of the corrected Gram matrix}

Using $B_R=I_n-S_R$, define
\[
(K_R)_{ab}
=\kappa(\widehat P^\perp\mathbf X_a,\widehat P^\perp\mathbf X_b),
\quad
\widetilde K_R=B_RK_RB_R^\top.
\]
Then
\[
\widetilde\kappa_{ab}
=(\widetilde K_R)_{ab}
=\langle\widehat\varrho_a^*,\widehat\varrho_b^*\rangle_{\mathcal H_\kappa},
\quad
\widetilde k_{ab}
=\langle\widehat\phi_a^*,\widehat\phi_b^*\rangle_{\mathcal H_k}.
\]

The derivative reproducing identities are
\[
\langle\varrho(r),\varrho'(r')[v]\rangle_{\mathcal H_\kappa}
=\nabla_2\kappa(r,r')^\top v
\]
and
\[
\langle\varrho'(r)[u],\varrho'(r')[v]\rangle_{\mathcal H_\kappa}
=u^\top\nabla_1\nabla_2^\top\kappa(r,r')v.
\]
Define the $n\times n$ matrices
\[
\Delta^{(i)}_{ab}
=
\nabla_2\kappa(\widehat P^\perp\mathbf X_a,
              \widehat P^\perp\mathbf X_b)^\top
\widehat\Phi_{P^\perp,i}\mathbf X_b
\]
and
\[
\Xi^{(ij)}_{ab}
=
(\widehat\Phi_{P^\perp,i}\mathbf X_a)^\top
\nabla_1\nabla_2^\top
\kappa(\widehat P^\perp\mathbf X_a,\widehat P^\perp\mathbf X_b)
(\widehat\Phi_{P^\perp,j}\mathbf X_b),
\]
where the subscripts on $\nabla$ identify the kernel argument.
Substituting the sample derivative into
$\widehat\psi_{\mathrm{KCI},i}$ and applying these identities gives
\[
\begin{aligned}
(\widehat G_{\mathrm{KCI}})_{ij}
={}&\widetilde\kappa_{ij}\widetilde k_{ij}\\
&+\frac1n\sum_{\ell=1}^n
(B_R\Delta^{(j)}B_R^\top)_{i\ell}\widetilde k_{i\ell}\\
&+\frac1n\sum_{\ell=1}^n
(B_R\Delta^{(i)}B_R^\top)_{j\ell}\widetilde k_{j\ell}\\
&+\frac1{n^2}\sum_{\ell=1}^n\sum_{m=1}^n
(B_R\Xi^{(ij)}B_R^\top)_{\ell m}\widetilde k_{\ell m}.
\end{aligned}
\]

For the Gaussian kernel
$\kappa(r,r')=\exp\{-\|r-r'\|^2/(2s_\kappa^2)\}$,
with $s_\kappa>0$,
\[
\nabla_2\kappa(r,r')
=\frac{\kappa(r,r')}{s_\kappa^2}(r-r')
\]
and
\[
\nabla_1\nabla_2^\top\kappa(r,r')
=
\frac{\kappa(r,r')}{s_\kappa^2}
\left\{
I_p-\frac{(r-r')(r-r')^\top}{s_\kappa^2}
\right\}.
\]

\section{Comparison of the tests and example violations}
\label{app:comparison}

Table~\mainref{tab:methods-comparison} compares the five tests of structural sufficiency in Section~\mainref{sec:testing}. Appendix~\ref{app:ss-violation-examples} gives examples of violations and the restrictions that each one breaks, and Appendix~\ref{app:ss-invisible-direction} gives a violation that leaves the restrictions examined by all five tests unchanged.

\subsection{Example violations in latent-exposure mediation models}
\label{app:ss-violation-examples}

Consider the linear factor model \maineqref{eq:linear-model},
with $\boldsymbol\eta$, $\boldsymbol\delta$, $\varepsilon_M$,
and $\varepsilon_Y$ mutually independent and independent of
$\mathbf C$, and with the Gaussian distributions specified
in Section~\mainref{subsec:parametric}.
In each example, the outcome follows
\[
Y=\boldsymbol\beta_L^\top\mathbf L+\beta_M M
+\boldsymbol\beta_C^\top\mathbf C+\varepsilon_Y.
\]
Choose $\boldsymbol\alpha_X\in\mathbb R^p$ such that
$P^\perp\Theta\boldsymbol\alpha_X\ne\mathbf0_p$.
Since
$\boldsymbol\delta=\mathbf X-\Gamma\mathbf C-\Lambda\mathbf L$,
dependence on $\boldsymbol\delta$ represents dependence on
$\mathbf X$ given $(\mathbf L,\mathbf C)$.
The calculations below use
\[
R-E(R\mid\mathbf C)=P^\perp\boldsymbol\delta.
\]

\textbf{Linear dependence.}
Let
\[
M=\boldsymbol\alpha_L^\top\mathbf L
+\boldsymbol\alpha_C^\top\mathbf C
+\boldsymbol\alpha_X^\top\boldsymbol\delta+\varepsilon_M.
\]
Structural sufficiency fails because
\[
\operatorname{Cov}(\mathbf X,M\mid\mathbf L,\mathbf C)
=\operatorname{Cov}\{
\boldsymbol\delta,
\boldsymbol\alpha_X^\top\boldsymbol\delta
\mid\mathbf L,\mathbf C\}
=\Theta\boldsymbol\alpha_X\ne\mathbf0_p.
\]
Since $R-E(R\mid\mathbf C)=P^\perp\boldsymbol\delta$
and $\boldsymbol\delta$ is independent of
$(\mathbf L,\mathbf C,\varepsilon_M,\varepsilon_Y)$,
\[
\operatorname{Cov}(R,M\mid\mathbf C)
=P^\perp\Theta\boldsymbol\alpha_X\ne\mathbf0_p,
\quad
\operatorname{Cov}(R,Y\mid\mathbf C)
=\beta_M P^\perp\Theta\boldsymbol\alpha_X.
\]
The nonzero covariance between $R$ and $M$ violates the
covariance restrictions examined by LRT, GSc, and PCov.
It also violates \maineqref{eq:projected-cov-restriction}
with $f(M,Y)=M$, so the covariance restriction examined
by KCov fails. Finally, it rules out $R\indep(M,Y)\mid\mathbf C$,
violating the conditional independence restriction
examined by KCI. Therefore, the observable restrictions examined by KCov and KCI also fail. All five tests are expected to have power against this violation.

\textbf{Variance dependence.}
Now let
\[
M=\boldsymbol\alpha_L^\top\mathbf L
+\boldsymbol\alpha_C^\top\mathbf C
+(1+\boldsymbol\alpha_X^\top\boldsymbol\delta)\varepsilon_M.
\]
The conditional variance
\[
\operatorname{Var}(M\mid\mathbf X,\mathbf L,\mathbf C)
=\sigma_M^2(1+\boldsymbol\alpha_X^\top\boldsymbol\delta)^2
\]
depends on $\mathbf X$ given $(\mathbf L,\mathbf C)$,
violating structural sufficiency.
However, the mean-zero error $\varepsilon_M$ gives
\[
\operatorname{Cov}(R,M\mid\mathbf C)=\mathbf0_p,
\quad
\operatorname{Cov}(R,Y\mid\mathbf C)=\mathbf0_p.
\]
The covariance restrictions examined by LRT, GSc, and
PCov therefore still hold.

To examine a nonlinear function of $(M,Y)$, note that
\[
E(M^2\mid\boldsymbol\delta,\mathbf C)
=\{E(M\mid\mathbf C)\}^2
+\|\boldsymbol\alpha_L\|^2
+\sigma_M^2(1+\boldsymbol\alpha_X^\top\boldsymbol\delta)^2.
\]
The first two terms do not depend on $\boldsymbol\delta$.
Using its zero third moments gives
\[
\operatorname{Cov}(R,M^2\mid\mathbf C)
=\sigma_M^2P^\perp E\!\left[
\boldsymbol\delta
(1+\boldsymbol\alpha_X^\top\boldsymbol\delta)^2
\right]
=2\sigma_M^2P^\perp\Theta\boldsymbol\alpha_X
\ne\mathbf0_p.
\]
The covariance restriction underlying KCov fails, as does
the conditional independence restriction underlying KCI. Therefore, KCov and KCI are expected to capture this violation while LRT, GSc and PCov do not.

\textbf{Quadratic dependence.}
Finally, let
\[
M=\boldsymbol\alpha_L^\top\mathbf L
+\boldsymbol\alpha_C^\top\mathbf C
+(\boldsymbol\alpha_X^\top\boldsymbol\delta)^2
+\varepsilon_M.
\]
The conditional mean of $M$ depends on $\mathbf X$ given
$(\mathbf L,\mathbf C)$, so structural sufficiency fails.
Replacing $\boldsymbol\delta$ by $-\boldsymbol\delta$
leaves both $M$ and $Y$ unchanged.
The symmetry of the Gaussian factor errors therefore gives
\[
E(\boldsymbol\delta\mid M,Y,\mathbf C)=\mathbf0_p.
\]
For every square-integrable function $f$ of $(M,Y)$,
\[
\operatorname{Cov}\{R,f(M,Y)\mid\mathbf C\}
=P^\perp E\!\left[
f(M,Y)E(\boldsymbol\delta\mid M,Y,\mathbf C)
\mid\mathbf C
\right]
=\mathbf0_p.
\]
Therefore, the covariance restrictions examined by LRT, GSc,
PCov, and KCov all hold.

To check conditional independence, choose a component $j$
such that $(P^\perp\Theta\boldsymbol\alpha_X)_j\ne0$.
Gaussian symmetry gives
\[
\operatorname{Cov}(R_j^2,M\mid\mathbf C)
=\operatorname{Cov}\!\left\{
(P^\perp\boldsymbol\delta)_j^2,
(\boldsymbol\alpha_X^\top\boldsymbol\delta)^2
\right\}
=2\{(P^\perp\Theta\boldsymbol\alpha_X)_j\}^2>0.
\]
Hence $R\indep(M,Y)\mid\mathbf C$ fails, violating the
conditional independence restriction underlying KCI. Therefore, only KCI is expected to capture this violation.

\subsection{A violation not detected by any of the five tests}
\label{app:ss-invisible-direction}

Let the following Gaussian errors be mutually independent
and independent of $\mathbf C$:
\[
\begin{aligned}
\boldsymbol\eta
&\sim\mathcal N_d(\mathbf0_d,I_d),
&
\boldsymbol\delta
&\sim\mathcal N_p(\mathbf0_p,\Theta),\\
\varepsilon_M
&\sim\mathcal N(0,\sigma_M^2),
&
\varepsilon_Y
&\sim\mathcal N(0,\sigma_Y^2),
\end{aligned}
\]
where $\Theta$ is positive diagonal and
$\sigma_M^2,\sigma_Y^2>0$.
Consider
\[
\begin{aligned}
\mathbf X
&=\Gamma\mathbf C+\Lambda\mathbf L+\boldsymbol\delta,
&
\mathbf L
&=\Pi\mathbf C+\boldsymbol\eta,\\
M
&=\boldsymbol\alpha_L^\top\mathbf L
  +\boldsymbol\alpha_X^\top\mathbf X+\varepsilon_M,
&
Y&=\varepsilon_Y,
\end{aligned}
\]
with $\operatorname{rank}(\Lambda)=d$ and
\[
\boldsymbol\alpha_X=\Theta^{-1}\Lambda\mathbf b,
\quad
\mathbf b\in\mathbb R^d\setminus\{\mathbf0_d\}.
\]
The factor model and (E1) hold, and
\[
\operatorname{Cov}(R,M\mid\mathbf C)
=P^\perp\Theta\boldsymbol\alpha_X
=P^\perp\Lambda\mathbf b=\mathbf0_p,
\quad
\operatorname{Cov}(R,Y\mid\mathbf C)=\mathbf0_p.
\]
Conditional joint Gaussianity implies
$R\indep(M,Y)\mid\mathbf C$,
so both \maineqref{eq:projected-cov-restriction} and
\maineqref{eq:residual-product-restriction} hold for every
square-integrable $f$.
However,
\[
\operatorname{Cov}(\mathbf X,M\mid\mathbf L,\mathbf C)
=\Theta\boldsymbol\alpha_X
=\Lambda\mathbf b\ne\mathbf0_p.
\]
Therefore, $\mathbf X$ and $M$ are not independent given
$(\mathbf L,\mathbf C)$, and structural sufficiency fails.

\section{Simulation parameters and additional results for structural sufficiency testing}
\label{app:sim-params}

\subsection{Latent and covariate model}

We independently generate
$\mathbf C\sim\mathcal N(\mathbf0,I_3)$ and
$\boldsymbol\eta\sim\mathcal N(\mathbf0,I_3)$.
The latent exposure is generated as
\[
\mathbf L=\Pi\mathbf C+\boldsymbol\eta,
\quad
\Pi=
\begin{pmatrix}
0.3 & 0.2 & 0\\
0   & 0.3 & 0.2\\
0.2 & 0   & 0.3
\end{pmatrix}.
\]

\subsection{Linear factor model}

The observed exposures are generated as
\[
\mathbf X=\Gamma\mathbf C+\Lambda\mathbf L+\boldsymbol\delta.
\]
The matrix $\Gamma$ has entries $0.3$ in column 2 of
odd-numbered rows and column 3 of even-numbered rows, with all
remaining entries equal to zero. The loading matrix and factor
model error covariance are
\[
  \Lambda^\top
  =
  \begin{pmatrix}
    0.8&0.2&0.2&0.7&0.8&0.6&0.1&0.2&0.1&0.1&0.2\\
    0&0.8&0.2&0.1&0.2&0.2&0.7&0.8&0.6&0.1&0.2\\
    0&0&0.8&0.1&0.1&0.2&0.1&0.2&0.2&0.7&0.8
  \end{pmatrix}
\]
and
\[
  \Theta
  =
  \operatorname{diag}
  \left(
    0.36,\,0.32,\,0.28,\,0.49,\,0.31,\,0.56,\,
    0.49,\,0.28,\,0.59,\,0.49,\,0.28
  \right).
\]
The first three rows of $\Lambda$ form a lower triangular anchor
block with positive diagonal entries. The remaining observed
exposures load primarily on one latent exposure and have smaller
loadings on the other latent exposures. The idiosyncratic variances
are chosen as
\[
  \theta_j=1-\|\Lambda_{j\cdot}\|^2,
\]
so that each observed exposure has unit conditional variance:
\[
  \operatorname{Var}(\mathbf X\mid\mathbf C)
  =
  \Lambda\Lambda^\top+\Theta.
\]

\subsection{Mediator and outcome models}

The mediator and outcome are generated as
\[
\begin{aligned}
M
&=\boldsymbol\alpha_L^\top\mathbf L
+\boldsymbol\alpha_C^\top\mathbf C+\Delta_M+\varepsilon_M,\\
Y
&=\boldsymbol\beta_L^\top\mathbf L
+\boldsymbol\beta_C^\top\mathbf C+\beta_M M+\varepsilon_Y,
\end{aligned}
\]
where $\varepsilon_M$ and $\varepsilon_Y$ are independently
distributed as $\mathcal N(0,1)$. The parameter values are
\[
\boldsymbol\alpha_L=(1.2,0.8,0.6)^\top,
\quad
\boldsymbol\alpha_C=(0,0.5,-0.3)^\top,
\]
\[
\boldsymbol\beta_L=(1.0,0.6,0.4)^\top,
\quad
\boldsymbol\beta_C=(0,0.4,0.2)^\top,
\quad
\beta_M=0.8.
\]

\subsection{Violations}

Violations act through the off-factor score
\[
  u
  =
  \frac{\boldsymbol\alpha_X^\top\boldsymbol\delta}
       {(\boldsymbol\alpha_X^\top\Theta
          \boldsymbol\alpha_X)^{1/2}},
\]
where
\[
  \boldsymbol\alpha_X
  =
  (1,-1,1,-1,1,-1,1,-1,1,-1,1)^\top/\sqrt{11}.
\]
In the Gaussian design,
\[
  (\boldsymbol\alpha_X^\top\Theta
    \boldsymbol\alpha_X)^{1/2}
  =
  0.636,
  \quad
  \operatorname{Var}(u\mid\mathbf C)=1,
\]
and
\[
  \left\|
  P^\perp\Theta\boldsymbol\alpha_X
  \right\|
  =
  0.417>0,
\]
so that $u$ remains associated with the projected residual.

The explicit forms of the violations are
\begin{align*}
  \text{linear:}\quad
  &\Delta_M=\theta u,
\\
  \text{variance:}\quad
  &\varepsilon_M\longmapsto(1+\theta u)\varepsilon_M,
  \quad \Delta_M=0,
\\
  \text{quadratic:}\quad
  &\Delta_M
  =
  \theta\frac{u^2-1}{\sqrt{2}},
\\
  \text{linear-variance mixture:}\quad
  &\Delta_M=\theta(1-\omega)u,
  \quad
  \varepsilon_M
  \longmapsto
  (1+\theta\omega u)\varepsilon_M,
\\
  \text{linear-quadratic mixture:}\quad
  &\Delta_M
  =
  \theta
  \left\{
    (1-\omega)u
    +
    \omega\frac{u^2-1}{\sqrt{2}}
  \right\}.
\end{align*}

\subsection{Error conditions}

In the heteroscedastic case (N2), let
$\boldsymbol\delta_i^{(0)}\sim\mathcal N(\mathbf0,\Theta)$
independently of $(\mathbf L_i,\mathbf C_i)$ and define
\[
\boldsymbol\delta_i=g_i\boldsymbol\delta_i^{(0)},
\quad
g_i=\{(1-\tau)+\tau\eta_{i1}^2\}^{1/2}.
\]
Because $\mathbb E(\eta_{i1}^2\mid\mathbf C_i)=1$,
we have $\mathbb E(g_i^2\mid\mathbf C_i)=1$ and hence
\[
\mathbb E(\boldsymbol\delta_i\mid\mathbf L_i,\mathbf C_i)
=\mathbf0,
\quad
\operatorname{Var}(\boldsymbol\delta_i\mid\mathbf C_i)=\Theta,
\]
whereas
\[
\operatorname{Var}(\boldsymbol\delta_i\mid\mathbf L_i,\mathbf C_i)
=g_i^2\Theta
\]
depends on $L_{i1}$ given $\mathbf C_i$ through
$\eta_{i1}=L_{i1}-(\Pi\mathbf C_i)_1$ when $\tau>0$.
Condition (E1) holds, whereas condition (E$\infty$) fails
for $\tau>0$.

For the invisible violation, let
\[
  \mathbf v=\Theta^{-1}\Lambda\mathbf b,
  \quad
  \mathbf b=(b_1,0,\ldots,0)^\top,
\]
with $b_1>0$ chosen so that $\mathbf v^\top\Theta\mathbf v=1$, and replace the mediator error by
\[
  \varepsilon_M
  \longmapsto
  \kappa_{\mathrm{inv}}\,
  \boldsymbol\delta^\top\mathbf v
  +
  \sqrt{1-\kappa_{\mathrm{inv}}^2}\,
  \varepsilon_M.
\]
This is the violation in Appendix~\ref{app:ss-invisible-direction} with $\boldsymbol\alpha_X=\kappa_{\mathrm{inv}}\mathbf v$. Because
$\mathbf v\in\operatorname{col}(\Theta^{-1}\Lambda)$,
\[
  P^\perp\Theta\mathbf v=\mathbf0_p,
\]
so this violation leaves no observable signal after projection.

\subsection{Effect sizes}

The effect-size grids are chosen so that the resulting power curves
contain intermediate rejection rates rather than being concentrated
near zero or one. Table~\ref{tab:grids} gives the grids used in the
simulations. The null, heteroscedasticity, and power simulations use
$n\in\{250,500,1000\}$, and the invisible violation simulations use
$n\in\{250,500\}$.

\begin{table}[h]
\centering
\caption{Effect-size grids used in the structural sufficiency testing
simulations.}
\label{tab:grids}
\begin{tabular}{@{}ll@{}}
\toprule
Setting & Grid\\
\midrule
Linear ($\theta$)
& $0.2,\ 0.35,\ 0.5,\ 0.75,\ 1$\\
Variance ($\theta$)
& $0.25,\ 0.5,\ 0.75,\ 1,\ 1.5$\\
Quadratic ($\theta$)
& $1,\ 2,\ 3,\ 4,\ 5$\\
Mixture weight ($\omega$, at $\theta=1$)
& $0,\ 0.5,\ 1$\\
Heteroscedasticity ($\tau$)
& $0,\ 0.25,\ 0.5,\ 1$\\
Invisible coupling ($\kappa_{\mathrm{inv}}$)
& $0,\ 0.25,\ 0.5$\\
\bottomrule
\end{tabular}
\end{table}

\subsection{Structural sufficiency violations}
We introduce violations of structural sufficiency so that the mediator directly depends on the observed exposures beyond the latent factors. We impose such dependence through an off-factor score
\[
  u=\frac{\boldsymbol\alpha_X^\top\boldsymbol\delta}
         {(\boldsymbol\alpha_X^\top\Theta\,\boldsymbol\alpha_X)^{1/2}},
\]
a standardized linear combination of the factor model errors. The direction $\boldsymbol\alpha_X$ is chosen to be detectable, i.e., $P^\perp\Theta\,\boldsymbol\alpha_X\neq 0$, except in the case designed specifically for invisible violation.
The forms of $\Delta_M$ differ in the lowest moment of $(M,Y)$ at which the violation appears, which is what separates the observable restrictions in Theorems~\mainref{thm:mean-cov-restriction} and~\mainref{thm:ci-restriction}. 

\begin{table}[t]
\centering
\caption{Structural sufficiency violations, the lowest restriction each breaks, and the tests that detect it. LRT, Gaussian likelihood ratio test; GSc, Gaussian score test; PCov, projected covariance test; KCov, kernel covariance test; KCI, kernel conditional independence test.}
\label{tab:violations}
{\small
\begin{tabular}{@{}l l l l@{}}
\toprule
Violation & $\Delta_M$ & Restriction broken & Detected by \\
\midrule
Linear (V1) & $\theta u$ & covariance & LRT, GSc, PCov, KCov, KCI \\[2pt]
Variance (V2)$^{\dagger}$
& & $(M,Y)$-function covariance & KCov, KCI \\[2pt]
Quadratic (V3) & $\theta(u^2-1)/\sqrt2$ & cond.\ independence & KCI\\[2pt]
Invisible & $\boldsymbol\alpha_X\in\operatorname{col}(\Theta^{-1}\Lambda)$ & none  & none \\
\bottomrule
\end{tabular}}

\smallskip
{\footnotesize $^{\dagger}$ the variance form replaces $\varepsilon_M$ by
$(1+\theta u)\varepsilon_M$, so $\operatorname{Cov}(R,M\mid\mathbf C)=0$ while a higher moment of $M$ depends on $u$.
}
\end{table}
The violations are designed to differ in two aspects, with
Table~\ref{tab:violations} providing a summary. The first is whether they violate the covariance restrictions
in Theorem~\mainref{thm:mean-cov-restriction}. In the Gaussian design, the linear (V1)
and variance (V2) violations break these restrictions, whereas
the quadratic violation (V3) preserves them by sign symmetry
and breaks the conditional independence restriction in
Theorem~\mainref{thm:ci-restriction}. The second aspect, within the covariance case, is the lowest-order function of $(M,Y)$ needed to expose the dependence, which separates the projected covariance test (linear $f$) from the kernel covariance test (nonlinear $f$). The quadratic violation leaves the covariance restriction unchanged and therefore falls to the kernel conditional independence test alone. The invisible violation aligns $\boldsymbol\alpha_X$ with
$\operatorname{col}(\Theta^{-1}\Lambda)$, for which
$P^\perp\Theta\boldsymbol\alpha_X=0$, so that it violates structural sufficiency but leaves no observable trace. Additionally, as a real violation does not have to be purely of one kind, we also generate violations that combine two forms in proportions set by a weight $\omega\in[0,1]$, so that at $\omega=0$ the violation is the linear form, at $\omega=1$ it is the variance form (and, in a second combination, the quadratic form), with intermediate values mixing the two.

\subsection{Implementation details}
\label{app:sim-implementation}

LRT and GSc use maximum likelihood fits implemented in the R package \texttt{lavaan} \citep{rosseel2012lavaan}. All procedures adjust the observed exposures for an intercept and $\mathbf C$ using OLS. For PCov, KCov, and KCI, the loading space is estimated by weighted least squares factor analysis with identity weights. PCov also uses OLS to adjust $M$ and $Y$. The corrected procedures account for the first-order contribution from loading space estimation (Appendix~\ref{app:pcov-if}). The oracle comparisons use the true loading matrix, while the naive comparisons use the estimated loading matrix with this correction omitted.

The kernel procedures use Gaussian kernels of the form
\[
  k_\sigma(\mathbf z,\mathbf z')
  =
  \exp
  \left\{
    -\frac{\|\mathbf z-\mathbf z'\|^2}{2\sigma^2}
  \right\}.
\]
The covariate kernel is applied to $\mathbf C$ on its generated
scale. The $(M,Y)$ kernel is applied to
$\mathbf V=(M,Y)^\top$ after each component is centred by its
sample mean and divided by its sample standard deviation.
For each of these two kernels, the bandwidth is the median of
the positive pairwise Euclidean distances in the corresponding
space.

Let $K_{\mathbf C}$ denote the covariate Gram matrix.
Kernel ridge regression uses the residual matrix
\[
  B(\lambda)
  =
  \lambda
  \left(
    K_{\mathbf C}+\lambda I_n
  \right)^{-1}.
\]
For a feature Gram matrix $K$, conditional centring gives
$B(\lambda)KB(\lambda)^\top$.
For both KCov and KCI, the ridge parameter for the $(M,Y)$ features is selected
within each replication from
\[
  \left\{
    10^{-6+7j/24}:j=0,\ldots,24
  \right\}
\]
by minimizing the mean squared leave one out prediction error
averaged over the mediator and outcome on their generated scales.
The resulting regression weights are used to centre the $(M,Y)$
features.

For KCI, the exposure ridge parameter $\lambda_{\mathbf R}$ and
exposure kernel bandwidth $s_\kappa$ are selected using independent
pilot simulations from the Gaussian structural sufficiency null.
Each pilot replication uses the same exposure adjustment and
loading space estimator as the simulation study. The exposure
ridge parameter is selected from the same grid by minimizing
the mean squared leave one out prediction error for the projected
exposure residuals, and the bandwidth is their median positive
pairwise distance. For each sample size, we retain the modal
ridge parameter and median bandwidth across pilot replications.
Every pilot replication selects $\lambda_{\mathbf R}=10$.
Table~\ref{tab:sim-kci-tuning} gives the resulting constants.

\begin{table}[t]
\centering
\caption{KCI exposure tuning parameters selected from independent
Gaussian null pilot simulations.}
\label{tab:sim-kci-tuning}
\begin{tabular}{@{}rrrr@{}}
\toprule
$n$ & Pilot replications & $\lambda_{\mathbf R}$ & $s_\kappa$\\
\midrule
250  & 200 & 10 & 2.419\\
500  & 100 & 10 & 2.444\\
1000 & 50  & 10 & 2.451\\
\bottomrule
\end{tabular}
\end{table}

These constants are fixed across all scenarios and loading space
comparisons at the corresponding sample size. Conditional on the
pilot results, the exposure smoothing matrix depends only on
$\mathbf C$, as required by the loading space correction in
Appendix~\ref{app:kci}. The same $s_\kappa$ is used in the exposure
kernel and all its derivative terms in that correction.

Section~\mainref{sec:testing} estimates the KCov and KCI reference weights by the positive eigenvalues of $n^{-1}\widehat G$. In our implementation, $\widehat G$ is first doubly centred, which removes the sample mean of the influence contributions, and is divided by $n-1$ instead of $n$. Both changes are asymptotically negligible because the influence contributions have mean zero under $H_0$. Eigenvalues no greater than $10^{-12}$ are discarded. Upper tail probabilities of the resulting weighted chi-squared distribution are evaluated using Imhof's method
\citep{imhof1961computing}, implemented by the R function \texttt{CompQuadForm::imhof} \citep{duchesne2010computing}.

\subsection{Level calibration of power}
\label{app:sim-calibration}

For each test $t$ and sample size $n$, let
\[
  p^{(0)}_{t,n,1},
  \ldots,
  p^{(0)}_{t,n,5000}
\]
denote the $p$-values obtained under the null of joint normality and structural sufficiency. We define the calibrated cutoff $\widehat a_{t,n}$ as their empirical fifth percentile and reject an alternative replicate when
\[
  p^{(1)}_{t,n,b}
  \leq
  \widehat a_{t,n}.
\]
This places the power comparisons at the same empirical $5\%$ null rejection rate. Table~\ref{tab:sim-calibration-cutoffs} reports the cutoffs.

\begin{table}[t]
\centering
\caption{Test and sample size specific $p$-value cutoffs used to compute level-calibrated power.}
\label{tab:sim-calibration-cutoffs}
\begin{tabular}{@{}lccc@{}}
\toprule
Test & $n=250$ & $n=500$ & $n=1000$\\
\midrule
LRT  & 0.0408 & 0.0393 & 0.0533\\
GSc  & 0.0481 & 0.0426 & 0.0536\\
PCov & 0.0548 & 0.0468 & 0.0523\\
KCov & 0.0509 & 0.0542 & 0.0480\\
KCI  & 0.0561 & 0.0592 & 0.0509\\
\bottomrule
\end{tabular}
\end{table}

For LRT, GSc, and PCov, whose reference distributions are fixed across replications, calibration on the $p$-value scale is equivalent to using the corresponding empirical critical value for the test statistic. For KCov and KCI, the estimated weights in the weighted chi-squared reference distribution vary across replications. Calibrating their $p$-values retains this replicate-specific reference adjustment, whereas applying a common cutoff directly to their raw statistics would discard it.

The Wilson intervals reported for calibrated rejection rates are calculated from the resulting binary rejection indicators and condition on the estimated cutoffs. They quantify Monte Carlo variation in the alternative simulations.

\subsection{Loading-space correction and type I error control}
\label{app:sim-loading-correction}

\begin{figure}[t]
\centering
\includegraphics[width=\textwidth]{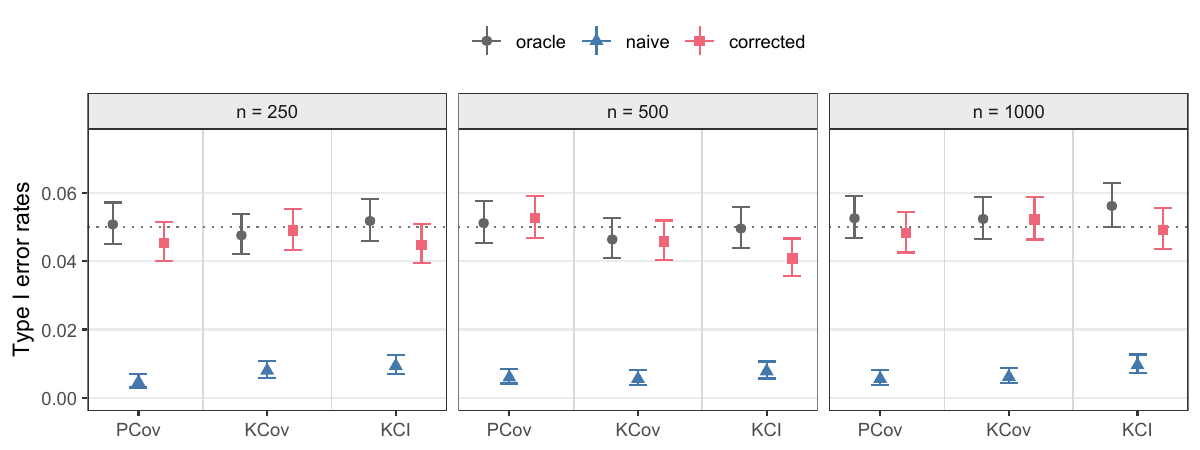}
\caption{Empirical type I error rates of oracle, naive, and corrected
versions of PCov, KCov, and KCI under the Gaussian benchmark (N1).
Oracle uses the true loading space; naive treats the estimated
loading space as fixed; corrected accounts for its estimation. Error bars indicate $95\%$ Wilson
confidence intervals based on 5000 replications per setting.
Dotted lines indicate the nominal $5\%$ level.
PCov, projected covariance test; KCov, kernel covariance test;
KCI, kernel conditional independence test.}
\label{fig:sim-a0-correction}
\end{figure}

Figure~\ref{fig:sim-a0-correction} illustrates the importance of
accounting for loading-space estimation in controlling type I error
rates for PCov, KCov, and KCI under the Gaussian benchmark (N1).
The naive versions are severely conservative, with rejection rates
of only $0.46\%$--$0.96\%$ across the three sample sizes.
The loading-space correction substantially reduces this conservatism:
the corrected versions have rejection rates of $4.08\%$--$5.26\%$,
close to those of the oracle versions.

\subsection{Power against three pure violations}

\begin{figure}[t]
\centering
\includegraphics[width=\textwidth]{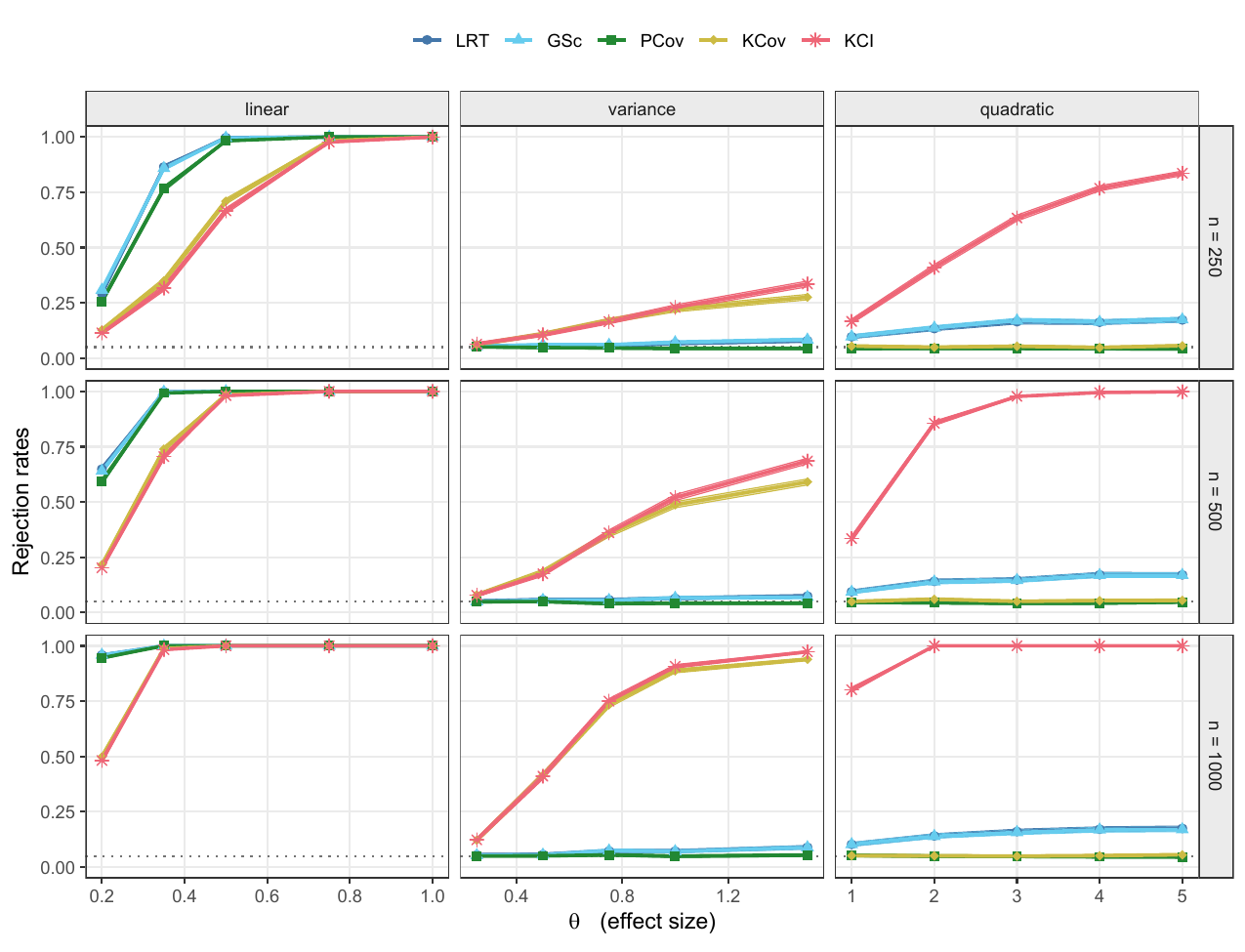}
\caption{Level-calibrated power against the linear (V1), variance (V2), and quadratic (V3) violations (columns) at $n=250, 500, 1000$ (rows), by test and effect size $\theta$. Shaded bands indicate $95\%$ Wilson confidence intervals based on 5000 replications. Dotted lines indicate the $5\%$ target level.}
\label{fig:sim-a1}
\end{figure}

Figure~\ref{fig:sim-a1} reports power against the three violations at $n\in\{250,500,1000\}$. Which test detects which violation is stable across sample sizes and follows what each test examines.

The linear violation (V1) changes the covariance between the projected residual and the mediator, and all five tests detect it, with power rising to one. The variance violation (V2) leaves this covariance unchanged but changes the covariance between the projected residual and the squared mediator. Therefore, the two kernel tests detect it, while the projected covariance test does not and remains at its nominal level at every effect size and sample size. The quadratic violation (V3) leaves the covariance between the projected residual and every function of $(M,Y)$ unchanged, and only the kernel conditional independence test is sensitive to it.

Against the linear violation, the likelihood ratio, score, and projected covariance tests need a smaller effect than the kernel tests to reach a given power, as the kernel tests allocate their power to detecting alternatives that the others cannot.

The likelihood ratio and score tests rise modestly against the variance and quadratic violations, to about $0.10$ and $0.20$, respectively. This is not detection power, since neither violation breaks the covariance restriction these tests assess. Instead, it is size inflation arising from the non-Gaussianity the violations introduce, and it does
not grow with the sample size, with the rejection rate at the largest effect size essentially unchanged from $n=250$ to $n=1000$.

\subsection{Power against mixed violations}
\label{app:sim-mixed}

\begin{figure}[t]
\centering
\includegraphics[width=\textwidth]{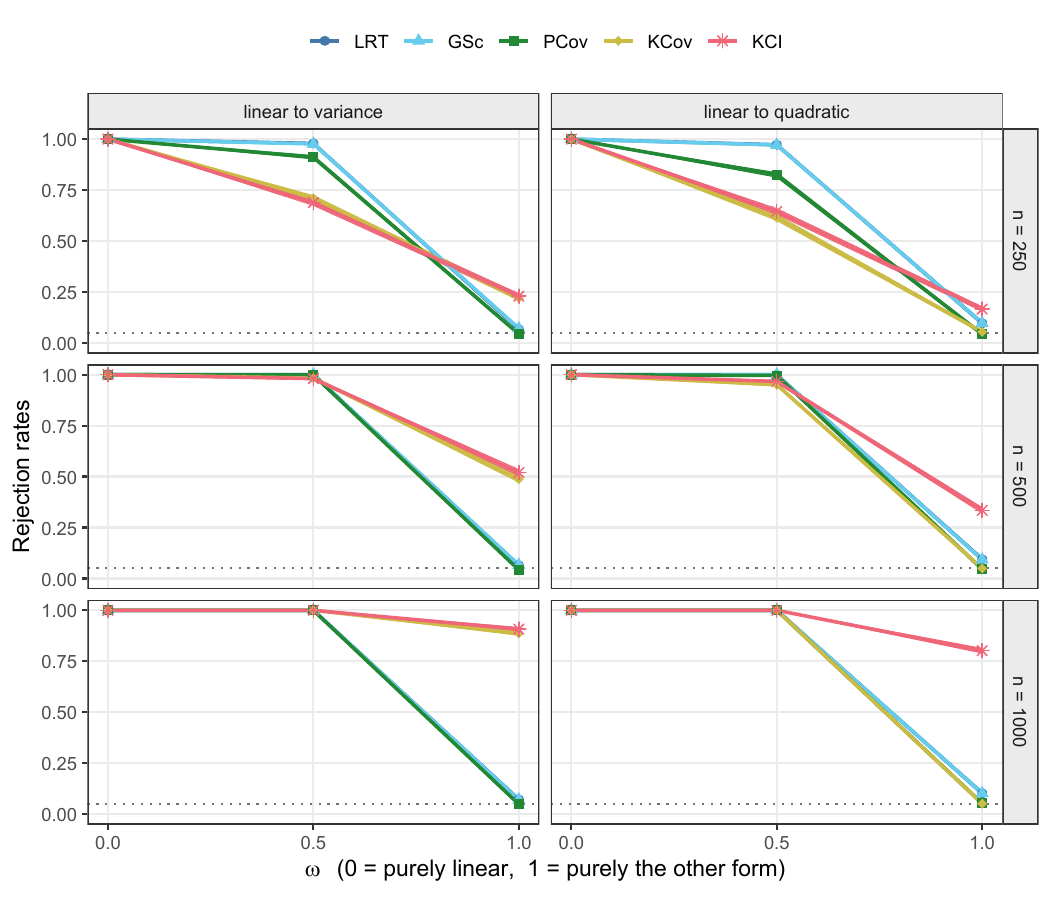}
\caption{Level-calibrated power for linear-variance mixtures
(left) and linear-quadratic mixtures (right), with $\theta=1$
and $\omega\in\{0,0.5,1\}$. The mixture weight $\omega=0$
corresponds to the linear violation (V1), whereas $\omega=1$
corresponds to the variance (V2) or quadratic (V3) violation.
Rows correspond to $n=250,500,1000$.
Power is calibrated using test- and sample-size-specific
Gaussian-null $p$-value cutoffs.
Shaded bands indicate $95\%$ Wilson confidence intervals
based on 5000 replications, conditional on the estimated cutoffs.
Dotted lines indicate the $5\%$ target level.
LRT, Gaussian likelihood ratio test; GSc, Gaussian score test;
PCov, projected covariance test; KCov, kernel covariance test;
KCI, kernel conditional independence test.}
\label{fig:sim-dials}
\end{figure}

Figure~\ref{fig:sim-dials} shows level-calibrated power for the
linear-variance and linear-quadratic mixtures at $\theta=1$.
When $\omega=0.5$, all five tests have power of at least $95.10\%$
at $n=500$ in both mixtures.
When the linear component is removed at $\omega=1$, however,
LRT, GSc, and PCov lose power in both settings.

For the linear-variance mixture, KCov and KCI remain sensitive
to the variance component. At $n=500$ and $\omega=1$, their power
is $48.74\%$ and $52.00\%$, respectively, compared with rejection
rates of $4.22\%$--$6.58\%$ for LRT, GSc, and PCov.
In contrast, KCov also loses power when the remaining component
is quadratic: at the same sample size and mixture weight, its
rejection rate is $4.96\%$, compared with $33.44\%$ for KCI.
This difference is consistent with the quadratic violation
preserving the covariance restrictions assessed by KCov but
violating the conditional independence restriction assessed by KCI.

\subsection{Power against an undetectable violation}

\begin{figure}[t]
\centering
\includegraphics[width=0.95\textwidth]
{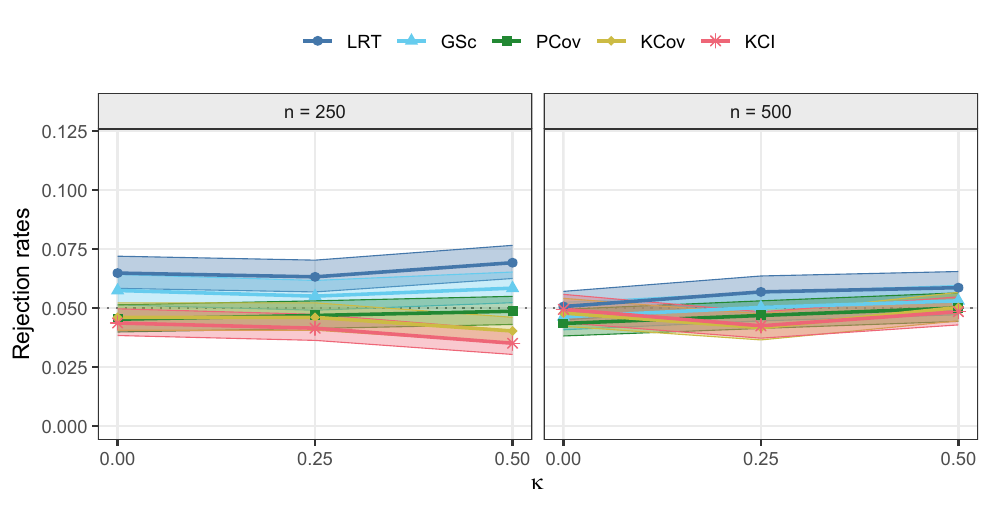}
\caption{Rejection rates under the invisible violation as the coupling strength $\kappa_{\mathrm{inv}}$ increases, by test and sample size. Shaded bands indicate $95\%$ Wilson confidence intervals based on 5000 replications. Dotted lines indicate the nominal level.}
\label{fig:sim-miss}
\end{figure}

The invisible violation illustrates a fundamental limit of what these tests can detect. Its dependence acts in a direction that the projection cannot separate from the loading space. Specifically, its coefficient lies in
$\operatorname{col}(\Theta^{-1}\Lambda)$, so that $P^\perp\Theta\mathbf v=\mathbf0_p$. As shown in Figure~\ref{fig:sim-miss}, none of the five tests gains power as $\kappa_{\mathrm{inv}}$ increases, and their rejection rates remain close to the nominal level throughout.

This demonstrates the limitation described in
Appendix~\ref{app:ss-invisible-direction}. A nonrejection is not evidence that structural sufficiency holds: for a violation in this direction, nothing remains after projection for these tests to detect.

\subsection{Sensitivity to choice of residualization model}
\label{app:sim-residualisation}

\subsubsection{Study design}

We compare linear and Gaussian-kernel residualization for
PCov, KCov, and KCI with all three covariates included. We use the Gaussian simulation design specified above and vary the covariate terms in the mediator and outcome models. With $\mathbf L$ and $u$ as defined above, the mediator and outcome follow
\[
\begin{aligned}
M
&=\boldsymbol\alpha_L^\top\mathbf L
+g_M(\mathbf C)+\theta u+\varepsilon_M,\\
Y
&=\boldsymbol\beta_L^\top\mathbf L
+\beta_M M+g_Y(\mathbf C)+\varepsilon_Y.
\end{aligned}
\]
The linear covariate case uses the same
$g_M(\mathbf C)=0.5C_2-0.3C_3$ and
$g_Y(\mathbf C)=0.4C_2+0.2C_3$ as in the main simulation studies.
For the nonlinear case, define
\[
\begin{aligned}
  h_1(\mathbf C)
  &=
  \frac{C_1^2-1}{\sqrt{2}},\\
  h_2(\mathbf C)
  &=
  \frac{\sin(C_2)-e^{-1/2}C_2}
       {\{(1-e^{-2})/2-e^{-1}\}^{1/2}},\\
  h_3(\mathbf C)
  &=
  C_1C_3.
\end{aligned}
\]
Under the Gaussian covariate distribution, these functions have
mean zero and unit variance, are pairwise uncorrelated, and are
uncorrelated with each component of $\mathbf C$. We set
\[
\begin{aligned}
  g_M(\mathbf C)
  &=
  0.767h_1(\mathbf C)
  +
  0.126h_2(\mathbf C)
  -
  0.108h_3(\mathbf C),\\
  g_Y(\mathbf C)
  &=
  0.731h_1(\mathbf C)
  -
  0.214h_2(\mathbf C)
  +
  0.143h_3(\mathbf C).
\end{aligned}
\]
The coefficients, to three decimal places, are chosen
so that both cases have
\[
  \operatorname{Var}
  \begin{pmatrix}
    \mathbb E(M\mid\mathbf C)\\
    \mathbb E(Y\mid\mathbf C)
  \end{pmatrix}
  =
  \begin{pmatrix}
    1.19 & 1.92\\
    1.92 & 3.25
  \end{pmatrix}.
\]
Consequently, the variances and covariance of the conditional means of $M$ and $Y$ are matched across the two cases.

We use $\theta=0$ under structural sufficiency and
$\theta\in\{0.20,0.35,0.50\}$ for the linear violation. We use 5000 replications for each setting and sample size $n\in\{250,500,1000\}$.

\subsubsection{Residualization and test performance}

We compare two adjustment methods, linear and Gaussian
KRR. For PCov, linear uses OLS for the conditional means of
$M$ and $Y$. For KCov and KCI, it uses ridge regression with a
linear covariate kernel for the conditional feature means.
Gaussian KRR uses a Gaussian covariate kernel for the
corresponding regressions. For KCI, the comparison includes both
the exposure and $(M,Y)$ conditional feature means. The feature
kernels remain Gaussian under both adjustment methods.

All procedures adjust $\mathbf X$ by componentwise OLS with an
intercept and use the estimated loading space with its correction.
The linear covariate kernel uses inner products of the sample
standardized covariates augmented by an intercept. Gaussian
kernel specifications, $(M,Y)$ ridge selection, loading
estimation, and Imhof calculations follow
Appendix~\ref{app:sim-implementation}. Both adjustment methods use
the same fixed KCI exposure ridge parameter and kernel bandwidth
at each sample size.

With all three covariates included, null rejection rates are
calculated using $p\leq0.05$. For power, the empirical fifth
percentile of the matching null $p$ values is estimated
separately for each test, adjustment method, sample size, and
covariate case, following the calibration approach in
Appendix~\ref{app:sim-calibration}.

Figure~\ref{fig:sim-residualisation-size} shows little change in
null rejection rates between adjustment methods. PCov and KCov
remain close to the nominal level in both covariate cases. This is consistent with the simulation design as exposure adjustment is correctly specified in both covariate cases. Under the Gaussian homoscedastic null, the population residual $\mathbf R^*=P^\perp\boldsymbol\delta$ is independent of $(\mathbf C,M,Y)$. Consequently, covariate effects remaining after adjustment of $M$ and $Y$ do not generate a population signal in the tested moments.

\begin{figure}[t]
\centering
\includegraphics[width=\textwidth]
{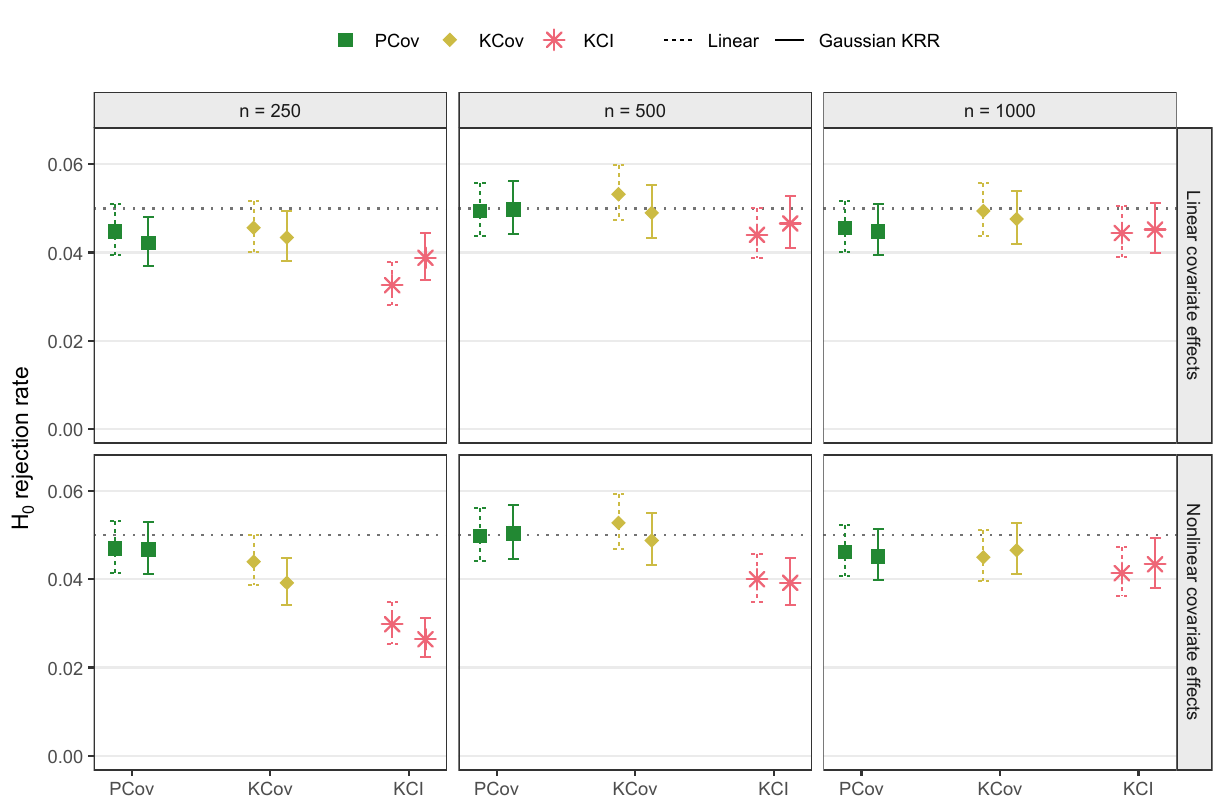}
\caption{Null rejection rates with all three covariates included,
under linear (top) and nonlinear (bottom) covariate
effects. Columns correspond to sample size. Linear denotes OLS
adjustment for PCov and ridge regression with a linear covariate
kernel for KCov and KCI; Gaussian KRR uses a Gaussian covariate
kernel. Error bars are $95\%$ Wilson intervals based on 5000 replications, and dotted lines indicate the nominal level.}
\label{fig:sim-residualisation-size}
\end{figure}

\begin{figure}[t]
\centering
\includegraphics[width=\textwidth]
{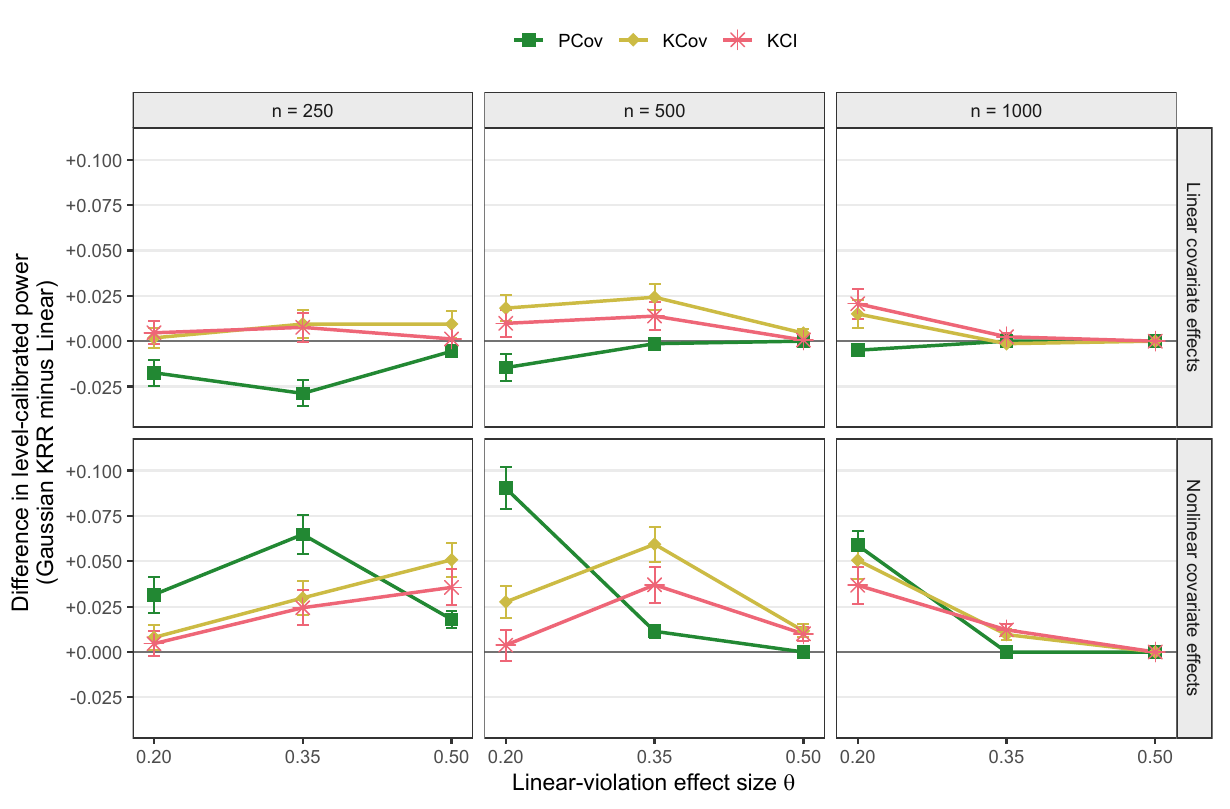}
\caption{Difference in level-calibrated power, Gaussian KRR
minus linear adjustment, against the linear violation.
Rows correspond to linear and nonlinear covariate effects,
and columns to sample size. Calibration uses the matching
full-adjustment null separately for each test, adjustment
method, sample size, and covariate case. Error bars are
approximate $95\%$ Monte Carlo intervals based on 5000 paired
rejection indicators, treating the estimated cutoffs as fixed.
The horizontal line indicates zero difference.}
\label{fig:sim-residualisation-power}
\end{figure}

Figure~\ref{fig:sim-residualisation-power} reports the difference
in calibrated power between Gaussian KRR and linear adjustment.
Let $D_b$ be the Gaussian KRR rejection indicator minus the
linear rejection indicator in replication $b$. The estimated
gain is $\overline D$, with approximate $95\%$ Monte Carlo
interval
\[
  \overline D
  \ \pm\
  1.96\,\frac{s_D}{\sqrt{5000}},
\]
where $s_D$ is the sample standard deviation of the paired
differences. These intervals treat the estimated calibration
cutoffs as fixed.

Under linear covariate effects, power differences are small. Under nonlinear
covariate effects, Gaussian KRR yields larger gains, reaching $9.02$, $5.94$, and $3.70$ percentage points for PCov, KCov, and KCI, respectively. For example, at $n=500$ and $\theta=0.20$, PCov power increases from $47.64\%$ to $56.66\%$. Differences diminish when both adjustment methods approach power one.

\subsection{Sensitivity to covariate omission}
\label{app:sim-adjustment-set}

\begin{figure}[t]
\centering
\includegraphics[width=\textwidth]{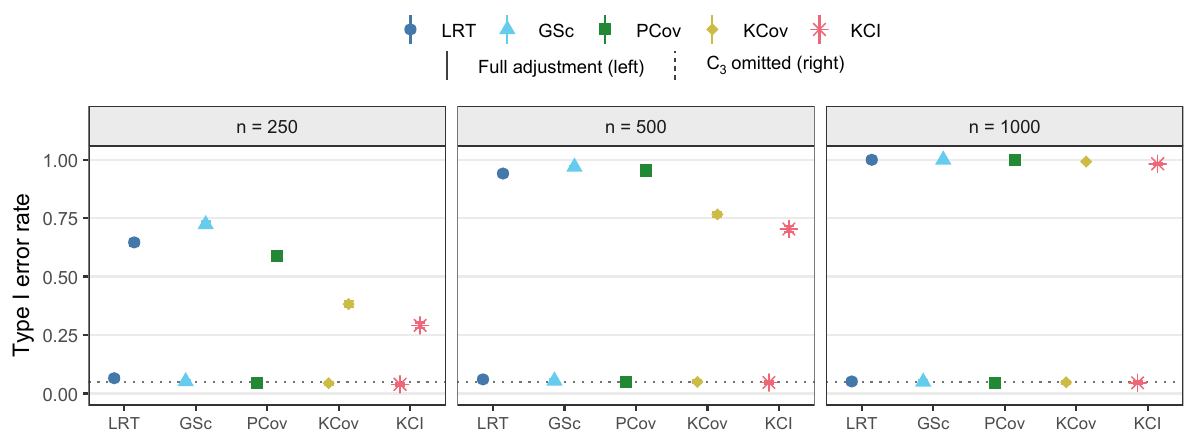}
\caption{Empirical type I error rates with full adjustment for
$(C_1,C_2,C_3)$ and with $C_3$ omitted. Data are generated
under structural sufficiency conditional on $(C_1,C_2,C_3)$,
using the Gaussian benchmark (N1) at $\theta=0$.
For each test, the left point denotes full adjustment and
the right point denotes omission. Columns correspond to
sample size. All five tests use their main-simulation
implementations. Error bars are $95\%$ Wilson intervals
based on 5000 replications. Dotted horizontal lines mark the nominal level.}
\label{fig:sim-covariate-omission}
\end{figure}

We examine how omitting a relevant covariate affects the five tests. Data are generated under structural sufficiency conditional on $(C_1,C_2,C_3)$, using the Gaussian benchmark (N1) with linear covariate effects and $\theta=0$. For each of 5000 replications at $n=250,500,1000$, we compare full adjustment for $(C_1,C_2,C_3)$ with adjustment for $(C_1,C_2)$. All fitting and adjustment steps are repeated using the specified covariate set, with the test implementations and tuning settings from the main simulations.

Omitting $C_3$ substantially inflates empirical type I error
for all five tests (Figure~\ref{fig:sim-covariate-omission}).
At $n=250$, the rates range from $29.12\%$ to $72.34\%$;
at $n=1000$, they range from $98.28\%$ to $100\%$.
Because $C_3$ affects the observed exposures as well as the mediator and outcome,
its omission leaves covariate-induced associations that lead
to rejection even though structural sufficiency holds
conditional on the full covariate set.

\section{Additional details for estimation}
\label{app:estimation}

\subsection{Identification of the latent coordinates and the mediation coefficients}

Section~\mainref{subsec:estimation-identification} imposes a prespecified zero pattern on $\Lambda$ satisfying the orthogonal factor identification condition discussed by \citet{cui2026identifiability}. After a prespecified ordering of the latent factors, let
\[
  \mathcal Z_r
  =\left\{j\in\{1,\ldots,p\}:\lambda_{jr}=0\text{ is imposed}\right\},
  \quad r=2,\ldots,d.
\]
The condition requires
\[
  |\mathcal Z_r|=r-1,
  \quad
  \operatorname{rank}\left\{\Lambda_{\mathcal Z_r,\,1:(r-1)}\right\}=r-1,
  \quad r=2,\ldots,d.
\]
The lower triangular restriction in Section~\mainref{subsec:estimation-identification} is the special case in which $\mathcal Z_r$ contains the first $r-1$ rows of the $d\times d$ submatrix.

Given $\Lambda$, the exposure-mediator and exposure-outcome covariances satisfy
\[
\Sigma^*_{XM}=\Lambda\boldsymbol\alpha_L,
\quad
\Sigma^*_{XY}
=\Lambda(\boldsymbol\beta_L+\beta_M\boldsymbol\alpha_L).
\]
With $\Lambda$ identified and $\operatorname{rank}(\Lambda)=d$,
\[
\boldsymbol\alpha_L
=(\Lambda^\top\Lambda)^{-1}\Lambda^\top\Sigma^*_{XM},
\quad
\boldsymbol\beta_L+\beta_M\boldsymbol\alpha_L
=(\Lambda^\top\Lambda)^{-1}\Lambda^\top\Sigma^*_{XY}.
\]
The mediator and outcome residual models also give
\[
\sigma^*_{MM}
=\boldsymbol\alpha_L^\top\boldsymbol\alpha_L+\sigma_M^2,
\]
\[
\sigma^*_{MY}
=\boldsymbol\alpha_L^\top\boldsymbol\beta_L
+\beta_M\sigma^*_{MM}
=\boldsymbol\alpha_L^\top
(\boldsymbol\beta_L+\beta_M\boldsymbol\alpha_L)
+\beta_M\sigma_M^2.
\]
Solving these equations gives
\[
\beta_M
=
\frac{
\sigma^*_{MY}
-\boldsymbol\alpha_L^\top
(\Lambda^\top\Lambda)^{-1}\Lambda^\top\Sigma^*_{XY}
}{
\sigma^*_{MM}
-\boldsymbol\alpha_L^\top\boldsymbol\alpha_L
},
\]
\[
\boldsymbol\beta_L
=(\Lambda^\top\Lambda)^{-1}\Lambda^\top\Sigma^*_{XY}
-\beta_M\boldsymbol\alpha_L.
\]
The denominator in the expression for $\beta_M$ is
$\sigma_M^2>0$.
These expressions identify the coefficients determining
the effects in \maineqref{eq:estimation-effects} without
separately identifying $\Pi$ and $\Gamma$.

\subsection{Naive two-stage estimation}
\label{app:naive-bias}
\mbox{}\\

\textbf{Exposure likelihood and factor scores.}
Applying the profiling calculation in
Appendix~\ref{app:gaussian-profile} to the exposure variables
gives the OLS residuals $\widehat{\mathbf X}_i^*$ and
\[
S^*_{XX}
=\frac1n\sum_{i=1}^n
\widehat{\mathbf X}_i^*
\widehat{\mathbf X}_i^{*\top}.
\]
The profiled exposure marginal log-likelihood is
\[
\ell_{X,n}^{\mathrm{PL}}(\Lambda,\Theta)
=-\frac n2\left[
\log|\Lambda\Lambda^\top+\Theta|
+\operatorname{tr}\{S^*_{XX}
(\Lambda\Lambda^\top+\Theta)^{-1}\}
\right]+\mathrm{constant}.
\]
The first-stage estimates maximize this expression subject
to the loading restrictions in
Section~\mainref{subsec:estimation-identification}.

At the population parameters, the Gaussian exposure model gives
\[
\operatorname{Cov}(\boldsymbol\eta_i,\mathbf X_i^*)
=\Lambda^\top,
\quad
\operatorname{Var}(\mathbf X_i^*)=\Sigma^*_{XX}.
\]
The conditional mean and covariance of $\boldsymbol\eta_i$ are
\[
\widetilde{\boldsymbol\eta}_i
=E(\boldsymbol\eta_i\mid\mathbf X_i,\mathbf C_i)
=\Lambda^\top(\Sigma^*_{XX})^{-1}\mathbf X_i^*,
\]
\[
V_\eta
=\operatorname{Var}(\boldsymbol\eta_i\mid\mathbf X_i,\mathbf C_i)
=I_d-\Lambda^\top(\Sigma^*_{XX})^{-1}\Lambda.
\]
Replacing the parameters and conditional means by their estimates gives
\[
\widehat{\boldsymbol\eta}_i
=\widehat\Lambda^\top
(\widehat\Lambda\widehat\Lambda^\top+\widehat\Theta)^{-1}
\widehat{\mathbf X}_i^*.
\]

\textbf{Second-stage regressions.}
Write $\mathbf d_i=(1,\mathbf C_i^\top)^\top$, as in
Appendix~\ref{app:gaussian-profile}.
The OLS exposure residuals satisfy
$\sum_i\mathbf d_i\widehat{\mathbf X}_i^{*\top}=\mathbf0$,
so
\[
\sum_{i=1}^n\mathbf d_i\widehat{\boldsymbol\eta}_i^\top
=
\left(\sum_{i=1}^n
\mathbf d_i\widehat{\mathbf X}_i^{*\top}\right)
(\widehat\Lambda\widehat\Lambda^\top+\widehat\Theta)^{-1}
\widehat\Lambda
=\mathbf0.
\]
For a vector $\mathbf a$ of intercept and covariate coefficients,
partialling out $\mathbf d_i$ therefore gives
\[
\min_{\mathbf a}\sum_{i=1}^n
(M_i-\mathbf a^\top\mathbf d_i
-\boldsymbol\alpha_L^\top\widehat{\boldsymbol\eta}_i)^2
=
\sum_{i=1}^n
(\widehat M_i^*
-\boldsymbol\alpha_L^\top\widehat{\boldsymbol\eta}_i)^2,
\]
\[
\min_{\mathbf a}\sum_{i=1}^n
(Y_i-\mathbf a^\top\mathbf d_i
-\boldsymbol\beta_L^\top\widehat{\boldsymbol\eta}_i-\beta_M M_i)^2
=
\sum_{i=1}^n
(\widehat Y_i^*
-\boldsymbol\beta_L^\top\widehat{\boldsymbol\eta}_i
-\beta_M\widehat M_i^*)^2.
\]
The residual regressions in
Section~\mainref{subsec:estimation-procedures} consequently give
the same coefficient estimates and residual sums of squares
as the regressions including an intercept and $\mathbf C_i$.
Conventional regression standard errors use residual degrees
of freedom $n-q-d-1$ for the mediator regression and
$n-q-d-2$ for the outcome regression.

\textbf{Population bias.}
Let
$\mathbf U_i=\boldsymbol\eta_i-\widetilde{\boldsymbol\eta}_i$.
Gaussian conditioning gives
\[
E(\mathbf U_i)=\mathbf0_d,
\quad
\operatorname{Var}(\mathbf U_i)=V_\eta,
\quad
\mathbf U_i\indep\widetilde{\boldsymbol\eta}_i.
\]
Substituting
$\boldsymbol\eta_i=\widetilde{\boldsymbol\eta}_i+\mathbf U_i$
into the residual models gives
\[
M_i^*
=\boldsymbol\alpha_L^\top\widetilde{\boldsymbol\eta}_i
+\boldsymbol\alpha_L^\top\mathbf U_i+\varepsilon_{M,i},
\]
\[
Y_i^*
=\boldsymbol\beta_L^\top\widetilde{\boldsymbol\eta}_i
+\beta_M M_i^*
+\boldsymbol\beta_L^\top\mathbf U_i+\varepsilon_{Y,i}.
\]
Define
\[
q_M=\sigma_M^2+\boldsymbol\alpha_L^\top V_\eta\boldsymbol\alpha_L,
\quad
c=\frac{\boldsymbol\beta_L^\top V_\eta\boldsymbol\alpha_L}{q_M}.
\]
The mediator equation gives
\[
E(M_i^*\mid\widetilde{\boldsymbol\eta}_i)
=\boldsymbol\alpha_L^\top\widetilde{\boldsymbol\eta}_i,
\]
\[
\operatorname{Cov}(\mathbf U_i,M_i^*
\mid\widetilde{\boldsymbol\eta}_i)
=V_\eta\boldsymbol\alpha_L,
\quad
\operatorname{Var}(M_i^*
\mid\widetilde{\boldsymbol\eta}_i)=q_M.
\]
The conditional mean of $\mathbf U_i$ is therefore
\[
E(\mathbf U_i\mid M_i^*,\widetilde{\boldsymbol\eta}_i)
=\frac{V_\eta\boldsymbol\alpha_L}{q_M}
\{M_i^*-\boldsymbol\alpha_L^\top\widetilde{\boldsymbol\eta}_i\}.
\]
Substitution into the outcome equation gives
\[
E(Y_i^*\mid M_i^*,\widetilde{\boldsymbol\eta}_i)
=\boldsymbol\beta_L^\top\widetilde{\boldsymbol\eta}_i
+\beta_M M_i^*
+c\{M_i^*-\boldsymbol\alpha_L^\top
\widetilde{\boldsymbol\eta}_i\},
\]
\[
E(Y_i^*\mid M_i^*,\widetilde{\boldsymbol\eta}_i)
=(\boldsymbol\beta_L-c\boldsymbol\alpha_L)^\top
\widetilde{\boldsymbol\eta}_i+(\beta_M+c)M_i^*.
\]
The population second-stage coefficients are
\[
\boldsymbol\alpha_L^{\mathrm{TS}}=\boldsymbol\alpha_L,
\quad
\beta_M^{\mathrm{TS}}=\beta_M+c,
\quad
\boldsymbol\beta_L^{\mathrm{TS}}
=\boldsymbol\beta_L-c\boldsymbol\alpha_L.
\]
With consistent first-stage estimation, these are also
the probability limits of the second-stage estimates.
For a one-unit increase in latent coordinate $j$,
\[
\mathrm{NIE}_j^{\mathrm{TS}}-\mathrm{NIE}_j=c\alpha_{L,j},
\quad
\mathrm{NDE}_j^{\mathrm{TS}}-\mathrm{NDE}_j=-c\alpha_{L,j},
\quad
\mathrm{TE}_j^{\mathrm{TS}}-\mathrm{TE}_j=0.
\]
The direct and indirect effect biases cancel in the population
total effect.

\subsection{Bayesian prior specification and posterior computation}
\mbox{}\\

\textbf{Model and priors.}
Substituting $\mathbf L_i=\Pi\mathbf C_i+\boldsymbol\eta_i$
into the SEM gives the covariate coefficients
\[
\Gamma+\Lambda\Pi,
\quad
\boldsymbol\alpha_C+\Pi^\top\boldsymbol\alpha_L,
\quad
\boldsymbol\beta_C+\Pi^\top\boldsymbol\beta_L.
\]
Let $\boldsymbol\xi$ collect the intercepts and these covariate coefficients, and partition it into
$\boldsymbol\xi_{X,j}$, $j=1,\ldots,p$,
$\boldsymbol\xi_M$, and $\boldsymbol\xi_Y$,
each containing an intercept followed by the corresponding
covariate coefficients above.
Writing $\boldsymbol\lambda_j^\top$ for row $j$ of $\Lambda$ and $\mathbf d_i=(1,\mathbf C_i^\top)^\top$,
the models used for posterior computation are
\[
X_{ij}
=\boldsymbol\xi_{X,j}^\top\mathbf d_i
+\boldsymbol\lambda_j^\top\boldsymbol\eta_i+\delta_{ij},
\]
\[
M_i
=\boldsymbol\xi_M^\top\mathbf d_i
+\boldsymbol\alpha_L^\top\boldsymbol\eta_i+\varepsilon_{M,i},
\]
\[
Y_i
=\boldsymbol\xi_Y^\top\mathbf d_i
+\boldsymbol\beta_L^\top\boldsymbol\eta_i
+\beta_M M_i+\varepsilon_{Y,i}.
\]
Posterior computation updates these mean coefficients instead of fixing them at their OLS estimates.

The priors in Section~\mainref{subsec:estimation-procedures} take the following form in this parameterization.
Every component of $\boldsymbol\xi$, $\boldsymbol\alpha_L$,
and $\boldsymbol\beta_L$, together with $\beta_M$,
has an independent $\mathcal N(0,2^2)$ prior.
Each free non-anchor loading has a $\mathcal N(0,1)$ prior.
The prespecified anchor loading for each latent coordinate
has a $\mathcal N(0,1)$ prior truncated to $(0,\infty)$,
and the specified zero loadings remain fixed.
The independent variance priors are
\[
\theta_j,\ \sigma_M^2,\ \sigma_Y^2
\sim\operatorname{IG}(2,1),
\]
with inverse-gamma density
$p(v)\propto v^{-3}\exp(-1/v)$ for $v>0$.

In the full conditional distributions below, $\cdot$ denotes
the observed data and all quantities not being updated.

\textbf{Latent exposure updates.}
The terms involving $\boldsymbol\eta_i$ in the log posterior are
\[
\begin{aligned}
\log\pi(\boldsymbol\eta_i\mid\cdot)
={}&-\frac12\boldsymbol\eta_i^\top\boldsymbol\eta_i
-\frac12\sum_{j=1}^p
\frac{
(X_{ij}-\boldsymbol\xi_{X,j}^\top\mathbf d_i
-\boldsymbol\lambda_j^\top\boldsymbol\eta_i)^2
}{\theta_j}\\
&-\frac{
(M_i-\boldsymbol\xi_M^\top\mathbf d_i
-\boldsymbol\alpha_L^\top\boldsymbol\eta_i)^2
}{2\sigma_M^2}
-\frac{
(Y_i-\beta_M M_i-\boldsymbol\xi_Y^\top\mathbf d_i
-\boldsymbol\beta_L^\top\boldsymbol\eta_i)^2
}{2\sigma_Y^2}
+\mathrm{constant}.
\end{aligned}
\]
Collecting the quadratic and linear terms gives
\[
\operatorname{Var}(\boldsymbol\eta_i\mid\cdot)^{-1}
=I_d+\Lambda^\top\Theta^{-1}\Lambda
+\frac{\boldsymbol\alpha_L\boldsymbol\alpha_L^\top}{\sigma_M^2}
+\frac{\boldsymbol\beta_L\boldsymbol\beta_L^\top}{\sigma_Y^2},
\]
\[
\begin{aligned}
E(\boldsymbol\eta_i\mid\cdot)
={}&\operatorname{Var}(\boldsymbol\eta_i\mid\cdot)
\Bigg[
\sum_{j=1}^p
\frac{\boldsymbol\lambda_j}{\theta_j}
(X_{ij}-\boldsymbol\xi_{X,j}^\top\mathbf d_i)\\
&\quad+
\frac{\boldsymbol\alpha_L}{\sigma_M^2}
(M_i-\boldsymbol\xi_M^\top\mathbf d_i)
+\frac{\boldsymbol\beta_L}{\sigma_Y^2}
(Y_i-\beta_M M_i-\boldsymbol\xi_Y^\top\mathbf d_i)
\Bigg].
\end{aligned}
\]
The update draws
\[
\boldsymbol\eta_i\mid\cdot
\sim\mathcal N_d\!\left\{
E(\boldsymbol\eta_i\mid\cdot),
\operatorname{Var}(\boldsymbol\eta_i\mid\cdot)
\right\}.
\]

\textbf{Coefficient updates.}
The exposure, mediator, and outcome coefficient blocks use
the same Gaussian regression calculation.
For a coefficient vector $\mathbf b$, response $s_i$,
design vector $\mathbf z_i$, error variance $v$,
and prior precision $A$, the log full conditional on its
allowed support is
\[
\log\pi(\mathbf b\mid\cdot)
=-\frac1{2v}\sum_{i=1}^n(s_i-\mathbf z_i^\top\mathbf b)^2
-\frac12\mathbf b^\top A\mathbf b+\mathrm{constant}.
\]
Expanding the squares gives
\[
\log\pi(\mathbf b\mid\cdot)
=-\frac12\mathbf b^\top
\left(A+\frac1v\sum_{i=1}^n\mathbf z_i\mathbf z_i^\top\right)
\mathbf b
+\mathbf b^\top\frac1v\sum_{i=1}^n\mathbf z_i s_i
+\mathrm{constant}.
\]
Write
\[
V=\left(A+\frac1v\sum_{i=1}^n\mathbf z_i\mathbf z_i^\top\right)^{-1},
\quad
\mathbf m=\frac1v V\sum_{i=1}^n\mathbf z_i s_i.
\]
Completing the square gives
\[
\log\pi(\mathbf b\mid\cdot)
=-\frac12(\mathbf b-\mathbf m)^\top
V^{-1}(\mathbf b-\mathbf m)+\mathrm{constant}.
\]

For exposure $j$, let $\mathcal F_j$ contain the indices
of the free loadings in row $j$.
Use $s_i=X_{ij}$, $v=\theta_j$, and
\[
\mathbf b=
\begin{pmatrix}
\boldsymbol\xi_{X,j}\\
\boldsymbol\lambda_{j,\mathcal F_j}
\end{pmatrix},
\quad
\mathbf z_i=
\begin{pmatrix}
\mathbf d_i\\
\boldsymbol\eta_{i,\mathcal F_j}
\end{pmatrix},
\quad
A=\operatorname{diag}\!\left(\tfrac14 I_{q+1},I_{|\mathcal F_j|}\right).
\]
For the mediator regression, use $s_i=M_i$,
$v=\sigma_M^2$, and
\[
\mathbf b=
\begin{pmatrix}
\boldsymbol\xi_M\\
\boldsymbol\alpha_L
\end{pmatrix},
\quad
\mathbf z_i=
\begin{pmatrix}
\mathbf d_i\\
\boldsymbol\eta_i
\end{pmatrix},
\quad
A=\tfrac14 I_{q+d+1}.
\]
For the outcome regression, use $s_i=Y_i$,
$v=\sigma_Y^2$, and
\[
\mathbf b=
\begin{pmatrix}
\boldsymbol\xi_Y\\
\boldsymbol\beta_L\\
\beta_M
\end{pmatrix},
\quad
\mathbf z_i=
\begin{pmatrix}
\mathbf d_i\\
\boldsymbol\eta_i\\
M_i
\end{pmatrix},
\quad
A=\tfrac14 I_{q+d+2}.
\]
Blocks without an anchor loading are drawn from
$\mathcal N(\mathbf m,V)$.
For an exposure row containing a prespecified anchor loading,
this multivariate normal distribution is truncated to
positive values of that loading.

\textbf{Variance updates.}
For each of the regression blocks above, combining the
Gaussian likelihood with the $\operatorname{IG}(2,1)$ prior gives
\[
\pi(v\mid\cdot)
\propto
v^{-(3+n/2)}
\exp\!\left[
-\frac{1+\frac12\sum_{i=1}^n(s_i-\mathbf z_i^\top\mathbf b)^2}{v}
\right].
\]
The update is
\[
v\mid\cdot
\sim\operatorname{IG}\!\left(
2+\frac n2,\,
1+\frac12\sum_{i=1}^n(s_i-\mathbf z_i^\top\mathbf b)^2
\right),
\]
using the corresponding response and coefficient block
for each $\theta_j$, $\sigma_M^2$, and $\sigma_Y^2$.
\subsection{Primary simulation study for estimation}
\label{app:est-sim}
\mbox{}\\
\textbf{Data-generating setting.}
We use simulations to compare the three estimation procedures for the natural indirect, natural direct, and total effects. For the primary estimation simulation study summarized in Section~\mainref{subsec:sim-estimation}, we use the same data-generating model and parameter values as the Gaussian benchmark (N1) in the testing simulations in Section~\mainref{sim-test}. In this setting, structural sufficiency holds, and the factor-specific natural indirect, natural direct, and total effects are
\[
\operatorname{NIE}=(0.96,0.64,0.48)^\top,
\quad
\operatorname{NDE}=(1.00,0.60,0.40)^\top,
\quad
\operatorname{TE}=(1.96,1.24,0.88)^\top.
\]
We consider sample sizes $n=250,500,1000$, with
1000 replications per sample size.

\begin{table}[!htbp]
\centering
\scriptsize
\setlength{\tabcolsep}{3pt}
\caption{Factor-specific estimation performance in the primary estimation simulation study, when both the natural indirect and direct effects are nonzero. ESE is the empirical standard error; ASE is the average estimated standard error for the two frequentist
procedures; PSD is the average posterior standard deviation. Coverage is the empirical coverage percentage of the nominal \(95\%\) confidence or credible interval. Results are based on \(1000\) replications per sample size.}
\label{tab:sim-estimation}
\resizebox{\textwidth}{!}{
\begin{tabular}{cc*{3}{cccc}}
\toprule
& &
\multicolumn{4}{c}{Naive two-stage} &
\multicolumn{4}{c}{Joint maximum likelihood} &
\multicolumn{4}{c}{Joint Bayesian}\\
\cmidrule(lr){3-6}
\cmidrule(lr){7-10}
\cmidrule(lr){11-14}
Effect & Latent exposure
& Bias & ESE & ASE & Coverage
& Bias & ESE & ASE & Coverage
& Bias & ESE & PSD & Coverage\\
\midrule

\multicolumn{14}{l}{\textit{\(n=250\)}}\\
NIE & \(L_1\)
&  0.17 & 0.14 & 0.10 & 60.5
& -0.01 & 0.13 & 0.13 & 94.2
&  0.00 & 0.13 & 0.14 & 95.6\\
NIE & \(L_2\)
&  0.11 & 0.11 & 0.09 & 70.8
& -0.01 & 0.11 & 0.11 & 95.1
&  0.00 & 0.11 & 0.11 & 95.6\\
NIE & \(L_3\)
&  0.08 & 0.10 & 0.08 & 76.9
& -0.01 & 0.09 & 0.09 & 93.1
&  0.00 & 0.10 & 0.10 & 94.7\\
\addlinespace

NDE & \(L_1\)
& -0.19 & 0.12 & 0.10 & 52.2
&  0.00 & 0.15 & 0.15 & 93.9
&  0.03 & 0.15 & 0.15 & 95.7\\
NDE & \(L_2\)
& -0.13 & 0.10 & 0.09 & 64.6
& -0.01 & 0.12 & 0.12 & 93.5
&  0.01 & 0.12 & 0.12 & 94.7\\
NDE & \(L_3\)
& -0.10 & 0.09 & 0.08 & 74.0
& -0.01 & 0.10 & 0.10 & 95.4
&  0.00 & 0.11 & 0.11 & 95.8\\
\addlinespace

TE & \(L_1\)
& -0.03 & 0.18 & 0.11 & 76.3
& -0.02 & 0.18 & 0.17 & 93.9
&  0.03 & 0.18 & 0.18 & 94.7\\
TE & \(L_2\)
& -0.02 & 0.16 & 0.10 & 76.3
& -0.02 & 0.16 & 0.16 & 94.6
&  0.01 & 0.17 & 0.17 & 95.6\\
TE & \(L_3\)
& -0.02 & 0.15 & 0.10 & 79.1
& -0.02 & 0.15 & 0.14 & 94.4
&  0.00 & 0.15 & 0.15 & 95.4\\

\midrule
\multicolumn{14}{l}{\textit{\(n=500\)}}\\
NIE & \(L_1\)
&  0.18 & 0.10 & 0.07 & 37.1
&  0.00 & 0.09 & 0.09 & 93.4
&  0.01 & 0.09 & 0.09 & 94.2\\
NIE & \(L_2\)
&  0.11 & 0.09 & 0.06 & 57.2
& -0.01 & 0.08 & 0.08 & 93.4
&  0.00 & 0.08 & 0.08 & 94.0\\
NIE & \(L_3\)
&  0.09 & 0.07 & 0.06 & 63.6
&  0.00 & 0.07 & 0.07 & 93.3
&  0.00 & 0.07 & 0.07 & 94.7\\
\addlinespace

NDE & \(L_1\)
& -0.19 & 0.08 & 0.07 & 29.1
& -0.01 & 0.10 & 0.10 & 94.5
&  0.01 & 0.10 & 0.11 & 95.0\\
NDE & \(L_2\)
& -0.13 & 0.07 & 0.06 & 46.4
& -0.01 & 0.09 & 0.08 & 94.2
&  0.00 & 0.09 & 0.08 & 94.6\\
NDE & \(L_3\)
& -0.09 & 0.07 & 0.06 & 61.3
&  0.00 & 0.07 & 0.07 & 95.1
&  0.01 & 0.08 & 0.07 & 94.4\\
\addlinespace

TE & \(L_1\)
& -0.01 & 0.12 & 0.08 & 78.6
& -0.01 & 0.12 & 0.12 & 95.2
&  0.02 & 0.12 & 0.13 & 95.6\\
TE & \(L_2\)
& -0.01 & 0.12 & 0.07 & 74.6
& -0.01 & 0.12 & 0.11 & 94.1
&  0.00 & 0.12 & 0.12 & 94.2\\
TE & \(L_3\)
&  0.00 & 0.10 & 0.07 & 79.7
&  0.00 & 0.10 & 0.10 & 94.6
&  0.01 & 0.11 & 0.10 & 94.8\\

\midrule
\multicolumn{14}{l}{\textit{\(n=1000\)}}\\
NIE & \(L_1\)
&  0.17 & 0.07 & 0.05 & 13.2
& -0.01 & 0.06 & 0.06 & 94.4
&  0.00 & 0.06 & 0.07 & 94.8\\
NIE & \(L_2\)
&  0.12 & 0.06 & 0.04 & 25.8
&  0.00 & 0.05 & 0.05 & 94.9
&  0.00 & 0.05 & 0.05 & 95.0\\
NIE & \(L_3\)
&  0.09 & 0.05 & 0.04 & 42.5
&  0.00 & 0.05 & 0.05 & 94.0
&  0.00 & 0.05 & 0.05 & 94.4\\
\addlinespace

NDE & \(L_1\)
& -0.19 & 0.06 & 0.05 & 7.8
& -0.01 & 0.07 & 0.07 & 94.6
&  0.00 & 0.07 & 0.07 & 94.3\\
NDE & \(L_2\)
& -0.12 & 0.05 & 0.04 & 22.3
&  0.00 & 0.06 & 0.06 & 95.2
&  0.00 & 0.06 & 0.06 & 95.7\\
NDE & \(L_3\)
& -0.09 & 0.04 & 0.04 & 43.1
&  0.00 & 0.05 & 0.05 & 96.2
&  0.00 & 0.05 & 0.05 & 95.9\\
\addlinespace

TE & \(L_1\)
& -0.01 & 0.09 & 0.06 & 77.5
& -0.01 & 0.09 & 0.09 & 95.1
&  0.00 & 0.09 & 0.09 & 95.1\\
TE & \(L_2\)
&  0.00 & 0.08 & 0.05 & 77.9
&  0.00 & 0.08 & 0.08 & 95.5
&  0.00 & 0.08 & 0.08 & 95.9\\
TE & \(L_3\)
&  0.00 & 0.07 & 0.05 & 82.2
&  0.00 & 0.07 & 0.07 & 95.2
&  0.00 & 0.07 & 0.07 & 95.4\\
\bottomrule
\end{tabular}}
\end{table}

\textbf{Methods and evaluation.}
We implement naive two-stage, joint maximum likelihood,
and joint Bayesian estimation as described in Section~\mainref{subsec:estimation-procedures}. All three procedures use the same loading restrictions to identify the latent exposure coordinates. For each factor-specific effect, let $\zeta$ denote its true value and $\widehat\zeta^{(r)}$ its point estimate
in replication $r$.
We calculate empirical bias and empirical standard error (ESE)  as
\[
\text{Bias}
=\frac1{1000}\sum_{r=1}^{1000}
\bigl(\widehat\zeta^{(r)}-\zeta\bigr), \quad \text{ESE}
=\left[
\frac1{1000-1}\sum_{r=1}^{1000}
\bigl(\widehat\zeta^{(r)}
-\overline{\widehat\zeta}\bigr)^{2}
\right]^{1/2},
\]
where $\overline{\widehat\zeta}=\sum_{r=1}^{1000}\widehat\zeta^{(r)}/1000$ is the mean estimate across replications. To assess estimation of uncertainty, we compare ESE with the average estimated standard error (ASE) for the two frequentist procedures and the average posterior standard deviation (PSD) for the Bayesian procedure,
\[
\text{ASE}
=\frac1{1000}\sum_{r=1}^{1000}
\widehat{\operatorname{SE}}
\bigl(\widehat\zeta^{(r)}\bigr), \quad \text{PSD}
=\frac1{1000}\sum_{r=1}^{1000}
\operatorname{SD}\bigl(\zeta\mid\text{data}^{(r)}\bigr),
\]
where $\widehat{\operatorname{SE}}(\widehat\zeta^{(r)})$ is the estimated standard error, $\operatorname{SD}(\zeta\mid\text{data}^{(r)})$ is the posterior standard deviation, and $\text{data}^{(r)}$ denotes the dataset in replication $r$. Empirical coverage is calculated as
\[
\text{Coverage}
=\frac1{1000}\sum_{r=1}^{1000}
\mathbb I\bigl\{\zeta\in\text{Interval}_{0.95}^{(r)}\bigr\} \times 100\%,
\]
where $\text{Interval}_{0.95}^{(r)}$ is the nominal
$95\%$ confidence interval for a frequentist procedure or the $95\%$ equal-tailed credible interval for the Bayesian procedure in replication $r$.

\textbf{Bias.}
Table~\ref{tab:sim-estimation} shows that joint maximum likelihood and joint Bayesian estimation have small biases
across the three sample sizes, with absolute biases no greater than $0.03$. In contrast, naive two-stage estimation overestimates the natural indirect effects and underestimates the natural direct effects. These biases persist as the sample size increases: at $n=1000$, the biases for the indirect and direct effects of $L_1$ are $0.17$ and $-0.19$, respectively. The opposing biases largely cancel in the total effect, whose bias is only $-0.01$. This pattern agrees with the bias calculation in
Appendix~\ref{app:naive-bias}.

\textbf{Uncertainty and coverage.}
For both joint procedures, the average estimated standard errors or posterior standard deviations agree closely with
the empirical standard errors, and coverage ranges from $93.1\%$ to $96.2\%$. For naive two-stage estimation, sampling variability decreases with sample size while the indirect and direct effect biases persist, resulting in increasingly worse coverage. At $n=1000$, coverage for the indirect and direct effects of $L_1$ is only $13.2\%$ and $7.8\%$, respectively. The small total-effect bias does not ensure reliable inference either: for the same latent exposure and sample size, ASE is $0.06$ compared with ESE of $0.09$, and coverage is $77.5\%$.

\subsection{Additional simulation studies for estimation}
\label{app:est-additional}

\subsubsection{Configurations with a null effect}

We additionally examine configurations in which either the natural
indirect effects or the natural direct effects are zero. The loading
restrictions, sample sizes, and number of replications are the same as
in Appendix~\ref{app:est-sim}. In the first configuration, we
set
$$
  \boldsymbol\alpha_L=\mathbf 0,
  \quad
  \boldsymbol\alpha_C=(0,\,0.5,\,-0.3)^\top,
$$
so that the natural indirect effects are zero while the natural direct
effects remain nonzero. In the second configuration, we set
$$
  \boldsymbol\beta_L=\mathbf 0,
  \quad
  \boldsymbol\beta_C=(0,\,0.4,\,0.2)^\top,
$$
so that the natural direct effects are zero while the natural indirect
effects remain nonzero. All remaining data generating parameters are
as in Appendix~\ref{app:est-sim}.

Table~\ref{tab:sim-estimation-null} reports the factor-specific results. All
three procedures have negligible bias under these null effect configurations.
Their empirical standard errors closely agree with the average estimated
standard errors or posterior standard deviations, and coverage ranges from
\(93.1\%\) to \(96.6\%\). The satisfactory performance of the two-stage
procedure at these exact null values does not contradict its persistent bias
when both pathways are nonzero. Its pseudo-true effect can equal zero under
these particular configurations even though it does not generally recover
the decomposition away from the null.

\begin{table}[t]
\centering
\scriptsize
\setlength{\tabcolsep}{3pt}
\caption{Factor-specific estimation performance when the target effect is zero. The first panel reports the natural indirect effects when \(\boldsymbol\alpha_L=\mathbf 0\), and the second panel reports the natural direct effects when \(\boldsymbol\beta_L=\mathbf 0\). ESE is the empirical standard error, calculated as the standard deviation of the point estimates across replications. ASE is the average estimated standard error across replications for the naive two-stage and joint maximum likelihood estimators, and PSD is the average posterior standard deviation for the joint Bayesian estimator. Coverage is the empirical coverage percentage of the nominal \(95\%\) confidence or credible interval. Results are based on \(1000\) replications.}
\label{tab:sim-estimation-null}
\resizebox{\textwidth}{!}{
\begin{tabular}{cc*{3}{cccc}}
\toprule
& &
\multicolumn{4}{c}{Naive two-stage} &
\multicolumn{4}{c}{Joint maximum likelihood} &
\multicolumn{4}{c}{Joint Bayesian}\\
\cmidrule(lr){3-6}
\cmidrule(lr){7-10}
\cmidrule(lr){11-14}
Effect & Latent exposure
& Bias & ESE & ASE & Coverage
& Bias & ESE & ASE & Coverage
& Bias & ESE & PSD & Coverage\\
\midrule

\multicolumn{14}{c}{
\textit{Zero natural indirect effects:
\(\boldsymbol\alpha_L=\mathbf 0\)}}\\
\addlinespace[2pt]

\multicolumn{14}{l}{\textit{\(n=250\)}}\\
NIE & \(L_1\)
& 0.00 & 0.06 & 0.06 & 95.3
& 0.00 & 0.06 & 0.06 & 95.0
& 0.00 & 0.06 & 0.06 & 95.0\\
NIE & \(L_2\)
& 0.00 & 0.06 & 0.06 & 95.1
& 0.00 & 0.06 & 0.06 & 94.5
& 0.00 & 0.06 & 0.06 & 94.5\\
NIE & \(L_3\)
& 0.00 & 0.06 & 0.06 & 95.2
& 0.00 & 0.06 & 0.06 & 94.9
& 0.00 & 0.06 & 0.06 & 95.0\\
\addlinespace

\multicolumn{14}{l}{\textit{\(n=500\)}}\\
NIE & \(L_1\)
& 0.00 & 0.04 & 0.04 & 94.7
& 0.00 & 0.04 & 0.04 & 94.8
& 0.00 & 0.04 & 0.04 & 94.5\\
NIE & \(L_2\)
& 0.00 & 0.04 & 0.04 & 95.9
& 0.00 & 0.04 & 0.04 & 95.9
& 0.00 & 0.04 & 0.04 & 96.1\\
NIE & \(L_3\)
& 0.00 & 0.04 & 0.04 & 95.1
& 0.00 & 0.04 & 0.04 & 94.7
& 0.00 & 0.04 & 0.04 & 94.8\\
\addlinespace

\multicolumn{14}{l}{\textit{\(n=1000\)}}\\
NIE & \(L_1\)
& 0.00 & 0.03 & 0.03 & 94.6
& 0.00 & 0.03 & 0.03 & 94.2
& 0.00 & 0.03 & 0.03 & 94.4\\
NIE & \(L_2\)
& 0.00 & 0.03 & 0.03 & 94.7
& 0.00 & 0.03 & 0.03 & 94.7
& 0.00 & 0.03 & 0.03 & 94.4\\
NIE & \(L_3\)
& 0.00 & 0.03 & 0.03 & 93.5
& 0.00 & 0.03 & 0.03 & 93.4
& 0.00 & 0.03 & 0.03 & 93.6\\

\midrule
\multicolumn{14}{c}{
\textit{Zero natural direct effects:
\(\boldsymbol\beta_L=\mathbf 0\)}}\\
\addlinespace[2pt]

\multicolumn{14}{l}{\textit{\(n=250\)}}\\
NDE & \(L_1\)
& 0.00 & 0.10 & 0.10 & 93.8
& 0.01 & 0.12 & 0.12 & 93.1
& 0.01 & 0.13 & 0.12 & 93.8\\
NDE & \(L_2\)
& 0.00 & 0.08 & 0.08 & 94.4
& 0.00 & 0.09 & 0.09 & 93.8
& 0.00 & 0.10 & 0.10 & 94.5\\
NDE & \(L_3\)
& 0.00 & 0.08 & 0.08 & 94.7
& 0.00 & 0.08 & 0.08 & 94.1
& 0.00 & 0.09 & 0.09 & 94.5\\
\addlinespace

\multicolumn{14}{l}{\textit{\(n=500\)}}\\
NDE & \(L_1\)
& 0.00 & 0.07 & 0.07 & 95.9
& 0.00 & 0.08 & 0.08 & 95.6
& 0.00 & 0.08 & 0.09 & 96.0\\
NDE & \(L_2\)
& 0.00 & 0.06 & 0.06 & 95.3
& 0.00 & 0.06 & 0.06 & 95.4
& 0.00 & 0.07 & 0.07 & 95.5\\
NDE & \(L_3\)
& 0.00 & 0.06 & 0.06 & 94.8
& 0.00 & 0.06 & 0.06 & 94.6
& 0.00 & 0.06 & 0.06 & 94.9\\
\addlinespace

\multicolumn{14}{l}{\textit{\(n=1000\)}}\\
NDE & \(L_1\)
& 0.00 & 0.05 & 0.05 & 94.1
& 0.00 & 0.06 & 0.06 & 94.0
& 0.00 & 0.06 & 0.06 & 94.2\\
NDE & \(L_2\)
& 0.00 & 0.04 & 0.04 & 95.2
& 0.00 & 0.05 & 0.05 & 94.8
& 0.00 & 0.05 & 0.05 & 95.1\\
NDE & \(L_3\)
& 0.00 & 0.04 & 0.04 & 96.6
& 0.00 & 0.04 & 0.04 & 96.5
& 0.00 & 0.04 & 0.04 & 96.5\\
\bottomrule
\end{tabular}}
\end{table}

\subsubsection{Estimation with a near-zero factor model error variance}

\begin{table}[t]
\centering
\small
\setlength{\tabcolsep}{4pt}
\caption{Estimation performance when the factor model error variance of
\(X_8\) is close to zero. Usable fits are percentages of the \(1000\)
generated datasets in each cell. Mean absolute bias and coverage summarize
the nine factor-specific natural indirect, direct, and total effects and are
conditional on a final admissible or converged fit. Coverage is reported as
the mean followed by the range across the nine effects. Runtime is the mean
number of seconds per dataset, including any additional fitting attempt.}
\label{tab:boundary-performance}
\begin{tabular}{lllcccr}
\toprule
Stress & \(n\) & Method
& Usable fits $\%$
& Mean \(\lvert\mathrm{bias}\rvert\)
& Coverage
& Runtime\\
\midrule
Moderate & 250
& Naive two-stage
& 95.4 & 0.080 & 73.5 (60.9--79.0) & 0.080\\
&
& Joint maximum likelihood
& 96.4 & 0.009 & 93.9 (93.2--95.3) & 0.103\\
&
& Joint Bayesian
& 99.9 & 0.018 & 94.6 (93.4--96.0) & 33.2\\
\addlinespace

& 500
& Naive two-stage
& 99.4 & 0.077 & 63.6 (41.4--79.8) & 0.075\\
&
& Joint maximum likelihood
& 99.9 & 0.004 & 94.5 (94.0--95.4) & 0.084\\
&
& Joint Bayesian
& 99.9 & 0.010 & 94.8 (94.1--95.4) & 39.1\\
\addlinespace

& 1000
& Naive two-stage
& 100.0 & 0.078 & 48.1 (17.1--80.3) & 0.080\\
&
& Joint maximum likelihood
& 100.0 & 0.004 & 94.4 (93.6--95.7) & 0.087\\
&
& Joint Bayesian
& 100.0 & 0.004 & 94.4 (93.7--95.4) & 57.5\\
\midrule

Severe & 250
& Naive two-stage
& 60.8 & 0.074 & 74.8 (64.5--80.9) & 0.072\\
&
& Joint maximum likelihood
& 65.1 & 0.008 & 94.0 (92.2--95.4) & 0.201\\
&
& Joint Bayesian
& 99.9 & 0.022 & 94.4 (93.1--95.8) & 31.2\\
\addlinespace

& 500
& Naive two-stage
& 66.6 & 0.070 & 66.3 (49.7--79.7) & 0.074\\
&
& Joint maximum likelihood
& 71.3 & 0.004 & 94.2 (93.4--95.4) & 0.185\\
&
& Joint Bayesian
& 99.9 & 0.014 & 94.7 (94.1--95.3) & 39.3\\
\addlinespace

& 1000
& Naive two-stage
& 74.3 & 0.073 & 50.1 (21.7--79.5) & 0.075\\
&
& Joint maximum likelihood
& 78.0 & 0.004 & 94.0 (92.8--95.1) & 0.161\\
&
& Joint Bayesian
& 100.0 & 0.008 & 94.1 (93.5--95.3) & 55.5\\
\bottomrule
\end{tabular}
\end{table}

\begin{table}[t]
\centering
\small
\setlength{\tabcolsep}{4pt}
\caption{Recovery of the factor model error variance of \(X_8\). Joint
maximum likelihood summaries are conditional on a final admissible fit and
Bayesian summaries on final MCMC convergence. \(N\) is the number of fits
included. Coverage is the empirical coverage percentage of the nominal
\(95\%\) confidence or credible interval. Each cell contains \(1000\)
generated datasets.}
\label{tab:boundary-error-variance}
\begin{tabular}{llr*{2}{rccc}}
\toprule
& & &
\multicolumn{4}{c}{Joint maximum likelihood} &
\multicolumn{4}{c}{Joint Bayesian}\\
\cmidrule(lr){4-7}
\cmidrule(lr){8-11}
Stress & \(n\) & True
& \(N\) & Mean & Bias & Coverage
& \(N\) & Mean & Bias & Coverage\\
\midrule
Moderate
& 250  & 0.05
& 964  & 0.0496 & -0.0004 & 97.1
& 999  & 0.1075 & 0.0575 & 0.0\\
& 500  & 0.05
& 999  & 0.0489 & -0.0011 & 95.4
& 999  & 0.0892 & 0.0392 & 0.2\\
& 1000 & 0.05
& 1000 & 0.0490 & -0.0010 & 94.2
& 1000 & 0.0757 & 0.0257 & 10.3\\
\midrule
Severe
& 250  & 0.01
& 651  & 0.0211 & 0.0111 & 97.1
& 999  & 0.0873 & 0.0773 & 0.0\\
& 500  & 0.01
& 713  & 0.0172 & 0.0072 & 96.4
& 999  & 0.0685 & 0.0585 & 0.0\\
& 1000 & 0.01
& 780  & 0.0139 & 0.0039 & 95.5
& 1000 & 0.0544 & 0.0444 & 0.0\\
\bottomrule
\end{tabular}
\end{table}

We conduct an additional simulation study to examine estimation when the factor model error variance of one observed exposure is close to zero. This places the factor model near the boundary of its parameter space, where likelihood-based estimation may fail to yield an admissible solution.

The study starts from the nonzero-effect configuration in
Appendix~\ref{app:est-sim}. We stress \(X_8\), a non-anchor observed exposure, while leaving all mediation-model parameters and hence all natural indirect, direct, and total effects unchanged. Because \(X_8\) has unit conditional variance in the baseline design, for
\(h\in\{0.05,0.01\}\) we set
\[
  \theta_8(h)=h,
  \quad
  \boldsymbol\lambda_8(h)
  =
  \left\{
    \frac{1-h}{
      \left\|
        \boldsymbol\lambda_8^{(0)}
      \right\|^2
    }
  \right\}^{1/2}
  \boldsymbol\lambda_8^{(0)}.
\]
Therefore, the factor model error variance is reduced while the conditional variance and loading direction of \(X_8\) are preserved. The settings \(h=0.05\) and \(h=0.01\) represent moderate and severe stress, respectively. We consider \(n\in\{250,500,1000\}\) and use \(1000\) replications per setting and sample size.

The naive two-stage, joint maximum likelihood, and joint Bayesian procedures use the same models, priors, and identifying restrictions as in the primary simulation. Frequentist effect summaries are conditional on obtaining an admissible fit. Bayesian fits not satisfying the prespecified convergence criteria are rerun with a longer chain under a rule fixed before the simulation, and posterior summaries include only finally converged fits. Table~\ref{tab:boundary-performance} reports the final usable-fit rate,
effect performance, and runtime. Because the nine factor-specific effects
exhibit similar patterns within each setting, we summarize their performance
using the mean absolute bias and the mean and range of interval coverage.

Under moderate stress, both joint procedures produce usable fits in nearly
all datasets and attain coverage close to \(95\%\). The naive two-stage
procedure also usually produces an admissible fit, but its effect coverage
deteriorates as the sample size increases because its persistent bias becomes
large relative to its decreasing sampling variability.

The distinction between the joint procedures becomes clearer under severe stress. Joint maximum likelihood produces an admissible fit in only \(65.1\%\)--\(78.0\%\) of datasets. Conditional on those fits, its effect estimates have small bias and coverage close to \(95\%\). The Bayesian procedure produces a converged fit in \(99.9\%\)--\(100.0\%\) of datasets and similarly maintains near-nominal effect coverage. This greater availability comes with substantially more computation: the Bayesian
procedure requires approximately \(31\)--\(58\) seconds per dataset,
compared with less than \(0.21\) seconds for either frequentist procedure.

However, the joint Bayesian approach generally fails to accurately recover the factor model error variance near zero. Table~\ref{tab:boundary-error-variance} compares estimation of this variance under joint maximum likelihood and joint Bayesian estimation. Conditional on an admissible fit, joint maximum likelihood estimates the small factor model error variance with modest bias and \(94.2\%\)--\(97.1\%\) coverage. The Bayesian estimator instead pulls this variance away from zero. Under severe stress, its bias ranges from \(0.0444\) to \(0.0773\), and none of its credible intervals contains the true value.

The two joint procedures therefore have complementary strengths near the factor model boundary. Joint maximum likelihood accurately estimates both the mediation effects and the small error variance when an admissible solution is obtained, but may fail to provide such a solution. Bayesian estimation provides usable inference for nearly every dataset, but this stability reflects prior regularization of the near-zero error variance and comes with substantially greater computation.

\section{Additional details for the PROTECT application}
\label{app:protect}

\subsection{Study samples and gestational age}
\label{app:protect-samples}

\begin{figure}[!htbp]
\centering
\begin{subfigure}[t]{0.49\textwidth}
  \centering
  \includegraphics[width=\textwidth]{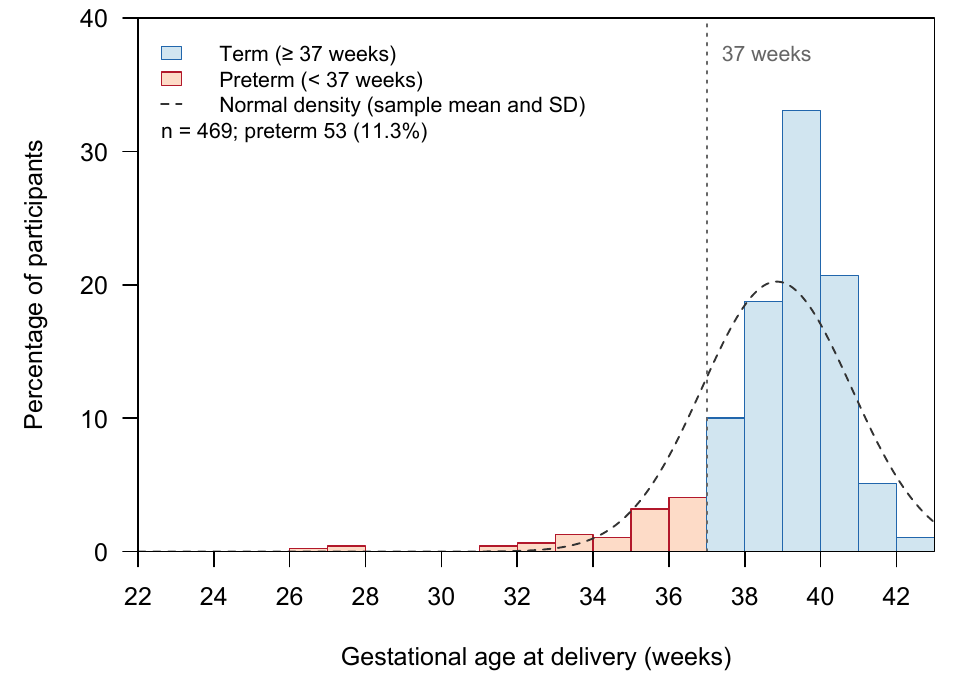}
  \caption{Mediation sample ($n=469$)}
\end{subfigure}
\hfill
\begin{subfigure}[t]{0.49\textwidth}
  \centering
  \includegraphics[width=\textwidth]{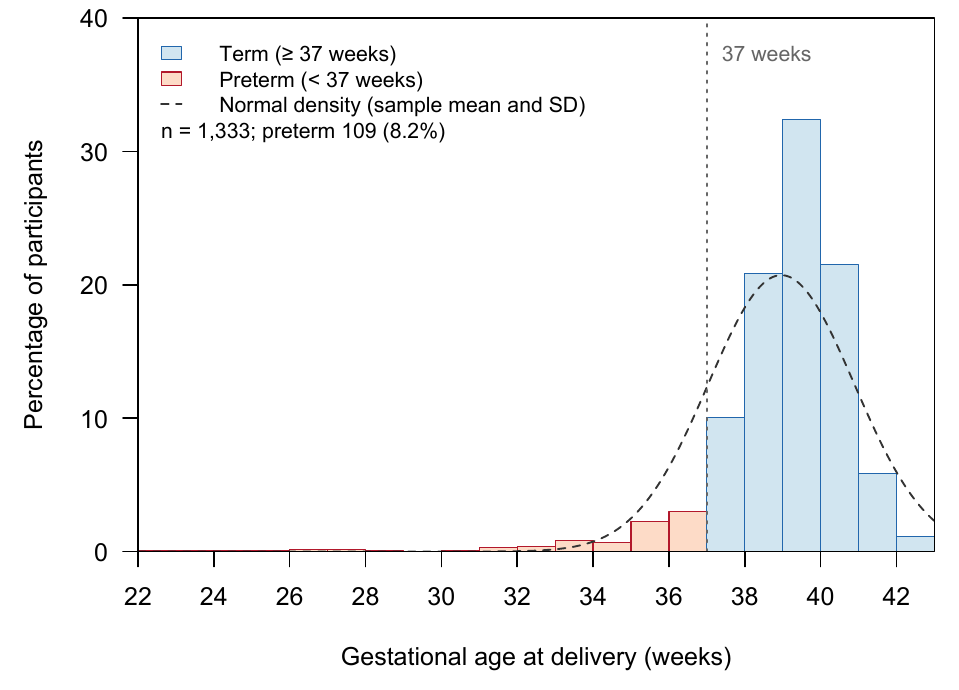}
  \caption{Outcome-independent sample ($n=1{,}333$)}
\end{subfigure}
\caption{Distribution of gestational age at delivery in the PROTECT mediation and outcome-independent samples. Bars show the percentage of participants in each completed week, with preterm deliveries (before 37 weeks) in red. The dotted vertical line marks 37 weeks, and the dashed curve is the normal density with the sample mean and standard deviation.}
\label{fig:protect-ga}
\end{figure}

\begin{figure}[!htbp]
\centering
\includegraphics[width=\textwidth]{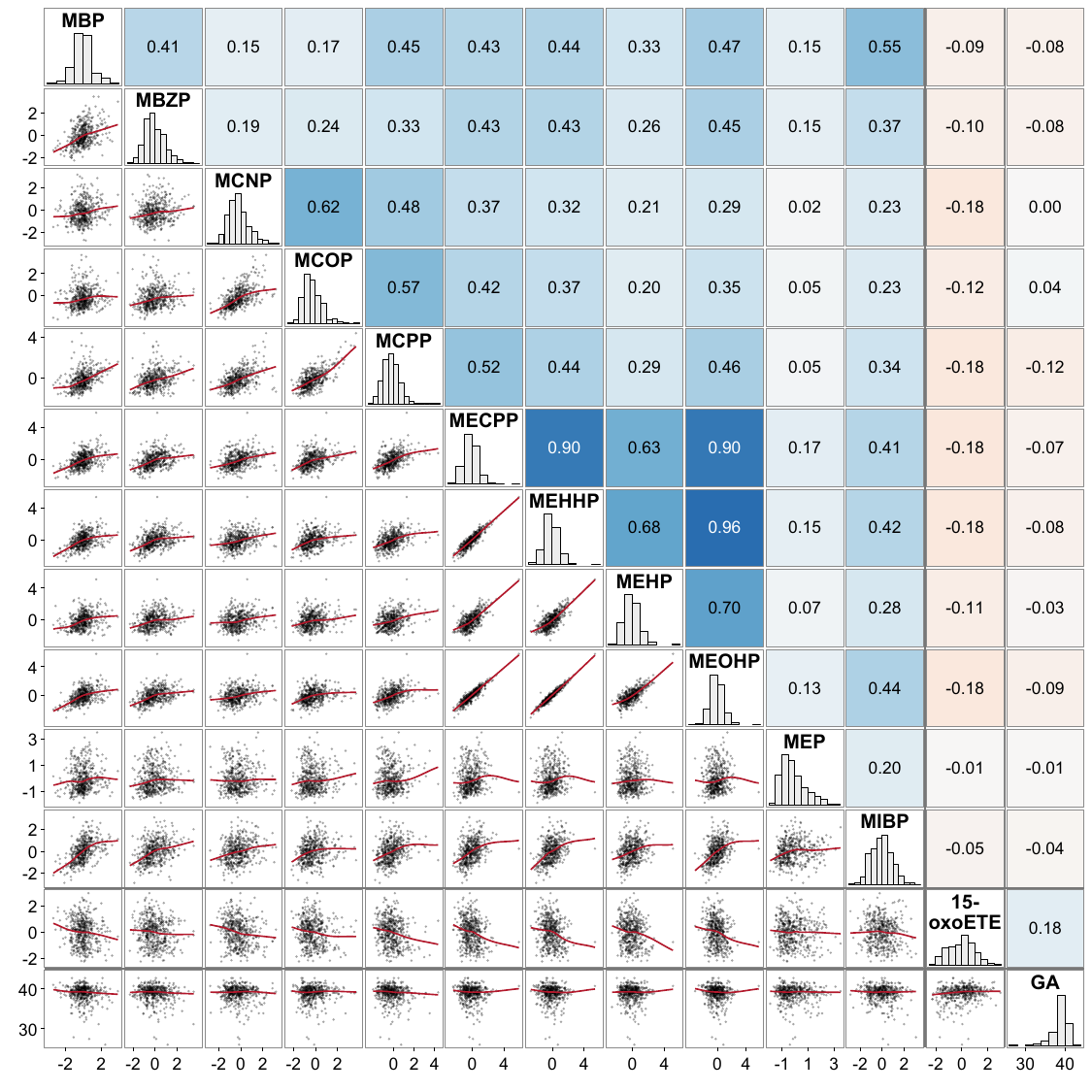}
\caption{Pairwise relationships among the 11 urinary phthalate metabolites, 15-oxoETE, and gestational age (GA) in the PROTECT mediation sample (\(n=469\)). The metabolite concentrations and 15-oxoETE are pre-processed as in the analysis, and gestational age is in weeks. Panels below the diagonal show scatterplots with loess curves, diagonal panels show histograms, and panels above the diagonal give Spearman correlations, shaded as in Figure~\ref{fig:protect-dimension}(a).}
\label{fig:protect-pairs}
\end{figure}

Table~\ref{tab:protect-characteristics} summarizes participant characteristics in the outcome-independent sample ($n=1{,}333$), used to select the latent dimension, and in the mediation sample ($n=469$), used for the structural sufficiency tests and mediation analysis, with the mediation sample divided by term and preterm delivery. Table~\ref{tab:protect-metabolites} summarizes the urinary concentrations of the 11 phthalate metabolites. Figure~\ref{fig:protect-ga} shows the distribution of gestational age at delivery in both samples, discussed in Section~\mainref{subsec:protect-data}. Figure~\ref{fig:protect-pairs} shows the pairwise relationships among the 11 metabolites, 15-oxoETE, and gestational age in the mediation sample.

\begin{table}[!htbp]
\caption{Characteristics of the PROTECT outcome-independent sample and mediation sample, with the mediation sample divided by term and preterm delivery.}
\label{tab:protect-characteristics}
\centering
\footnotesize
\setlength{\tabcolsep}{3pt}
\begin{tabular}{lcccc}
\toprule
& Outcome-independent & \multicolumn{3}{c}{Mediation sample}\\
\cmidrule(lr){3-5}
Characteristic & sample ($n=1{,}333$) & All ($n=469$) & Term ($n=416$) & Preterm ($n=53$)\\
\midrule
\multicolumn{5}{l}{Maternal age (years), n (\%)}\\
\quad 18--24 & 476 (35.7) & 176 (37.5) & 155 (37.3) & 21 (39.6) \\
\quad 25--29 & 424 (31.8) & 150 (32.0) & 134 (32.2) & 16 (30.2) \\
\quad 30--34 & 279 (20.9) & 83 (17.7) & 74 (17.8) & 9 (17.0) \\
\quad $\geq35$ & 154 (11.6) & 60 (12.8) & 53 (12.7) & 7 (13.2) \\
\addlinespace
\multicolumn{5}{l}{Education, n (\%)}\\
\quad GED or less & 280 (21.0) & 109 (23.2) & 90 (21.6) & 19 (35.8) \\
\quad Some college & 455 (34.1) & 159 (33.9) & 142 (34.1) & 17 (32.1) \\
\quad Bachelor's or higher & 598 (44.9) & 201 (42.9) & 184 (44.2) & 17 (32.1) \\
\addlinespace
\multicolumn{5}{l}{Pre-pregnancy body mass index (kg/m$^2$), n (\%)}\\
\quad $\leq25$ & 662 (49.7) & 233 (49.7) & 206 (49.5) & 27 (50.9) \\
\quad $>25$ to $29.9$ & 392 (29.4) & 131 (27.9) & 119 (28.6) & 12 (22.6) \\
\quad $>29.9$ & 279 (20.9) & 105 (22.4) & 91 (21.9) & 14 (26.4) \\
\addlinespace
\multicolumn{5}{l}{Parity, n (\%)}\\
\quad 0 & 579 (43.4) & 225 (48.0) & 193 (46.4) & 32 (60.4) \\
\quad 1 & 458 (34.4) & 145 (30.9) & 137 (32.9) & 8 (15.1) \\
\quad $\geq2$ & 296 (22.2) & 99 (21.1) & 86 (20.7) & 13 (24.5) \\
\addlinespace
\multicolumn{5}{l}{Annual household income (US\$), n (\%)}\\
\quad $<10{,}000$ & 304 (22.8) & 157 (33.5) & 141 (33.9) & 16 (30.2) \\
\quad $10{,}000$ to $<30{,}000$ & 334 (25.1) & 109 (23.2) & 96 (23.1) & 13 (24.5) \\
\quad $30{,}000$ to $<50{,}000$ & 253 (19.0) & 96 (20.5) & 86 (20.7) & 10 (18.9) \\
\quad $\geq50{,}000$ & 162 (12.2) & 49 (10.4) & 43 (10.3) & 6 (11.3) \\
\quad Missing & 280 (21.0) & 58 (12.4) & 50 (12.0) & 8 (15.1) \\
\addlinespace
\multicolumn{5}{l}{Marital status, n (\%)}\\
\quad Single & 246 (18.5) & 86 (18.3) & 76 (18.3) & 10 (18.9) \\
\quad Married & 705 (52.9) & 234 (49.9) & 212 (51.0) & 22 (41.5) \\
\quad Cohabiting & 376 (28.2) & 145 (30.9) & 124 (29.8) & 21 (39.6) \\
\quad Missing & 6 (0.5) & 4 (0.9) & 4 (1.0) & 0 (0.0) \\
\addlinespace
\multicolumn{5}{l}{Smoking status, n (\%)}\\
\quad Never & 1{,}177 (88.3) & 420 (89.6) & 370 (88.9) & 50 (94.3) \\
\quad Ever & 140 (10.5) & 42 (9.0) & 39 (9.4) & 3 (5.7) \\
\quad Current & 16 (1.2) & 7 (1.5) & 7 (1.7) & 0 (0.0) \\
\addlinespace
\multicolumn{5}{l}{Alcohol use, n (\%)}\\
\quad Never & 726 (54.5) & 269 (57.4) & 236 (56.7) & 33 (62.3) \\
\quad Before pregnancy & 524 (39.3) & 176 (37.5) & 160 (38.5) & 16 (30.2) \\
\quad During pregnancy & 76 (5.7) & 21 (4.5) & 18 (4.3) & 3 (5.7) \\
\quad Missing & 7 (0.5) & 3 (0.6) & 2 (0.5) & 1 (1.9) \\
\addlinespace
\multicolumn{5}{l}{Fetal sex, n (\%)}\\
\quad Female & 575 (43.1) & 220 (46.9) & 195 (46.9) & 25 (47.2) \\
\quad Male & 641 (48.1) & 219 (46.7) & 196 (47.1) & 23 (43.4) \\
\quad Missing & 117 (8.8) & 30 (6.4) & 25 (6.0) & 5 (9.4) \\
\addlinespace
\multicolumn{5}{l}{Gestational age at delivery (weeks)}\\
\quad Median (Q1, Q3) & 39.3 (38.3, 40.0) & 39.1 (38.3, 40.0) & 39.3 (38.6, 40.1) & 35.4 (33.9, 36.3) \\
\quad Range & 22.9--42.7 & 26.0--42.7 & 37.0--42.7 & 26.0--36.9 \\
\addlinespace
\multicolumn{5}{l}{Preterm birth ($<37$ weeks), n (\%)}\\
\quad Yes & 109 (8.2) & 53 (11.3) & -- & -- \\
\addlinespace
\multicolumn{5}{l}{15-oxoETE at visit 3 (nmol/L)}\\
\quad Median (Q1, Q3) & -- & 13.2 (3.6, 34.7) & 15.0 (3.9, 38.8) & 5.9 (1.4, 13.2) \\
\bottomrule
\end{tabular}

\smallskip
\begin{minipage}{\textwidth}
\scriptsize Percentages use the column sample size as the denominator. 15-oxoETE is not required for the outcome-independent sample. GED, General Educational Development; Q1 and Q3, first and third quartiles.
\end{minipage}
\end{table}

\begin{table}[!htbp]
\caption{Specific-gravity-corrected urinary concentrations (ng/mL) of the 11 phthalate metabolites at the first study visit.}
\label{tab:protect-metabolites}
\centering
\small
\begin{tabular}{lcccc}
\toprule
& \multicolumn{2}{c}{Outcome-independent sample ($n=1{,}333$)} & \multicolumn{2}{c}{Mediation sample ($n=469$)}\\
\cmidrule(lr){2-3}\cmidrule(lr){4-5}
Metabolite & $\%\geq\mathrm{LOD}$ & Median (Q1, Q3) & $\%\geq\mathrm{LOD}$ & Median (Q1, Q3)\\
\midrule
MBP & 99.5 & 16.5 (9.47, 28.5) & 99.1 & 16.2 (9.60, 26.3) \\
MBZP & 94.8 & 2.30 (1.12, 5.67) & 95.7 & 2.14 (1.16, 5.15) \\
MCNP & 99.0 & 1.64 (1.00, 2.83) & 98.7 & 1.41 (0.88, 2.33) \\
MCOP & 99.9 & 8.02 (4.42, 17.9) & 99.8 & 6.54 (3.87, 14.0) \\
MCPP & 86.6 & 1.24 (0.73, 2.31) & 82.7 & 1.11 (0.67, 1.83) \\
MECPP & 100.0 & 12.1 (7.73, 20.8) & 100.0 & 11.4 (7.40, 18.9) \\
MEHHP & 99.7 & 7.00 (4.20, 12.2) & 99.8 & 6.40 (4.00, 10.8) \\
MEHP & 82.4 & 2.46 (1.30, 4.29) & 81.0 & 2.10 (1.24, 3.82) \\
MEOHP & 99.8 & 6.17 (3.73, 10.6) & 100.0 & 5.80 (3.50, 9.68) \\
MEP & 99.7 & 31.4 (12.3, 117.3) & 99.4 & 26.1 (11.5, 90.0) \\
MIBP & 99.5 & 10.2 (5.75, 18.2) & 99.1 & 10.1 (5.50, 17.5) \\
\bottomrule
\end{tabular}

\smallskip
\begin{minipage}{0.92\textwidth}
\scriptsize $\%\geq\mathrm{LOD}$, percentage of participants with concentrations at or above the limit of detection; Q1 and Q3, first and third quartiles.
\end{minipage}
\end{table}

\subsection{Latent exposure dimension}
\label{app:protect-dimension}

\begin{figure}[!htbp]
\centering
\begin{subfigure}[t]{0.49\textwidth}
  \centering
  \includegraphics[width=\textwidth]
    {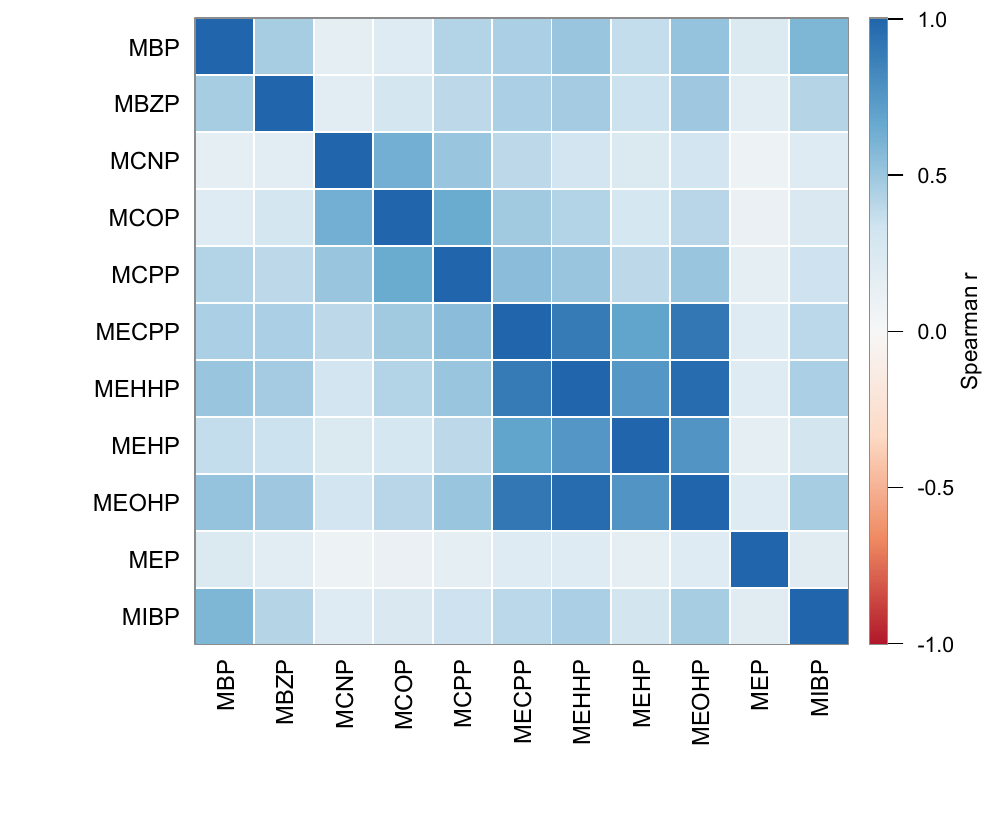}
  \caption{Spearman correlation matrix}
\end{subfigure}
\hfill
\begin{subfigure}[t]{0.49\textwidth}
  \centering
  \includegraphics[width=\textwidth]
    {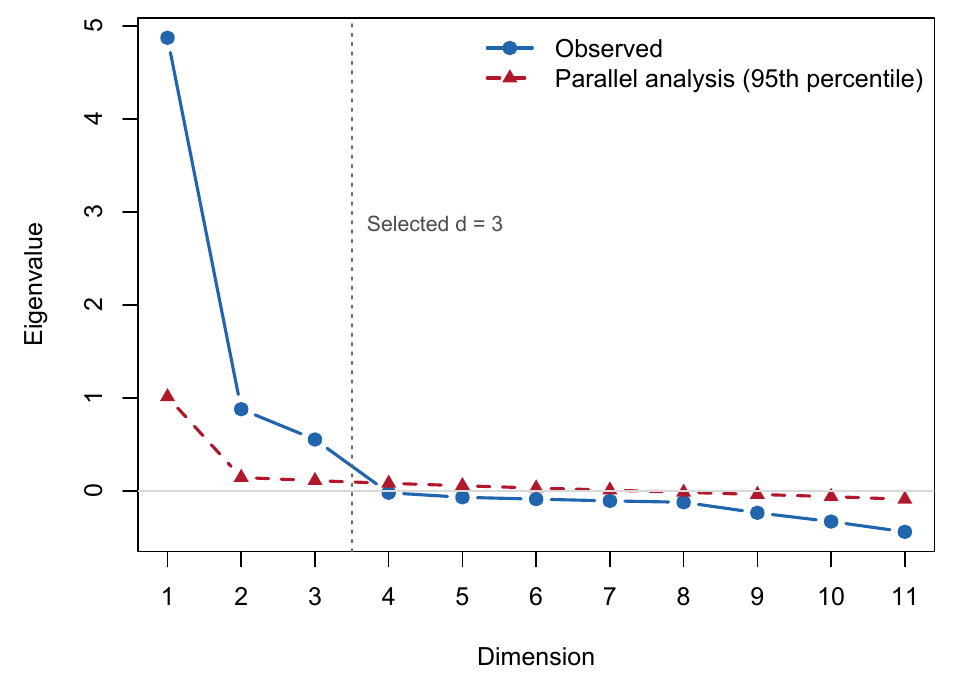}
  \caption{Scree plot with parallel analysis reference values}
\end{subfigure}
\caption{Dependence structure of the 11 urinary phthalate metabolites and selection of the latent dimension in the PROTECT outcome-independent sample (\(n=1{,}333\)). Panel (a) shows Spearman correlations among the pre-processed concentrations. Panel (b) shows the observed factor analysis eigenvalues and the 95th-percentile parallel analysis reference values. The vertical line marks the three retained dimensions.}
\label{fig:protect-dimension}
\end{figure}

Figure~\ref{fig:protect-dimension} shows the dependence structure of the 11 phthalate metabolites and the parallel analysis used to select the latent dimension in Section~\mainref{subsec:protect-dimension}.

\subsection{Sensitivity to covariate adjustment}
\label{app:protect-sensitivity}

\begin{figure}[!htbp]
\centering
\includegraphics[width=\textwidth]
  {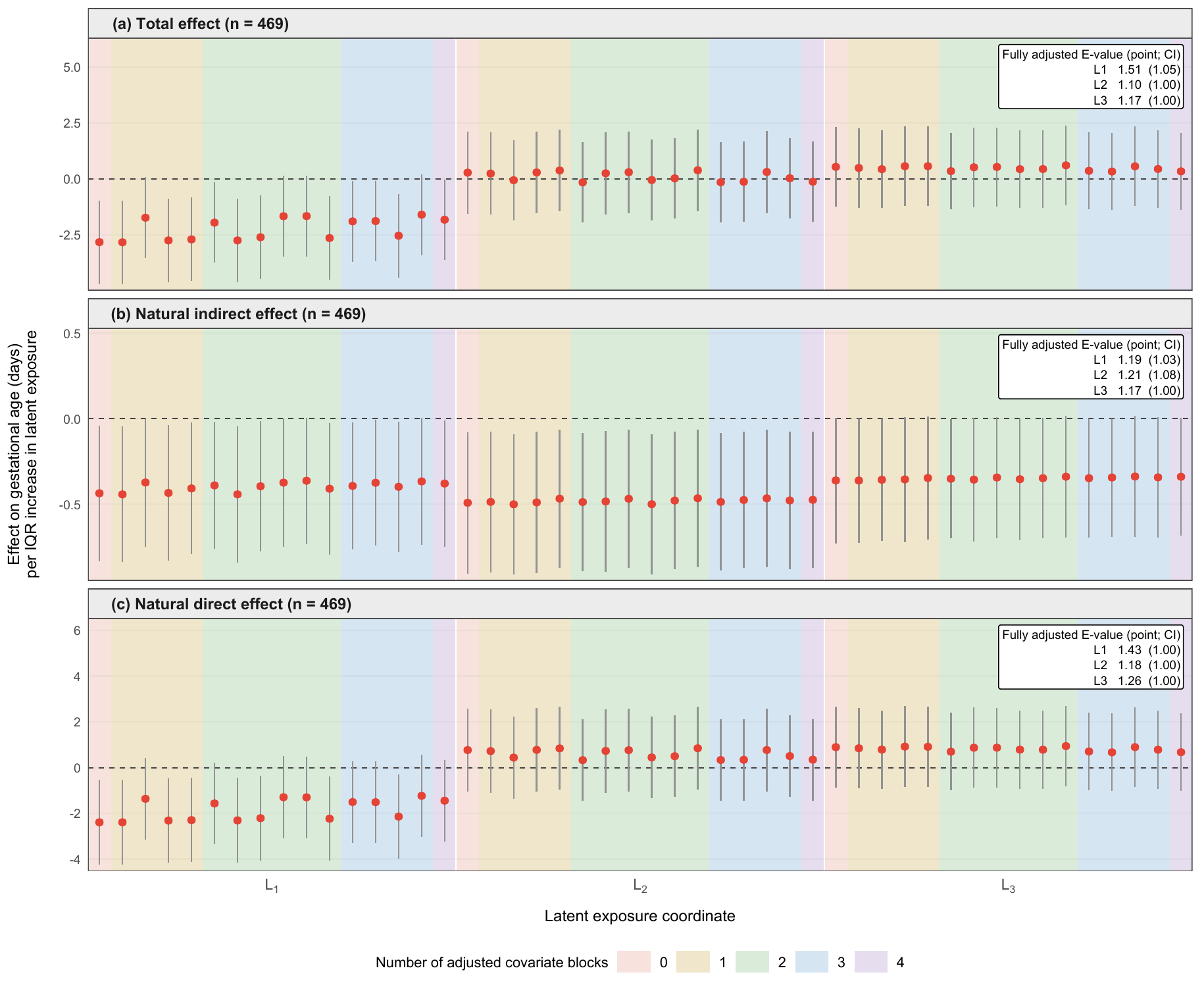}
\caption{Sensitivity of the PROTECT joint maximum likelihood estimates to covariate adjustment: (a) total, (b) natural indirect, and (c) natural direct effects in the mediation sample ($n=469$). Points and bars show effects on gestational age (days) per IQR increase in each latent coordinate and $95\%$ confidence intervals. Within each coordinate, the 16 adjustment sets are the subsets of age, education, BMI, and parity, ordered by the number of covariates included (background colours). Annotations give approximate E-values for the fully adjusted point estimates and confidence intervals in parentheses.}
\label{fig:protect-sensitivity}
\end{figure}

Figure~\ref{fig:protect-sensitivity} shows the joint maximum likelihood estimates of the total, natural indirect, and natural direct effects for all 16 subsets of the four baseline covariates, discussed in Section~\mainref{subsec:protect-mediation}.

\subsection{Implementation details for the PROTECT analysis}
\label{app:protect-implementation}
\mbox{}\\

\textbf{Structural sufficiency tests.}
Maternal age, educational attainment, pre-pregnancy body mass index, and parity enter $\mathbf C$ as nine indicator variables, with the first category of each covariate as the reference. The five tests otherwise follow Appendix~\ref{app:sim-implementation}, with the following specifications. LRT and GSc are computed from \texttt{lavaan} fits to the OLS residuals of the exposures, mediator, and outcome on an intercept and $\mathbf C$, with a lower triangular zero pattern on $\Lambda$ removing rotational indeterminacy. For PCov, KCov, and KCI, the loading space is estimated as in Appendix~\ref{app:pcov-if}, using a principal component starting value and four randomly perturbed starting values. The covariate kernel is applied to the nine indicators, and the $(M,Y)$ kernel to standardized log 15-oxoETE and gestational age, each with the median heuristic bandwidth. For KCI, we fix the exposure ridge parameter and bandwidth at $\lambda_{\mathbf R}=10$ and $s_\kappa=2.436$ by applying the pilot procedure in Appendix~\ref{app:sim-implementation} to 200 replications of the Gaussian benchmark (N1) in Section~\mainref{sim-test} with $n=469$, so that the exposure smoother depends only on $\mathbf C$, as Lemma~\mainref{lem:kci} requires.

\textbf{Interval estimation.}
Joint maximum likelihood intervals for the natural effects are Wald intervals with delta-method standard errors from the inverse expected information. The proportion of the \(L_1\) total effect mediated through 15-oxoETE is the plug-in value \(\mathrm{NIE}_1/\mathrm{TE}_1\). For naive two-stage estimation, the standard error of $\mathrm{NIE}_j=\alpha_{L,j}\beta_M$ is computed by the first-order delta method from the OLS variances of $\widehat\alpha_{L,j}$ and $\widehat\beta_M$, treating the factor scores as fixed and the two regressions as independent. The standard error of $\mathrm{TE}_j$ is computed in the same way, also using the covariance between $\widehat\beta_{L,j}$ and $\widehat\beta_M$ in the outcome regression, and all naive intervals are Wald intervals.

\subsection{Preterm birth as a binary outcome}
\label{app:protect-ptb}

\begin{figure}[!htbp]
\centering
\begin{subfigure}[t]{0.32\textwidth}
\centering
\includegraphics[width=\textwidth]{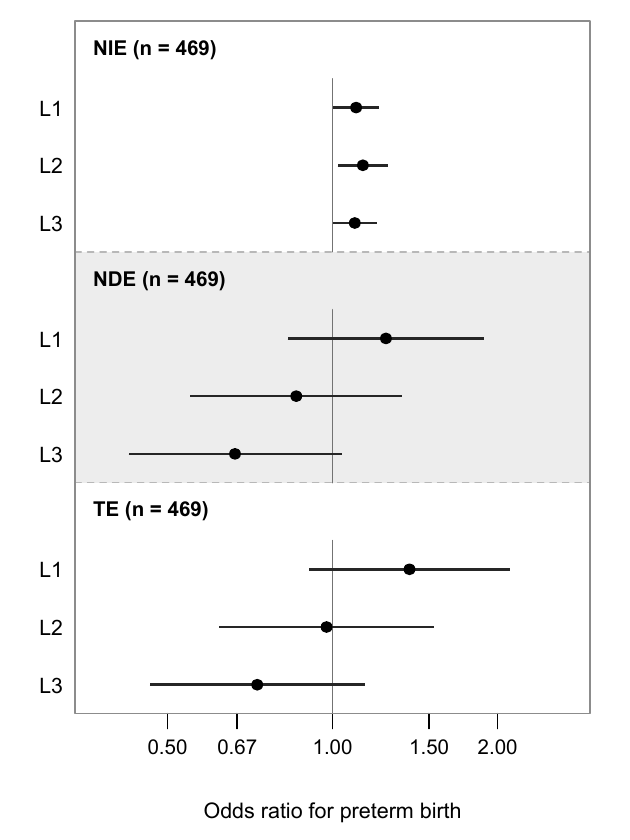}
\caption{Naive two-stage}
\end{subfigure}
\hfill
\begin{subfigure}[t]{0.32\textwidth}
\centering
\includegraphics[width=\textwidth]{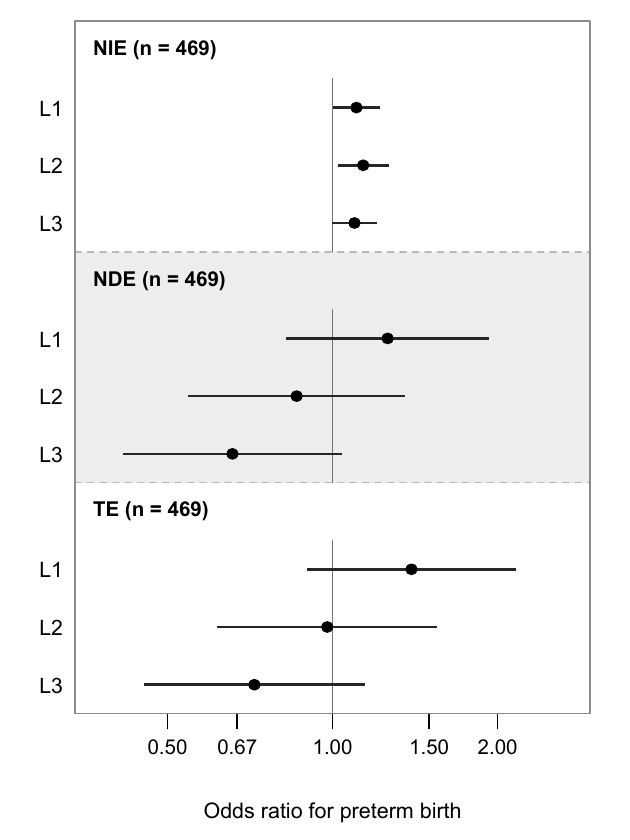}
\caption{Joint maximum likelihood}
\end{subfigure}
\hfill
\begin{subfigure}[t]{0.32\textwidth}
\centering
\includegraphics[width=\textwidth]{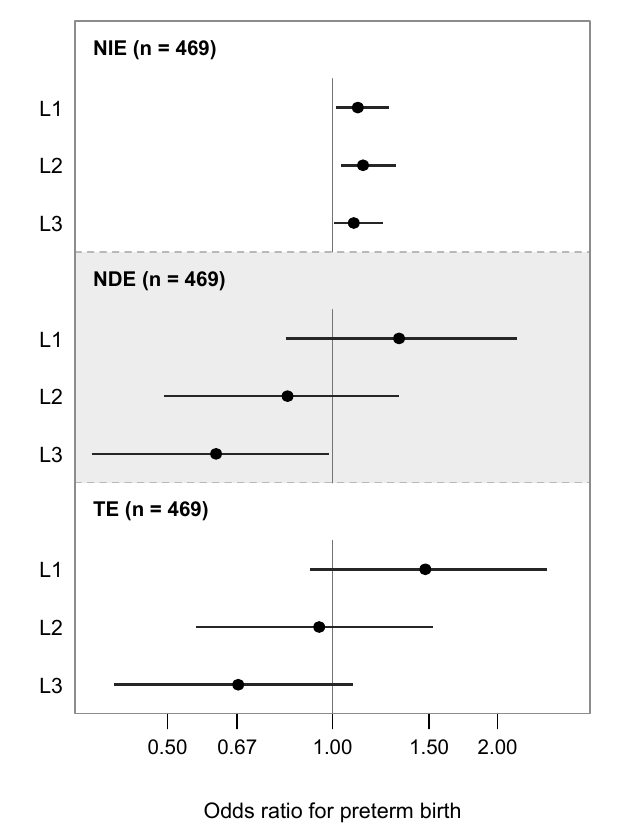}
\caption{Joint Bayesian}
\end{subfigure}
\caption{Effect estimates for preterm birth in PROTECT under the three estimation procedures. Effects are odds ratios of preterm birth for an IQR increase in the corresponding latent coordinate, holding baseline covariates fixed. Each panel presents natural indirect effects, natural direct effects, and total effects estimated in the mediation sample (\(n=469\), 53 preterm births). Points denote estimates and horizontal lines denote \(95\%\) confidence intervals in panels (a) and (b) and \(95\%\) credible intervals in panel (c).}
\label{fig:protect-ptb-effects}
\end{figure}

We repeat the analysis in Section~\mainref{sec:protect} with preterm birth, defined as delivery before 37 weeks, as the outcome $Y\in\{0,1\}$. In the mediation sample, 53 of the 469 participants ($11.3\%$) deliver preterm. The exposures, mediator, baseline covariates, latent dimension, and loading restrictions remain the same.

\textbf{Model and effects.}
We keep the exposure model \maineqref{eq:linear-model} and the mediator model in Section~\mainref{subsec:parametric}, and replace the outcome model by the logistic model
\[
\operatorname{logit}P(Y=1\mid\mathbf L,M,\mathbf C)
=\boldsymbol\beta_L^\top\mathbf L+\beta_M M+\boldsymbol\beta_C^\top\mathbf C.
\]
For an IQR increase in latent coordinate $j$, holding the baseline covariates fixed, we report the natural indirect, natural direct, and total effects as odds ratios,
\[
\mathrm{OR}^{\mathrm{NIE}}_j=\exp(1.349\,\alpha_{L,j}\beta_M),
\quad
\mathrm{OR}^{\mathrm{NDE}}_j=\exp(1.349\,\beta_{L,j}),
\quad
\mathrm{OR}^{\mathrm{TE}}_j=\mathrm{OR}^{\mathrm{NIE}}_j\,\mathrm{OR}^{\mathrm{NDE}}_j.
\]
These expressions are approximations that hold when the outcome is rare \citep{vanderweele2010odds}.

\textbf{Structural sufficiency tests.}
PCov, KCov, and KCI do not rely on Gaussian assumptions on the mediator or outcome, and we apply them with the preterm birth indicator as $Y$. The implementation follows Appendix~\ref{app:protect-implementation}, except that PCov centres the outcome by its fitted probability from a logistic regression on $\mathbf C$. None of the three tests rejects structural sufficiency, with $p=0.513$ for PCov, $p=0.318$ for KCov, and $p=0.358$ for KCI. With OLS centring of the outcome, PCov gives $p=0.494$.

\textbf{Estimation.}
We adapt the three procedures in Section~\mainref{subsec:estimation-procedures} to the logistic outcome model. Naive two-stage estimation computes the factor scores as before and fits the outcome model by logistic regression of $Y$ on the scores, the mediator, and $\mathbf C$. Joint maximum likelihood maximizes the observed-data likelihood in Section~\mainref{subsec:estimation-procedures} with a Bernoulli density for the outcome, and estimates the conditional means jointly with the other parameters. Given $\mathbf X$, $M$, and $\mathbf C$, the outcome probability depends on the latent exposure only through $\boldsymbol\beta_L^\top\boldsymbol\eta$, and we compute the resulting one-dimensional normal integral by Gauss--Hermite quadrature with 30 nodes. Standard errors are calculated by the delta method from the inverse observed information. Joint Bayesian estimation keeps the priors in Section~\mainref{subsec:estimation-procedures} and adds P\'olya--Gamma data augmentation \citep{polson2013bayesian} to the Gibbs sampler in Appendix~\ref{app:estimation}, under which all full conditional distributions remain available in closed form. We report posterior medians of the odds ratios with $95\%$ equal-tailed credible intervals. All intervals are computed on the log odds ratio scale.

\textbf{Effect estimates.}
Figure~\ref{fig:protect-ptb-effects} presents the estimated odds ratios. The natural indirect effect odds ratios are above 1 for all three coordinates, and their intervals exclude 1 for \(L_1\) and \(L_2\) under all three procedures. The joint maximum likelihood estimates are $1.11$ (95\% CI: $1.00,1.22$) for \(L_1\), whose interval only narrowly excludes 1, and $1.14$ (95\% CI: $1.02,1.27$) for \(L_2\). This suggests that exposure from the sources that \(L_1\) and \(L_2\) may represent, such as paints and adhesives for \(L_1\) and food packaging for \(L_2\) (Section~\mainref{subsec:protect-mediation}), may increase the odds of preterm birth through 15-oxoETE, although the total effect odds ratio of \(L_2\) is close to 1.

With a modest sample size and relatively small number of preterm births, the total and natural direct effects are estimated with less precision. For example, under joint maximum likelihood, the total effect odds ratio of \(L_1\) is $1.39$ (95\% CI: $0.90,2.16$). It has the same direction as the total effect of \(L_1\) on gestational age, but with an interval that includes 1.

\subsection{Power of the structural sufficiency tests in PROTECT}
\label{app:protect-power}

None of the five tests rejects structural sufficiency for gestational age in the mediation sample (Table~\mainref{tab:protect-ss}), and none of PCov, KCov, and KCI rejects it for preterm birth (Appendix~\ref{app:protect-ptb}). A nonrejection is informative only about violations that it could have detected. We therefore conduct a simulation study designed to mimic the PROTECT data used for analysis to assess which violations the tests can detect in data of this size and structure, as well as the robustness of the effect estimates to the violations that they miss. The design follows Section~\mainref{sim-test}, except that the data-generating parameters come from the PROTECT analysis estimates and the violation directions include each of the 11 metabolites.

\textbf{Data-generating settings.}
In the null setting (P0) for gestational age, we generate $n=469$ participants from the Gaussian SEM in Section~\mainref{subsec:parametric}, with the parameters estimated by joint maximum likelihood in the PROTECT analysis. Since $\Pi$ and $\Gamma$ are not separately identified (Appendix~\ref{app:estimation}), we write the model in terms of $\boldsymbol\eta=\mathbf L-\Pi\mathbf C$,
\[
\begin{aligned}
\mathbf X&=\boldsymbol\nu+\widetilde\Gamma\mathbf C+\Lambda\boldsymbol\eta+\boldsymbol\delta,\\
M&=\alpha_0+\widetilde{\boldsymbol\alpha}_C^\top\mathbf C+\boldsymbol\alpha_L^\top\boldsymbol\eta+\varepsilon_M,\\
Y&=\beta_0+\widetilde{\boldsymbol\beta}_C^\top\mathbf C+\boldsymbol\beta_L^\top\boldsymbol\eta+\beta_M M+\varepsilon_Y,
\end{aligned}
\]
where $\boldsymbol\eta\sim\mathcal N_3(\mathbf0,I_3)$, $\boldsymbol\delta\sim\mathcal N_{11}(\mathbf0,\Theta)$, $\varepsilon_M\sim\mathcal N(0,\sigma_M^2)$, and $\varepsilon_Y\sim\mathcal N(0,\sigma_Y^2)$ are mutually independent and independent of $\mathbf C$. The covariate coefficients $\widetilde\Gamma=\Gamma+\Lambda\Pi$, $\widetilde{\boldsymbol\alpha}_C$, and $\widetilde{\boldsymbol\beta}_C$ absorb the dependence of $\mathbf L$ on $\mathbf C$. They and the intercepts are set so that the conditional means of $\mathbf X$, $M$, and $Y$ given $\mathbf C$ equal their OLS fits in the mediation sample. Each replication draws the 469 covariate vectors with replacement from the mediation sample, coded as the nine indicators in Appendix~\ref{app:protect-implementation}. For preterm birth, the outcome model is replaced by
\[
\operatorname{logit}P(Y=1\mid\boldsymbol\eta,M,\mathbf C)=\beta_0+\widetilde{\boldsymbol\beta}_C^\top\mathbf C+\boldsymbol\beta_L^\top\boldsymbol\eta+\beta_M M,
\]
and all parameters, including those of the exposure and mediator models, are the joint maximum likelihood estimates in Appendix~\ref{app:protect-ptb}. Structural sufficiency, (E1), and (E$\infty$) hold in P0. 

The alternative settings modify P0 through $u=\boldsymbol\alpha_X^\top\boldsymbol\delta/(\boldsymbol\alpha_X^\top\Theta\boldsymbol\alpha_X)^{1/2}$, as in Section~\mainref{sim-test} (Table~\ref{tab:protect-power-settings}). To represent a dependence on a single metabolite that the latent exposures do not capture, we set the direction $\boldsymbol\alpha_X$ of the violation to $\mathbf e_j$, the $j$th unit vector, for each of the 11 metabolites, and label it by the metabolite. We also include the alternating direction $\boldsymbol\alpha_X=11^{-1/2}(1,-1,1,\ldots,1)^\top$ used in Section~\mainref{sim-test}, with the metabolites ordered as in Table~\ref{tab:protect-metabolites}. Settings V1--V3 modify the mediator model as in Section~\mainref{sim-test}, and the outcome is then generated from the modified mediator. Setting V1-Y instead adds $\theta u$ to the gestational age model and represents a direct effect of the metabolite-specific variation on gestational age. We measure the size of each violation by its violation share $\rho^2$. Each setting adds a violation term involving $u$ to one equation, the mediator equation in V1--V3 and the gestational age equation in V1-Y. Given the other variables in that equation, the modified variable varies only through the violation term and the error, and $\rho^2$ is the proportion of this variation that is due to the violation term. It is therefore the partial $R^2$ of the violation term. With $\mu_M=\alpha_0+\widetilde{\boldsymbol\alpha}_C^\top\mathbf C+\boldsymbol\alpha_L^\top\boldsymbol\eta$ and $\mu_Y=\beta_0+\widetilde{\boldsymbol\beta}_C^\top\mathbf C+\boldsymbol\beta_L^\top\boldsymbol\eta+\beta_M M$, the modified equations and their violation shares are
\[
\begin{aligned}
&\text{V1:} && M=\mu_M+\theta u+\varepsilon_M, && \rho^2=\frac{\theta^2}{\theta^2+\sigma_M^2},\\
&\text{V2:} && M=\mu_M+\varepsilon_M+\theta u\,\varepsilon_M, && \rho^2=\frac{\theta^2\sigma_M^2}{\theta^2\sigma_M^2+\sigma_M^2}=\frac{\theta^2}{1+\theta^2},\\
&\text{V3:} && M=\mu_M+\theta(u^2-1)/\sqrt2+\varepsilon_M, && \rho^2=\frac{\theta^2}{\theta^2+\sigma_M^2},\\
&\text{V1-Y:} && Y=\mu_Y+\theta u+\varepsilon_Y, && \rho^2=\frac{\theta^2}{\theta^2+\sigma_Y^2}.
\end{aligned}
\]
The violation term has variance $\theta^2$ in V1, V3, and V1-Y and $\theta^2\sigma_M^2$ in V2, and it is uncorrelated with the error, because $u$ is standard normal and independent of $\boldsymbol\eta$, $\mathbf C$, $\varepsilon_M$, and $\varepsilon_Y$. For each value of $\rho^2$, we set $\theta$ by solving these equations (Table~\ref{tab:protect-power-settings}). For V1 and V1-Y, $\rho$ is the partial correlation between $u$ and the modified variable given the other variables in its equation. For example, $\rho^2=0.05$ corresponds to a partial correlation of $0.22$, to $\theta=0.22$ on the scale of standardized log 15-oxoETE under V1, and to $\theta=0.43$ weeks of gestational age under V1-Y.

We use $\rho^2$ instead of $\theta$ here because the error variances in PROTECT differ from 1 and V1-Y is on the scale of weeks, which would make values of $\theta$ incomparable across settings. In Section~\mainref{sim-test}, where $\sigma_M^2=\sigma_Y^2=1$, the violation share is $\rho^2=\theta^2/(1+\theta^2)$ in all three settings, so that $\theta$ there and $\rho^2$ here represent the same quantity on different scales. We use $\rho^2\in\{0.005,0.01,0.025,0.05,0.10,0.20,0.40\}$, with 5000 replications for P0 and 1000 replications for each combination of setting, direction, and $\rho^2$.

\begin{table}[!htbp]
\caption{Data-generating settings in the PROTECT power study.}
\label{tab:protect-power-settings}
\centering
\footnotesize
\begin{tabular}{llll}
\toprule
Setting & Change from P0 & Outcome & $\theta$ for violation share $\rho^2$\\
\midrule
P0 & --- & GA, PTB & ---\\
\addlinespace
V1 & Add $\theta u$ to the mediator model & GA, PTB & $\sigma_M\{\rho^2/(1-\rho^2)\}^{1/2}$\\
V2 & Replace $\varepsilon_M$ by $(1+\theta u)\varepsilon_M$ & GA, PTB & $\{\rho^2/(1-\rho^2)\}^{1/2}$\\
V3 & Add $\theta(u^2-1)/\sqrt2$ to the mediator model & GA, PTB & $\sigma_M\{\rho^2/(1-\rho^2)\}^{1/2}$\\
V1-Y & Add $\theta u$ to the GA model & GA & $\sigma_Y\{\rho^2/(1-\rho^2)\}^{1/2}$\\
\bottomrule
\end{tabular}

\smallskip
\begin{minipage}{0.95\textwidth}
\scriptsize GA, gestational age; PTB, preterm birth. P0 is the Gaussian SEM with the joint maximum likelihood estimates from PROTECT, with a logistic outcome model for PTB. The violation term is $u=\boldsymbol\alpha_X^\top\boldsymbol\delta/(\boldsymbol\alpha_X^\top\Theta\boldsymbol\alpha_X)^{1/2}$, with $\boldsymbol\alpha_X$ equal to the unit vector of one of the 11 metabolites or to the alternating direction. The violation share $\rho^2$ is the share of the residual variance of the modified variable, given the other variables in its equation, that is due to the term involving $u$. In V1--V3, the outcome is generated from the modified mediator.
\end{minipage}
\end{table}

\textbf{Methods and evaluation.}
In each replication, we apply the tests as in the PROTECT analysis (Appendix~\ref{app:protect-implementation}), including $d=3$, the loading-space corrections, kernel ridge regression centring of the $(M,Y)$ features for KCov and KCI, median heuristic bandwidths computed in each replication, and the fixed KCI constants $\lambda_{\mathbf R}=10$ and $s_\kappa=2.436$. For preterm birth, we apply PCov, KCov, and KCI with the binary outcome as $Y$, with the outcome centred by logistic regression on $\mathbf C$ for PCov. The type I error rate is the proportion of the 5000 replications of P0 with $p\leq0.05$. We report two versions of power. The level-calibrated power compares the tests at a common empirical null rejection rate, as in Section~\mainref{sim-test}. The nominal-level power compares each $p$-value with $0.05$, as in the PROTECT analysis, and describes how often that analysis would detect the violation. Let $\mathcal B_t$ be the set of replications in which test $t$ can be computed, out of the 1000 generated for an alternative setting, and let $B_t$ be their number. Then
\[
\text{Power}^{\mathrm{cal}}_{t}
=\frac{1}{B_t}\sum_{b\in\mathcal B_t}
\mathbb I\!\left\{p_{t,b}^{(1)}\leq\widehat a_t\right\},
\quad
\text{Power}^{\mathrm{nom}}_{t}
=\frac{1}{B_t}\sum_{b\in\mathcal B_t}
\mathbb I\!\left\{p_{t,b}^{(1)}\leq0.05\right\},
\]
where $p_{t,b}^{(1)}$ is the $p$-value of test $t$ in replication $b$ of an alternative setting and $\widehat a_t$ is the empirical fifth percentile of the 5000 $p$-values of test $t$ in P0 for the same outcome. Every test can be computed in all 5000 replications of P0. In the alternative settings, $B_t$ is below 990 only for LRT and GSc under V1 and V1-Y at large violation shares, as discussed below.

To summarize each power curve by one number, we define $\rho^2_{80}$ as the violation share at which the power first reaches $0.80$, for each test, setting, and direction. Because the power is estimated only at the seven grid values of $\rho^2$, we interpolate linearly on the log scale. If the power first reaches $0.80$ between grid values $r_k$ and $r_{k+1}$, with estimated power $\psi_k<0.80\leq\psi_{k+1}$, then
\[
\log\rho^2_{80}=\log r_k+\frac{0.80-\psi_k}{\psi_{k+1}-\psi_k}\,(\log r_{k+1}-\log r_k).
\]
We report $\rho^2_{80}$ for both versions of power, and as $>40\%$ when the power stays below $0.80$ at $\rho^2=0.40$.

In each replication, we also compute the naive two-stage and joint maximum likelihood estimates of the natural indirect, natural direct, and total effects of an IQR increase in each latent coordinate, in weeks for gestational age and on the log odds ratio scale for preterm birth. We omit joint Bayesian estimation because of its computational cost. The true effects in every setting are those implied by the P0 parameters, that is, the joint maximum likelihood estimates from the PROTECT analysis. For each estimator, we report the bias, the mean of the estimates minus the true effect, relative to the empirical standard error, the standard deviation of the estimates across replications.

\begin{table}[!htbp]
\caption{Empirical type I error rates (\%) of the structural sufficiency tests in the null setting P0 of the PROTECT power study.}
\label{tab:protect-power-size}
\centering
\footnotesize
\begin{tabular}{lcc}
\toprule
Test & Gestational age & Preterm birth\\
\midrule
LRT  & 6.06 (5.43, 6.76) & ---\\
GSc  & 5.32 (4.73, 5.98) & ---\\
PCov & 4.78 (4.22, 5.41) & 4.48 (3.94, 5.09)\\
KCov & 4.98 (4.41, 5.62) & 5.12 (4.54, 5.77)\\
KCI  & 4.52 (3.98, 5.13) & 4.20 (3.68, 4.79)\\
\bottomrule
\end{tabular}

\smallskip
\begin{minipage}{0.6\textwidth}
\scriptsize Each rate is based on 5000 replications at the nominal $5\%$ level, with the $95\%$ Wilson interval in parentheses.
\end{minipage}
\end{table}

\textbf{Type I error.}
All five tests have type I error rates close to the nominal $5\%$ level in P0 (Table~\ref{tab:protect-power-size}). For gestational age, only the Wilson interval of LRT excludes $5\%$. As in the Gaussian benchmark N1 at $n=500$ (Section~\mainref{sim-test}), LRT shows mild inflation ($6.06\%$) and KCI is slightly conservative ($4.52\%$). For preterm birth, PCov and KCov reject in $4.48\%$ and $5.12\%$ of the null replications, and KCI is slightly conservative ($4.20\%$).

\begin{table}[!htbp]
\caption{Violation share $\rho^2_{80}$ (\%) at which the level-calibrated power reaches $0.80$ for gestational age under linear violations through the mediator (V1) and through gestational age (V1-Y), by direction, in the PROTECT power study.}
\label{tab:protect-power-linear}
\centering
\footnotesize
\setlength{\tabcolsep}{4pt}
\begin{tabular}{lcccccccccc}
\toprule
& \multicolumn{5}{c}{V1: mediator} & \multicolumn{5}{c}{V1-Y: gestational age}\\
\cmidrule(lr){2-6}\cmidrule(lr){7-11}
Direction & LRT & GSc & PCov & KCov & KCI & LRT & GSc & PCov & KCov & KCI\\
\midrule
MEP & 4.3 & 4.2 & 4.5 & 3.6 & 3.8 & 4.3 & 4.2 & 4.4 & 3.6 & 3.8 \\
MBZP & 4.3 & 4.2 & 4.6 & 4.3 & 4.4 & 4.4 & 4.4 & 4.5 & 4.3 & 4.4 \\
MEHP & 4.3 & 4.3 & 4.5 & 7.2 & 7.0 & 4.3 & 4.3 & 4.5 & 7.5 & 7.4 \\
MIBP & 4.6 & 4.5 & 4.8 & 5.4 & 5.5 & 4.6 & 4.6 & 4.8 & 5.5 & 5.5 \\
MECPP & 4.6 & 4.6 & 4.8 & 26.2 & 22.9 & 4.6 & 4.6 & 4.8 & 25.7 & 21.8 \\
MCNP & 4.6 & 4.6 & 4.8 & 6.1 & 6.0 & 4.7 & 4.7 & 5.2 & 6.3 & 6.4 \\
MEHHP & 6.3 & 6.1 & 6.5 & $>40$ & $>40$ & 6.0 & 5.9 & 6.4 & $>40$ & $>40$ \\
MCPP & 6.4 & 6.4 & 6.7 & 11.5 & 10.5 & 6.0 & 5.9 & 6.4 & 10.8 & 10.0 \\
MCOP & 11.6 & 11.5 & 12.5 & 21.4 & 19.6 & 12.4 & 11.8 & 13.4 & 22.4 & 20.5 \\
MEOHP & 13.0 & 13.0 & 13.4 & $>40$ & $>40$ & 12.3 & 12.0 & 13.1 & $>40$ & $>40$ \\
MBP & $>40$ & $>40$ & $>40$ & $>40$ & $>40$ & $>40$ & $>40$ & $>40$ & $>40$ & $>40$ \\
\addlinespace
Alternating & 4.7 & 4.7 & 4.9 & 5.0 & 5.3 & 4.7 & 4.6 & 4.9 & 5.5 & 5.7 \\
\bottomrule
\end{tabular}

\smallskip
\begin{minipage}{0.95\textwidth}
\scriptsize Metabolite directions are ordered by the level-calibrated $\rho^2_{80}$ of LRT under V1. $\rho^2_{80}$ is interpolated in $\log\rho^2$ over the grid $\{0.5,1,2.5,5,10,20,40\}\%$, with 1000 replications per grid value, and $>40$ indicates that the power stays below $0.80$ at $\rho^2=40\%$. A violation share $\rho^2$ corresponds to a partial correlation $\rho$ between the metabolite-specific variation and the modified variable.
\end{minipage}
\end{table}

\begin{figure}[p]
\centering
\includegraphics[width=\textwidth]{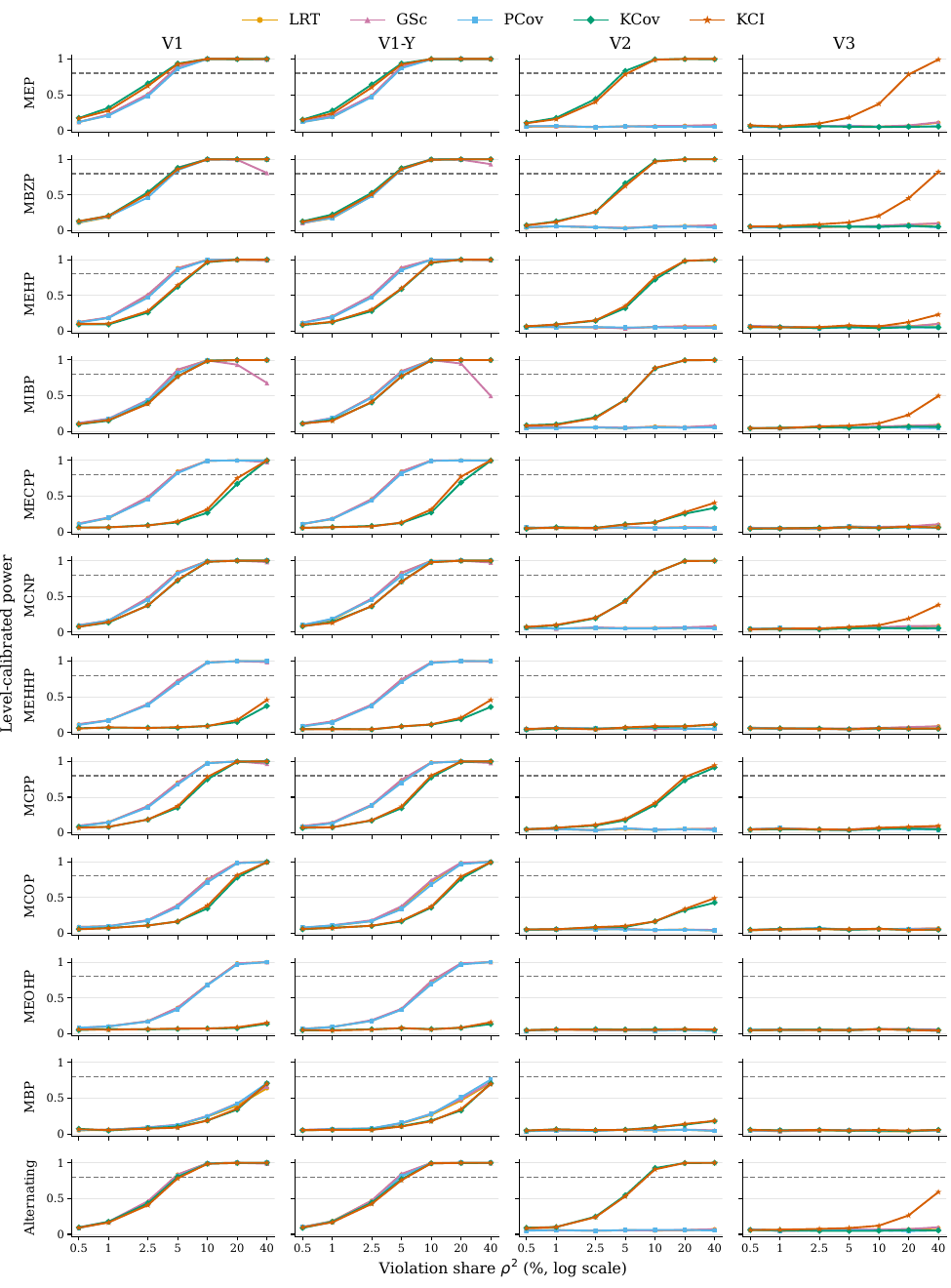}
\caption{Level-calibrated power of the structural sufficiency tests against the violation share $\rho^2$ for gestational age in the PROTECT power study, by direction (rows, ordered as in Table~\ref{tab:protect-power-linear}) and setting (columns). Each point is based on the $B_t$ replications in which the test can be computed, and dashed lines mark a power of $0.80$. LRT, Gaussian likelihood ratio test; GSc, Gaussian score test; PCov, projected covariance test; KCov, kernel covariance test; KCI, kernel conditional independence test.}
\label{fig:protect-power-cal}
\end{figure}

\textbf{Linear violations (V1 and V1-Y).}
LRT, GSc, and PCov detect a linear dependence on the metabolite-specific variation of most single metabolites when it explains about $5\%$ of the residual variance (Table~\ref{tab:protect-power-linear} and Figure~\ref{fig:protect-power-cal}). For eight of the 11 metabolites, $\rho^2_{80}$ ranges from $4.2\%$ to $6.7\%$ under V1 and from $4.2\%$ to $6.4\%$ under V1-Y, which correspond to partial correlations of $0.20$--$0.26$. For MCOP and MEOHP, $\rho^2_{80}$ ranges from $11.5\%$ to $13.4\%$, and for MBP the power of every test stays below $0.80$ at $\rho^2=0.40$, with a maximum of $0.76$. MBP, MCOP, and MEOHP are the anchor indicators of $L_1$, $L_2$, and $L_3$ (Section~\mainref{subsec:protect-dimension}). Their metabolite-specific variation is presumably hard to separate from the corresponding latent coordinate because the predictors of these coordinates rely heavily on them. A dependence of 15-oxoETE or gestational age on the metabolite-specific variation of MBP, for example, is therefore nearly indistinguishable from a dependence on $L_1$.

KCov and KCI have $\rho^2_{80}$ similar to those of LRT, GSc, and PCov for MEP and MBZP ($3.6\%$--$4.4\%$) but are less powerful in the other directions, and their power stays below $0.80$ for MEHHP, MEOHP, and MBP. For MECPP, $\rho^2_{80}$ under V1 is $4.6\%$--$4.8\%$ for LRT, GSc, and PCov but $26.2\%$ for KCov and $22.9\%$ for KCI. LRT, GSc, and PCov standardize the estimated covariance by its estimated variance, and KCov and KCI do not. The metabolite-specific variances $\Theta_{jj}$ of MECPP, MEHHP, and MEOHP are small ($0.10$ or less), which presumably explains the low power of the kernel tests in these directions. In the directions of MBZP, MCPP, and MIBP, the Gaussian SEM fits of LRT and GSc fail in up to $60\%$ of the replications at $\rho^2=0.40$ and in up to $25\%$ at $\rho^2=0.20$, and their power at these violation shares is based on the remaining replications. Among these, LRT rejects in every replication, but the power of GSc falls to as low as $0.50$. This is presumably because the score test evaluates the information matrix at the fit under structural sufficiency, which is badly misspecified in these cases, and score tests can lose power far from the null \citep{freedman2007score}.

\begin{table}[!htbp]
\caption{Violation share $\rho^2_{80}$ (\%) at which the level-calibrated power reaches $0.80$ for linear violations with preterm birth and for variance (V2) and quadratic (V3) violations, by direction, in the PROTECT power study.}
\label{tab:protect-power-other}
\centering
\footnotesize
\setlength{\tabcolsep}{4pt}
\begin{tabular}{lccccccccc}
\toprule
& \multicolumn{3}{c}{V1: PTB} & \multicolumn{2}{c}{V2: GA} & \multicolumn{2}{c}{V2: PTB} & V3: GA & V3: PTB\\
\cmidrule(lr){2-4}\cmidrule(lr){5-6}\cmidrule(lr){7-8}\cmidrule(lr){9-9}\cmidrule(lr){10-10}
Direction & PCov & KCov & KCI & KCov & KCI & KCov & KCI & KCI & KCI\\
\midrule
MEP & 4.4 & 3.7 & 3.9 & 4.7 & 5.3 & 3.9 & 4.0 & 21.2 & 21.4 \\
MBZP & 4.3 & 4.3 & 4.3 & 6.8 & 7.1 & 4.9 & 5.0 & 38.2 & 36.0 \\
MEHP & 4.5 & 7.7 & 7.2 & 12.3 & 11.4 & 8.6 & 8.2 & $>40$ & $>40$ \\
MIBP & 4.6 & 5.4 & 5.2 & 8.8 & 8.7 & 6.4 & 6.3 & $>40$ & $>40$ \\
MECPP & 4.8 & 27.8 & 23.0 & $>40$ & $>40$ & $>40$ & $>40$ & $>40$ & $>40$ \\
MCNP & 5.1 & 6.9 & 6.6 & 9.5 & 9.5 & 7.3 & 7.2 & $>40$ & $>40$ \\
MEHHP & 6.3 & $>40$ & $>40$ & $>40$ & $>40$ & $>40$ & $>40$ & $>40$ & $>40$ \\
MCPP & 6.0 & 11.7 & 10.4 & 25.7 & 21.6 & 15.2 & 14.2 & $>40$ & $>40$ \\
MCOP & 12.2 & 24.5 & 21.2 & $>40$ & $>40$ & $>40$ & $>40$ & $>40$ & $>40$ \\
MEOHP & 12.6 & $>40$ & $>40$ & $>40$ & $>40$ & $>40$ & $>40$ & $>40$ & $>40$ \\
MBP & $>40$ & $>40$ & $>40$ & $>40$ & $>40$ & $>40$ & $>40$ & $>40$ & $>40$ \\
\addlinespace
Alternating & 4.6 & 5.3 & 5.2 & 7.9 & 8.2 & 5.9 & 6.2 & $>40$ & $>40$ \\
\bottomrule
\end{tabular}

\smallskip
\begin{minipage}{0.95\textwidth}
\scriptsize GA, gestational age; PTB, preterm birth. Directions follow the order in Table~\ref{tab:protect-power-linear}. Under V2 and V3, the power of LRT, GSc, and PCov stays below $0.13$ in every direction, as does the power of KCov under V3, and these columns are omitted. Other details are as in Table~\ref{tab:protect-power-linear}.
\end{minipage}
\end{table}

\textbf{Variance and quadratic violations (V2 and V3).}
As in Section~\mainref{sim-test}, only KCov and KCI detect variance violations (Table~\ref{tab:protect-power-other} and Figure~\ref{fig:protect-power-cal}). For gestational age, their $\rho^2_{80}$ ranges from $4.7\%$ to $12.3\%$ for MEP, MBZP, MEHP, MIBP, MCNP, and the alternating direction and from $21.6\%$ to $25.7\%$ for MCPP, and their power stays below $0.80$ for MECPP, MEHHP, MCOP, MEOHP, and MBP. The five metabolites in the first group have the largest metabolite-specific variances ($0.40$--$0.83$), compared with $0.24$ for MCPP and $0.17$ or less for the other five. Only KCI detects quadratic violations, and only for MEP and MBZP, the two metabolites with the largest metabolite-specific variances, with $\rho^2_{80}$ of $21.2\%$ and $38.2\%$ for gestational age.

\textbf{Preterm birth.}
The tests have similar power for preterm birth and gestational age (Tables~\ref{tab:protect-power-linear} and~\ref{tab:protect-power-other}), presumably because V1--V3 act on the mediator, which is the same for both outcomes. Under V1, for example, $\rho^2_{80}$ of PCov ranges from $4.3\%$ to $6.3\%$ for preterm birth and from $4.5\%$ to $6.7\%$ for gestational age across the eight metabolites other than the anchor indicators. The main difference is that KCov and KCI detect variance violations at smaller violation shares for preterm birth. For MEP, MBZP, MEHP, MIBP, MCNP, and the alternating direction, their $\rho^2_{80}$ under V2 ranges from $3.9\%$ to $8.6\%$ for preterm birth and from $4.7\%$ to $12.3\%$ for gestational age, and for MCPP it ranges from $14.2\%$ to $15.2\%$ and from $21.6\%$ to $25.7\%$.

\begin{table}[!htbp]
\caption{Violation share $\rho^2_{80}$ (\%) at which the nominal-level power reaches $0.80$ for gestational age under linear violations through the mediator (V1) and through gestational age (V1-Y), by direction, in the PROTECT power study.}
\label{tab:protect-power-linear-nominal}
\centering
\footnotesize
\setlength{\tabcolsep}{4pt}
\begin{tabular}{lcccccccccc}
\toprule
& \multicolumn{5}{c}{V1: mediator} & \multicolumn{5}{c}{V1-Y: gestational age}\\
\cmidrule(lr){2-6}\cmidrule(lr){7-11}
Direction & LRT & GSc & PCov & KCov & KCI & LRT & GSc & PCov & KCov & KCI\\
\midrule
MEP & 4.1 & 4.2 & 4.5 & 3.6 & 3.8 & 4.1 & 4.2 & 4.5 & 3.6 & 3.9 \\
MBZP & 4.1 & 4.2 & 4.7 & 4.3 & 4.5 & 4.2 & 4.3 & 4.5 & 4.3 & 4.5 \\
MEHP & 4.2 & 4.3 & 4.6 & 7.2 & 7.2 & 4.2 & 4.2 & 4.6 & 7.5 & 7.5 \\
MIBP & 4.4 & 4.4 & 4.9 & 5.5 & 5.8 & 4.4 & 4.5 & 4.9 & 5.5 & 5.7 \\
MECPP & 4.4 & 4.5 & 4.9 & 26.3 & 24.4 & 4.5 & 4.5 & 4.9 & 25.7 & 23.3 \\
MCNP & 4.4 & 4.5 & 4.9 & 6.1 & 6.3 & 4.5 & 4.6 & 5.3 & 6.3 & 6.5 \\
MEHHP & 5.8 & 5.9 & 6.6 & $>40$ & $>40$ & 5.5 & 5.7 & 6.5 & $>40$ & $>40$ \\
MCPP & 5.9 & 6.2 & 6.8 & 11.6 & 11.0 & 5.6 & 5.7 & 6.5 & 10.8 & 10.7 \\
MCOP & 11.0 & 11.3 & 12.7 & 21.4 & 20.4 & 11.6 & 11.5 & 13.5 & 22.5 & 21.6 \\
MEOHP & 12.3 & 12.8 & 13.5 & $>40$ & $>40$ & 11.4 & 11.8 & 13.4 & $>40$ & $>40$ \\
MBP & $>40$ & $>40$ & $>40$ & $>40$ & $>40$ & $>40$ & $>40$ & $>40$ & $>40$ & $>40$ \\
\addlinespace
Alternating & 4.4 & 4.6 & 4.9 & 5.0 & 5.6 & 4.4 & 4.5 & 4.9 & 5.5 & 5.8 \\
\bottomrule
\end{tabular}

\smallskip
\begin{minipage}{0.9\textwidth}
\scriptsize The nominal-level power is the proportion of replications with $p\leq0.05$, as in the PROTECT analysis. Directions follow the order in Table~\ref{tab:protect-power-linear}, and other details are as in that table.
\end{minipage}
\end{table}

\begin{table}[!htbp]
\caption{Violation share $\rho^2_{80}$ (\%) at which the nominal-level power reaches $0.80$ for linear violations with preterm birth and for variance (V2) and quadratic (V3) violations, by direction, in the PROTECT power study.}
\label{tab:protect-power-other-nominal}
\centering
\footnotesize
\setlength{\tabcolsep}{4pt}
\begin{tabular}{lccccccccc}
\toprule
& \multicolumn{3}{c}{V1: PTB} & \multicolumn{2}{c}{V2: GA} & \multicolumn{2}{c}{V2: PTB} & V3: GA & V3: PTB\\
\cmidrule(lr){2-4}\cmidrule(lr){5-6}\cmidrule(lr){7-8}\cmidrule(lr){9-9}\cmidrule(lr){10-10}
Direction & PCov & KCov & KCI & KCov & KCI & KCov & KCI & KCI & KCI\\
\midrule
MEP & 4.6 & 3.6 & 4.0 & 4.7 & 5.6 & 3.9 & 4.2 & 22.6 & 23.8 \\
MBZP & 4.5 & 4.3 & 4.5 & 6.8 & 7.4 & 4.9 & 5.5 & 39.8 & 38.1 \\
MEHP & 4.7 & 7.6 & 7.6 & 12.4 & 12.2 & 8.6 & 8.5 & $>40$ & $>40$ \\
MIBP & 4.7 & 5.4 & 5.6 & 8.8 & 8.9 & 6.4 & 6.7 & $>40$ & $>40$ \\
MECPP & 4.9 & 27.8 & 25.2 & $>40$ & $>40$ & $>40$ & $>40$ & $>40$ & $>40$ \\
MCNP & 5.5 & 6.9 & 6.9 & 9.5 & 9.8 & 7.3 & 7.6 & $>40$ & $>40$ \\
MEHHP & 6.5 & $>40$ & $>40$ & $>40$ & $>40$ & $>40$ & $>40$ & $>40$ & $>40$ \\
MCPP & 6.3 & 11.6 & 11.4 & 25.8 & 24.4 & 15.1 & 14.9 & $>40$ & $>40$ \\
MCOP & 12.7 & 24.3 & 23.5 & $>40$ & $>40$ & $>40$ & $>40$ & $>40$ & $>40$ \\
MEOHP & 13.3 & $>40$ & $>40$ & $>40$ & $>40$ & $>40$ & $>40$ & $>40$ & $>40$ \\
MBP & $>40$ & $>40$ & $>40$ & $>40$ & $>40$ & $>40$ & $>40$ & $>40$ & $>40$ \\
\addlinespace
Alternating & 4.7 & 5.2 & 5.7 & 8.0 & 8.4 & 5.9 & 6.5 & $>40$ & $>40$ \\
\bottomrule
\end{tabular}

\smallskip
\begin{minipage}{0.9\textwidth}
\scriptsize The nominal-level power is the proportion of replications with $p\leq0.05$, as in the PROTECT analysis. Other details are as in Table~\ref{tab:protect-power-other}.
\end{minipage}
\end{table}

\begin{figure}[p]
\centering
\includegraphics[width=\textwidth]{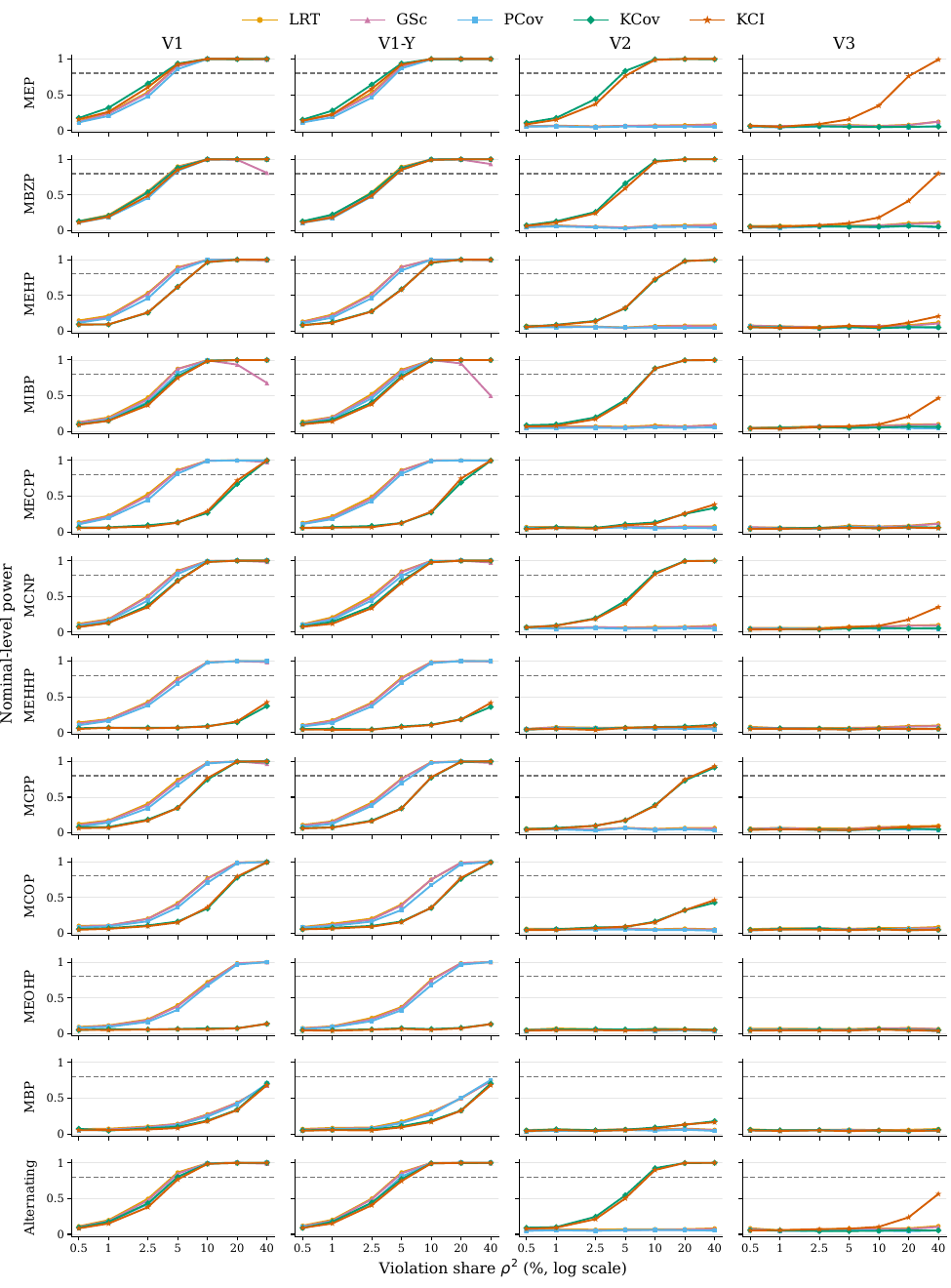}
\caption{Nominal-level power of the structural sufficiency tests against the violation share $\rho^2$ for gestational age in the PROTECT power study. The nominal-level power is the proportion of replications with $p\leq0.05$, as in the PROTECT analysis. Other details are as in Figure~\ref{fig:protect-power-cal}.}
\label{fig:protect-power-nom}
\end{figure}

\textbf{Nominal-level power.}
At the nominal $5\%$ level used in the PROTECT analysis, the findings are largely unchanged (Tables~\ref{tab:protect-power-linear-nominal} and~\ref{tab:protect-power-other-nominal} and Figure~\ref{fig:protect-power-nom}). The same combinations of test, setting, direction, and outcome reach a power of $0.80$, and the values of $\rho^2_{80}$ differ only slightly from their level-calibrated values (for example, $4.1\%$ instead of $4.3\%$ for LRT in the MEP direction under V1). At the nominal level, $\rho^2_{80}$ is slightly lower for LRT and GSc, which reject a little more often than $5\%$ in P0, and slightly higher for PCov and KCI, which reject a little less often.

\begin{table}[!htbp]
\caption{Highest level-calibrated power among the tests and largest absolute bias of the joint maximum likelihood estimator at violation share $\rho^2=5\%$, by direction, in the PROTECT power study.}
\label{tab:protect-power-bias}
\centering
\footnotesize
\begin{tabular}{lcccccc}
\toprule
& \multicolumn{2}{c}{V1: GA (NIE)} & \multicolumn{2}{c}{V1-Y: GA (NDE)} & \multicolumn{2}{c}{V1: PTB (NIE)}\\
\cmidrule(lr){2-3}\cmidrule(lr){4-5}\cmidrule(lr){6-7}
Direction & Power & $|\text{Bias}|/\text{ESE}$ & Power & $|\text{Bias}|/\text{ESE}$ & Power & $|\text{Bias}|/\text{ESE}$\\
\midrule
MEP & 0.94 & 0.13 ($L_1$) & 0.94 & 0.18 ($L_1$) & 0.94 & 0.16 ($L_2$) \\
MBZP & 0.88 & 0.33 ($L_1$) & 0.88 & 0.30 ($L_1$) & 0.88 & 0.26 ($L_3$) \\
MEHP & 0.88 & 0.15 ($L_3$) & 0.89 & 0.17 ($L_3$) & 0.86 & 0.21 ($L_1$) \\
MIBP & 0.87 & 0.42 ($L_1$) & 0.84 & 0.37 ($L_1$) & 0.85 & 0.27 ($L_3$) \\
MECPP & 0.84 & 0.24 ($L_2$) & 0.85 & 0.30 ($L_2$) & 0.82 & 0.19 ($L_2$) \\
MCNP & 0.84 & 0.58 ($L_2$) & 0.83 & 0.65 ($L_2$) & 0.79 & 0.39 ($L_2$) \\
MEHHP & 0.73 & 0.32 ($L_3$) & 0.74 & 0.31 ($L_3$) & 0.70 & 0.26 ($L_3$) \\
MCPP & 0.70 & 0.58 ($L_2$) & 0.74 & 0.79 ($L_2$) & 0.74 & 0.48 ($L_3$) \\
MCOP & 0.39 & 1.25 ($L_2$) & 0.38 & 1.48 ($L_2$) & 0.38 & 1.16 ($L_2$) \\
MEOHP & 0.36 & 0.41 ($L_3$) & 0.35 & 0.48 ($L_3$) & 0.35 & 0.39 ($L_3$) \\
MBP & 0.13 & 1.58 ($L_1$) & 0.16 & 1.73 ($L_1$) & 0.12 & 1.43 ($L_1$) \\
\addlinespace
Alternating & 0.84 & 0.42 ($L_1$) & 0.85 & 0.59 ($L_1$) & 0.85 & 0.34 ($L_3$) \\
\bottomrule
\end{tabular}

\smallskip
\begin{minipage}{0.9\textwidth}
\scriptsize GA, gestational age; PTB, preterm birth; NIE, natural indirect effect; NDE, natural direct effect; ESE, empirical standard error. Power is the highest level-calibrated power among the tests. For each direction and setting, the bias is that of the NIE (V1) or NDE (V1-Y) of the latent coordinate, shown in parentheses, with the largest absolute bias. Effects are in weeks for GA and on the log odds ratio scale for PTB.
\end{minipage}
\end{table}

\textbf{Bias of the effect estimates under violations.}
Violations that the tests are unlikely to detect can bias the estimated effects, and the bias grows as the power falls (Table~\ref{tab:protect-power-bias}). A violation through the mediator (V1) biases mainly the natural indirect effect, and a violation through gestational age (V1-Y) biases mainly the natural direct effect. At $\rho^2=5\%$, for the eight metabolites other than the anchor indicators and for the alternating direction, the highest power among the tests is at least $0.70$, and the largest absolute bias of the joint maximum likelihood estimator is at most $0.79$ empirical standard errors. For MCOP and MBP, the highest power is at most $0.39$, and the effects of $L_2$ and $L_1$ are biased by $1.16$ to $1.73$ empirical standard errors. For MEOHP, the power is also low, but the bias is at most $0.48$ empirical standard errors. The naive two-stage estimator has biases of similar size.

\textbf{Summary.}
In data of the size and structure of PROTECT, all five tests have type I error rates close to the nominal level. LRT, GSc, and PCov detect with power $0.80$, under both versions of power, a linear dependence of 15-oxoETE or gestational age on the metabolite-specific variation of a single metabolite that explains about $4\%$--$7\%$ of the residual variance, unless the metabolite is one of the anchor indicators. Dependences on the metabolite-specific variation of MBP, MCOP, and MEOHP are much harder to detect, and those through MBP and MCOP bias the estimated effects of $L_1$ and $L_2$ by more than one empirical standard error at $\rho^2=5\%$. Only KCov and KCI detect variance violations, and only for metabolites with large metabolite-specific variances. Quadratic violations are rarely detected, and only KCI detects them, for MEP and MBZP at violation shares above $20\%$. These conclusions hold for both gestational age and preterm birth.

\clearpage

\bibliographystyle{imsart-nameyear}
\bibliography{references}

\end{document}